# A BIT–TOKEN Theory of Artificial Intelligence

Bo Bai

As the cost of training and running LLMs grows, what can information theory tell us about the capabilities we gain? We propose that intelligence is the ability to predict what matters for a task and update those predictions as evidence arrives. Our **BIT–TOKEN Theory** examines Weaver’s three levels through the work of Shannon and Kolmogorov. Level A reviews **Classical Information Theory** and its Kolmogorov dual, where the atom is the **BIT** and the task is to *recover* it. At Level B, **Semantic Information Theory** asks how to *predict* the next **TOKEN**. We represent tokens as semantic vectors and model next-token prediction (NTP) in a Transformer as nonlinear vector autoregression (B.0). The NTP–Granger thesis relates NTP to predictive dependence. Over the same prompting policies meeting a mean reward floor, semantic information capacity is the supremum of mean information gain and token complexity is the infimum of expected generated length (B.1). The sequential information bottleneck (IB) and Fisher–Rao geometry motivate the division of labor between Attention and the feed-forward network (FFN) (B.2). We study first-order optimality of Attention as an IB encoder via Hirschfeld–Gebelein–Rényi modes and Jaynes’ maximum entropy (B.3.1). A Hopfield model of the FFN as an approximate IB decoder reveals an Attention–FFN capacity mismatch (B.3.2). We ask which optima training can reach (B.3.3), connect mixture-of-experts models to the CEO problem (B.4) and pose three conjectures linking the mathematical descriptions of Level B (B.$\infty$). Solomonoff’s prior motivates a mixture over prompts. Levin complexity motivates a task cost combining program length with the logarithm of expected token use. Level C delves into **Pragmatic Information Theory**, where the task is to *act* and the two atoms are required jointly — tokens carry the intent, bits execute it. We propose a Neyman–Pearson criterion for action (C.0) and identify conditions under which a verifier’s evidence requirement implies a lower bound on generated tokens (C.1). We study physical feedback through the IB framework (C.2) and close with two conjectures linking prediction and logic (C.$\infty$). **Whereas the BIT defined the Information Era, the TOKEN will define the AI Era.**

**Dr. Bo Bai** (ee.borisbai@gmail.com) received his Ph.D. in Electronic Engineering from Tsinghua University, Beijing, 2010, where he was recognized as a Young Academic Talent of Tsinghua University. He then served as a Research Associate in the Department of Electronic and Computer Engineering at Hong Kong University of Science and Technology (2010–2012), and as an Assistant Professor in the Department of Electronic Engineering at Tsinghua University (2012–2017). He currently serves as Director of Leibniz Research Center, President of Modeling, Simulation and Mathematical Applications Institute, Director of Theory Lab, and Chief Scientist of Information Theory, 2012 Laboratories, Huawei Technologies Co., Ltd., Hong Kong. His research lies at the confluence of classical and algorithmic information theory, signal processing, statistical physics, and information geometry, with a focus on their application to the foundations of machine learning, LLMs, and data science.

Dr. Bai is an IEEE Senior Member, and has authored over 150 peer-reviewed publications in leading IEEE and ACM journals and flagship conferences, along with two book chapters and one textbook. He currently serves as an Associate Editor for *IEEE Communications Surveys & Tutorials*, and previously served as the founding Vice Chair of the IEEE TCCN SIG SBD-CRN. He has contributed to the Technical Program Committees of numerous IEEE conferences and regularly reviews for leading IEEE and ACM transactions, journals, and conferences. He received the IEEE ICC 2016 Best Paper Award.

**Relation to earlier work**: Part of Level B — the token substrate (B.0), the directed-information account of LLMs (B.1.1), and the ELBO, generalization, and memory-capacity results of B.3.2 — develops, in revised and in places corrected form, material first released in the preprint [1]. The present monograph supersedes that preprint in scope and notation.

**Acknowledgments**: I am indebted to my colleagues Tingyi Wu, Xueyan Niu, Ken Zhang, Chaorui Zhang, Yuan Lan, Zhimeng Zhong, Bing Chen, and Qunying Zhang for the many stimulating discussions that shaped the ideas in this monograph. I am grateful to colleagues in the information theory community who, through various academic exchanges over the years, introduced me to directed information that proved foundational to this monograph. I also thank the broader Theory Lab community for fostering an intellectual environment in which cross-disciplinary inquiry — at the confluence of classical and algorithmic information theory, signal processing, statistical physics, information geometry, and the categorical and type-theoretic foundations of machine learning — can flourish.

*“The interesting question is,*<br>
*just because something thinks differently from you,*<br>
*does that mean it’s not thinking?”*

— Alan Turing as portrayed in *The Imitation Game*, 2014

# Contents

# 1. Introduction

Several months after the release of ChatGPT in late 2022, we hosted Prof. Erdal Arıkan, the inventor of polar codes, for a panel discussion.[1] Our colleague Dr. Wu opened with a question. “Prof. Arıkan, what do you consider the paramount conceptual breakthrough of the Information Era?” After a brief pause, he replied, “The **BIT**. I believe the bit stands as the greatest invention of the Information Era.” His answer left us with a question of our own. What plays the same foundational role in the AI Era? After several years of working with large language models (LLMs), our answer is the **TOKEN**.

## 1.1. From BIT to TOKEN

Why did the BIT matter so much? It gave **Shannon’s theory of communication** [2] and **Turing’s theory of computation** [3] a common language. Shannon asked how far we can compress the output of a source and at what rate we can transmit it reliably. Turing asked what we can compute by following a finite set of rules. His universal machine can simulate any Turing machine given its description and input. Yet no algorithm can decide for every such pair whether the computation will halt.

Kolmogorov brought the two perspectives together. How few bits suffice to describe an individual message if the receiver can run the description as a program? The length in bits of the shortest program that produces the message on a fixed universal Turing machine is its **Kolmogorov complexity** [4]. Even a short program can take a long time to run. Fig. 1 illustrates this interplay between communication and computation, adapting a diagram in [5].

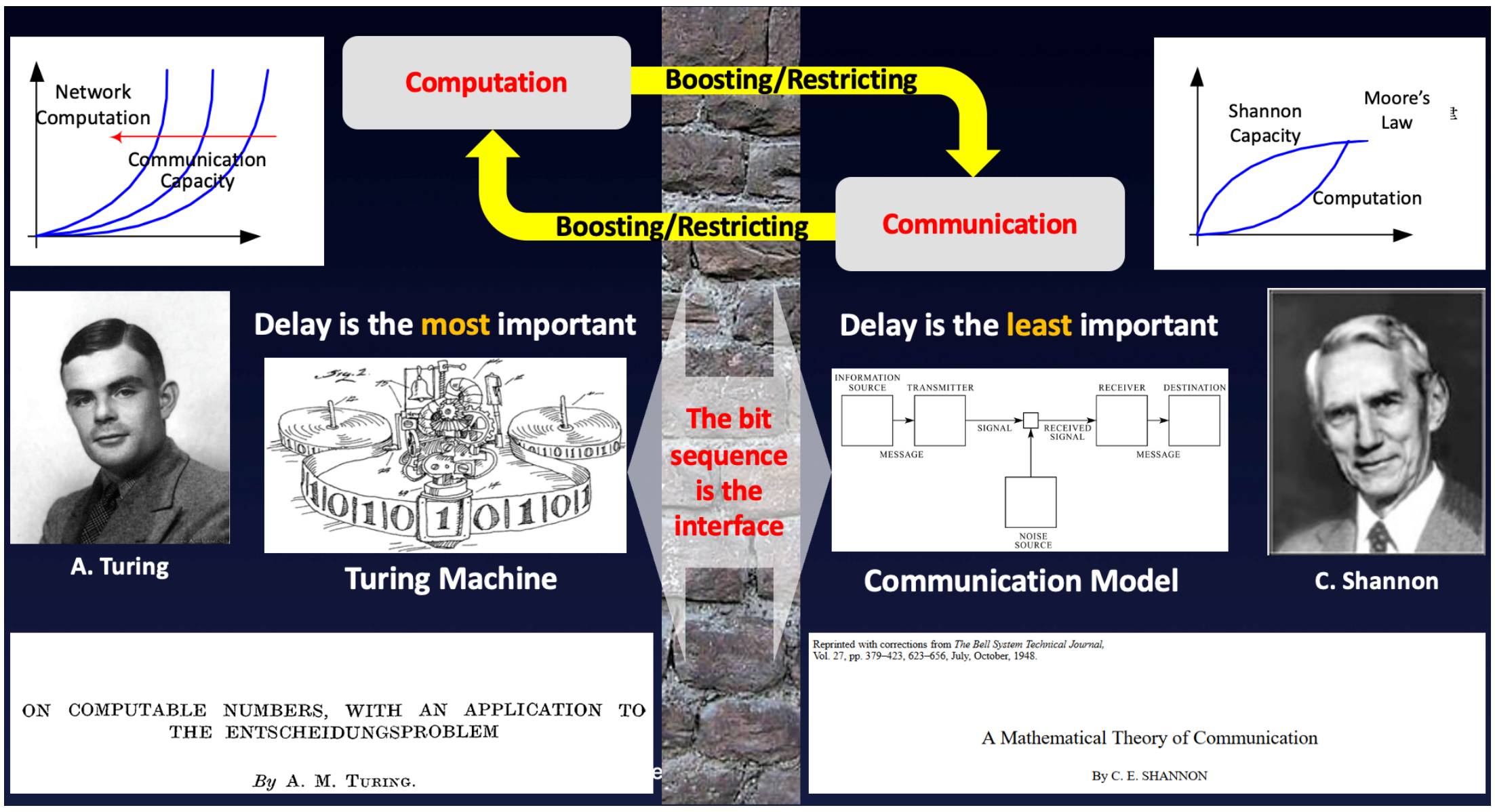

Fig. 1: The BIT connects Turing’s theory of computation with Shannon’s theory of communication. Decoding a message takes computation. Running a program on multiple processors can require them to exchange messages.

The **TOKEN** connects prediction to the cost of inference. An autoregressive LLM predicts the next token from the prompt and the answer so far. Each generated token counts as one decoding step and becomes part of the context for the next prediction.

[1] The event was broadcast live on Chaspark°.

## 1.2. Beyond Reliable Communication

In his 1949 account of Shannon’s theory, Warren Weaver distinguished three levels of the communication problem [6].

- **Level A (Technical Problem):** How accurately can the symbols of communication be transmitted?
- **Level B (Semantic Problem):** How precisely do the transmitted symbols convey the intended meaning?
- **Level C (Effectiveness Problem):** How effectively does the received meaning affect conduct in the desired way?

One of Shannon’s great insights was that we can study the limits of reliable communication without first having a theory of meaning [2]. We can verify that a receiver has reproduced a question word for word without understanding it. What changes when we ask the receiver to answer the question?

We approach Weaver’s semantic problem through prediction. At Level A, the message is what we seek to recover. In our formulation of Level B, the same message becomes evidence. We ask what it enables the receiver to predict.

Two messages may be interchangeable for one prediction and crucially different for another. A receiver that cannot distinguish them must give the same forecast for both. For a given prediction task, we call the distinction *semantically relevant* if the conditional distribution of the target differs between the two messages.

When we train an LLM, the prefix is the evidence and the next token is the target. Two prompts may have the same next-token distribution yet call for different answers. A distinction that matters little for the next word may decide whether we should act on the completed answer.

We organize this book around three tasks. At Level A the receiver recovers a message whose basic unit is the BIT. At Level B the model predicts the next TOKEN in context. At Level C the agent decides whether to act. Here the two units meet again. A sequence of predicted tokens can specify the very bits a processor will execute. *Even if we know exactly what those instructions will do, should we authorize their execution?* We call this framework **BIT–TOKEN Theory**.

**Remark 1.1** (Weaver’s Three Levels in Code Repair): “I clicked ‘Pay’ once and was charged twice.” The store sends the complaint and its checkout code to a coding agent.

**A. Recover.** Did the agent receive an exact copy of the complaint and the code?

**B. Predict.** What change would prevent the second charge? The agent finds that each click sends two payment requests and proposes removing the duplicate.

**C. Act.** In a test of the patch, one click sends one request. Should the store deploy the fix now? Restarting the service would interrupt payments in progress. Waiting risks charging more customers twice.

## 1.3. Prediction Is Intelligence

In Section 1.2 the question of meaning led us to prediction. LLMs invite us to follow the path in reverse. A machine pretrained to predict the next token in a text can sometimes work out an answer that eluded the person who asked the question.

*Why should learning to predict the next token give rise to intelligence?*

The word *next* tells us where the token occurs. It tells us very little about what it takes to predict it. Sometimes the surest way to anticipate the conclusion of an argument is to work through the argument oneself.

A familiar turn of phrase may also give the conclusion away. Yet the same argument admits many wordings, and a change in a single premise can reverse the conclusion. When the text reflects this dependence, the cost of overlooking the premise may appear in the prediction loss hundreds of tokens later. A training objective that scores one token at a time can thus reward a model for preserving distinctions we called *semantically relevant.*

One test of understanding is whether we can anticipate which conclusions still hold under an unfamiliar combination of premises. The same capacity lets us think before we act. We can weigh the consequences of several courses of action even when we can take only one. *Some consequences never come to pass precisely because we foresee them.*

Once we act, the outcome becomes evidence. A distinction we overlooked may prove decisive and lead us to revise our expectations in other situations. What unites learning, understanding and deliberation in our account is the ability to judge, in light of what *did* happen, what *would* happen under different conditions.

**Thesis 1.1** (Prediction Is Intelligence): We propose that intelligence is the ability to **predict what matters for a task** and **update those predictions as evidence arrives**.

Why, then, is the view that *compression is intelligence* so appealing? Occam’s razor favors the simpler of two equally good explanations. The two-part minimum description length principle counts the bits needed to describe both a model and the data it encodes [7]. The Hutter Prize° uses lossless text compression as a test of machine intelligence.

Our answer is that *predictability makes compression possible.* With a shared predictor, ideal code length equals cumulative log loss in bits. A prefix code can in turn yield a predictor. Yet the compressibility of the past alone cannot guarantee the predictability of the future.

In Kolmogorov’s formulation (Section 1.1), the shortest program prints the observed history and halts. Where it halts, the problem of induction begins. Solomonoff gives shorter programs greater weight in predicting how that history will continue (Section 4.4).

We can now put our opening question more precisely. When does learning to predict *what people write* enable a machine to predict *what matters for a task*?

**Remark 1.2** (A Thousand Passes and the Next Test):

A lab tests whether a material’s band gap meets a fixed criterion (Subsection 14.2.6). Suppose that at 300 K all samples from a batch give the same verdict. Each batch is equally likely to pass or fail, independently of the others. The lab tests 1,000 samples from one batch. All pass.

**Why does one bit suffice?** The lab and the receiver both know the sampling rule and the number of tests. The lab sends one bit for the first verdict. The receiver can now predict each of the remaining 999 verdicts with certainty. That predictability saves all 999 bits the lab would otherwise send at one bit per test.

**Will sample 1,001 pass?** If it comes from the same batch, the probability is one. If it comes from an independently chosen batch, the probability is one half. The first 1,000 verdicts have exactly the same distribution and exactly the same one-bit code under either sampling rule.

Suppose the lab starts a new batch and the first sample fails. The previous 1,000 passes gave us no advantage in predicting this failure. Yet this one failure settles the verdict for every remaining sample in the new batch. The very bit we could not save is the bit that lets us predict all the others.

**Which prediction matters?** In a separate experiment the lab draws samples from a new population and varies the test temperature. Each record gives a temperature $x$ from a finite set and a verdict $y$. The lab knows $x$ when it asks for a prediction of $y$. With a shared predictor, the ideal length of the record in bits is

$$-\log_2 \mathbb{P}(x, y) = -\log_2 \mathbb{P}(x) - \log_2 \mathbb{P}(y \mid x).$$

The bars show these two costs for **(300 K, PASS)**. Each model forecasts the verdict it considers more likely at the observed temperature.

| **Model** | $\mathbb{P}(300\text{ K})$ | $\mathbb{P}(\text{PASS} \mid 300\text{ K})$ | **Temperature** + **Verdict** | **Bits** | **Forecast** |
| --- | --- | --- | --- | --- | --- |
| **A** | 0.20 | 0.80 | **2.32** **0.32** | 2.64 | **PASS** |
| **B** | 0.80 | 0.20 | **0.32** **2.32** | 2.64 | **FAIL** |

Both models give this record a probability of $0.16$ and use about $2.64$ bits. B saves two bits on the temperature and spends exactly those two bits on the verdict. The lab already knew the temperature. For this PASS, A saves $\log_2(0.80/0.20) = 2$ bits on the prediction the lab asked for. A FAIL would reverse the advantage.

If the pass probability at 300 K is $q$, A’s expected saving over B is $2q - 2(1 - q) = 4q - 2$ bits per verdict. A has lower expected loss exactly when $q > 0.5$. One record cannot settle that question.

## 1.4. Three Questions About LLM Inference

Thesis 1.1 concerns the ability to predict what matters for a task. A language model assigns probabilities to tokens. How can we relate a forecast at one position to the performance of the model on a complete task?

Shannon’s theory of reliable communication suggests a way to organize the inquiry. We first specify a criterion for success. We then describe the process by a probability law and ask what performance is attainable under that law.

| | Reliable communication | LLM inference |
| --- | --- | --- |
| **Q1**<br>Criterion | What does reliable recovery mean? | What are semantics for LLMs, mathematically? |
| **Q2**<br>Model | What law maps inputs to channel outputs? | What is an information-theoretic model of LLMs? |
| **Q3**<br>Performance | Which rates permit vanishing block error? | How should we measure inference performance? |

**Q1. Which distinctions must a representation preserve?** In reliable communication, two distinct messages must remain distinguishable. For prediction, the answer depends on the target. We call two prefixes *predictively equivalent* if they give the same conditional distribution for the chosen reference target (Definition 7.4.1.1). The same state can then serve both prefixes without increasing the minimum achievable log loss. A different target may require a finer distinction.

**Q2. How does the prompt influence the answer?** We model an autoregressive LLM as a channel with state and feedback. Fix the prompt, the decoding rule and the stopping rule. By the chain rule, the conditional laws of successive tokens then determine the distribution of complete answers.

This gives a direct connection between token prediction and task performance. For a fixed task with a binary success criterion, the probability of success is the sum of the probabilities of all acceptable answers. More generally, a reward function assigns a score to each answer. Its expectation depends on both the law of generation and the chosen task.

**Q3. What performance is attainable?** Fix a population of tasks and a required mean reward. Among prompting policies that meet this requirement, how much information can the prompt convey to the answer? How few tokens must the model generate on average? The two questions lead to *semantic information capacity* and *token complexity*.

The evidence shapes the predictive law. Once we specify how to score an answer, that law determines the expected reward. But the evaluator, like the model, needs information. Hold a correct answer fixed and change the question so that the answer is now wrong. *What must the evaluator know about the question to detect the error?* At Level C the verdict may determine whether an agent acts.

**Remark 1.3** (What Does a Good Answer Have to Preserve?):

Choose France or Italy with equal probability. Independently, toss a fair coin to choose the wording. For France, ask “What is the capital of France?” or “Which city is France’s capital?” Substituting Italy gives two more questions.

**Which distinctions matter for meaning?**

Repeating the question verbatim takes two bits, one for the country and one for the wording. Suppose we can keep only one bit. Keeping the country lets us answer perfectly. Both questions about France call for “Paris” and both questions about Italy call for “Rome”. Keeping only the wording leaves the two cities equally likely.

**Does more information imply a better answer?**

Let $X$ be the country and $Y$ the city the model names, either Paris or Rome. The mutual information $I(X; Y)$ measures the average reduction in uncertainty about the country when we observe the city. Accuracy measures how often the city is correct.

| Decoder | $I(X; Y)$ | Accuracy |
| --- | --- | --- |
| Correct | 1 bit | 100% |
| Noisy | 0.531 bits | 90% |
| Swapped | 1 bit | 0% |
| Always Paris | 0 bits | 50% |

For either country, the noisy decoder names the correct city with probability $0.9$. Hearing “Paris” raises the probability of France from $0.5$ to $0.9$. On average, the reply reduces our uncertainty from one bit to about $0.469$ bits, a gain of $0.531$ bits.

The swapped decoder always names the other city. Hearing “Paris” now tells us with certainty that the question was about Italy. We can recover the country perfectly even though every answer is wrong.

**What does a prediction cost?**

Keep the noisy decoder and change only how it reports the city. Count each word as one token and include one end-of-sequence token. The score depends only on the city.

| Reply format | Accuracy | Generated tokens |
| --- | --- | --- |
| “Paris” or “Rome” | 90% | 2 |
| “It is Paris” or “It is Rome” | 90% | 4 |

The longer reply costs twice as many tokens for either city. A theory of LLM inference must specify **what matters for the task**, **how much information the answer conveys** and **what it costs to generate**.

## 1.5. A BIT–TOKEN Theory of Artificial Intelligence

The rows of Fig. 2 follow Weaver’s three levels. The columns trace the probabilistic and algorithmic approaches to recovery and prediction.

**The probabilistic approach.** In Shannon’s theory [2] the source law determines the average description length attainable in the limit. In autoregressive inference we ask how much the prompt reduces uncertainty about the next token once the answer prefix is known.

Massey’s directed information [8] lets us follow that gain through a sequence. To look inside the model, we ask what its state retains about the future and how changes in that state affect the predicted probabilities. These questions lead to the information bottleneck of Tishby, Pereira and Bialek [9] and to Amari’s work on information geometry [10], [11].

**The algorithmic approach.** Kolmogorov complexity [4], [12] starts with an individual object and asks for its shortest description. For a finite-alphabet i.i.d. source with a computable law, expected prefix complexity per symbol converges to the entropy rate [13], [14] (Section 2.3).

How should a program that explains the past influence a forecast? Inspired by Carnap’s account of confirmation [15], Solomonoff gave more weight to shorter programs when predicting a continuation [16], [17], [18]. Levin’s $\mathrm{Kt}$ complexity adds a logarithmic running-time penalty to program length [19], [20]. This motivates charging for both an agent’s description and its expected token use (Section 5.7).

Why start with probability? Kolmogorov complexity is uncomputable in general. We can score forecasts on held-out data. Expected log loss equals source entropy plus the Kullback–Leibler (KL) divergence from source to forecast. We can thus compare forecasts with and without a prompt even when estimating mutual information is difficult [21].

**From prediction to action.** In Section 1.1 we asked for the shortest program with a given output. If a machine can write the program for us, *what must we still tell it?*

The last row of Fig. 2 brings probability and logic together. A model can propose a program and a proof that it meets a specification. Even a flawless proof leaves us to judge whether the specification captures the user’s intent.

How should we act under uncertainty? A Bayesian rule uses a prior and a utility function. Given the laws of the evidence under invalid and valid proposals, the Neyman–Pearson rule [22] caps acceptance under the first law and maximizes it under the second.

Carnap and Bar-Hillel’s semantic information [23], [24] and Carnap’s modal logic [25] motivate our interest in compositional meaning. For surveys see [26], [27].

**Remark 1.4** (What Does Expediting an Order Guarantee?): A system can guarantee that an upgrade sets an order’s service field to “expedited” (Subsection 14.2.4). Does this make on-time delivery more likely? A proof about the record alone cannot tell us.

| | | **Probabilistic Axis**<br>*Shannon Register* | **Algorithmic Axis**<br>*Kolmogorov Register* |
| --- | --- | --- | --- |
| **BIT**<br>*Recover*<br>↓ | **Level A**<br>*Technical Problem* | **Classical Information Theory**<br>• Chapter 2: Classical Information Theory: BIT and Its Limits | • Section 2.3: Algorithmic Dual: Kolmogorov Complexity |
| **TOKEN**<br>*Predict*<br>↓ | **Level B**<br>*Semantic Problem* | **Semantic Information Theory**<br>• Chapter 3 (B.0): The Token Substrate: Semantic Vector Space and Transformer Dynamics<br>• Chapter 4 (B.1.1): End-to-End Modeling I: Directed Information and Granger Causality<br>• Chapter 5 (B.1.2): End-to-End Modeling II: Token Complexity for Inference<br>• Chapter 6 (B.2.1): Architectural Optimality I: Sequential Information Bottleneck<br>• Chapter 7 (B.2.2): Architectural Optimality II: Fisher–Rao Geometry of Semantic Representations<br>• Chapter 8 (B.3.1): Module Optimality I: Attention as Modal Decomposition and Its Sequence Limit<br>• Chapter 9 (B.3.2): Module Optimality II: Energy, Memory Capacity, and the Attention–FFN Mismatch<br>• Chapter 10 (B.3.3): From Statics to Dynamics: Phases of Training and the Algorithmic Threshold<br>• Chapter 11 (B.4): Architectural Extension: Understanding MoE via the CEO Problem<br>• Chapter 12 (B.$\infty$): Open Problems in Semantic Information Theory | • Section 4.4: Algorithmic Dual: Solomonoff’s Universal Prior<br>• Section 5.7: Algorithmic Dual: Levin Complexity |
| **TOKEN**<br>&<br>**BIT**<br>*Act* | **Level C**<br>*Effectiveness Problem* | **Pragmatic Information Theory**<br>*Probabilistic Prediction + Logical Guarantee*<br>• Chapter 13 (C.0): Pragmatic Information Theory: The Neyman–Pearson Foundation<br>• Chapter 14 (C.1): From Prediction to Action: The Effectiveness Problem<br>• Chapter 15 (C.2): Embodiment: The Physical Completion of the Action Loop<br>• Chapter 16 (C.$\infty$): Open Problems in Pragmatic Information Theory | |

Fig. 2: A BIT–TOKEN Theory of Artificial Intelligence

## 1.6. Organization of the Book

The three questions give us a way to read the chapters together. We first answer them for the transmission of a message. We then follow the information in that message through an LLM, from the prompt to the answer and finally to a decision.

**Level A (Chapter 2) — reliable communication.** After a brief history of information theory and AI (Section 2.1), Subsection 2.2.1 answers the three questions for finite-alphabet i.i.d. sources and memoryless channels. Reliable recovery requires the probability of a block error to vanish as the block length grows. The source law determines the rate needed to describe the message. The channel law determines the rate at which we can reliably transmit it.

For reliable recovery the source itself supplies the target. For inference we must specify what is to be predicted from the message.

**Level B (Chapter 3–Chapter 12) — LLM inference.**

**Q1. Meaning in token space (B.0, Chapter 3).** Which distinctions in a prompt must a model preserve? We start with the geometry of token embeddings and ask how much of that geometry survives compression. To assess a representation as a predictor, we also need a target. Contrastive prediction gives a lower bound on the information a code retains about a future observation (Theorem 3.2.5.1). We then model Transformer decoding as a nonlinear vector autoregression.

**Q2. Prediction given a prompt (B.1.1, Chapter 4).** We model an LLM as a channel with state and feedback. Each token the model generates becomes part of the history for the next prediction. The predictive gain in Section 1.5 is the reduction in optimal expected log loss when the prompt is available in addition to the answer prefix. It equals a conditional mutual information (Proposition 4.3.1). Under the single-turn stopping rule the gains sum in expectation to the mutual information between prompt and answer (Proposition 4.2.3.1).

When does next-token prediction (NTP) recover the Granger dependencies of the reference process? By the NTP–Granger thesis (Thesis 4.3.1), matching the reference conditional law suffices when we compare forecasts on the same distribution of histories. Identifying the effects of interventions requires further evidence or assumptions.

**Q3. Information and cost (B.1.1–B.1.2).** Fix the task distribution, model, decoder, prompt length and generation budget. Consider all prompting policies that meet a given mean reward target. What is the most information the prompt can convey to the complete answer? What is the least expected number of generated tokens? The first question defines *semantic information capacity* (Definition 4.2.3.3). The second defines *token complexity* (Definition 5.3.1). Different policies may attain the two optima.

In *The Bitter Lesson* [28], Richard Sutton stresses the value of general methods that can exploit more computation. How much generation does a given task require? Chapter 5 relates these quantities through bounds on information gain per token (Theorem 5.4.1). It then asks how an agent can use feedback to choose later prompts and how to account for both the agent’s description and its token use (Section 5.7).

**From predictions to internal representations.** An end-to-end analysis tells us what a model can achieve and at what cost. To explain a gap in performance, we must distinguish what the model retains about the target from how well it uses that information.

- **B.2.1 — Architectural Optimality I: Sequential Information Bottleneck (Chapter 6).** What should an encoder retain from a prefix, and how should a decoder use the resulting state? The sequential information bottleneck asks how much each state adds about the continuation given earlier states. In next-token prediction the text supplies a target at every position.

  Expected log loss separates into reference uncertainty, information lost in encoding and a penalty for decoder mismatch (Eqn. (159)°, Eqn. (160)°). This helps us assess the costs of quantization, pruning and distillation.

- **B.2.2 — Architectural Optimality II: Fisher–Rao Geometry of Semantic Representations (Chapter 7).** Which prefixes can share a state? Prefixes with the same conditional law for the next reference token form a *predictive class* (Definition 7.4.1.1). On finite alphabets with unrestricted encoders and decoders, the minimum rate for preserving that law is the entropy of the class label (Proposition 7.4.1.1).

  The Fisher–Rao metric measures local changes in next-token probabilities. We study natural gradient descent and ask how far a predictive law must move, in KL divergence, to meet a reward target.

A Transformer offers one way to implement encoding and decoding. How does Attention gather evidence from the context, and how does the feed-forward network (FFN) use this evidence to predict the next token?

A head has limited width. To ask which dependencies it can capture, we draw on Hirschfeld–Gebelein–Rényi maximal correlation [29], [30], [31] and Jaynes’ maximum-entropy principle [32]. To ask how many associations the decoder can store, we turn to Hopfield and Gardner [33], [34].

Can training reach the predicted limits? Replica and dynamical mean-field methods [35], [36] motivate the study of learning thresholds [37], [38]. When a model routes inputs to several experts, Berger’s CEO problem [39] offers a way to compare expert specialization with distributed source coding.

**Provisional chapter overviews.** The summaries from Chapter 8 onward will be revised as each chapter stabilizes.

- **B.3.1 — Module Optimality I: Attention as Modal Decomposition and Its Sequence Limit (Chapter 8).** *Pending revision after this chapter stabilizes.* Reading the concrete Attention mechanism through the **Hirschfeld–Gebelein–Rényi (HGR) maximal correlation** and Jaynes’ **maximum-entropy (MaxEnt) principle**, three results follow. Unconditionally, a head of width $d$ is a rank-$d$ separable scorer and so cannot recover more of the query–context dependence than its top $d$ modal directions contain: head width is a **modal budget** with a hard floor. Under two named hypotheses the bilinear query–key gate attains that floor, making it the **optimal** low-rank truncation of the HGR modal decomposition — hence a **first-order approximation of query–context mutual information**. The softmax is then the unique MaxEnt completion of the resulting score. The two-part structure is optimal under four postulates — bilinear sufficiency, canonical normalization, full-support aggregation, first-moment adequacy — and known Attention variants map to relaxations of these postulates. Multi-head Attention is read as a parallel modal budget with a multiterminal **CEO** structure on the encoder side, in which capacity depends only on the product $hd$ while the split buys aggregation structure instead. The chapter closes by charging one of its own postulates: because full-support aggregation asserts the MaxEnt completion over the entire admissible prefix, the Attention output converges almost surely to a length-independent limit at rate $1/L$ — Attention *forgets* — a rate quantified through a hierarchy of ergodic, large-deviation and concentration bounds whose sequence-dependence hypotheses are exactly the escape routes from it.

- **B.3.2 — Module Optimality II: Energy, Memory Capacity, and the Attention–FFN Mismatch (Chapter 9).** *Pending revision after this chapter stabilizes.* With Attention’s form already fixed in B.3.1 as the IB encoder, this chapter closes the IB pipeline on the decoder side and then prices the two halves against each other. The FFN is identified as an **approximate IB decoder** — nonlinear associative map plus vocabulary softmax, read as a continuous-state Hopfield / energy-based memory — whose capacity to realize the relevance map is bounded by a Gardner-type exponential along the parameter axis; a generalization-error bound via local Rademacher complexity controls the out-of-sample decoder KL. Setting that storage exponential against the encoder-side $\frac{1}{L}$ forgetting of Attention mechanism yields the **Attention–FFN capacity mismatch**: an exponentially capacious IB decoder starved by a bottleneck that loses long-range content, the two capacities living on different axes so that enlarging parametric memory cannot buy back sequence-length forgetting.

- **B.3.3 — From Statics to Dynamics: Phases of Training and the Algorithmic Threshold (Chapter 10).** *Pending revision after this chapter stabilizes.* Everything B.2 and B.3 have established to this point describes the Transformer without describing its training: B.3.1′s converses hold at whatever parameters training returns, and B.3.2 counts the configurations that **exist** without following a path to one. This chapter names that restriction and turns it into a question. The statistical physics of inference distinguishes an **information-theoretic** threshold, below which the data determine the solution, from an **algorithmic** one, below which local search actually finds it; between them lies a **hard phase** in which a solution exists and is identifiable while the landscape has shattered into exponentially many metastable clusters that no local algorithm escapes, a phenomenon whose rigorous form is the overlap-gap property [37], [38], [40]. Placed against that pair, B.3.1 engages neither threshold and B.3.2 sits on the static side, so the **reachability** of every optimum the theory has characterized is open. The chapter assembles what mean-field and spin-glass analyses have established about Transformer training specifically — depth-wise representational collapse and the thermodynamic role of residual connections and normalization, the discontinuous transition from position-dominated to semantics-driven Attention, the expressivity ceiling that a spin-glass mapping imposes on linear Attention, and the finding that whether the $h$ heads of B.3.1 evolve as independent agents or as correlated copies is decided by a parameter-scaling choice — and records as explicit open work the replica, kernel and mean-field machinery a first-principles dynamical account would require. It contributes no theorem: its role is to make the preceding chapters’ entitlements unambiguous and to state precisely what would have to be computed to close the gap.

- **B.4 — Architectural Extension: Understanding MoE via the CEO Problem (Chapter 11).** *Pending revision after this chapter stabilizes.* Beyond the single encoder–decoder pair settled in B.3, we connect **mixture-of-experts (MoE)** designs to the classical CEO problem of multiterminal source coding, exhibiting MoE as the categorical dual of CEO — a single encoder routed to many decoders, against many encoders compressed to a single decoder. This isolates the information-theoretic content of expert specialization and routing.

- **B.$\infty$ — Open Problems in Semantic Information Theory (Chapter 12).** *Pending revision after this chapter stabilizes.* Theorem 4.2.3.2 gives a coding interpretation for independent queries with fixed prompt costs. Open questions include capacity for related queries with feedback, the extension to semantic capacity regions (the meaning-aware analogs of the multiple-access, broadcast, and interference channels), a semantic memory capacity that lifts Gardner capacity in B.3.2 from stored patterns to stored meanings, a measure-aware semantic dimension–distortion theory that replaces the worst-case Johnson–Lindenstrauss bound of B.0, a coding theorem modulo semantic equivalence, and the hand-off to Level C through a conjectured semantic-to-pragmatic data-processing inequality. The items divide into three kinds. Most ask for a **new quantity** — a capacity, a capacity region, a dimension–distortion trade-off, a coding theorem. One asks instead whether an optimum the theory has **already** characterized is **reachable**: whether the modal converses of B.3.1, which hold at any parameters, are separated from what gradient training can find by a **hard phase**, in the sense the statistical physics of inference gives that term [37], [38] — B.3.3 sets up that question, and this item is what remains of it after the setup. The chapter then closes on the third kind, three of the theory’s five conjectures, which assert that the probabilistic, geometric and physical idioms of Level B are not parallel descriptions but the same description in different notation. The $\infty$ subscript marks this as the open Level-B horizon.

**Level C (Chapter 13–Chapter 16) — from prediction to action, and the closing conjectures.** Four chapters address the Effectiveness Problem. The first specifies a decision criterion. The second asks what evidence can support a decision and when acquiring it costs tokens. The third considers physical feedback. The fourth returns to the two conjectures that involve the logical part of the theory.

- **C.0 — Pragmatic Information Theory: The Neyman–Pearson Foundation (Chapter 13).** *Pending revision after this chapter stabilizes.* We propose to fix a tolerance for accepting invalid proposals and maximize the probability of accepting valid ones. This criterion is useful when a prior or a common scale for losses is difficult to specify. The chapter distinguishes methods that change the proposal distribution, such as RLHF, from checks that govern release. It derives an evidence requirement for sequential tests that use tool results, measurements or generated text. Size and power refer to the specified pair of laws. Robustness to a new population requires separate justification.

- **C.1 — From Prediction to Action: The Effectiveness Problem (Chapter 14).** *Pending revision after this chapter stabilizes.* What evidence can an agent obtain through its tools? Even perfect forecasts from observational data may leave the effect of an intervention unidentified (Thesis 4.3.1). A representation sufficient for prediction may also discard information needed to decide whether an action is admissible. Section 14.2 quantifies this loss and shows how an enterprise ontology can specify the null hypothesis $H_0$ of C.0 and the changes an action makes to a record. Subsection 14.2.6 connects these guarantees to the Curry–Howard correspondence and asks which survive the composition and translation of ontologies.

  Section 14.3 follows a request from human intent to machine code. Which choices must remain visible to the user when a model writes the program? We examine how AI-native programming languages express those choices. In Rattle a checked proof can leave a choice open if the contract omits it. In llm.asm we ask whether a verifier that sees the program run can tell if it did what the user asked. A change in the request can reverse the correct verdict while leaving the entire execution record unchanged.

  Does bypassing source code save tokens? We separate the costs of generation, verification and execution. Section 14.4 gives a lower bound on expected token use under limits on evidence per observation and observations per generated token. A bound over a trajectory requires conditional tests and an explicit allocation of risk.

- **C.2 — Embodiment: The Physical Completion of the Action Loop (Chapter 15).** *Pending revision after this chapter stabilizes.* The chapter extends the loop TOKEN → world → feedback from software agents to robots that perceive and act in a physical environment. It compares vision–language–action (VLA) policies and world models as information bottlenecks with different relevance variables. A controller may exploit a regularity without representing it as an explicit law. Conversely, a predictor can propose a law even when the available observations leave several mechanisms possible. The chapter asks when additional experiments, human judgment or a formal check can distinguish proposals, and when an implicit, task-specific world model suffices for control.

- **C.$\infty$ — Open Problems in Pragmatic Information Theory (Chapter 16).** *Pending revision after this chapter stabilizes.* Three of the five conjectures can be stated within Level B. The last two require the logical structure of Level C. One connects probabilistic prediction to type theory. The other asks whether the proposed correspondences together give a categorical equivalence.

Thesis 1.1 asks what matters for a task and when a prediction should change. The first question determines which distinctions the representation must preserve. The second directs our attention to the information each observation adds to the history. Level C asks when that evidence justifies action.

Arıkan’s answer brings us back to the BIT. It measures how much evidence reduces uncertainty on average. Each TOKEN gives us a prediction to evaluate and a step of generation to count. **Whereas the BIT defined the Information Era, the TOKEN will define the AI Era.**

# Chapter status

16 chapters · Appendix listed separately

**6 Stable**
Notation has been checked. No proof gaps are known.

**3 Under revision**
The main text is in place. Claims or proofs may change.

**7 Draft**
Key sections are incomplete or outline a research program.

| No. | Part | Chapter | Status | Assessment |
| --- | --- | --- | --- | --- |
| 1 | — | Introduction | **Under revision** | The overviews of Chapters 2–7 are updated. Later overviews await stable chapters. |
| **Level A — BIT, recover** | | | | |
| 2 | A | Classical Information Theory: BIT and Its Limits | **Stable** | The coding results and their sources have been checked. |
| **Level B — TOKEN, predict** | | | | |
| 3 | B.0 | The Token Substrate: Semantic Vector Space and Transformer Dynamics | **Stable** | The scope of the InfoNCE and Attention bounds is explicit. |
| 4 | B.1.1 | End-to-End Modeling I: Directed Information and Granger Causality | **Stable** | The task law is fixed. The coding theorem assumes fixed prompt costs. |
| 5 | B.1.2 | End-to-End Modeling II: Token Complexity for Inference | **Stable** | The bounds specify rate limits and the cost of simulating another agent. |
| 6 | B.2.1 | Architectural Optimality I: Sequential Information Bottleneck | **Stable** | The decoder assumptions and the compression and width bounds are explicit. |
| 7 | B.2.2 | Architectural Optimality II: Fisher–Rao Geometry of Semantic Representations | **Stable** | The minimum rate for exact prediction is proved. The local geometry assumes constant rank. |
| 8 | B.3.1 | Module Optimality I: Attention as Modal Decomposition and Its Sequence Limit | **Under revision** | The Talagrand proof needs revision. A lower bound on information loss is missing. |
| 9 | B.3.2 | Module Optimality II: Energy, Memory Capacity, and the Attention–FFN Mismatch | **Draft** | The mismatch argument still requires a lower bound from B.3.1. |
| 10 | B.3.3 | From Statics to Dynamics: Phases of Training and the Algorithmic Threshold | **Draft** | The survey leaves the training threshold for this model open. |
| 11 | B.4 | Architectural Extension: Understanding MoE via the CEO Problem | **Draft** | The routing model is sketched. The proposed CEO duality is unproved. |
| 12 | B.$\infty$ | Open Problems in Semantic Information Theory | **Draft** | Feedback capacity and three conjectures remain open. |
| **Level C — TOKEN & BIT, act** | | | | |
| 13 | C.0 | Pragmatic Information Theory: The Neyman–Pearson Foundation | **Under revision** | The evidence bound uses two fixed laws. Its use in deployment needs review. |
| 14 | C.1 | From Prediction to Action: The Effectiveness Problem | **Draft** | The bound relates checks to tokens. The harness section is an outline. |
| 15 | C.2 | Embodiment: The Physical Completion of the Action Loop | **Draft** | The chapter outlines how physical feedback could guide action. |
| 16 | C.$\infty$ | Open Problems in Pragmatic Information Theory | **Draft** | Two conjectures address the link to logic and a categorical equivalence. |
| — | — | Appendix: Machine-Checked Proofs | **Under revision** | Lean verifies the source coding converse and the combinatorial part of Cover’s theorem. |

Table 1: Status of each chapter in release r0.1, grouped by the rows of Fig. 2.

# 2. Classical Information Theory: BIT and Its Limits

**Position in the BIT–TOKEN Theory (Level A).** *This chapter assembles the classical, BIT-centered apparatus on which the rest of the monograph is built: Shannon’s information theory [2], its Kolmogorov-side algorithmic dual [4], and the trio of rate-distortion, directed information [8], and information density tools that will carry the autoregressive analyses of Level B. The chapter collects in one place the toolkit Level B will use, makes explicit the heritage from which Levels B and C grow, and identifies the precise points at which the BIT-centered apparatus becomes inadequate for semantic and effective questions.*

**Notation in this chapter.** Logarithms are to base 2. The symbols below are local to this chapter; global symbols are collected in the Notation section.

| Symbol | Description |
| ---: | --- |
| $n, X_{1:n}, Y_{1:n}$ | Block length and generic channel input and output sequences; the global meanings apply from Chapter 3 on. |
| $\mathcal{X}, \mathcal{Y}, \mathcal{Z}$ | Finite alphabets of the generic random variables $X$, $Y$, $Z$. |
| $S, \mathcal{S}, \hat{\mathcal{S}}$ | Source symbol, source alphabet, and reconstruction alphabet. |
| $\ell$ | Length of the source output $S_{1:\ell}$ in Subsection 2.4.2. |
| $j, x_{1:n}(j), \hat{\jmath}, P_e$ | Message index, its codeword, its decoded estimate, and block error probability; $P_e^{\mathrm{s}}$ is the source-block error probability. |
| $R$ | Channel rate (bits/channel use) or compression rate (bits/source symbol); not to be confused with the function $R(\varepsilon_D)$. |
| $\mathbb{P}^*(X), \mathbb{P}^*(Y)$ | Capacity-achieving input distribution and the (unique) induced output distribution. |
| $\mathbb{P}_1, K(\mathbb{P})$ | Per-letter law of an i.i.d. source; Kolmogorov complexity of a computable distribution. |
| $\imath(x; y), \imath(x; y \mid z)$ | Information density and conditional information density Definition 2.4.3.1. |
| $d_{\mathrm{RD}}, \varepsilon_D$ | Per-letter distortion measure and distortion tolerance Definition 2.4.1.1. |
| $\mathcal{U}, \mathcal{T}_k$ | Universal prefix Turing machine and the $k$-th prefix machine of an effective enumeration Section 2.3. |
| $K_{\mathcal{U}}(y), K(y \vert x)$ | Prefix Kolmogorov complexity and conditional Kolmogorov complexity Section 2.3. |

## 2.1. Information Theory and AI

The intersection of information theory and AI is not a modern development. Claude Shannon, the founder of information theory, was one of the four co-proposers, with McCarthy, Minsky, and Rochester, of the 1956 Dartmouth Summer Research Project on AI — the workshop now recognized as AI’s disciplinary birthplace [41]. Shannon’s quantitative framing of information and uncertainty shaped early AI from the outset. His 1950 paper on computer chess pioneered the minimax / evaluation-function paradigm that became central to early AI search [42].

In the subsequent decades, information-theoretic methods reshaped natural language processing (NLP). Building on Jelinek’s 1968 textbook treatment of probabilistic information theory [43], his IBM group throughout the 1970s–80s fused statistical and information-theoretic ideas into the core of speech recognition and language modeling [44]. By modeling acoustic decoding with hidden Markov models and language generation with $n$-gram distributions, the IBM group led the shift from hand-crafted, rule-based approaches to data-driven statistical NLP, laying the groundwork for modern statistical language modeling.

The cross-pollination was sealed by a mathematical unification of error-correcting coding and probabilistic inference. Gallager’s 1962 iterative sum–product decoder for low-density parity-check (LDPC) codes [45] and the belief propagation algorithm formalized by Judea Pearl for Bayesian inference on graphical models [46] were subsequently recognized as the same algorithm [47], [48]. This established graphical models and message passing as a common algorithmic substrate between information theory and machine learning. Subsequent work has continued in the same vein: approximate message passing for compressive sensing [49], and Rényi information dimension as the fundamental limit of almost lossless analog compression [50], a limit attained in compressed sensing by spatially coupled message passing [51].

In the deep-neural-network era, this relationship has deepened further. Information-theoretic principles continue to illuminate the mathematical mechanics and generalization properties of modern machine-learning models [52]. The information bottleneck principle [9], in particular, has become an influential, if debated [53], lens on learning dynamics, phase transitions, and representational trade-offs in deep networks [54]; we develop it as a Level-B tool for the Transformer in Chapter 6. The same machinery is now being brought to bear on the LLM “black box”: classical rate-distortion and information-bottleneck formulations have been used to analyze semantic vectorization in large models [55]; autoregressive language models have been repurposed as textual transform coders to improve multimedia compression [56]; rate-distortion theory has been extended with perceptual-quality constraints into the rate-distortion-perception function for evaluating generative fidelity [57], [58] (surveyed in [59]); and Transformer Attention has been modeled as an interacting-particle system to characterize its asymptotic clustering behavior [60]. The centrality of massive datasets in LLM pre-training only reinforces information theory’s role as a foundational lens for data science [61].

Despite this resurgence, a concrete gap remains: the autoregressive generative mechanics of LLMs — and of the Transformer in particular — have not yet been given a principled, end-to-end information-theoretic characterization. The remainder of this chapter assembles the classical toolkit that Level B will use to close that gap.

## 2.2. Shannon Information Theory

The schematic in Fig. 3 is Shannon’s 1948 depiction of a general communication system [2].

### 2.2.1. Three Fundamental Theorems

The receiver must reconstruct what the source sent. Take a finite-alphabet i.i.d. source $S$ and allow one use of the channel per source symbol. The three questions of Chapter 1 now have precise answers.

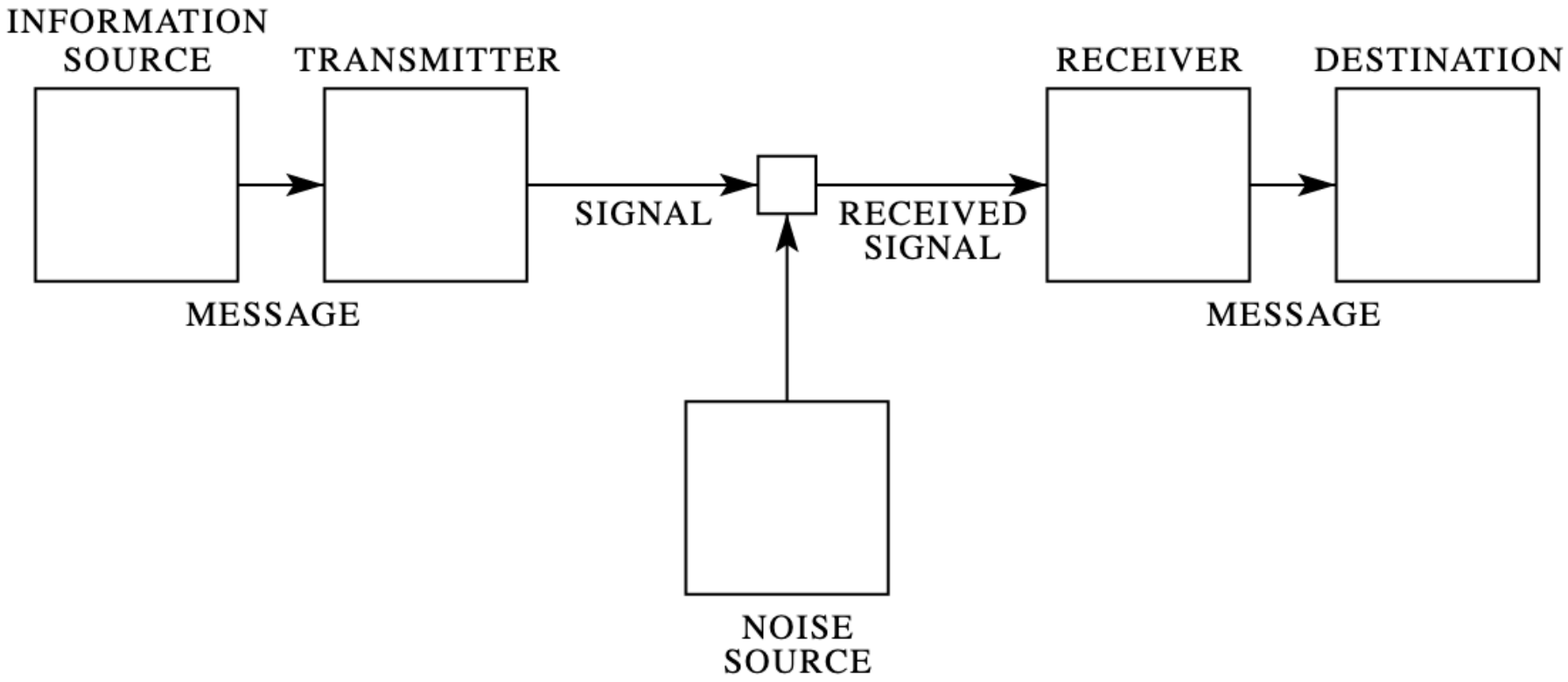

Fig. 3: Shannon’s canonical schematic of a general communication system.

**1. What does reliability mean?** For a block of $n$ source symbols, the encoder $f_n$ selects a channel input block and the decoder $g_n$ estimates the source block from the channel output.

$$S_{1:n} \xrightarrow{\;f_n\;} X_{1:n} \xrightarrow{\;\text{DMC}\;} Y_{1:n} \xrightarrow{\;g_n\;} \hat{S}_{1:n}. \tag{1}$$

A sequence of codes is reliable if the probability of a block error vanishes,

$$P_e^{\mathrm{s}} = \mathbb{P}\left(\hat{S}_{1:n} \neq S_{1:n}\right) \to 0 \quad \text{as} \quad n \to \infty. \tag{2}$$

Here we average over the source and the channel. One wrong symbol in every block would give a symbol error rate of $1/n$ but a block error probability of one.

**2. What is the mathematical model?** The source assigns probability $\prod_{i=1}^{n} \mathbb{P}(s_i)$ to $s_{1:n}$. One use of a **discrete memoryless channel (DMC)** has transition probabilities $\mathbb{P}(y \mid x)$ on finite alphabets $\mathcal{X}$ and $\mathcal{Y}$. With the whole input block chosen before transmission, the channel law for $n$ uses is

$$\mathbb{P}(y_{1:n} \mid x_{1:n}) = \prod_{i=1}^{n} \mathbb{P}(y_i \mid x_i). \tag{3}$$

The encoder can introduce dependence among the $X_i$. The product describes the outputs *conditional on the input block*. With feedback, a later input may reveal an earlier output. Subsection 2.4.2 separates the channel’s memorylessness from the encoder’s use of feedback [8], [62].

**3. Which rates allow reliable communication?** Two limits enter the answer. Entropy measures the source’s demand in bits per source symbol. Capacity measures what the channel can carry in bits per channel use. The assumed one-to-one use ratio lets us compare the two numbers directly.

**Source coding.** The entropy of one source symbol is

$$H(S) = -\sum_{s \in \mathcal{S}} \mathbb{P}(s) \log_2 \mathbb{P}(s). \tag{4}$$

For a lossless, uniquely decodable binary block code, the Kraft–McMillan inequality gives an expected length of at least $nH(S)$ bits. A prefix code achieves an expected length below $nH(S) + 1$ bits. Thus the infimum of the expected length per symbol tends to $H(S)$.

For transmission over a channel we also need the fixed-length form of the *source coding theorem*. For every $R > H(S)$, a set of at most $\lceil 2^{nR} \rceil$ source blocks carries probability tending to one. Indexing that set gives a fixed-length description with vanishing probability of error. At $R < H(S)$ no such sequence of descriptions exists.

**Channel coding.** Let $j$ be a uniform index among $\lceil 2^{nR} \rceil$ messages. The encoder sends the codeword $x_{1:n}(j)$. Given the observation $y_{1:n}$, maximum-likelihood decoding chooses

$$\hat{\jmath} \in \underset{1 \le j' \le \lceil 2^{nR} \rceil}{\arg\max} \, \mathbb{P}(y_{1:n} \mid x_{1:n}(j')). \tag{5}$$

Under the uniform prior this minimizes $P_e = \mathbb{P}(\hat{\jmath} \ne j)$. The actual rate is $(1/n) \log_2 \lceil 2^{nR} \rceil$ bits per channel use and tends to $R$. Fix the transition probabilities and vary the input distribution $\mathbb{P}(X)$. The induced joint law is $\mathbb{P}(x, y) = \mathbb{P}(x)\mathbb{P}(y \mid x)$, and the mutual information is

$$I(X; Y) = \sum_{x \in \mathcal{X}} \sum_{y \in \mathcal{Y}} \mathbb{P}(x, y) \log_2 \frac{\mathbb{P}(y \mid x)}{\mathbb{P}(y)}. \tag{6}$$

The *noisy-channel coding theorem* identifies the supremum of reliable rates as the channel capacity

$$C = \max_{\mathbb{P}(X)} I(X; Y). \tag{7}$$

Every $0 \le R < C$ admits codes with $P_e \to 0$. At $R > C$ no such sequence exists. A maximizing input distribution $\mathbb{P}^*(X)$ need not be unique. All maximizers induce the same output distribution $\mathbb{P}^*(Y)$ [63]. For reliable codes whose rates approach capacity, the output law satisfies $(1/n) D_{\mathrm{KL}}(\mathbb{P}(Y_{1:n}) \parallel \mathbb{P}^*(Y)^{\otimes n}) \to 0$ [64].

**Source–channel separation.** At one channel use per source symbol, $H(S) < C$ suffices for reliable transmission. Choose a common rate

$$H(S) < R < C.$$

The source code produces an index at rate $R$ and the channel code transports it. The probability of a reconstruction error is at most the sum of the source coding error and the probability of a channel decoding error. Both can vanish. Conversely, if $H(S) > C$, every design, including a joint one, has $P_e^{\mathrm{s}}$ bounded away from zero. At equality these tests alone give no verdict. For example, a noiseless binary channel can transmit a fair bit exactly at $H(S) = C = 1$.[2]

[2] Separation is asymptotic. At finite block length, joint source–channel designs can outperform separate coding [65].

**What if the source indices are nonuniform?** Start with a channel code at a rate slightly above $R$ but below $C$. Discard up to half the messages, removing every one whose conditional error exceeds twice the average. At least half must remain by the definition of the average. This costs at most one bit per block and still leaves enough codewords. This gives vanishing *maximal* error, so the channel code works for any distribution of source indices.

For the converse, data processing and the DMC product law give $I\left(S_{1:n}; \hat{S}_{1:n}\right) \leq I(X_{1:n}; Y_{1:n}) \leq nC$. Fano’s inequality gives the other side,

$$nH(S) \leq nC + 1 + P_e^{\mathrm{s}} n \log_2 |\mathcal{S}|.$$

When $H(S) > C$, dividing by $n$ proves the claimed lower bound on error.

### 2.2.2. Methodological Implications

Shannon’s method starts with a requirement on the receiver and works back to the functions a communication system must perform. The proof by random coding illustrates the value of this abstraction. Bounding the error averaged over an ensemble of codebooks establishes the existence of a good code, an instance of the *probabilistic method* [66]. Later work on error exponents quantifies how fast the error can decay below capacity [67].

**Example. A binary erasure channel.** Let a binary source emit a one with probability $1/8$. Independently on each use, the channel erases the input with probability $1/4$ and otherwise delivers the bit unchanged. An erasure leaves the uncertainty about $X$ unchanged and a received bit resolves it. Thus

$$H(X \mid Y) = \frac{1}{4} H(X), \quad I(X; Y) = \frac{3}{4} H(X).$$

A fair channel input gives $C = 0.75$ bit per use. The source has $H(S) \approx 0.544$ bit per symbol. Separate codes can therefore use $R = 2/3$ at one channel use per source symbol. The source and the capacity-achieving channel input have different distributions. The encoder connects them.

Now change the receiver’s task. Suppose it needs the capital named by a question about France. Faithfully reconstructing every word of the question and generating the correct city call for different tests. We can change the wording while preserving the answer, or change a single country name and require a different answer. Section 2.5 uses this example to motivate a relevance criterion. Chapter 4 then specifies the conditional law of an answer and the performance measures for a fixed task.

### 2.2.3. Kullback–Leibler Divergence and Cross-Entropy

A close relative of Shannon’s quantities — developed after 1948 by Kullback and Leibler [68] and later adopted, through the cross-entropy, as the training objective of modern machine learning — is the **Kullback–Leibler (KL) divergence**, of which the mutual information $I(X; Y)$ is a special case. KL divergence measures the (asymmetric, non-metric) dissimilarity of two distributions: for $\mathbb{P}, \mathbb{Q}$ on a finite alphabet $\mathcal{X}$ satisfying the absolute-continuity condition $\mathbb{P} \ll \mathbb{Q}$,

$$D_{\mathrm{KL}}(\mathbb{P} \parallel \mathbb{Q}) = \sum_{x \in \mathcal{X}} \mathbb{P}(x) \log_2 \frac{\mathbb{P}(x)}{\mathbb{Q}(x)}, \tag{8}$$

where $\mathbb{P} \ll \mathbb{Q}$ means $\mathbb{Q}(x) = 0 \Longrightarrow \mathbb{P}(x) = 0$; equivalently, the support of $\mathbb{P}$ is contained in that of $\mathbb{Q}$. Under the conventions $0 \log_2(0/q) = 0$ and $p \log_2(p/0) = +\infty$ for $p > 0$, this condition is precisely what rules out the divergent terms, so that on a finite alphabet the sum is well-defined and finite (on a countable alphabet it may still diverge). Operationally, $\mathbb{Q}$ cannot assign zero mass where $\mathbb{P}$ assigns positive mass — one cannot code samples from $\mathbb{P}$ using a code optimized for $\mathbb{Q}$ if $\mathbb{Q}$ deems some outcomes impossible. With this in place,

$$I(X; Y) = D_{\mathrm{KL}}(\mathbb{P}(X, Y) \parallel \mathbb{P}(X)\mathbb{P}(Y)), \tag{9}$$

where the absolute-continuity requirement is automatic: $\mathbb{P}(x)\mathbb{P}(y) = 0$ forces $\mathbb{P}(x, y) = 0$. The **cross-entropy** loss ubiquitous in modern machine learning admits a parallel decomposition in terms of entropy and KL divergence:

$$H(\mathbb{P}; \mathbb{Q}) := -\mathbb{E}_{\mathbb{P}}[\log_2 \mathbb{Q}], \tag{10}$$

and

$$H(\mathbb{P}; \mathbb{Q}) = H(\mathbb{P}) + D_{\mathrm{KL}}(\mathbb{P} \parallel \mathbb{Q}). \tag{11}$$

Since $H(\mathbb{P})$ is independent of the model $\mathbb{Q}$, minimizing cross-entropy minimizes $D_{\mathrm{KL}}(\mathbb{P} \parallel \mathbb{Q})$. The same identity holds for the empirical law $\hat{\mathbb{P}}$ of a training sample.

Under $\mathbb{P}$, the ideal length $-\log_2 \mathbb{Q}(X)$ averages $H(\mathbb{P}) + D_{\mathrm{KL}}(\mathbb{P} \parallel \mathbb{Q})$ bits. Rounding up to the Shannon length $\ell_{\mathbb{Q}}(x) = \lceil -\log_2 \mathbb{Q}(x) \rceil$ adds less than one bit per symbol, so

$$D_{\mathrm{KL}}(\mathbb{P} \parallel \mathbb{Q}) \leq \mathbb{E}_{\mathbb{P}}\left[\ell_{\mathbb{Q}}(X)\right] - H(\mathbb{P}) < D_{\mathrm{KL}}(\mathbb{P} \parallel \mathbb{Q}) + 1.$$

This links Shannon’s source coding theorem to the cross-entropy objective of LLM training.

## 2.3. Algorithmic Dual: Kolmogorov Complexity

Shannon’s theory measures information *probabilistically*, by the average uncertainty of a source. A parallel tradition, opened independently by Solomonoff, Kolmogorov, and Chaitin in the 1960s [4], [16], [69], measures information *algorithmically*, by the length of the shortest program that generates a given string. We need a working acquaintance with this second register because the central Shannon-side statements in the chapters that follow admit algorithmic duals; the Solomonoff side of this story — which lifts algorithmic information into a predictive prior over sequences and supplies the algorithmic image of NTP — is developed in Chapter 4.

Fix a prefix Turing machine $\mathcal{U}$ — one whose halting programs form a prefix-free set — that is universal among prefix machines. For a finite string $y \in \{0, 1\}^*$, the (prefix) **Kolmogorov complexity** of $y$ relative to $\mathcal{U}$ is the length of the shortest program producing $y$:

$$K_{\mathcal{U}}(y) := \min\{|p| : \mathcal{U}(p) = y\}, \tag{12}$$

where $|p|$ denotes the length in bits of the program $p$. Kolmogorov introduced the plain version, without the prefix requirement [4], [12]; the prefix version used here, which makes $K$ compatible with Kraft's inequality and hence with Shannon entropy, is due to Levin and Chaitin [70], [71]. By the invariance theorem, $K_{\mathcal{U}}$ depends on $\mathcal{U}$ only up to an additive constant, and we drop the subscript when no confusion arises. The *conditional* Kolmogorov complexity extends the definition to pairs:

$$K(y \mid x) := \min\{|p| : \mathcal{U}(p, x) = y\}, \tag{13}$$

i.e., the length of the shortest program that, given $x$ as input, outputs $y$.

Kolmogorov complexity admits an instructive two-part decomposition, as presented by Grünwald and Vitányi [72], [73]:

$$K(y) = \min_{k,p}\{K(k) + |p| : \mathcal{T}_k(p) = y\} + O(1), \tag{14}$$

in which the minimization is over pairs $(k, p)$ consisting of the index $k$ of a prefix Turing machine $\mathcal{T}_k$ in an effective enumeration and a program $p$. Writing $(\mathcal{T}_{k^*}, p^*)$ for a minimizing pair, $\mathcal{T}_{k^*}$ is read as the model (or **meaningful information**) and $p^*$ as the irregular residual. Minimizing pairs are not unique — taking $\mathcal{T}_k = \mathcal{U}$ attains the minimum within $O(1)$ with a trivial model part — so the meaningful-information reading requires selecting among near-minimizing pairs, as made precise by Kolmogorov's structure function [74]. With greedy decoding, a frozen Transformer and a prompt also determine an output. The model plays the role of an interpreter and the prompt that of a program. Neither need realize a minimizing pair. With stochastic decoding the same prompt selects an answer law. This observation motivates the prompt mixture in Chapter 4.

The relationship between Kolmogorov complexity and Shannon entropy is given by the following classical fact: for any computable distribution $\mathbb{P}$ on a finite set of binary strings, the expected prefix complexity of a sample exceeds its entropy by at most the complexity of the distribution itself [13], [14]:

$$0 \leq \sum_x \mathbb{P}(x)K(x) - H(\mathbb{P}) \leq K(\mathbb{P}) + O(1), \tag{15}$$

where the sum runs over the binary strings $x$ in the support of $\mathbb{P}$ and $K(\mathbb{P})$ is the length of a shortest program computing $\mathbb{P}$. For an i.i.d. source $S_{1:n}$ with computable per-letter law $\mathbb{P}_1$ on $\mathcal{S}$, letters encoded as fixed-length binary strings, the block law $\mathbb{P}_1^{\otimes n}$ has $K(\mathbb{P}_1^{\otimes n}) \leq K(\mathbb{P}_1) + O(\log_2 n)$, so $\frac{1}{n}\mathbb{E}[K(S_{1:n})] \to H(S_1)$. Conditional and joint versions hold mutatis mutandis. Consequently, *Shannon's probabilistic information theory and Kolmogorov's algorithmic information theory are two facets of the same underlying quantity, coinciding in expectation up to an additive constant that depends on the distribution but not on the sample.* This is the **Shannon–Kolmogorov correspondence** of Fig. 2.

The correspondence concerns expected description length. No algorithm computes $K(y)$ for every string (Chapter 1). Two different questions lead from here to Level B. How much weight does a predictor assign to $y$ as the beginning of a longer output? Solomonoff's prior sums over all minimal input prefixes sufficient to produce that output prefix (Section 4.4). How costly is it to produce exactly $y$ and halt? Levin complexity charges for the running time as well as the description of one program (Section 5.7). At Level C, Hutter’s AIXI illustrates how predictions guide actions and how actions change the evidence available to the agent (Chapter 14).

## 2.4. Information-Theoretic Tools for LLM Analysis

This section assembles three information-theoretic objects — rate-distortion, directed information, and information density — that the chapters of Level B will use as primary tools. The Level-A definitions of this section and their Level-B (Chapter 4) uses are paired as follows: rate-distortion is lifted to the directed setting, where it underwrites the cost functionals of LLM pre-training and post-training; directed information is the asymmetric, feedback-aware quantity that characterizes the LLM as a stateful generative channel; and information density lifts both quantities from ensemble averages to single-sample-path statements, supporting the inference-time analysis of an LLM that generates one token sequence at a time.

### 2.4.1. Rate-Distortion: Lossy Compression

Lossy compression — reconstructing source symbols approximately rather than exactly — underlies most large-scale data pipelines for image, video, and audio. Shannon introduced the rate-distortion function to characterize its ultimate limits [2], [75]. Operationally, one seeks the infimum rate $R$ (bits/source symbol) at which the source can be encoded so that the decompressed sequence has expected distortion at most a prescribed tolerance $\varepsilon_D$. Let $\mathbb{R}_+ := \{x \in \mathbb{R} : x \geq 0\}$, let $\hat{\mathcal{S}}$ be a finite reconstruction alphabet, and let $d_{\mathrm{RD}} : \mathcal{S} \times \hat{\mathcal{S}} \to \mathbb{R}_+$ be a bounded per-letter distortion measure, extended to sequences by the block average

$$d_{\mathrm{RD}}\left(S_{1:n}, \hat{S}_{1:n}\right) = \frac{1}{n} \sum_{i=1}^{n} d_{\mathrm{RD}}\left(S_i, \hat{S}_i\right), \tag{16}$$

where $S_{1:n}$ is the original source sequence and $\hat{S}_{1:n}$ is its lossy reconstruction.

**Definition 2.4.1.1** (Rate-Distortion Function): For a stationary source on $\mathcal{S}$, the (informational) **rate-distortion function** at distortion level $\varepsilon_D$ is

$$R(\varepsilon_D) = \lim_{n \to \infty} \frac{1}{n} \inf_{\mathbb{P}\left(\hat{S}_{1:n} \mid S_{1:n}\right) : \mathbb{E}\left[d_{\mathrm{RD}}\left(S_{1:n}, \hat{S}_{1:n}\right)\right] \leq \varepsilon_D} I\left(S_{1:n}; \hat{S}_{1:n}\right), \tag{17}$$

where the infimum is over all conditional distributions that — together with the source law $\mathbb{P}(S_{1:n})$ — yield a joint distribution satisfying the expected-distortion constraint.

Shannon’s rate-distortion theorem identifies this informational quantity with the operational one: for finite alphabets and a bounded distortion measure, $R(\varepsilon_D)$ is the infimum of rates $R$ for which there exist block codes of rate $R$ with $\limsup_{n \to \infty} \mathbb{E}\left[d_{\mathrm{RD}}\left(S_{1:n}, \hat{S}_{1:n}\right)\right] \leq \varepsilon_D$ — for i.i.d. sources, where the limit reduces to the single-letter problem [75], and more generally for stationary ergodic sources [76].

Following Shannon’s methodology, this definition abstracts the entire encoder/decoder pipeline into a single conditional law $\mathbb{P}\left(\hat{S}_{1:n} \mid S_{1:n}\right)$. The variational problem is to find the conditional law that minimizes the mutual information between source and reconstruction subject to the expected-distortion constraint. The minimized normalized mutual information is then the rate, in bits per source symbol, required to describe the source within distortion $\varepsilon_D$.

Because controlled information loss in lossy compression is dual to channel-induced noise, rate-distortion theory is structurally dual to channel coding. For a comprehensive treatment we refer to Berger’s monograph [76].

**Remark 2.4.1.1** (Why Mutual Information, Not Reconstruction Entropy): The objective in Definition 2.4.1.1 is the mutual information between source and reconstruction, not the marginal entropy $H\left(\hat{S}_{1:n}\right)$. Using

$$I\left(S_{1:n}; \hat{S}_{1:n}\right) = H(S_{1:n}) - H\left(S_{1:n} \mid \hat{S}_{1:n}\right), \tag{18}$$

the conditional entropy $H\left(S_{1:n} \mid \hat{S}_{1:n}\right)$ is exactly the residual uncertainty in $S_{1:n}$ after observing the reconstruction — the information deliberately discarded to meet the distortion tolerance $\varepsilon_D$. An optimal lossy scheme therefore discards as much of $S_{1:n}$ as the distortion tolerance allows, maximizing $H\left(S_{1:n} \mid \hat{S}_{1:n}\right)$ subject to the constraint. The alternative $H\left(\hat{S}_{1:n}\right)$ is the rate required to describe $\hat{S}_{1:n}$ losslessly — a different problem — and one has the elementary inequality

$$I\left(S_{1:n}; \hat{S}_{1:n}\right) \leq H\left(\hat{S}_{1:n}\right). \tag{19}$$

Closed-form evaluation of $R(\varepsilon_D)$ is rarely available, and the $n$-letter variational problem optimizes over $|\mathcal{S}|^n \left(|\hat{\mathcal{S}}|^n - 1\right)$ free parameters. For i.i.d. sources the problem single-letterizes, and the Blahut–Arimoto algorithm — Blahut’s for both rate-distortion and capacity [77], Arimoto’s for capacity [78] — solves the single-letter problem by alternating optimization. Our group has recently proposed an optimal-transport-based algorithm that accelerates this numerical evaluation [79].

The construction above is intrinsically symmetric: the mutual information $I\left(S_{1:n}; \hat{S}_{1:n}\right)$ does not distinguish the direction source-to-reconstruction from reconstruction-to-source, and the encoder/decoder pair is implicitly open-loop. To match the autoregressive structure of LLM generation — where each output token is fed back as input for the next step — we will lift this construction to the directed setting in Chapter 4, replacing the symmetric mutual information rate with the directed-information rate introduced next.

### 2.4.2. Directed Information: The Feedback Lift

The concept of directed information was introduced by James Massey, the 1988 IEEE Claude Shannon Award laureate. In his 1990 paper [8], Massey argued that the canonical DMC factorization in Ash’s classical textbook (first published in 1965) [62] cannot capture the causal dynamics of feedback. He noted that Shannon devoted the first Shannon Lecture, at the 1973 IEEE International Symposium on Information Theory, to feedback channels — a choice that reflected how little the classical theory had to say about closed-loop communication at the time.

Massey's first step was to disentangle two independent structural assumptions hidden in Ash's classical DMC: one constrains the channel itself, the other constrains the input generator.

**Definition 2.4.2.1** (Massey-DMC and Massey-DNFC):

1. A discrete channel is a **Massey-DMC** if, for all $1 \leq i \leq n$,

$$\mathbb{P}(Y_i \mid X_{1:i}, Y_{1:i-1}) = \mathbb{P}(Y_i \mid X_i), \tag{20}$$

i.e., the output $Y_i$ depends only on the current input $X_i$, independent of the rest of the input history and all past outputs.

2. A discrete channel is **used without feedback** — a mode we call the **Massey discrete no-feedback channel (Massey-DNFC)** — if the input law satisfies, for all $1 \leq i \leq n$,

$$\mathbb{P}(X_i \mid X_{1:i-1}, Y_{1:i-1}) = \mathbb{P}(X_i \mid X_{1:i-1}), \tag{21}$$

i.e., $X_i$ is shaped by its own history $X_{1:i-1}$ alone, carrying no closed-loop influence from past outputs $Y_{1:i-1}$. Equivalently, the input generator runs in open loop.

The Massey-DMC condition is a property of the channel; the Massey-DNFC condition is a property of how the channel is used. Massey showed that a Massey-DMC satisfies the Ash-style factorization if and only if it is used as a Massey-DNFC; since the factorization conversely implies the Massey-DMC condition, the two conditions together are necessary and sufficient: on input–output prefixes of positive probability, the channel and its input satisfy Massey-DMC and Massey-DNFC if and only if the $n$-th extension satisfies

$$\mathbb{P}(Y_{1:n} \mid X_{1:n}) = \prod_{i=1}^{n} \mathbb{P}(Y_i \mid X_i), \tag{22}$$

which we refer to as **Ash-DMC**.

As used in the classical channel-capacity theorem, the mutual information $I(X; Y)$ measures the statistical dependence between the input and output of an Ash-DMC. Because $I(X; Y) = I(Y; X)$, it is symmetric in $X$ and $Y$, and cannot capture the directional, causal dependence present in a Massey-DMC with feedback. Building on Marko's earlier work on bidirectional communication [80], Massey introduced directed information to quantify precisely this causal, asymmetric dependence between input and output sequences.

**Definition 2.4.2.2** (Directed Information): The **directed information** from an input sequence $X_{1:n}$ to an output sequence $Y_{1:n}$ is

$$I(X_{1:n} \to Y_{1:n}) = \sum_{i=1}^{n} I(X_{1:i}; Y_i \mid Y_{1:i-1}). \tag{23}$$

Massey established the following basic properties of this quantity; the “only if” direction of Property 1 follows from the conservation law of [81]:

**Theorem 2.4.2.1** (Properties of Directed Information):

1. For any discrete channel with input $X_{1:n}$ and output $Y_{1:n}$,

$$I(X_{1:n} \to Y_{1:n}) \leq I(X_{1:n}; Y_{1:n}), \tag{24}$$

with equality if and only if the channel is used without feedback (Massey-DNFC).

2. For a Massey-DMC,

$$I(X_{1:n} \to Y_{1:n}) \leq \sum_{i=1}^{n} I(X_i; Y_i), \tag{25}$$

with equality if and only if the outputs $Y_1, \ldots, Y_n$ are mutually independent — in particular, when the channel is used without feedback and the inputs $X_1, \ldots, X_n$ are independent.

Massey also gave a precise definition of causality in communication systems. He required that, for a causal channel, the output obey the conditional independence

$$\mathbb{P}(Y_i \mid Y_{1:i-1}, X_{1:i}, S_{1:\ell}) = \mathbb{P}(Y_i \mid Y_{1:i-1}, X_{1:i}), \quad 1 \leq i \leq n, \tag{26}$$

where $S_{1:\ell}$ is the full source output of length $\ell$. The condition says that *the source acts on the channel output $Y_i$ only through the inputs $X_{1:i}$ up to the current time and the past outputs $Y_{1:i-1}$.* $Y_i$ cannot look into the source directly, in particular not into its future. Under this definition, Massey established a third property of directed information:

**Theorem 2.4.2.2** (Directed Information and Massey Causality): Let $X_{1:n}$ and $Y_{1:n}$ be the input and output sequences of a **Massey-causal discrete channel**, and let $S_{1:\ell}$ denote the source output. Then

$$I(S_{1:\ell}; Y_{1:n}) \leq I(X_{1:n} \to Y_{1:n}). \tag{27}$$

Chaining Theorem 2.4.2.2 with Property 2 of Theorem 2.4.2.1, which applies whenever the channel is also a Massey-DMC, gives

$$I(S_{1:\ell}; Y_{1:n}) \leq I(X_{1:n} \to Y_{1:n}) \leq \sum_{i=1}^{n} I(X_i; Y_i), \tag{28}$$

from which, with $I(X_i; Y_i) \leq C$ and Fano’s inequality, one recovers Shannon’s classical (and counter-intuitive) fact [82] that *noiseless feedback does not increase the capacity of a DMC.*

The results above show that directed information extends the reach of (symmetric) mutual information to a broad class of channels with memory and feedback. For decades, however, mainstream information-theoretic practice stayed within the classical Ash-DMC framework, and directed information received little attention outside specialist work. For a full treatment and modern applications, we refer to Kramer's PhD thesis [83] and the survey of Tsur et al. [84].

### 2.4.3. Information Density: From Ensemble to Sample Path

Information density goes back to Dobrushin in 1959 (English translation [85]) and to Pinsker, who used it to define the information stability of random variables and processes [86]. Strassen gave the first second-order (Gaussian) asymptotic analysis of the coding rate, governed by the variance of the information density, at the 1962 Prague Conference [87], later sharpened by [88], [89].

**Definition 2.4.3.1** (Information Density): Let $X$ and $Y$ be discrete random variables on alphabets $\mathcal{X}$ and $\mathcal{Y}$ with joint mass function $\mathbb{P}(x, y)$ and marginals $\mathbb{P}(x)$, $\mathbb{P}(y)$. The **information density** of a realization pair $(x, y)$ with $\mathbb{P}(x, y) > 0$ is the log-likelihood ratio

$$\imath(x; y) = \log_2 \frac{\mathbb{P}(x, y)}{\mathbb{P}(x)\mathbb{P}(y)} = \log_2 \frac{\mathbb{P}(y \mid x)}{\mathbb{P}(y)}. \tag{29}$$

When a third random variable $Z$ on alphabet $\mathcal{Z}$ is conditioned on, the *conditional* information density at a realization $(x, y, z)$ with $\mathbb{P}(x, y, z) > 0$ is

$$\imath(x; y \mid z) = \log_2 \frac{\mathbb{P}(y \mid x, z)}{\mathbb{P}(y \mid z)}. \tag{30}$$

Evaluated at $(X, Y)$, the information density $\imath(X; Y)$ is a scalar random variable whose law is induced by the joint distribution $\mathbb{P}(X, Y)$; averaging it recovers the Shannon mutual information,

$$I(X; Y) = \mathbb{E}_{\mathbb{P}(X,Y)}[\imath(X; Y)] = \sum_{x \in \mathcal{X}} \sum_{y \in \mathcal{Y}} \mathbb{P}(x, y)\imath(x; y). \tag{31}$$

The expectation of $\imath(X; Y \mid Z)$ under $\mathbb{P}(X, Y, Z)$ recovers the conditional mutual information $I(X; Y \mid Z)$.

Information density is the realization-level (per-sample) representative of mutual information: it lifts ensemble-level rate statements to sample-path statements via almost-sure limits and martingale arguments. It has become a standard tool for analyzing communication limits in the non-asymptotic, finite-blocklength regime [52].

Extending information density to the causally ordered temporal setting gives the directed information density.

**Definition 2.4.3.2** (Directed Information Density): For realizations $x_{1:n}$ and $y_{1:n}$ of stochastic input and output sequences, the **directed information density** from $x_{1:n}$ to $y_{1:n}$ is the time-indexed sum of step-wise conditional information densities

$$\imath(x_{1:n} \to y_{1:n}) = \sum_{i=1}^{n} \imath(x_{1:i}; y_i \mid y_{1:i-1}), \tag{32}$$

where each summand is the conditional information density of Definition 2.4.3.1 at step $i$ with conditioning variable $y_{1:i-1}$:

$$\imath(x_{1:i}; y_i \mid y_{1:i-1}) = \log_2 \frac{\mathbb{P}(y_i \mid y_{1:i-1}, x_{1:i})}{\mathbb{P}(y_i \mid y_{1:i-1})}. \tag{33}$$

Like its undirected counterpart, directed information density is a random variable along the sequence, and its expectation under the joint distribution recovers the directed information,

$$\begin{aligned} I(X_{1:n} \to Y_{1:n}) &= \mathbb{E}_{\mathbb{P}(X_{1:n}, Y_{1:n})}[\imath(X_{1:n} \to Y_{1:n})] \\ &= \sum_{i=1}^{n} \mathbb{E}_{\mathbb{P}(X_{1:i}, Y_{1:i})}[\imath(X_{1:i}; Y_i \mid Y_{1:i-1})] \\ &= \sum_{i=1}^{n} I(X_{1:i}; Y_i \mid Y_{1:i-1}), \end{aligned} \tag{34}$$

where the second equality is linearity of expectation applied to the step-wise decomposition of Definition 2.4.3.2, and the third is the definition of conditional mutual information.

At inference time, a deployed LLM produces a single token sequence rather than an ensemble. Directed information density is the realization-level object that drives the sample-path analysis of Chapter 4.

## 2.5. Where the BIT-Centered Apparatus Stops

The separation theorem in Section 2.2 compares source entropy with channel capacity to decide when a receiver can reliably reconstruct a source block. Replacing every bit by its complement preserves entropy. If we ask the receiver to answer a question about the block, however, even one changed bit may reverse the correct answer. Three observations mark the transition to Level B.

1. **What does the representation preserve?** A token’s marginal probability determines its surprise. Its relevance depends on a second object, such as a prediction target or a reference law. The KL divergence $D_{\mathrm{KL}}(\mathbb{P} \parallel \mathbb{Q})$ of Subsection 2.2.3 compares two laws. Mutual information $I(X;Y) = D_{\mathrm{KL}}(\mathbb{P}(X,Y) \parallel \mathbb{P}(X)\mathbb{P}(Y))$ compares a joint law with its product of marginals. Directed information $I(X_{1:n} \to Y_{1:n})$ of Subsection 2.4.2 respects the order in which the inputs become available. For a prompt supplied in full before generation, Chapter 4 measures its contribution to each forecast given the answer prefix.

   Geometry gives another way to compare objects. Cosine similarity compares two vectors (Chapter 3). The Hirschfeld–Gebelein–Rényi (HGR) maximal correlation in Chapter 8 identifies the strongest nonconstant mode of dependence. Near independence, the nontrivial singular values $\sigma_t$ of the normalized joint law yield the local approximation

   $$I(X;Y) \approx \frac{\log_2 e}{2} \sum_{t \geq 1} \sigma_t^2 \quad \text{bits.}$$

   These comparisons acquire a semantic interpretation once we say which distinctions matter.

2. **Who specifies the target?** Rate-distortion theory takes the distortion function $d_{\mathrm{RD}}$ as given (Subsection 2.4.1). The information bottleneck [9] uses a relevance variable $Y$. For a representation $V$ with $V - X - Y$, we can minimize $I(X;V)$ subject to retaining a specified amount of $I(V;Y)$. In next-token prediction the training sequence supplies an observable target at each position. The loss decomposition $H(\mathbb{P};\mathbb{Q}) = H(\mathbb{P}) + D_{\mathrm{KL}}(\mathbb{P} \parallel \mathbb{Q})$ shows why, for fixed reference law $\mathbb{P}$, only the divergence varies with the predictor $\mathbb{Q}$. Chapter 6 studies this choice of target along the Attention–FFN chain. A task can impose a different criterion on the complete answer.

3. **What happens after the answer?** A receiver may act on the message. The effect of that action raises the intervention and counterfactual questions of Pearl [90] and the agent–environment questions of universal reinforcement learning [91]. These belong to Weaver’s Effectiveness Problem [6], the pragmatic level of Morris [92], and Level C of this theory.

**Which bit should a predictor keep?** Choose France or Italy with equal probability and independently choose one of two wordings with equal probability. Write $X$ for the country, $Z$ for the wording and $Y^{\mathrm{h}}$ for the reference city after the common answer prefix “The capital is”. Treat each city as one token.

| **Question** | **Country $X$** | **Target $Y^{\mathrm{h}}$** |
|---|:---:|:---:|
| What is the capital of France? | France | Paris |
| Which city is France’s capital? | France | Paris |
| What is the capital of Italy? | Italy | Rome |
| Which city is Italy’s capital? | Italy | Rome |

A one-bit representation $V$ can keep the country or the wording. Both choices use the same rate, $I((X, Z); V) = 1$ bit. The information each retains about the target differs.

$$I\left(X; Y^{\mathrm{h}}\right) = 1 \text{ bit}, \quad I\left(Z; Y^{\mathrm{h}}\right) = 0.$$

Keeping $X$ permits perfect prediction. Given only $Z$, the two cities remain equally likely. A receiver asked to reproduce the question verbatim would need both bits.

**One bit, two different scores.** Suppose the representation keeps the country. Let $Y$ be the city that the decoder actually generates. Compare two deterministic decoders.

| **Decoder** | **France** | **Italy** | $I(X; Y)$ | **Accuracy** |
|---|:---:|:---:|:---:|:---:|
| Correct | Paris | Rome | 1 bit | 100% |
| Swapped | Rome | Paris | 1 bit | 0% |

Both preserve the country distinction perfectly. Either answer reveals which country was asked about once the decoder is known. In both cases $H(Y) = 1$ bit and $H(Y \mid X) = 0$. Accuracy measures $\mathbb{P}\left(Y = Y^{\mathrm{h}}\right)$. It specifies *which* city belongs to each country and assigns opposite scores to the two decoders.

This is the A $\rightarrow$ B transition in Fig. 2. Chapter 3 asks how to represent a distinction that survives a paraphrase. Chapter 4 measures the information conveyed by the generated answer under a reward constraint. Chapter 5 asks how many tokens it takes to meet that constraint.

# 3. The Token Substrate: Semantic Vector Space and Transformer Dynamics

**Position in the BIT–TOKEN Theory (Level B.0).** *In the example of Section 2.5, two questions about France differ in wording and agree on the answer. Changing one country name changes the answer. What features of the prompt should the model preserve? We study the TOKEN at two scales. Embeddings place vocabulary items on a sphere. A contextual representation combines information from a prefix to predict what comes next. Gromov–Wasserstein distance and the Johnson–Lindenstrauss lemma address geometric distortion under compression. Predictive relevance depends on the target. We then compare Transformer decoding with vector autoregression, contrast it with state-space and masked models, and ask when a bound for hard Attention also applies to soft Attention.*

**Notation in this chapter.** The symbols below are local to this chapter; global symbols are collected in the Notation section.

| Symbol | Description |
| ---: | :--- |
| $\mathsf{U}$ | Token-level semantic vector space $(\mathbb{S}^{M-1}, \mathcal{B}(\mathbb{S}^{M-1}), \mu)$ Definition 3.2.2.1. |
| $\mu = e_{\#}\mathbb{P}$ | Push-forward of $\mathbb{P}$ on $\mathbb{S}^{M-1}$ Definition 3.2.2.1. |
| $d_{\mathrm{e}}^2(\boldsymbol{u}_1, \boldsymbol{u}_2)$ | Squared Euclidean distance on $\mathbb{S}^{M-1}$; equals $2(1 - \langle \boldsymbol{u}_1, \boldsymbol{u}_2 \rangle)$. |
| $d_{\mathrm{s}}(\mathsf{U}, \mathsf{V}), \psi$ | Inner-product GW distance Definition 3.2.2.2 and a mass-preserving isometry of the supports when $d_{\mathrm{s}} = 0$. |
| $\boldsymbol{A}$ | JL projection matrix $\mathbb{R}^M \to \mathbb{R}^\kappa$ Theorem 3.2.3.1, Theorem 3.2.3.2. |
| $\kappa_{\mathrm{geo}}(\varepsilon)$ | Minimum dimension for static geometric distortion $d_{\mathrm{s}} \leq \varepsilon$ Subsection 3.2.3. |
| $g_{\mathrm{enc}}, g_{\mathrm{ar}}, \boldsymbol{Z}_i$ | CPC token encoder, autoregressive aggregator, and token code $\boldsymbol{Z}_i = g_{\mathrm{enc}}(X_i)$ (the $z_t$ of [93]). |
| $w_k, \boldsymbol{W}_k, K$ | Bilinear score and weight matrix at horizon $k$, and number of candidates including the positive in Eqn. (61)°. |
| $d_k, \boldsymbol{J}$ | Query and key width of one head and its interaction matrix $\boldsymbol{W}_{\mathrm{q}}^T \boldsymbol{W}_{\mathrm{k}}$ Definition 3.3.1. |
| $\boldsymbol{H}_i^{\mathrm{ssm}}, \kappa_{\mathrm{st}}, a_i$ | Mamba2 matrix state, its state dimension, and the input-dependent scalar decay. |
| $\boldsymbol{W}_{\mathrm{B}}, \boldsymbol{W}_{\mathrm{C}}, \boldsymbol{W}_{\mathrm{x}}$ | Mamba2 input, readout, and value projections; $\boldsymbol{W}_{\mathrm{C}}^T \boldsymbol{W}_{\mathrm{B}}$ is the bilinear interaction matrix of the SSD gate. |
| $J, \pi_i, \rho$ | Latent read position, its prior and its posterior given the target in the hard-Attention model Theorem 3.5.1. |

## 3.1. Information Theory, Signal Processing, and the Vector Substrate

A discrete source assigns probabilities to symbols and sequences. To build a predictor we also need a representation on which we can compute. Information theory gives limits on compression, transmission and storage [13]. Signal processing supplies ways to perform those operations on vectors in spaces such as $\mathbb{R}^n$ and $\mathbb{C}^n$ [94].

Consider the last token of the common answer prefix “The capital is”. Its entry in an embedding table is the same for the two countries. A predictor with access to the question can assign different probabilities to “Paris” and “Rome”. What changes is the representation of the history available to the predictor.

The use of vectors to represent lexical content goes back to Luhn [95] and the vector-space model of information retrieval [96]. Bengio *et al.* trained distributed word representations jointly with a neural language model [97]. Mikolov *et al.* showed how CBOW and Skip-gram could learn word vectors on large corpora [98] and explored regularities in vector differences [99]. GloVe [100] uses global co-occurrence statistics, while FastText [101] incorporates subword structure. ELMo [102] illustrates the move to representations that vary with the surrounding text [103].

With vocabulary $\Omega$ there are $|\Omega|^N$ possible strings of length $N$. Storing an unrestricted probability table over them soon becomes impractical. Structured models can share parameters across histories [104]. A neural model computes a vector from the observed prefix to predict a distribution over the vocabulary. How many coordinates suffice to preserve the geometry of a fixed set of embeddings? How much predictive information survives when a prefix is compressed?

## 3.2. Vector Representation of Token-Level Semantics

Starting from Section 3.1, we define a probability space for a single token and map it to a sphere. Gromov–Wasserstein distance, the Johnson–Lindenstrauss lemma and its compressive-sensing refinement let us study geometric distortion before turning to prediction.

### 3.2.1. Token-Level Semantic Space

Fix a tokenizer and a reference population of texts. Sampling a token position under a specified rule induces a distribution on the vocabulary. This marginal law is the first object we need.

**Definition 3.2.1.1** (Token-Level Semantic Space): The **token-level semantic space** of a language is the discrete probability space $(\Omega, 2^{\Omega}, \mathbb{P})$ in which:

- The sample space $\Omega = \{\omega_1, ..., \omega_M\}$ with $M \geq 2$ is the vocabulary. Its elements are the distinct token types.[3]
- The power set $2^{\Omega}$ is the $\sigma$-algebra.
- The reference law $\mathbb{P}$ assigns positive mass to each singleton $\{\omega_m\}$. We restrict the vocabulary to its support for this definition.

A marginal estimate $\hat{\mathbb{P}}$ from token counts leaves the sequence law undetermined. Independent fair bits and alternating bits with a fair initial bit have the same marginal at every position. In the first process the preceding bit gives no predictive gain. In the second it fixes the next bit.

[3] $\Omega$ plays the role of a finite alphabet in classical information theory [13].

### 3.2.2. Token-Level Semantic Vector Space

The empirical lineage of Section 3.1 established vector semantics as the indispensable substrate for modern NLP, but it has been built largely from heuristic experimentation, without a unified theoretical foundation. The remainder of this subsection gives a formal axiomatic definition of the token-level semantic vector space, complementing the probabilistic space of Definition 3.2.1.1.

A central design choice is the base geometry. While a substantial literature argues that semantic vectors should live on a more intricate low-dimensional manifold, Euclidean distance and cosine similarity remain the dominant metrics in practice, owing to their computational simplicity and strong empirical performance. We therefore take the unit sphere $\mathbb{S}^{M-1}$ as a sweet spot between the representational accuracy and computational efficiency. This choice is consistent with the result of Hu *et al.*, who show that Transformer memory capacity is formally equivalent to a spherical coding problem [105]. Claims about an “intrinsic low-dimensional manifold” in the literature concern the further geometric structure embedded within the compressed sphere $\mathbb{S}^{\kappa_{\text{rep}}-1}$ of Subsection 3.2.4, not a competing alternative to the spherical ambient.

**Definition 3.2.2.1** (Token-Level Semantic Vector Space): The **token-level semantic vector space** of a language is the probability space

$$\mathsf{U} := (\mathbb{S}^{M-1}, \mathcal{B}(\mathbb{S}^{M-1}), \mu) \tag{35}$$

equipped with the canonical inner product $\langle \cdot, \cdot \rangle$ inherited from the ambient Euclidean space $\mathbb{R}^M$, where:

- $\mathbb{S}^{M-1} := \{\boldsymbol{u} \in \mathbb{R}^M : \|\boldsymbol{u}\|_2 = 1\}$ is the unit sphere of $\mathbb{R}^M$, the ambient dimension $M$ matching the vocabulary size of Definition 3.2.1.1 so that each token in $\Omega$ already admits a one-hot embedding lying on $\mathbb{S}^{M-1}$, while a learned embedding map $e : \Omega \to \mathbb{S}^{M-1}$ may map it to any point of the sphere.
- $\mathcal{B}(\mathbb{S}^{M-1})$ is the Borel $\sigma$-algebra on $\mathbb{S}^{M-1}$.
- $\mu$ is a probability measure on $\mathcal{B}(\mathbb{S}^{M-1})$, induced by the mapping $e$ via the pushforward $\mu = e_{\#}\mathbb{P}$, where $e$ is injective and assigns to each token $\omega_m \in \Omega$ a token embedding $\boldsymbol{s}_m = e(\omega_m)$.

The $M$ image points $e(\Omega) = \{\boldsymbol{s}_1, ..., \boldsymbol{s}_M\}$ are exactly the atoms supporting $\mu$, and their matrix tabulation

$$\boldsymbol{E} := [\boldsymbol{s}_1, ..., \boldsymbol{s}_M]^T \in \mathbb{R}^{M \times M} \tag{36}$$

is the ambient codebook matrix. Throughout the monograph, $\boldsymbol{s}_m = e(\omega_m) \in \mathbb{S}^{M-1}$ denotes the ambient atom of this section, and its operational counterpart $\boldsymbol{s}_m^* := e_1^*(\omega_m) \in \mathbb{S}^{\kappa_{\text{rep}}-1}$, the image under the operational encoder of Subsection 3.2.4, is the atom used in the Transformer and downstream chapters; the rows of the compressed codebook $\boldsymbol{E}^*$ are the $\boldsymbol{s}_m^*$, as the rows of $\boldsymbol{E}$ are the $\boldsymbol{s}_m$.

Any point $\boldsymbol{u} \in \mathbb{S}^{M-1}$ can serve as a token-level semantic vector. In Section 3.3 each sampled token vector lies on $\mathbb{S}^{\kappa_{\mathrm{rep}}-1}$. The Attention output and the conditional mean of the next token vector can both lie off the sphere. For example, two opposite unit vectors have mean zero under equal weights.

Let $\boldsymbol{u}_1, \boldsymbol{u}_2 \in \mathbb{S}^{M-1}$ be two semantic vectors. The canonical inner product is the standard Euclidean dot product

$$\langle \boldsymbol{u}_1, \boldsymbol{u}_2 \rangle = \boldsymbol{u}_1^T \boldsymbol{u}_2, \tag{37}$$

the squared Euclidean distance is

$$d_{\mathrm{e}}^2(\boldsymbol{u}_1, \boldsymbol{u}_2) = \|\boldsymbol{u}_1 - \boldsymbol{u}_2\|_2^2 = (\boldsymbol{u}_1 - \boldsymbol{u}_2)^T (\boldsymbol{u}_1 - \boldsymbol{u}_2), \tag{38}$$

and, since both vectors lie on the unit sphere ($\|\boldsymbol{u}_1\|_2 = \|\boldsymbol{u}_2\|_2 = 1$), the cosine similarity reduces to the inner product itself:

$$\cos(\boldsymbol{u}_1, \boldsymbol{u}_2) = \frac{\boldsymbol{u}_1^T \boldsymbol{u}_2}{\|\boldsymbol{u}_1\|_2 \|\boldsymbol{u}_2\|_2} = \boldsymbol{u}_1^T \boldsymbol{u}_2. \tag{39}$$

For unit vectors, $d_{\mathrm{e}}^2(\boldsymbol{u}_1, \boldsymbol{u}_2) = 2(1 - \boldsymbol{u}_1^T \boldsymbol{u}_2)$. The Gram matrix therefore determines every pairwise distance and cosine similarity. This is one instance of the relative comparisons in Section 2.5.

Some embedding spaces also exhibit approximate relations between displacements. A familiar example from [99] is

$$e(\mathrm{King}) - e(\mathrm{Man}) + e(\mathrm{Woman}) \approx e(\mathrm{Queen}), \tag{40}$$

The accuracy of such analogies varies across word pairs. Even if two vocabularies encode the same relations, their coordinates may differ by a rotation. We can compare the inner products *within* each space without choosing common axes.

To include the frequency of each token, match points by a joint distribution and compare pairs of matched points. This gives the following inner-product version of the **Gromov–Wasserstein (GW) distance** [106], [107].

**Definition 3.2.2.2** (Geometric Distance Between Semantic Vector Spaces): Let $\mathsf{U}$ and $\mathsf{V}$ carry finitely supported probability measures $\mu$ and $\nu$ on unit spheres, possibly in different dimensions. A coupling $\pi \in \Pi(\mu, \nu)$ is a joint distribution with these marginals. Draw $(\boldsymbol{u}_1, \boldsymbol{v}_1)$ and $(\boldsymbol{u}_2, \boldsymbol{v}_2)$ independently from $\pi$. Define

$$d_{\mathrm{s}}^2(\mathsf{U}, \mathsf{V}) = \min_{\pi \in \Pi(\mu, \nu)} \mathbb{E}_{\pi \otimes \pi} \left[ \left( \boldsymbol{u}_1^T \boldsymbol{u}_2 - \boldsymbol{v}_1^T \boldsymbol{v}_2 \right)^2 \right]. \tag{41}$$

The minimum exists because the set of coupling matrices is compact and the cost is continuous.

**When does the distance vanish?** For these finite supports, $d_{\mathrm{s}} = 0$ exactly when a bijection $\psi$ between the supports preserves the mass of each atom and all pairwise inner products. Equivalently, $\psi$ is a measure-preserving isometry for the Euclidean distances on the supports. This is the finite version of the GW identification principle [108].

*Proof*: Suppose an optimal coupling has zero cost. Every two pairs in its support must have equal inner products on their two sides, since a positive squared error would contribute positive cost. If the coupling matches one $\boldsymbol{u}$ to both $\boldsymbol{v}$ and $\boldsymbol{v}'$, then

$$\boldsymbol{v}^T \boldsymbol{v}' = \boldsymbol{u}^T \boldsymbol{u} = 1.$$

The vectors have unit norm, so $\boldsymbol{v} = \boldsymbol{v}'$. Reversing the argument gives uniqueness in the other direction. The marginals cover both supports and give matched atoms the same mass. Conversely, pairing every atom with its image under such a bijection gives a coupling of cost zero. ■

**Example.** Rotate a vocabulary by $60°$ and carry the probabilities with the points. Each disk below shows the plane spanned by five unit vectors. Dot area is proportional to probability. The highlighted pair has inner product $\cos(60°) = \frac{1}{2}$ on both sides.

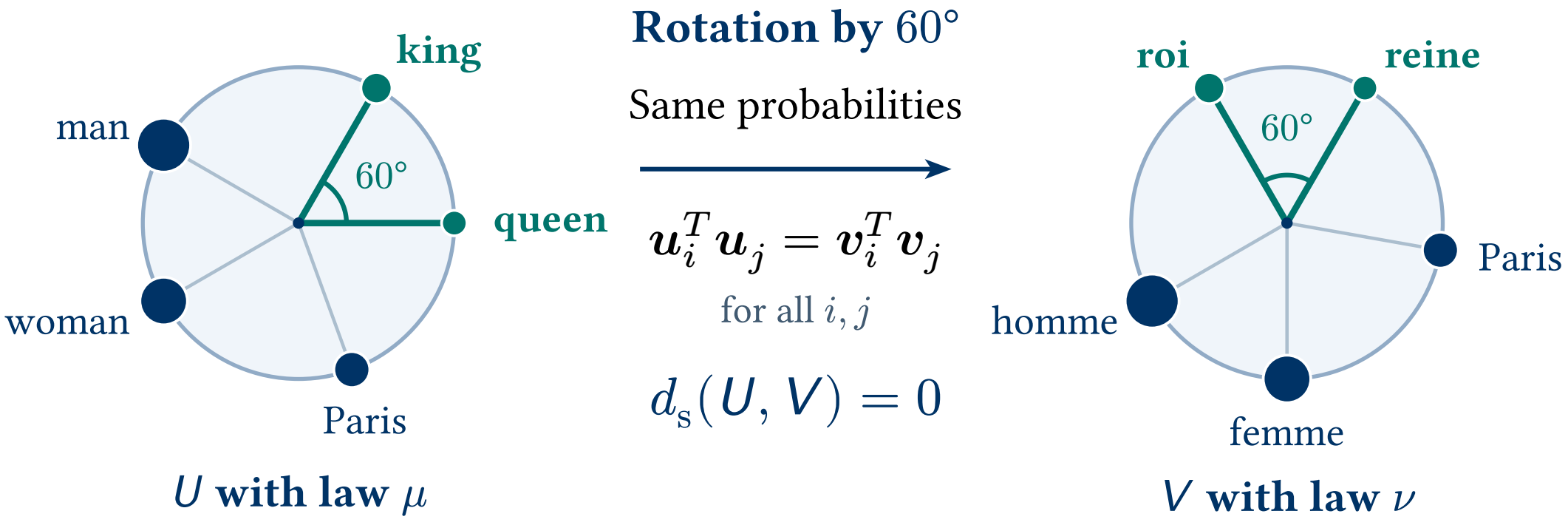

A rotation preserves every inner product. A change in the multiset of atom masses, however, makes zero cost impossible. The criterion concerns the supports, so the ambient spheres may have different dimensions.

This explains both the appeal and the limit of GW alignment for translation [109]. A rotation here carries “king” to “roi” and “queen” to “reine”. In a vocabulary with symmetries, geometry alone may allow several correspondences. It also leaves open how a word is used in a sentence.

### 3.2.3. Semantic Compression

Fix an embedding table of $M$ unit vectors $\boldsymbol{s}_i$ with token probabilities $p_i = \mu(\{\boldsymbol{s}_i\})$. How many coordinates suffice to preserve its geometry? In source coding the resource is bits per source symbol [76]. Here it is the dimension $\kappa$ of each embedding. We first allow real coordinates and return to finite precision in Subsection 3.2.4.

The **Johnson–Lindenstrauss (JL) lemma** [110], [111] gives a simultaneous guarantee for a fixed finite set. We first control the raw projection. The normalization needed for cosine similarities comes in Theorem 3.2.3.3.

**Theorem 3.2.3.1** (Inner-Product JL Lemma for a Gaussian Projection): Fix $K \geq 2$ unit vectors $\boldsymbol{u}_1, ..., \boldsymbol{u}_K \in \mathbb{R}^M$ and $0 < \varepsilon, \eta < 1$. For an absolute constant $C$, if

$$\kappa \geq C\varepsilon^{-2} \log_2(K/\eta), \tag{42}$$

then a matrix $\boldsymbol{A} \in \mathbb{R}^{\kappa \times M}$ with independent $\mathcal{N}(0, 1/\kappa)$ entries satisfies, with probability at least $1 - \eta$,

$$\left|\boldsymbol{u}_i^T \boldsymbol{u}_j - (\boldsymbol{A}\boldsymbol{u}_i)^T (\boldsymbol{A}\boldsymbol{u}_j)\right| \leq \varepsilon, \quad \forall i, j \in \{1, ..., K\}. \tag{43}$$

*Proof*: For each fixed nonzero $\boldsymbol{x}$, $\kappa\|\boldsymbol{A}\boldsymbol{x}\|_2^2/\|\boldsymbol{x}\|_2^2$ has the $\chi_\kappa^2$ law. The probability of a relative squared-norm error greater than $\varepsilon$ is at most $2\exp(-c\kappa\varepsilon^2)$ for an absolute $c > 0$ [111], [112].

Apply the union bound to the at most $2K^2$ sums and differences $\boldsymbol{u}_i \pm \boldsymbol{u}_j$. Zero vectors have zero error. The failure probability is at most $4K^2 \exp(-c\kappa\varepsilon^2) \leq \eta$ for a sufficiently large $C$.

To see why this controls inner products, use the polarization identity

$$4\boldsymbol{u}_i^T \boldsymbol{u}_j = \left\|\boldsymbol{u}_i + \boldsymbol{u}_j\right\|_2^2 - \left\|\boldsymbol{u}_i - \boldsymbol{u}_j\right\|_2^2.$$

Apply the same identity to the two images. Linearity lets us bound the error in each squared norm by $\varepsilon$ times its original value. Thus the absolute error in the inner product is at most

$$\frac{\varepsilon}{4}\left(\left\|\boldsymbol{u}_i + \boldsymbol{u}_j\right\|_2^2 + \left\|\boldsymbol{u}_i - \boldsymbol{u}_j\right\|_2^2\right) = \varepsilon.$$

In particular, the diagonal terms control every projected squared norm. ■

**Structured projections.** Theorem 3.2.3.1 costs $\mathcal{O}(\kappa M)$ operations per dense input. The **restricted isometry property (RIP)** gives an alternative for structured matrices.

A measurement matrix $\boldsymbol{A} \in \mathbb{R}^{\kappa \times M}$ satisfies the $(k, \delta)$-RIP if

$$(1 - \delta)\|\boldsymbol{u}\|_2^2 \leq \|\boldsymbol{A}\boldsymbol{u}\|_2^2 \leq (1 + \delta)\|\boldsymbol{u}\|_2^2 \tag{44}$$

for every $k$-sparse vector $\boldsymbol{u} \in \mathbb{R}^M$, where $\|\boldsymbol{u}\|_0 := |\{i : u_i \neq 0\}| \leq k$. This assumption alone gives no such guarantee for a dense embedding. Krahmer and Ward [113] showed how random column signs extend the guarantee to a fixed finite set, even when every point in the set is dense.

**Theorem 3.2.3.2** (RIP-based JL Lemma): Fix $K \geq 2$ unit vectors $\boldsymbol{u}_1, ..., \boldsymbol{u}_K \in \mathbb{R}^M$ and $0 < \varepsilon, \eta < 1$. For an absolute constant $C_0$, suppose $\boldsymbol{A} \in \mathbb{R}^{\kappa \times M}$ satisfies the $(k, \delta)$-RIP with

$$k \geq C_0 \log_2(K/\eta), \quad \delta \leq \varepsilon/4. \tag{45}$$

Draw independent uniform signs $\boldsymbol{\sigma} \in \{-1, +1\}^M$ and put $\boldsymbol{D}_{\boldsymbol{\sigma}} = \operatorname{diag}(\boldsymbol{\sigma})$. With probability at least $1 - \eta$ over the signs,

$$\left| \boldsymbol{u}_i^T \boldsymbol{u}_j - (\boldsymbol{A}\boldsymbol{D}_{\boldsymbol{\sigma}} \boldsymbol{u}_i)^T (\boldsymbol{A}\boldsymbol{D}_{\boldsymbol{\sigma}} \boldsymbol{u}_j) \right| \leq \varepsilon, \quad \forall i, j \in \{1, ..., K\}. \tag{46}$$

Apply the squared-norm guarantee of Krahmer and Ward [113] to all sums and differences and polarize as in Theorem 3.2.3.1. The larger set changes only the constant $C_0$.

For example, one can sample $\kappa$ rows of a normalized Hadamard matrix in an admissible dimension and rescale by $\sqrt{M/\kappa}$. Related constructions use cosine or Fourier transforms. The row count for RIP includes additional logarithmic factors [111]. A fast transform can reduce the multiplication cost to $\mathcal{O}(M \log_2 M)$. If the random row selection fails to yield RIP with probability at most $\eta'$, independent random signs give an overall failure probability at most $\eta + \eta'$. Related randomized transforms also appear in KV-cache quantization [114], [115]. The bounds here concern the projection before quantization.

**Returning to the sphere.** For each atom with $\boldsymbol{A}\boldsymbol{s}_i \neq \boldsymbol{0}$, define

$$\boldsymbol{v}_i = \mathcal{D}(\boldsymbol{s}_i) := \frac{\boldsymbol{A}\boldsymbol{s}_i}{\|\boldsymbol{A}\boldsymbol{s}_i\|_2} \in \mathbb{S}^{\kappa - 1}. \tag{47}$$

When all these images exist, let $\mathsf{V} = \mathcal{D}(\mathsf{U})$ have law $\nu = \mathcal{D}_{\#}\mu$. If two images coincide, their masses add. The GW comparison in Definition 3.2.2.2 uses distinct support points. Requiring $M$ distinct rows in the compressed embedding table is an additional constraint.

**The cost of normalization.** Suppose all raw inner products have absolute error at most $\varepsilon' < 1$. Taking $i = j$ gives $1 - \varepsilon' \leq \|\boldsymbol{A}\boldsymbol{s}_i\|_2^2 \leq 1 + \varepsilon'$, so all the images in Eqn. (47)° exist. For any pair, the normalizing factor

$$r = \|\boldsymbol{A}\boldsymbol{s}_i\|_2 \|\boldsymbol{A}\boldsymbol{s}_j\|_2$$

also lies in $[1 - \varepsilon', 1 + \varepsilon']$. Dividing the raw inner product by $r$ therefore introduces a second source of error. The next theorem budgets for both errors.

**Theorem 3.2.3.3** (Semantic Distortion under Normalized Projection): Fix the $M$ unit vectors before sampling the Gaussian matrix of Theorem 3.2.3.1. For $0 < \varepsilon, \eta < 1$ and an absolute constant $C'$, suppose

$$\kappa \geq C' \varepsilon^{-2} \log_2(M/\eta). \tag{48}$$

With probability at least $1 - \eta$, all normalized images exist and, simultaneously for every choice of masses $p_i$ on the fixed vectors,

$$\begin{aligned} d_{\mathrm{s}}^2(\mathsf{U}, \mathsf{V}) &\leq \sum_{i,j=1}^{M} p_i p_j \left(\boldsymbol{s}_i^T \boldsymbol{s}_j - \boldsymbol{v}_i^T \boldsymbol{v}_j\right)^2 \\ &\leq \max_{i,j} \left|\boldsymbol{s}_i^T \boldsymbol{s}_j - \boldsymbol{v}_i^T \boldsymbol{v}_j\right|^2 \leq \varepsilon^2. \end{aligned} \tag{49}$$

The same conclusion holds for $\boldsymbol{A}\boldsymbol{D}_{\boldsymbol{\sigma}}$ under Theorem 3.2.3.2 with $k \geq C_0 \log_2(M/\eta)$ and $\delta \leq \varepsilon/12$, with probability at least $1 - \eta$ over the signs.

*Proof*: Use the raw inner-product guarantee with $K = M$ and $\varepsilon' = \varepsilon/3$. The factor of nine in the Gaussian dimension is absorbed into $C'$. Using $|r - 1| \leq \varepsilon'$ and $\left|\boldsymbol{s}_i^T \boldsymbol{s}_j\right| \leq 1$, the triangle inequality gives

$$\begin{aligned} \left|\boldsymbol{s}_i^T \boldsymbol{s}_j - \boldsymbol{v}_i^T \boldsymbol{v}_j\right| &\leq \frac{|r - 1|\left|\boldsymbol{s}_i^T \boldsymbol{s}_j\right| + \varepsilon'}{r} \\ &\leq \frac{2\varepsilon'}{1 - \varepsilon'} = \frac{2\varepsilon}{3 - \varepsilon} \leq \varepsilon. \end{aligned}$$

Pair $\boldsymbol{s}_i$ with $\boldsymbol{v}_i$ using mass $p_i$. This coupling has marginals $\mu$ and $\nu$. Its cost is the weighted sum in the theorem. Minimizing over all couplings gives the first inequality. The weights sum to one, which gives the second. The same proof applies to the signed RIP matrix. ■

**Reading the guarantee.** For fixed $\varepsilon$ and $\eta$, a dimension of order $\log_2 M$ suffices. Compression requires $\kappa < M$. If the bound exceeds $M$, one can retain the original table. On the same event, images are distinct if $\boldsymbol{s}_i^T \boldsymbol{s}_j < 1 - \varepsilon$ for $i \neq j$, as in the one-hot table.

**A fixed map can overstate the GW cost.** Consider the three equally likely vectors $(1, 0)$, $(0, 1)$, and $(-1, 0)$ in a plane. Exchange the first two vectors and leave the third fixed. The map changes four of the nine ordered inner products by one in absolute value. Its paired cost is $\frac{4}{9}$. Yet the output law is identical to the input law. Matching equal points gives $d_{\mathrm{s}} = 0$. Which cost to use depends on whether token identities must stay paired.

**The minimum for a given vocabulary.** Write $\kappa_{\mathrm{geo}}(\varepsilon)$ for the least positive integer $\kappa$ admitting a map of the support into $\mathbb{S}^{\kappa-1}$ with $d_{\mathrm{s}} \leq \varepsilon$ under its induced law. At $\varepsilon = 0$ the minimum equals the Gram matrix rank. A support isometry preserves this rank, and a Gram factorization realizes it. At positive distortion the minimum can depend on the probabilities, as Section 12.10 illustrates.

In a synonym test with latent semantic analysis, accuracy peaked near 300 dimensions [116]. That experiment measured performance on a particular test. The JL guarantee concerns pairwise inner products, while the next section asks how many coordinates suffice to predict a continuation.

### 3.2.4. Semantic Vectorization for NTP

The speaker’s intent determines which features of an utterance matter. A training objective gives a model a concrete task. Take the questions about France and Italy in Section 2.5 and begin each reply with “The capital is”. The lookup for “is” is the same in both replies. A context vector can retain the country. What can it add if the predictor can also read earlier vectors?

| Dimension | What must be preserved? | Criterion |
| --- | --- | --- |
| JL target $\kappa$ | All pairwise inner products | Sufficient with high probability |
| $\kappa_{\text{geo}}(\varepsilon)$ | Geometry under the token law | Least with $d_{\text{s}} \leq \varepsilon$ |
| $\kappa^*(\delta)$ | Information about the continuation | Least with loss $\leq \delta$ bits per step |

**A common budget.** With exact real coordinates, even a circle contains enough points to encode any finite set of prefixes injectively. Fix $b \geq 2$ bits per coordinate. For each positive integer $\kappa$, use a fixed codebook $\mathbb{S}_b^{\kappa-1} \subseteq \mathbb{S}^{\kappa-1}$ containing the signed coordinate vectors and at most $2^{\kappa b}$ points. Likewise, $\mathbb{R}_b^{\kappa}$ denotes a finite-precision alphabet of at most $2^{\kappa b}$ vectors. For a deterministic encoder $f$ into either alphabet,

$$I(Z; f(Z)) = H(f(Z)) \leq \kappa b \tag{50}$$

for every discrete input $Z$. This is a storage bound. Quantizing a real JL projection can introduce additional distortion.

Fix a law for $X_{1:N}$ on the vocabulary $\Omega$ of Definition 3.2.1.1, with $N \geq 2$. A causal encoder family at dimension $\kappa$ gives the map

$$e^* : \Omega^N \to \left(\mathbb{S}_b^{\kappa-1}\right)^N, \quad \boldsymbol{C}_i = e_i^*(X_{1:i}). \tag{51}$$

The target is the whole continuation $X_{i+1:N}$. Its log loss decomposes into a sum of next-token log losses by the chain rule. A code optimal for the continuation may differ from one optimized for $X_{i+1}$ alone.

**Incremental gain.** Compare the best expected log losses for the same continuation, first given the past codes alone and then given the current code as well. Their difference in bits is

$$\begin{aligned} & H(X_{i+1:N} \mid \boldsymbol{C}_{1:i-1}) - H(X_{i+1:N} \mid \boldsymbol{C}_{1:i}) \\ & \quad = I(X_{i+1:N}; \boldsymbol{C}_i \mid \boldsymbol{C}_{1:i-1}). \end{aligned}$$

If a previous code already specifies Paris or Rome, copying it perfectly predicts the city but adds zero bits.

**Definition 3.2.4.1** (Step-Wise Information-Theoretically Optimal Semantic Vectorization): Fix $b$ and $\kappa$. Starting at $i = 1$, hold the earlier encoders $e_1^*, \ldots, e_{i-1}^*$ fixed. A family is **step-wise optimal** if, at each $1 \leq i < N$, it chooses

$$e_i^* \in \arg\max_{f_i : \Omega^i \to \mathbb{S}_b^{\kappa-1}} I\big(X_{i+1:N}; f_i(X_{1:i}) \mid \boldsymbol{C}_{1:i-1}\big), \tag{52}$$

A maximizer exists because both alphabets are finite. At $i = 1$ there is no conditioning code. The choice at $i = N$ is immaterial. For a tolerance $\delta \geq 0$ in bits per step, define the **predictive dimension**

$$\kappa^*(\delta) := \min \mathcal{K}_\delta, \tag{53}$$

where $\mathcal{K}_\delta$ consists of the positive integers $\kappa$ for which some step-wise optimal family satisfies, at every $1 \leq i < N$,

$$I\big(X_{i+1:N}; X_{1:i} \mid \boldsymbol{C}_{1:i-1}\big) - I\big(X_{i+1:N}; \boldsymbol{C}_i \mid \boldsymbol{C}_{1:i-1}\big) \leq \delta. \tag{54}$$

The first term is the full-prefix gain given the same earlier codes. Data processing makes the difference nonnegative.

The loss in Definition 3.2.4.1 equals $I\big(X_{i+1:N}; X_{1:i} \mid \boldsymbol{C}_{1:i}\big)$ by the chain rule, since all codes through step $i$ are functions of the prefix. Thus $\delta$ bounds the extra expected log loss incurred by predicting the continuation from the available codes instead of the full prefix.

**Existence.** If $\left|\mathbb{S}_b^{\kappa-1}\right| \geq M$, send $\boldsymbol{C}_i = r(X_i)$ using an injective lookup $r$. The codes recover the full prefix, so this memoryless encoder attains the ceiling at every step with $\delta = 0$. The signed coordinate vectors suffice if $2\kappa \geq M$.

**Per-step width and representation width.** The minimum $\kappa^*(\delta)$ applies to each new code when all earlier codes remain available. A decoder given only one state may need a wider representation (Section 6.9). Write $\kappa_{\text{rep}}$ for the actual representation width.

**Input lookup.** Our Transformer uses an injective $e_1^*$, so we require $\left|\mathbb{S}_b^{\kappa_{\text{rep}}-1}\right| \geq M$. We can set $\kappa_{\text{rep}} = \kappa^*(\delta)$ only if the codebook at that width holds $M$ distinct tokens. For an i.i.d. source, $\kappa^*(0) = 1$ even when $M > 2$, yet $\mathbb{S}^0$ has only two points. The input table

$$\boldsymbol{E}^* := \left[e_1^*(\omega_1), \ldots, e_1^*(\omega_M)\right]^T \in \mathbb{R}^{M \times \kappa_{\text{rep}}} \tag{55}$$

is the operational counterpart of $\boldsymbol{E}$ in Definition 3.2.2.1. A prompt uses $\boldsymbol{U}_i = e_1^*(X_i)$ for $i \leq n$. A generated token has $\boldsymbol{U}_i = \boldsymbol{s}_{m_i}^*$ and $Y_i = \varphi(\boldsymbol{U}_i)$ for $i > n$ (Definition 3.3.1). Injectivity preserves token identities and their information quantities.

Both $\boldsymbol{C}_i = e_i^*(X_{1:i})$ and the Attention output $\tilde{\boldsymbol{v}}_{i+1}$ depend on the prefix. Even at the same width, a trained network need not realize the optimizing maps.

The same incremental gain can be written as

$$I(X_{i+1:N}; \boldsymbol{C}_i \mid \boldsymbol{C}_{1:i-1}) = I(X_{i+1:N}; \boldsymbol{C}_{1:i}) - I(X_{i+1:N}; \boldsymbol{C}_{1:i-1}), \tag{56}$$

Both terms predict the same continuation. The target changes with $i$, so the differences need not telescope.

Summing these gains pairs the future of $X$ with the code history. By analogy with Definition 2.4.2.2 we call this sum **backward directed information**.[4]

**Definition 3.2.4.2** (Backward Directed Information): For finite sequences of length $N$, define the **backward directed information** by

$$I(X_{N:1} \to Y_{1:N}) = \sum_{i=1}^{N} I(X_{i+1:N}; Y_i \mid Y_{1:i-1}), \tag{57}$$

with the convention that the $i = N$ summand vanishes, since the empty future $X_{N+1:N} = \varnothing$ carries no information.

For any admissible family, each term of Definition 3.2.4.2 with $Y_i = \boldsymbol{C}_i$ is at most $H(\boldsymbol{C}_i \mid \boldsymbol{C}_{1:i-1})$. The entropy chain rule gives

$$\begin{aligned} I(X_{N:1} \to \boldsymbol{C}_{1:N}) &= \sum_{i=1}^{N-1} I(X_{i+1:N}; \boldsymbol{C}_i \mid \boldsymbol{C}_{1:i-1}) \\ &\leq H(\boldsymbol{C}_{1:N-1}) \leq (N-1)\kappa b. \end{aligned} \tag{58}$$

Write $I^*(X_{N:1} \to \boldsymbol{C}_{1:N})$ for the sum achieved by a chosen step-wise optimal family in Definition 3.2.4.1. The value can depend on how ties are resolved.

**A tie at the first step.** Let $A$ and $B$ be independent fair bits and take $X_1 = (A, B)$, $X_2 = A$, $X_3 = B$, with distinct symbols for pairs and for bits. With two codewords, either bit achieves the largest possible first gain of one bit.

| $\boldsymbol{C}_1$ | $\boldsymbol{C}_2$ | First gain | Second gain | Total |
|---|---|---|---|---|
| $A$ | $B$ | 1 bit | 1 bit | 2 bits |
| $B$ | $A$ | 1 bit | 0 bits | 1 bit |

In row one the encoder reads $B$ from $X_1$ at step two. In row two $\boldsymbol{C}_1$ already reveals $X_3 = B$, so every second code earns zero. Both rows are step-wise optimal. Only the first maximizes the sum.

How large can the gap to joint optimization be? A second question leads to CPC. Can a score based on the current code alone certify a gain over earlier codes?

[4] The term “backward” was inspired by the backward stochastic differential equations of Shige Peng’s nonlinear expectation theory [117].

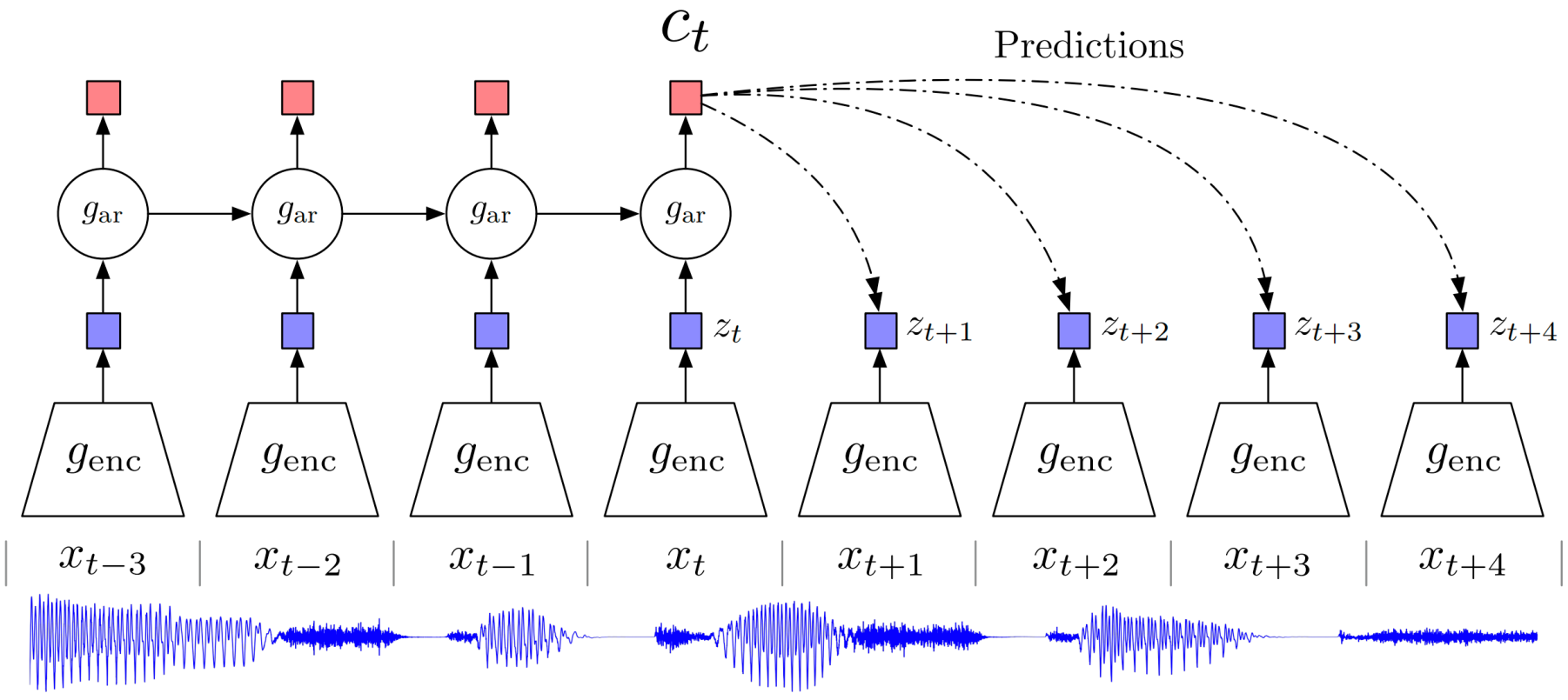

Fig. 4: CPC architecture [93]. The observation $x_t$, token code $z_t$, and context $c_t$ are denoted here by $X_i$, $\boldsymbol{Z}_i$, and $\boldsymbol{C}_i$.

### 3.2.5. Case Study: Contrastive Predictive Coding

A code may predict the next token perfectly even if the predictor knew the answer already. **Contrastive predictive coding (CPC)**, introduced by van den Oord *et al.* at DeepMind [93], trains a context vector to identify a future observation among alternatives.

The name recalls Peter Elias's two papers on *Predictive Coding* in Vol. 1, No. 1 of *IRE Transactions on Information Theory* (March 1955) [118], [119].[5]

**What does a single code predict?** At position $i$, use the same $\boldsymbol{C}_i = f_i(X_{1:i})$ to predict each $X_{i+k}$ separately. An idealized objective over all positions and horizons is

$$\sum_{i=1}^{N-1} \max_{f_i} \sum_{k=1}^{N-i} I\big(X_{i+k}; f_i(X_{1:i})\big). \tag{59}$$

Here $f_i$ ranges over the same finite codebook maps as in Subsection 3.2.4. The maximum sits outside the horizon sum because a single code serves every horizon. In practice CPC shares parameters across positions, typically selects a subset of horizons, and trains with a contrastive loss.

In Fig. 4, $g_{\text{enc}}$ encodes each observation. The autoregressive model $g_{\text{ar}}$ aggregates the resulting sequence,

$$\boldsymbol{Z}_i = g_{\text{enc}}(X_i), \quad \boldsymbol{C}_i = f_i(X_{1:i}) = g_{\text{ar}}(\boldsymbol{Z}_{1:i}). \tag{60}$$

The horizon $k$ determines which score to use. A common bilinear score is $w_k(x, \boldsymbol{C}_i) = g_{\text{enc}}(x)^T \boldsymbol{W}_k \boldsymbol{C}_i$. We return to bilinear scores in Section 3.3.

**One positive and $\boldsymbol{K-1}$ negatives.** Fix a position $i$ and horizon $k$. Set $X'_0 = X_{i+k}$. For $K \geq 2$, draw $X'_1, ..., X'_{K-1}$ independently from the law of $X_{i+k}$ and independently of $(\boldsymbol{C}_i, X_{i+k})$. A negative can equal the positive. The same score applies to every candidate without access to its index.

[5] Elias invented convolutional codes and received the 1977 Shannon Award. The journal later became *IEEE Transactions on Information Theory.*

The population **information noise-contrastive estimation (InfoNCE)** loss in bits is

$$\mathcal{L}_{\text{NCE}}^{i,k} = -\mathbb{E}\left[\log_2 \frac{\exp(w_k(X'_0, \boldsymbol{C}_i))}{\sum_{r=0}^{K-1} \exp(w_k(X'_r, \boldsymbol{C}_i))}\right]. \tag{61}$$

**Theorem 3.2.5.1** (What InfoNCE bounds): For any shared score with finite loss, the sampling law above gives [21], [93]

$$\log_2 K - \mathcal{L}_{\text{NCE}}^{i,k} \leq I(X_{i+k}; \boldsymbol{C}_i). \tag{62}$$

For fixed $K$, minimizing Eqn. (61)° maximizes this lower bound on the information about a single future observation.

*Proof*: Apply an independent uniform random permutation to the candidates. Write $\mathcal{X}$ for the resulting ordered list and $J_+$ for the position of the positive. The same score is used at every position, so the expected loss is unchanged. The cross-entropy for predicting $J_+$ from $(\boldsymbol{C}_i, \mathcal{X})$ is at least $H(J_+ \mid \boldsymbol{C}_i, \mathcal{X})$.

Given any $J_+$, the list $\mathcal{X}$ has the same product law after averaging over the context. Thus $H(J_+ \mid \mathcal{X}) = \log_2 K$. The permutation also makes $J_+$ independent of $\boldsymbol{C}_i$. With the position known, only the positive contributes information about the context. Applying the chain rule twice gives

$$\begin{aligned}
\log_2 K - \mathcal{L}_{\text{NCE}}^{i,k} &\leq I(J_+; \boldsymbol{C}_i \mid \mathcal{X}) \\
&= I(\boldsymbol{C}_i; \mathcal{X}, J_+) - I(\boldsymbol{C}_i; \mathcal{X}) \\
&= I(\boldsymbol{C}_i; X_{i+k}) - I(\boldsymbol{C}_i; \mathcal{X}).
\end{aligned}$$

Dropping the nonnegative information in the unlabeled list proves the bound. ■

**What limits the bound?** Since the loss is nonnegative, the bound cannot exceed $\log_2 K$. At $K = 1024$ this is 10 bits, even when the mutual information is larger. Given the context, Bayes’ rule assigns each candidate a posterior weight proportional to the ratio of its conditional and marginal probabilities. For fixed $(i, k)$, an unrestricted optimal score satisfies

$$\exp(w_k(x, \boldsymbol{C}_i)) \propto \frac{\mathbb{P}(X_{i+k} = x \mid \boldsymbol{C}_i)}{\mathbb{P}(X_{i+k} = x)}.$$

The factor can depend on the context. A zero numerator corresponds to a score of $-\infty$ in the limit. With the optimal score and standard integrability conditions, the bound approaches the mutual information as $K$ grows [21]. A bilinear score may leave a gap.

Averaging over the matched pairs in an i.i.d. batch gives the same population bound [21, Eqn. (10)]. An observed batch value can exceed the mutual information. Using negatives from a different law also changes the argument.

**From incremental gain to pairwise information.** Fix the earlier encoders and the budget of Definition 3.2.4.1. To reach Eqn. (59)°, first consider the information a code carries about the whole continuation on its own,

$$\sum_{i=1}^{N-1} \max_{f_i} I\big(X_{i+1:N}; f_i(X_{1:i})\big). \tag{63}$$

**1. Removing the earlier codes.** Expand $I(X_{i+1:N}; \boldsymbol{C}_{1:i})$ in both orders. This gives

$$\begin{aligned} &I(X_{i+1:N}; \boldsymbol{C}_i) - I(X_{i+1:N}; \boldsymbol{C}_i \mid \boldsymbol{C}_{1:i-1}) \\ &\quad = I(X_{i+1:N}; \boldsymbol{C}_{1:i-1}) - I(X_{i+1:N}; \boldsymbol{C}_{1:i-1} \mid \boldsymbol{C}_i). \end{aligned} \tag{64}$$

A sufficient condition for a nonnegative difference is

$$X_{i+1:N} \perp \boldsymbol{C}_{1:i-1} \mid \boldsymbol{C}_i.$$

Under this screening condition, the last term of Eqn. (64)° vanishes. The difference then equals the predictive information already in the earlier codes.

**2. Splitting the continuation into tokens.** The chain rule gives

$$I(X_{i+1:N}; \boldsymbol{C}_i) = \sum_{k=1}^{N-i} I(X_{i+k}; \boldsymbol{C}_i \mid X_{i+1:i+k-1}), \tag{65}$$

with empty conditioning at $k = 1$. A sufficient condition for a pairwise upper bound is

$$X_{i+k} \perp X_{i+1:i+k-1} \mid \boldsymbol{C}_i, \quad 2 \leq k \leq N - i.$$

Indeed, applying the same identity as in Eqn. (64)° with $X_{i+k}$ as the target and $X_{i+1:i+k-1}$ as side information gives a gap of $I(X_{i+k}; X_{i+1:i+k-1})$ at horizon $k$. Thus

$$I(X_{i+1:N}; \boldsymbol{C}_i) \leq \sum_{k=1}^{N-i} I(X_{i+k}; \boldsymbol{C}_i). \tag{66}$$

**When can we maximize?** Both conditions concern the candidate code. If they hold for every admissible $f_i$ with the same earlier codes and budget, the two inequalities survive maximization at that step. To compare only the incremental and pairwise maxima, it suffices that both conditions hold at one incremental maximizer. In either comparison the pairwise sum must include every horizon of the continuation.

**Why the conditions matter.** Let $A$ and $B$ be independent fair bits. Suppose the prefix reveals both bits.

- If the earlier code is $A$, the current code is $B$, and the one remaining token is $A \oplus B$, the current code alone carries zero bits about that token. Given $A$, it adds one bit.
- If the two remaining tokens are $A$ and $B$ and the current code is $A \oplus B$, each token alone is independent of the code. Together they determine it and give one bit.

Here $\oplus$ denotes addition modulo two. Each example reverses one of the preceding inequalities.

**What the bounds imply.** Fix the code and use all horizons. Under both screening conditions and the sampling law of Theorem 3.2.5.1, the sum of pairwise mutual informations bounds two quantities from above.

$$\underbrace{I(X_{i+1:N}; \boldsymbol{C}_i \mid \boldsymbol{C}_{1:i-1})}_{\text{Incremental gain}} \leq \underbrace{I(X_{i+1:N}; \boldsymbol{C}_i)}_{\text{Full continuation}} \leq \underbrace{\sum_k I(X_{i+k}; \boldsymbol{C}_i)}_{\text{Pairwise CPC}} \geq \underbrace{\sum_k \left(\log_2 K - \mathcal{L}_{\text{NCE}}^{i,k}\right)}_{\text{InfoNCE bound}}$$

**Paris or Rome?** Return to Section 2.5. At $i = N - 1$ the prefix determines the last token, equally likely to be Paris or Rome. The current code is a single bit identifying the city in both rows. Only the earlier codes change.

| Earlier codes | Pairwise MI | InfoNCE bound | Incremental gain |
| --- | --- | --- | --- |
| Identify the city | 1 bit | $\approx 0.292$ bits | **0 bits** |
| Reveal nothing | 1 bit | $\approx 0.292$ bits | **1 bit** |

Take $K = 2$ and give a match three times the softmax weight of a mismatch. The negative matches with probability $\frac{1}{2}$. The positive receives softmax probability $\frac{1}{2}$ in a tie and $\frac{3}{4}$ otherwise. In both rows,

$$\log_2 2 - \mathcal{L}_{\text{NCE}}^{i,1} = 1 + \frac{1}{2} \log_2\left(\frac{1}{2}\right) + \frac{1}{2} \log_2\left(\frac{3}{4}\right) = \frac{1}{2} \log_2\left(\frac{3}{2}\right).$$

In both rows the current code screens the city from the earlier codes. With one horizon the second condition is vacuous. The same positive InfoNCE bound is compatible with either zero or one bit of incremental gain.

**What to measure.** The lower bound in Eqn. (62)° exceeds the gain in the first row and falls below it in the second. To measure the gain directly, compare the optimal log losses for the same continuation with and without the current code, keeping the earlier codes fixed. This is the relevance criterion in the sequential information bottleneck of Definition 6.5.2.

We next turn from the training criterion to how a Transformer computes a contextual representation.

## 3.3. Transformer as a Non-Linear Time-Varying VAR Process

Consider “The capital of France is” and “The capital of Italy is”. The last token has the same embedding in both prompts. How can a decoder assign different probabilities to Paris and Rome? The first softmax assigns weights to **positions** in the prefix. The second assigns probabilities to **tokens** in the vocabulary. We follow one decoding step to see what each contributes.

We study a simplified decoder-only Transformer with one causal self-Attention head and a feed-forward network (FFN). Fig. 5 shows how this model relates to the original Transformer [120] and to classical vector autoregression (VAR). We tie the input and output codebooks and omit cross-attention to the encoder, residual connections, normalization and the layer stack.

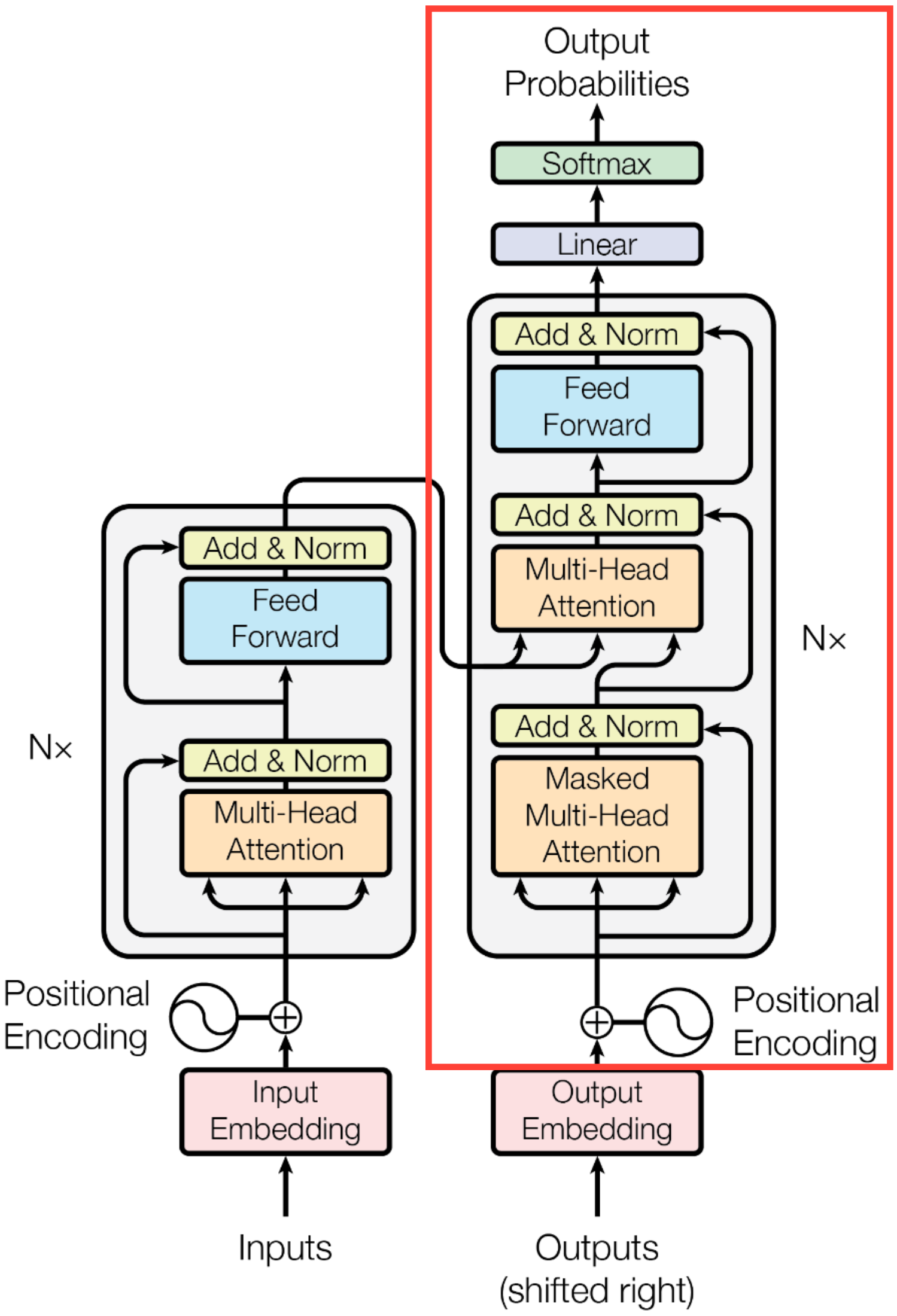

**(a)** Original Transformer [120] with the decoder outlined in red.

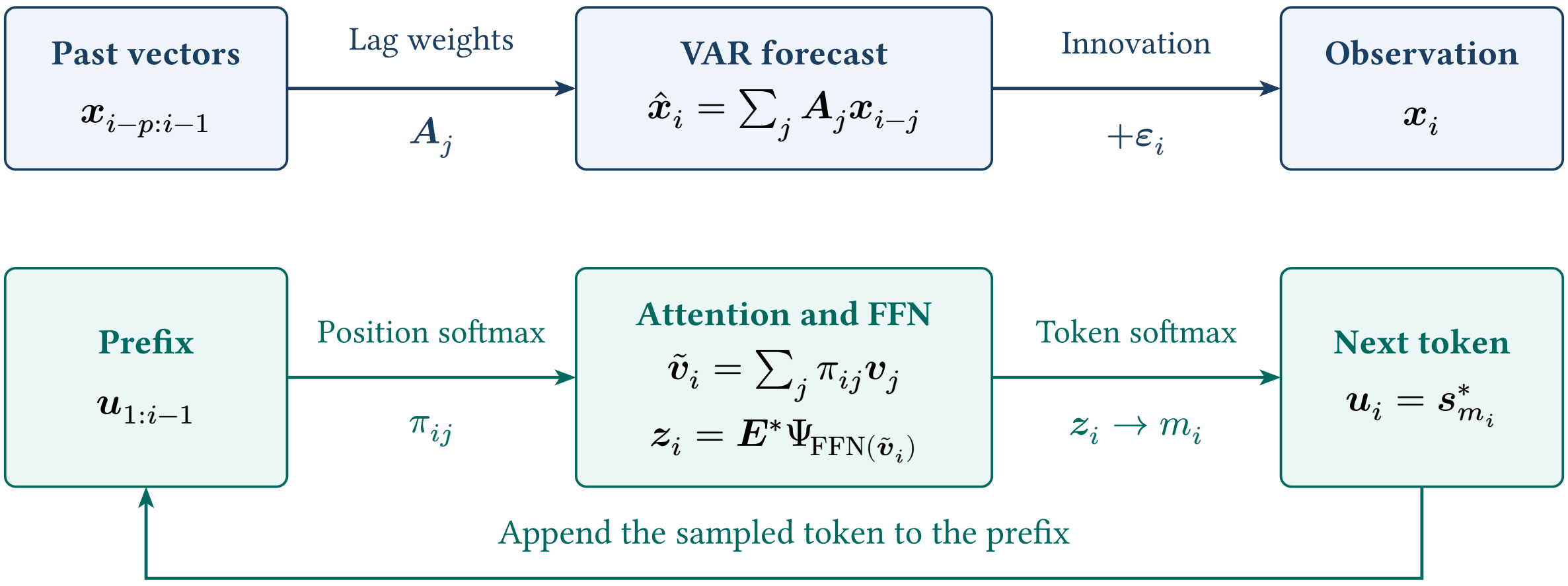

**(b)** One prediction step in a linear VAR and a decoder-only Transformer.

Fig. 5: From the Transformer architecture to a single decoding step. A linear VAR uses fixed lag weights. The decoder computes weights over prefix positions, then samples the next token from a distribution over the vocabulary.

**Where the VAR comparison applies.** A classical linear VAR of order $p$ with zero intercept [121] has fixed lag matrices $\boldsymbol{A}_j$ and an innovation $\boldsymbol{\varepsilon}_i$,

$$\boldsymbol{x}_i = \underbrace{\sum_{j=1}^{p} \boldsymbol{A}_j \boldsymbol{x}_{i-j}}_{\hat{\boldsymbol{x}}_i} + \boldsymbol{\varepsilon}_i. \tag{67}$$

Fix a prompt of length $n \geq 1$ and a realized prefix $\boldsymbol{u}_{1:i-1}$ at step $n < i \leq N$. Use the injective table of width $\kappa_{\text{rep}}$ from Subsection 3.2.4. Each $\boldsymbol{u}_j$ lies on $\mathbb{S}^{\kappa_{\text{rep}}-1}$. With $\boldsymbol{W}_{\text{v}} \in \mathbb{R}^{\kappa_{\text{rep}} \times \kappa_{\text{rep}}}$, the value at position $j$ is $\boldsymbol{v}_j = \boldsymbol{W}_{\text{v}} \boldsymbol{u}_j$. The head computes

$$\tilde{\boldsymbol{v}}_i = \sum_{j=1}^{i-1} \pi_{ij} \boldsymbol{v}_j = \sum_{j=1}^{i-1} \underbrace{\pi_{ij} \boldsymbol{W}_{\text{v}}}_{\boldsymbol{W}_{ij}} \boldsymbol{u}_j. \tag{68}$$

In Eqn. (67)°, $j$ counts lags. Here $j$ indexes prefix positions. The effective coefficients $\boldsymbol{W}_{ij}$ can change with the prefix even when every learned matrix is frozen. For a fixed array of weights the sum is linear in the values. Recomputing the weights as the inputs change generally makes the map nonlinear.

**First softmax. Which positions matter?** The query comes from the last available token, $\boldsymbol{q}_{i-1} = \boldsymbol{W}_{\text{q}} \boldsymbol{u}_{i-1}$. Each visible position supplies a key $\boldsymbol{k}_j = \boldsymbol{W}_{\text{k}} \boldsymbol{u}_j$. Both projections have $d_k$ rows and $\kappa_{\text{rep}}$ columns. Without positional information, scaled dot-product Attention gives

$$\begin{aligned}
s_j &= \langle \boldsymbol{q}_{i-1}, \boldsymbol{k}_j \rangle = \boldsymbol{u}_{i-1}^T \boldsymbol{J} \boldsymbol{u}_j, \quad \boldsymbol{J} = \boldsymbol{W}_{\text{q}}^T \boldsymbol{W}_{\text{k}}, \\
\pi_{ij} &= \frac{\exp\left(s_j / \sqrt{d_k}\right)}{\sum_{\ell=1}^{i-1} \exp\left(s_\ell / \sqrt{d_k}\right)}, \quad j < i.
\end{aligned} \tag{69}$$

The interaction matrix $\boldsymbol{J}$ need not be symmetric. Swapping query and key can change the score. In the opening prompts, changing the country can change both a key and a value while leaving the query fixed. Chapter 8 studies the dependence a rank-constrained score can capture.

**Remark 3.3.1** (FlashAttention): A full training pass over $n$ positions can materialize a quadratic array of scores. FlashAttention [122] computes the same normalized sum in blocks using running maxima and normalization factors. It reduces data movement and avoids storing the full array. A single query at generation time uses just one row.

**Remark 3.3.2** (Direction and Position): Compare the prefixes $(a, b, c)$ and $(b, a, c)$. The last query is the same. Swapping the first two tokens permutes their keys, values and weights together. The sum $\tilde{\boldsymbol{v}}_4$ is unchanged, even for asymmetric $\boldsymbol{J}$. The causal mask selects the available positions. This single head with token-only inputs cannot recover the order of the earlier tokens.

Positional inputs can break this symmetry. Sinusoidal or learned embeddings add a position vector [120]. RoPE rotates queries and keys [123]. ALiBi adds a distance-dependent score bias [124]. Earlier causal layers can also supply states that already encode order. The balance between positional and content cues can change during learning [125].

For example, suppose the content scores for $(a, b, c)$ are equal. Multiplying the unnormalized weights by $2^{j-3}$ gives weights $(1/7, 2/7, 4/7)$. Swapping $a$ and $b$ now changes the aggregate by $\frac{\boldsymbol{v}_a - \boldsymbol{v}_b}{7}$, where the subscripts name the tokens. The change is nonzero whenever their values differ.

In the terminology of Fig. 2, a positional rule can change the function represented by a head. Computing that function in blocks (Remark 3.3.1) or reusing previously computed keys and values (Remark 4.2.3.4) preserves it in exact arithmetic.

**Second softmax. Which token comes next?** The FFN maps the weighted sum to a vector that scores the vocabulary by inner products,

$$z_{i,m} = \langle \boldsymbol{s}_m^*, \Psi_{\mathrm{FFN}(\tilde{\boldsymbol{v}}_i)} \rangle, \quad \Psi_{\mathrm{FFN}(\tilde{\boldsymbol{v}}_i)} \in \mathbb{R}^{\kappa_{\mathrm{rep}}}. \tag{70}$$

A token can receive high probability even if it occurs nowhere in the prefix. Chapter 9 studies the interpretation of this map as a memory and its limitations. Chapter 6 asks what the Attention output must preserve for a decoder to match the reference distribution.

| Softmax | Normalized over | Used to |
| --- | --- | --- |
| Attention | $i - 1$ positions | Average $\boldsymbol{v}_j$ with weights $\pi_{ij}$ |
| Decoder | $M$ tokens | Draw the next index $m_i$ |

Both arrays are deterministic given the prefix and parameters at a fixed temperature. The random draw occurs at the second stage.

**Definition 3.3.1** (Transformer as a Non-Linear Time-Varying VAR Process): Fix the prefix, the codebook, the parameters $\mathcal{P} = \{\boldsymbol{W}_{\mathrm{q}}, \boldsymbol{W}_{\mathrm{k}}, \boldsymbol{W}_{\mathrm{v}}, \mathcal{W}, \mathcal{B}\}$ and a temperature $T > 0$. Here $\mathcal{W}, \mathcal{B}$ are the FFN weights and biases. At step $i$ the conditional transition is

$$\mathbb{P}(\boldsymbol{U}_i = \boldsymbol{s}_m^* \mid \boldsymbol{U}_{1:i-1} = \boldsymbol{u}_{1:i-1}; \mathcal{P}) = \mathbb{P}_{\mathrm{Trf}(m;\mathcal{P})}. \tag{71}$$

The right side suppresses the prefix and temperature. With the tied codebook,

$$\boldsymbol{z}_i = \boldsymbol{E}^* \Psi_{\mathrm{FFN}(\tilde{\boldsymbol{v}}_i)}, \quad \boldsymbol{E}^* = [\boldsymbol{s}_1^*, ..., \boldsymbol{s}_M^*]^T \in \mathbb{R}^{M \times \kappa_{\mathrm{rep}}}. \tag{72}$$

Under full softmax sampling the vocabulary law is

$$\mathbb{P}_{\mathrm{Trf}(m;\mathcal{P})} = \frac{\exp(z_{i,m}/T)}{\sum_{\ell=1}^{M} \exp(z_{i,\ell}/T)}, \quad 1 \leq m \leq M. \tag{73}$$

Draw $m_i$ from this law, append $\boldsymbol{u}_i = \boldsymbol{s}_{m_i}^*$, and repeat. For the set $\mathcal{A}_i$ of maximizing indices,

$$\lim_{T \to 0^+} \mathbb{P}_{\mathrm{Trf}(m;\mathcal{P})} = \frac{\mathbf{1}(m \in \mathcal{A}_i)}{|\mathcal{A}_i|}. \tag{74}$$

Subtracting the largest logit before exponentiation proves the limit. A unique maximizer gives greedy decoding. Ties give a uniform limit on the maximizers. Top-$k$ and nucleus sampling restrict and renormalize the law, so Eqn. (90)° must then use the actual sampler. Greedy choices need not maximize the probability of the full continuation.

**Where is the innovation?** For a fixed realized prefix, the conditional mean of the next token vector is a barycenter of the codebook. Let $\mathcal{F}_{i-1}$ denote the history generated by $\boldsymbol{U}_{1:i-1}$. Under the model's own sampling law,

$$\begin{aligned} \hat{\boldsymbol{U}}_i &= \mathbb{E}[\boldsymbol{U}_i \mid \mathcal{F}_{i-1}] = \sum_{m=1}^{M} \mathbb{P}_{\mathrm{Trf}(m;\mathcal{P})} \boldsymbol{s}_m^*, \\ \boldsymbol{\varepsilon}_i &= \boldsymbol{U}_i - \hat{\boldsymbol{U}}_i, \quad \mathbb{E}[\boldsymbol{\varepsilon}_i \mid \mathcal{F}_{i-1}] = \mathbf{0}. \end{aligned}$$

This prediction error is a martingale difference. Its conditional covariance can depend on the prefix. For a binary codebook $\{-1, 1\}$ with probability $p_i$ of $+1$, the conditional mean is $2p_i - 1$ and the variance is $4p_{i(1-p_i)}$. The mean can lie strictly inside the unit ball. The Attention vector $\tilde{\boldsymbol{v}}_i$ averages prefix values before decoding. Only the expectation under the vocabulary law gives the conditional mean used here.

Each draw determines the next prefix. Chapter 4 studies the resulting sequence through its transition law. On reference data, the residual has conditional mean zero only if the model predicts the correct reference mean at that prefix.

**What varies across architectures?** We use the following general causal form for the logits and the next token,

$$
\begin{aligned}
\boldsymbol{z}_i &= \boldsymbol{E}^* \Psi\left(\sum_{j=1}^{i-1} \boldsymbol{W}_{ij} \boldsymbol{u}_j\right), \\
m_i &\sim \mathbb{P}_{\mathrm{Trf}(\cdot;\mathcal{P})}, \quad \boldsymbol{u}_i = \boldsymbol{s}^*_{m_i}.
\end{aligned}
\tag{75}
$$

Each $\boldsymbol{W}_{ij}$ may depend on the available prefix. The single head has $\boldsymbol{W}_{ij} = \pi_{ij} \boldsymbol{W}_{\mathrm{v}}$ and $\Psi = \Psi_{\mathrm{FFN}}$. The matrices can depend on the entire prefix, so the lag order need not be fixed. The map $\Psi$ supplies a further possible nonlinearity.

**Multiple heads.** Let $\boldsymbol{O}^{(r)}$ be the block of the output projection applied to head $r$. Projecting the concatenated outputs of $h$ heads gives the effective matrix

$$
\boldsymbol{W}_{ij} = \sum_{r=1}^{h} \pi_{ij}^{(r)} \boldsymbol{O}^{(r)} \boldsymbol{W}_{\mathrm{v}}^{(r)}.
$$

The heads can give different weights to the same position. To extend the latent-position model in Theorem 3.5.1 one must specify a joint law over their read positions. The separate weight vectors determine only the marginals.

For example, let two heads each give equal weight to two positions with values $-1$ and $+1$. If both heads read the same randomly chosen position, their sum is $-2$ or $+2$. If the heads always read opposite positions, their sum is zero. Both schemes have the same per-head weights. A decoder that depends on the magnitude of the sum can distinguish them. In soft Attention each head returns its mean, so the sum is zero.

Section 3.4 examines how a recurrent state changes the coefficients and where the causal form stops applying. One can also change $\Psi$, for example by using a modern Hopfield network [126] or allowing retrieval-augmented generation [127] to supply an additional input $\boldsymbol{r}_i$ to $\Psi(\tilde{\boldsymbol{v}}_i, \boldsymbol{r}_i)$.

## 3.4. Alternative Architectures

The two architectures below change different parts of the prediction problem. A selective state-space model changes how the prefix is summarized. A masked diffusion model changes which positions are visible when a prediction is made. Only the first comparison keeps the left-to-right history in Eqn. (75)°.

| Model | Information available | Prediction |
| --- | --- | --- |
| Causal Attention | Stored keys and values | Next token |
| Selective state space | Updated recurrent state | Next token |
| Masked diffusion | Visible tokens on both sides | Masked tokens |

In the first two rows the input through position $i - 1$ determines the logits for position $i$. In the third, position $i$ can be predicted more than once as other positions are filled in.

### 3.4.1. Mamba Series

Mamba and Mamba2 [128], [129] use input-dependent state updates. Consider one simplified Mamba2 head with a scalar decay $0 < a_i < 1$, omitting the short convolution, skip connection and output gate. Write $\boldsymbol{u}_i$ for the token vector in Definition 3.3.1 and start with $\boldsymbol{H}_0^{\text{ssm}} = \boldsymbol{0}$. At position $i$ the head writes to a matrix state and reads from the updated state,

$$\begin{cases} \boldsymbol{H}_i^{\text{ssm}} = a_i \boldsymbol{H}_{i-1}^{\text{ssm}} + (\boldsymbol{W}_{\text{B}} \boldsymbol{u}_i)(\boldsymbol{W}_{\text{x}} \boldsymbol{u}_i)^T \\ \boldsymbol{y}_i = (\boldsymbol{H}_i^{\text{ssm}})^T \boldsymbol{W}_{\text{C}} \boldsymbol{u}_i \end{cases} \tag{76}$$

Here $\boldsymbol{H}_i^{\text{ssm}}, \boldsymbol{W}_{\text{B}}, \boldsymbol{W}_{\text{C}} \in \mathbb{R}^{\kappa_{\text{st}} \times \kappa_{\text{rep}}}$ and $\boldsymbol{W}_{\text{x}} \in \mathbb{R}^{\kappa_{\text{rep}} \times \kappa_{\text{rep}}}$. The readout $\boldsymbol{y}_i$ already uses token $i$, so to **predict** token $i$ we must use $\boldsymbol{y}_{i-1}$. Expanding the recursion gives

$$\boldsymbol{y}_{i-1} = \sum_{j=1}^{i-1} \left( \prod_{k=j+1}^{i-1} a_k \right) \left( \boldsymbol{u}_{i-1}^T \boldsymbol{W}_{\text{C}}^T \boldsymbol{W}_{\text{B}} \boldsymbol{u}_j \right) \boldsymbol{W}_{\text{x}} \boldsymbol{u}_j, \tag{77}$$

with the empty product at $j = i - 1$ equal to one. Matching terms in Eqn. (75)° gives

$$\begin{aligned} \boldsymbol{W}_{ij} &= \left( \prod_{k=j+1}^{i-1} a_k \right) \left( \boldsymbol{u}_{i-1}^T \boldsymbol{W}_{\text{C}}^T \boldsymbol{W}_{\text{B}} \boldsymbol{u}_j \right) \boldsymbol{W}_{\text{x}}, \\ \boldsymbol{z}_i &= \boldsymbol{E}^* \Psi(\boldsymbol{y}_{i-1}). \end{aligned} \tag{78}$$

**What survives the expansion?** As in Attention, the query and a past input interact through a bilinear form. Here $\boldsymbol{W}_{\text{C}}^T \boldsymbol{W}_{\text{B}}$ can be asymmetric. The scalars multiplying the values may be negative and need not sum to one. They cannot in general serve as probabilities over read positions. The vocabulary softmax can still be used without modification.

The recurrence and the sum compute the same readout [129]. It is linear in the values for fixed gates. Since the inputs determine the gates, applying time-varying VAR estimators [130], [131] requires additional assumptions.

**What fits in a fixed state?** With $b$ bits per entry, the matrix stores at most $b\kappa_{\text{st}}\kappa_{\text{rep}}$ bits. If a later query can ask for any of $L$ past tokens, exact recovery for every history through this state alone requires $M^L$ distinct states. Two histories mapped to one state would give conflicting answers at some position. Thus $b\kappa_{\text{st}}\kappa_{\text{rep}} \geq L \log_2 M$ for worst-case recall. Prediction can require less.

Mamba uses channel-dependent state dynamics. Gated DeltaNet [132] adds a corrective update, and hybrid designs such as Qwen3-Next° interleave gated linear Attention with full Attention. A full Attention layer can read stored positions directly.

Mamba3 [133] studies improved discretization, complex-valued updates and a multi-input, multi-output variant. At 1.5 billion parameters the authors report a 0.6 percentage point gain in average downstream accuracy over Gated DeltaNet and another 1.2 points with the multi-output variant. They also report comparable perplexity to Mamba2 at half the state size.

### 3.4.2. LLaDA

LLaDA [134] trains a bidirectional Transformer to reconstruct masked tokens. Here $n$ is the sequence length. First draw a masking probability $\tau$ uniformly on $(0, 1)$. Independently at each position, given $\tau$, replace the original index $m_i^0$ by $[\mathsf{MASK}]$ with probability $\tau$ and keep it otherwise. Write $m_i^\tau$ for the result and $\boldsymbol{u}_i^\tau$ for its embedding, extending the codebook with a mask vector.

The loss scores only the masked positions. Using $\mathbb{P}_{\mathrm{Trf}}$ here for the denoiser's vocabulary law at $T = 1$, the objective in bits is

$$\mathcal{L}(\mathcal{P}) = -\mathbb{E}\left[\frac{1}{\tau}\sum_{i=1}^{n} \mathbf{1}(m_i^\tau = [\mathsf{MASK}]) \log_2 \mathbb{P}_{\mathrm{Trf}}\left(m_i^0 \mid \boldsymbol{u}_{1:n}^\tau; \mathcal{P}\right)\right]. \tag{79}$$

**Why the factor $\frac{1}{\tau}$?** Given $\tau$, the expected mask count is $n\tau$. Let $A_i$ denote the event that site $i$ is masked, and $\ell_i$ the negative log probability assigned to the true token. Since $\mathbb{P}(A_i \mid \tau) = \tau$,

$$\mathbb{E}\left[\frac{\mathbf{1}(A_i)}{\tau}\ell_i \mid \tau\right] = \frac{\mathbb{P}(A_i \mid \tau)}{\tau}\mathbb{E}[\ell_i \mid A_i, \tau] = \mathbb{E}[\ell_i \mid A_i, \tau].$$

This corrects for how often a position is scored. The other positions are still masked with probability $\tau$, so the conditional prediction problem changes with $\tau$. The loss above sums over sites. Dividing by $n$ gives the corresponding loss per site.

**What can the predictor see?** Let $\mathcal{I}^\tau$ be the masked positions. For a single denoising pass we may write

$$\mathbb{P}_{\mathrm{Trf}\left(m_i^0 = m \mid \boldsymbol{u}_{1:n}^\tau; \mathcal{P}\right)} = \mathrm{softmax}\left(\boldsymbol{z}_i^\tau\right)_m, \quad \boldsymbol{z}_i^\tau = \boldsymbol{E}^* \Psi_{\mathrm{FFN}(\tilde{\boldsymbol{v}}_i^\tau)}, \quad i \in \mathcal{I}^\tau, \tag{80}$$

where $\tilde{\boldsymbol{v}}_i^\tau$ can depend on the entire corrupted sequence, including the mask at $i$. Here the output table contains only the $M$ ordinary tokens. During generation the denoiser can propose several replacements together. The update schedule determines which tokens are visible on the next pass.

**The same blank, different forecasts.** In “The capital of France is Paris”, suppose the word to predict is France. Each word occupies one position in this example.

| Forecast | 1 | 2 | 3 | 4 | 5 | 6 |
| --- | --- | --- | --- | --- | --- | --- |
| Causal | The | capital | of | **?** | — | — |
| Denoising | The | capital | of | **[MASK]** | is | Paris |

The denoiser can infer the country from Paris on its right. A comparison against the causal predictor would mix the value of the right context with any architectural difference.

For the Granger comparison of Section 4.3, fix the mask, the other visible tokens and the prediction step while varying access to the prompt. In Section 3.5 we return to a fixed causal prefix.

## 3.5. The ELBO for Hard and Soft Attention

What would an observed token tell us if the decoder could read only one position? Following the latent-variable interpretation of structured Attention [135], we construct a **hard-Attention model** with the same weights and the same decoder. Its evidence lower bound (ELBO) will also give a bound for soft Attention under an additional hypothesis.

**Fix the prediction problem.** At step $i$ evaluate Definition 3.3.1 on one reference prefix $\boldsymbol{u}^{\mathrm{h}}_{1:i-1}$. Keep the parameters and $T > 0$ fixed and use full softmax sampling. Write $m = m^{\mathrm{h}}_i$ for the observed next-token index. A training example contributes $-\log_2 \mathbb{P}_{\mathrm{Trf}(m)}$ to the log loss. Averaging over the conditional reference law $\mathbb{P}^{\mathrm{h}}_i$ gives cross-entropy. Observing one label does not make that law deterministic. We suppress the common prefix and parameters below.

**Reading one position.** Give a random index $J$ the distribution $\pi_i$ from the first softmax. Here $J$ is a scalar position and $\boldsymbol{J}$ is the bilinear interaction matrix. Conditional on reading position $j$, use its value as input to the second stage,

$$
\begin{aligned}
\mathbb{P}_{\mathrm{hard}(J=j)} &= \pi_{ij}, \quad 1 \leq j < i, \\
\boldsymbol{z}_i^{(j)} &= \boldsymbol{E}^* \Psi_{\mathrm{FFN}(\boldsymbol{v}_j)}, \quad \mathbb{P}^{(j)}_{\mathrm{Trf}}(m) = \mathrm{softmax}\left(\boldsymbol{z}_i^{(j)}/T\right)_m.
\end{aligned}
\tag{81}
$$

Writing $\mathbb{P}^{(j)}(m) = \mathbb{P}^{(j)}_{\mathrm{Trf}}(m)$, we have

$$
\begin{aligned}
\mathbb{P}_{\mathrm{hard}(m)} &= \sum_{j<i} \pi_{ij} \mathbb{P}^{(j)}(m), \\
\mathbb{P}_{\mathrm{Trf}(m)} &= \mathrm{softmax}\left(\frac{\boldsymbol{E}^* \Psi_{\mathrm{FFN}\left(\sum_{j<i} \pi_{ij} \boldsymbol{v}_j\right)}}{T}\right)_m.
\end{aligned}
\tag{82}
$$

Hard Attention averages token probabilities. Soft Attention averages values before applying the decoder. The two laws agree when all values coincide, or when the read distribution puts all its mass on one position.

**What does an observed token reveal?** The hard model assigns joint mass $\pi_{ij} \mathbb{P}^{(j)}(m)$ to position $j$ and token $m$. Bayes’ rule gives the posterior

$$
\rho_j := \mathbb{P}_{\mathrm{hard}(J=j \mid m)} = \frac{\pi_{ij} \mathbb{P}^{(j)}(m)}{\mathbb{P}_{\mathrm{hard}(m)}}, \quad \frac{\rho_j}{\pi_{ij}} = \frac{\mathbb{P}^{(j)}(m)}{\mathbb{P}_{\mathrm{hard}(m)}}. \tag{83}
$$

**Which positions gain weight?** On the support of the prior, the ratio gives a direct test,

$$
\rho_j > \pi_{ij} \quad \Leftrightarrow \quad \mathbb{P}^{(j)}(m) > \mathbb{P}_{\mathrm{hard}(m)}.
$$

A position can start with a small weight and become the most probable source of the token. This inference concerns the auxiliary hard model. The soft decoder computes its weights before observing the token and does not update them retrospectively.

**Two positions, one observation.** Suppose positions 1 and 2 assign Paris probabilities $0.10$ and $0.90$. With prior weights $(0.75, 0.25)$ the joint masses for Paris are $0.075$ and $0.225$. Their sum is $0.30$. Dividing by this sum reverses the weights.

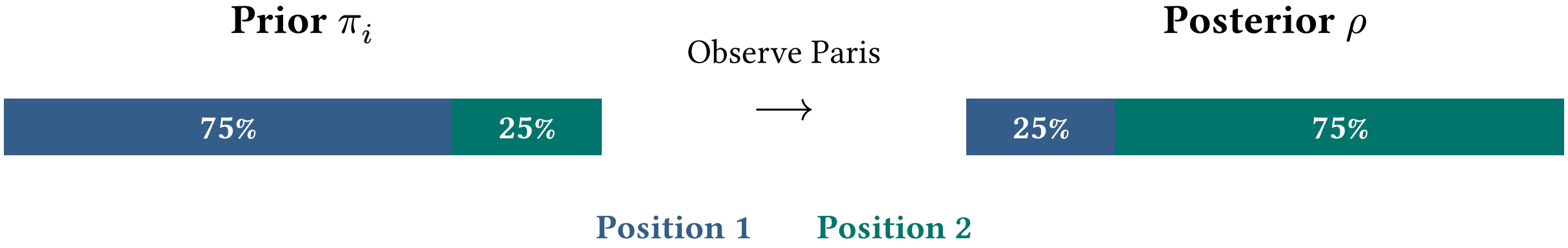

**Theorem 3.5.1** (Hard-Attention Posterior and ELBO): Fix the prefix and target $m$. For any distribution $\mathbb{Q}$ on the visible positions, define

$$\mathrm{ELBO}(\mathbb{Q}) = \sum_{j<i} \mathbb{Q}(j) \log_2 \mathbb{P}^{(j)}(m) - D_{\mathrm{KL}}(\mathbb{Q} \parallel \pi_i). \tag{84}$$

The hard model satisfies

$$\log_2 \mathbb{P}_{\mathrm{hard}(m)} = \mathrm{ELBO}(\mathbb{Q}) + D_{\mathrm{KL}}(\mathbb{Q} \parallel \rho). \tag{85}$$

The bound is tight exactly when $\mathbb{Q} = \rho$. In particular,

$$\begin{aligned} \mathrm{ELBO}(\pi_i) &= \sum_{j<i} \pi_{ij} \log_2 \mathbb{P}^{(j)}(m), \\ \log_2 \mathbb{P}_{\mathrm{hard}(m)} - \mathrm{ELBO}(\pi_i) &= D_{\mathrm{KL}}(\pi_i \parallel \rho). \end{aligned} \tag{86}$$

*Proof*: Full softmax with finite scores gives positive prior and emission probabilities. Substitute Bayes’ rule in the KL divergence, summing only over positions with $\mathbb{Q}(j) > 0$,

$$\begin{aligned} D_{\mathrm{KL}}(\mathbb{Q} \parallel \rho) &= \sum_{j:\mathbb{Q}(j)>0} \mathbb{Q}(j) \log_2 \frac{\mathbb{Q}(j)\mathbb{P}_{\mathrm{hard}(m)}}{\pi_{ij}\mathbb{P}^{(j)}(m)} \\ &= D_{\mathrm{KL}}(\mathbb{Q} \parallel \pi_i) - \sum_{j<i} \mathbb{Q}(j) \log_2 \mathbb{P}^{(j)}(m) \\ &\quad + \log_2 \mathbb{P}_{\mathrm{hard}(m)}. \end{aligned} \tag{87}$$

Rearrange and use nonnegativity of KL. Setting $\mathbb{Q} = \pi_i$ cancels the prior penalty. With a sparse mask the same proof applies on the support of the prior. ■

**Two directions of KL.** The gap at the prior vanishes exactly when all active positions give $m$ equal probability. For Paris, $\log_2 0.30 \approx -1.737$ and $0.75 \log_2 0.10 + 0.25 \log_2 0.90 \approx -2.529$. The gap is $0.792$ bits.

Averaging $D_{\mathrm{KL}}(\rho \parallel \pi_i)$ over tokens from the hard model gives the mutual information between position and token at the fixed prefix. The ELBO gap uses the opposite order. Here the two happen to agree because the weights swap.

**Corollary 3.5.1** (A Common Lower Bound for an Affine Decoder): Suppose $\Psi_{\text{FFN}}$ is affine on the convex hull of the values. Then

$$\log_2 \mathbb{P}_{\text{Trf}(m)} - \text{ELBO}(\pi_i) = \sum_{j<i} \pi_{ij} D_{\text{KL}}\left(\mathbb{P}_{\text{Trf}} \parallel \mathbb{P}^{(j)}\right) \geq 0. \tag{88}$$

Equality holds precisely when all positive-weight positions induce the same vocabulary distribution.

*Proof*: Affinity gives $\boldsymbol{z}_i = \sum_j \pi_{ij} \boldsymbol{z}_i^{(j)}$. Concavity of log-softmax already gives the inequality by Jensen. To compute the gap exactly, let $Z$ and $Z_j$ denote the vocabulary normalizers for $\frac{\boldsymbol{z}_i}{T}$ and $\frac{\boldsymbol{z}_i^{(j)}}{T}$. For any token $\ell$ the logit terms cancel,

$$\log_2 \mathbb{P}_{\text{Trf}(\ell)} - \sum_j \pi_{ij} \log_2 \mathbb{P}^{(j)}(\ell) = \sum_j \pi_{ij} \log_2 Z_j - \log_2 Z. \tag{89}$$

The right side is independent of $\ell$. Its value at $\ell = m$ therefore equals its average under $\mathbb{P}_{\text{Trf}}$. Expanding this average gives the stated sum of divergences. Each term of positive weight vanishes precisely when the two laws agree. ■

**The same two positions.** Give Paris and Rome codes $+1$ and $-1$. For prefix $(-1, +1)$, identity values and $d_k = 1$, choose $\boldsymbol{J}$ with $\exp(-2\boldsymbol{J}) = 3$. The weights are $(0.75, 0.25)$ and the mean value is $-\frac{1}{2}$. Let $g(v)$ be the base-two log odds of Paris at $T = 1$. Its probability is $\frac{1}{1+2^{-g(v)}}$. The tied table realizes these odds with $\Psi_{\text{FFN}(v)} = g(v)/(2 \log_2 e)$. An affine $g(v) = v \log_2 9$ gives probabilities $0.10$ and $0.90$ at the endpoints and $0.25$ at their mean. The hard model gives $0.30$. For Rome the ordering reverses. Even an affine decoder gives no pointwise ordering of the two models.

**A nonlinear counterexample.** Change the gap to $g(v) = v \log_2 9 - 4(\log_2 3)(1 - |v|)$. This piecewise linear function keeps both endpoint probabilities and hence the entire hard model unchanged. At the mean it gives $g\left(-\frac{1}{2}\right) = -\log_2 27$, so the soft probability of Paris drops to $\frac{1}{28}$.

| Prediction of Paris | Probability | Log probability (bits) |
| --- | --- | --- |
| Hard mixture | 0.3000 | $-1.737$ |
| Soft, affine | 0.2500 | $-2.000$ |
| Prior bound | 0.1732 | $-2.529$ |
| Soft, nonlinear | 0.0357 | $-4.807$ |

The prior bound on probability is $2^{\text{ELBO}(\pi_i)} \approx 0.1732$. Both the hard mixture and the affine soft decoder exceed it. The nonlinear decoder falls below it. In energy terms (Chapter 9), the prior averages per-position log probabilities, each with its own partition function. Soft-Attention training scores the prediction made **after** averaging the values. A hard-model ELBO can therefore serve as a diagnostic even when it gives no guarantee about the training loss.

# 4. End-to-End Modeling I: Directed Information and Granger Causality

**Position in the BIT–TOKEN Theory (Level B.1.1).** *Building on the TOKEN vector space of Chapter 3 and the classical information-theoretic toolkit of Chapter 2, this chapter takes an end-to-end view of the LLM as a stateful generative channel and asks: what, in information-theoretic terms, does the LLM compute? The principal tool is Massey’s directed information — recalled in Subsection 2.4.2 — which captures the causal flow from input prompt to autoregressive continuation:* $I(X_{1:n} \to Y_{1:n})$ *scores the continuation relative to the prompt, the causal member of the relative family of Section 2.5, and a token-wise* $H$ *has no arrow and does not characterize that meaning. This level operates as a black-box characterization: the Attention-FFN decomposition is held in abeyance until Chapter 6, and the specific form of Attention is held in abeyance until Chapter 8. The chapter closes with Solomonoff’s universal prior (Section 4.4). Its predictive interpretation helps distinguish the information in an observation from the evidence an action can supply.*

**Notation in this chapter.** The symbols below are local to this chapter; global symbols are collected in the Notation section.

| Symbol | Description |
| ---: | :--- |
| $L$ | Transfer-entropy lag Definition 4.2.4.1. |
| $\boldsymbol{U}_i^{\mathrm{h}}, \mathbb{P}_i^{\mathrm{h}}$ | Human-reference target token at step $i$ and its conditional law. |
| $R_{\mathrm{pre}}(\varepsilon_H)$ | Directed rate–distortion function for pre-training Definition 4.2.2.1. |
| $\varepsilon_H$ | Per-position cross-entropy tolerance used as the distortion constraint in Definition 4.2.2.1. |
| $H_{\min}$ | Cross-entropy floor $\frac{1}{N} \sum_{i=n+1}^{N} \mathbb{E}^{\mathrm{h}} H(\mathbb{P}_i^{\mathrm{h}})$ over reference histories Eqn. (93)°. Equality requires matching the reference conditionals almost surely. |
| $R_{\mathrm{post}}(W)$ | Directed rate–reward function for RL-based post-training Definition 4.2.2.2. |
| $N_{\mathrm{gen}}$ | Generation budget: maximum number of new tokens, which caps the stopping time $\tilde{N} \leq n + N_{\mathrm{gen}}$. |
| $A_i, M_i, \xi_i, V_i$ | Compensator, martingale, its increment and predictable quadratic variation Theorem 4.2.3.1 and Corollary 4.2.3.1. |
| $U, Y$ | Shorthand for the prompt $\boldsymbol{U}_{1:n}$ and the emitted answer $Y_{n+1:\tilde{N}}$ Remark 4.2.3.1. |
| $g, Z$ | Meaning map onto answer classes and similarity kernel on answers Remark 4.2.3.1. |
| $X_{\mathrm{task}}, \tau$ | Random task and its realization Definition 4.2.3.3. |
| $\pi(\cdot \mid \tau), \Pi_W$ | Prompting policy given the task and the set of policies meeting the reward floor $W$ Definition 4.2.3.3. |
| $b_{\mathrm{in}}(\boldsymbol{u}), k$ | Fixed prompt cost and number of independent queries Theorem 4.2.3.2. |
| $\mathbb{M}(y)$ | Solomonoff prior for output prefix $y$ Section 4.4. |

## 4.1. Lineage: Transformer and the Generation of Modern LLMs

Token-level representations alone (Chapter 3) capture only atomic units of meaning. Composing them into coherent sentences, paragraphs, and full documents long stood as a computational and theoretical bottleneck, until the Transformer architecture [120] — built around the Attention mechanism — resolved the composition problem and unleashed unprecedented representational power across the NLP spectrum. On this foundation, OpenAI introduced the GPT lineage, whose successive generations exhibited remarkable generalization across an ever-expanding range of complex tasks [136], [137], [138], [139]; more recently, DeepSeek has contributed architectural refinements that sharply improve training efficiency while preserving the core Transformer topology, yielding LLMs of notable inferential capability [140], [141]. The capability frontier has since extended across both Western and Chinese model families — notably Anthropic’s Claude [142] and Zhipu’s GLM series, whose industrial-grade code generation, exposed through agentic coding interfaces such as Claude Code, has elevated token throughput itself to a first-class engineering concern. Yet a mathematically unified theoretical account of why the Transformer works so well remains elusive, and contemporary architectural progress is still driven overwhelmingly by heuristic, large-scale GPU empiricism — a trajectory whose computational costs are becoming unsustainable. It is precisely this empirical bottleneck that motivates the end-to-end information-theoretic characterization we develop below.

## 4.2. Information-Theoretic Abstraction of LLM

Classical information theory analyzes communication systems from a runtime standpoint, an angle that turns out to be well suited to the mathematical first principles of LLMs. Our goal is a theoretical framework for LLMs that is decoupled from any particular architectural instance: even when the field moves beyond today’s Transformer, such a framework should remain applicable. The same design-time / runtime separation is central to Sutton’s Oak architecture for AGI [143].

The three questions in Chapter 1 follow a pattern familiar from Shannon’s channel coding theorem (Subsection 2.2.1). We specify what counts as reliable recovery, describe the channel by its transition law $\mathbb{P}(Y \mid X)$ and ask which rates permit vanishing error. We now return to the three questions about LLM inference.

1. **What are semantics for LLMs, mathematically?**
2. **What is an information-theoretic model of LLMs?**
3. **How should we measure inference performance?**

The first question requires us to say which distinctions a representation should preserve. Chapter 3 studies the relations among token vectors and how they change under compression. Here Subsection 4.2.1 takes up the second question by modeling generation as a channel with feedback and state. For the third, Subsection 4.2.2 relates the training objective to the prediction law, and Subsection 4.2.3 measures how much information the prompt conveys at a given reward level. Chapter 5 then asks how many tokens we must generate to reach that level.

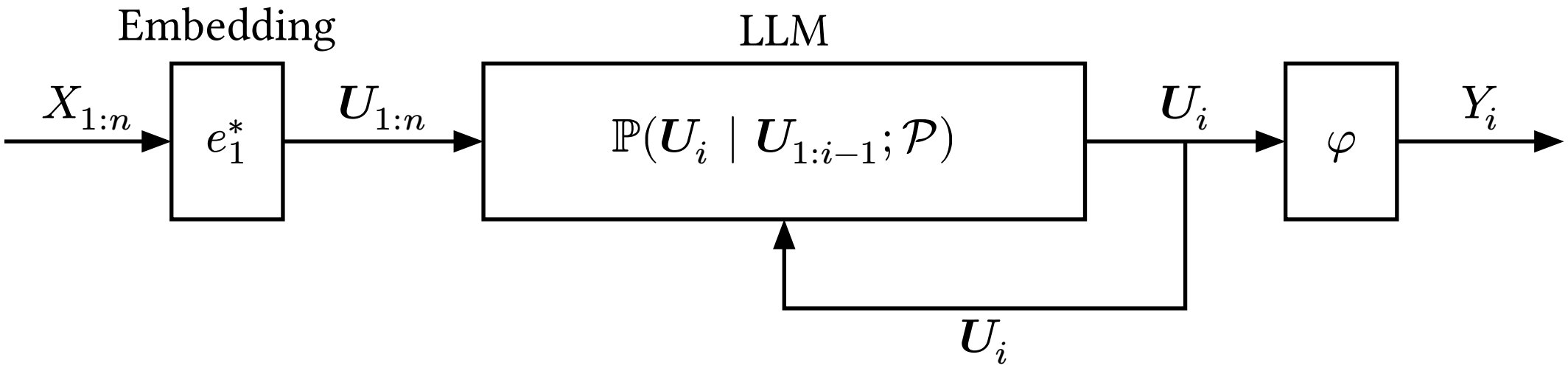

Fig. 6: Information-theoretic abstraction of an LLM as a causal communication channel with state and an autoregressive feedback loop with indices $n \in \mathbb{N}, n < i \leq N$.

### 4.2.1. LLM as a Channel with Feedback and State

As illustrated in Fig. 6, let $X_{1:n}$ be the discrete prompt sequence, with indices $n \in \mathbb{N}, n < i \leq N$. The input embedding $e_1^*$, applied token by token, maps this sequence to its token vectors $\boldsymbol{U}_j = e_1^*(X_j),\ 1 \leq j \leq n$. Conditioned on the prior internal representations $\boldsymbol{U}_{1:i-1}$, the autoregressive engine produces the next internal representation $\boldsymbol{U}_i$. The generative dynamics of the LLM are thus captured by the conditional law

$$\mathbb{P}(\boldsymbol{U}_i \mid \boldsymbol{U}_{1:i-1}; \mathcal{P}), \tag{90}$$

where $\mathcal{P}$ collects all trainable parameters. For the Transformer instantiation, $\mathcal{P} = \{\boldsymbol{W}_{\mathrm{q}}, \boldsymbol{W}_{\mathrm{k}}, \boldsymbol{W}_{\mathrm{v}}, \mathcal{W}, \boldsymbol{\mathcal{B}}\}$, and for other architectures (state-space models, etc.) $\mathcal{P}$ collects the corresponding parameter set. All decoding randomness — softmax sampling at temperature $T$ in Definition 3.3.1, together with any truncation heuristic such as top-$k$ or top-$p$ — is absorbed into the transition law Eqn. (90)°, so that $\boldsymbol{U}_i$ is the semantic vector of the token actually emitted. The decoder $\varphi$ is then the codebook lookup $\boldsymbol{s}_m^* \mapsto \omega_m$, i.e. $\varphi = (e_1^*)^{-1}$ on the codebook (not an inverse of the contextual $e_i^*$), a bijective relabeling that turns $\boldsymbol{U}_i$ into the discrete token $Y_i = \varphi(\boldsymbol{U}_i)$. Viewed through an information-theoretic lens, the LLM is exactly a **causal communication channel with internal memory state and autoregressive feedback**. The abstraction is architecture-agnostic (Transformers, state-space models, and so on), so studying it yields design guidance for next-generation generative architectures. The abstraction also highlights a pair of structural contrasts between classical Shannon communication and LLM generation; the loss-functional consequences sketched below are previewed here for contrast and developed fully in Subsection 4.2.2.

- **Classical communication.** The channel $\mathbb{P}(Y \mid X)$ is given by physics, and the designer chooses the input law. The goal is asymptotically error-free reconstruction of the message at the receiver, so the objective must reward outputs that reveal the input: Shannon's mutual information $I(X; Y) = D_{\mathrm{KL}}(\mathbb{P}(X, Y) \parallel \mathbb{P}(X)\mathbb{P}(Y))$, which measures how far the joint law departs from independence. For a fixed input law it upper-bounds the achievable rate of reliable transmission, and maximizing it over admissible input laws $\mathbb{P}(X)$ gives the channel capacity. *In machine-learning language, the loss functional driving the classical communication problem is mutual information, a form of KL divergence, optimized over the input law.*
- **LLM generation.** The roles are reversed: the input law is the corpus, fixed by human usage, and it is the channel Eqn. (90)° that is optimized. The goal is to approximate the conditional law $\mathbb{P}_i^{\mathrm{h}}$ of the human continuation $Y_{n+1:N}$ given a prompt $X_{1:n}$, so the objective is a divergence toward that reference rather than a dependence measure; maximizing mutual information over the channel would reward a continuation that echoes the prompt rather than one that answers it. Since human-annotated corpora provide direct access to samples from this ground-truth distribution, training can use KL divergence directly to fit the model distribution to the empirical target. Because the entropy of the target is constant in the model parameters, *the variational optimization of LLMs reduces to minimizing cross-entropy, an equivalent surrogate for KL divergence*. At inference the model and task distribution are fixed. The prompting policy induces the input law of the channel in Definition 4.2.3.3.

The move from BIT to TOKEN in Chapter 1 lets us ask how well the model predicts the next token. In the language of Thesis 1.1, we must also specify what matters for the task. In training, the target here is the human continuation. At inference, the reward rule evaluates the answer.

### 4.2.2. The Theoretical Principles of LLM Training

Let $\boldsymbol{U}_{n+1:N}^{\mathrm{h}}$ be the human-reference continuation of the prompt $\boldsymbol{U}_{1:n}$. At each step, compare two conditional laws at the same reference history. In the notation of Eqn. (90)°,

$$\mathbb{P}_i^{\mathrm{h}} = \mathbb{P}\left(\boldsymbol{U}_i^{\mathrm{h}} \mid \boldsymbol{U}_{1:i-1}^{\mathrm{h}}\right), \quad \mathbb{P}_i(\mathcal{P}) = \mathbb{P}(\boldsymbol{U}_i \mid \boldsymbol{U}_{1:i-1}; \mathcal{P}), \quad i = n+1, ..., N, \tag{91}$$

where the first law describes the reference and the second describes the model. Write $\mathbb{E}^{\mathrm{h}}$ for the expectation over reference histories $\boldsymbol{U}_{1:i-1}^{\mathrm{h}}$, including the prompt.

**Definition 4.2.2.1** (Directed Rate-Distortion Function for Pre-training): Fix the reference prompt law and a model class. For a feasible tolerance $\varepsilon_H$, define

$$\begin{gathered} R_{\mathrm{pre}}(\varepsilon_H) = \inf_{\mathcal{P}} \frac{1}{N} I(\boldsymbol{U}_{1:n} \to \boldsymbol{U}_{n+1:N}; \mathcal{P}) \\ \text{subject to} \quad \frac{1}{N} \sum_{i=n+1}^{N} \mathbb{E}^{\mathrm{h}} H\left(\mathbb{P}_i^{\mathrm{h}}; \mathbb{P}_i(\mathcal{P})\right) \leq \varepsilon_H. \end{gathered} \tag{92}$$

The rate uses model continuations on reference prompts. The distortion uses reference histories. Both are normalized by $N$. The distortion has lower bound

$$H_{\min} = \frac{1}{N} \sum_{i=n+1}^{N} \mathbb{E}^{\mathrm{h}} H\left(\mathbb{P}_i^{\mathrm{h}}\right), \tag{93}$$

attained exactly when $\mathbb{P}_i(\mathcal{P}) = \mathbb{P}_i^{\mathrm{h}}$ almost surely on reference histories at each $i$. The directed information admits the chain-rule decomposition

$$I(\boldsymbol{U}_{1:n} \to \boldsymbol{U}_{n+1:N}; \mathcal{P}) = \sum_{i=n+1}^{N} I(\boldsymbol{U}_{1:n}; \boldsymbol{U}_i \mid \boldsymbol{U}_{n+1:i-1}; \mathcal{P}), \tag{94}$$

a prompt-to-generation extension of Massey’s directed information in Definition 2.4.2.2.

As in Definition 2.4.1.1, the objective measures information at a specified distortion. Here the prompt precedes generation, so the sum of predictive gains equals the mutual information between the prompt and the fixed-length continuation under the model.

The distortion is the population cross-entropy used to assess next-token prediction. The rate measures the dependence of the model's continuation on the prompt. These two quantities use different laws away from the cross-entropy floor.

- **Rate at a given tolerance.** For a fixed model class, tightening $\varepsilon_H$ shrinks the feasible set, so the infimum can only stay the same or increase. To study a possible phase transition, one would need to estimate this frontier. A single training trajectory need not follow it.
- **Lagrangian formulation.** For $\lambda \geq 0$, omit the constant $-\lambda\varepsilon_H$ from the Lagrangian of Definition 4.2.2.1 to obtain

$$\mathcal{L}_{\mathrm{pre}(\mathcal{P})} = \frac{1}{N} I(\boldsymbol{U}_{1:n} \to \boldsymbol{U}_{n+1:N}; \mathcal{P}) + \frac{\lambda}{N} \sum_{i=n+1}^{N} \mathbb{E}^{\mathrm{h}} H\left(\mathbb{P}_i^{\mathrm{h}}; \mathbb{P}_i(\mathcal{P})\right), \tag{95}$$

  where the second term is proportional to the ordinary prediction loss. The first term penalizes the information rate explicitly.

At the entropy floor we can evaluate the rate exactly.

**Theorem 4.2.2.1** (Pre-training at the Population Cross-Entropy Floor): Suppose $\mathcal{P}^\dagger$ attains the population cross-entropy floor $H_{\min}$ of Eqn. (93)°. Under the reference prompt law and sampling from the fitted conditionals, the minimum-distortion rate is

$$R_{\mathrm{pre}}(H_{\min}) = \frac{1}{N} I\left(\boldsymbol{U}_{1:n} \to \boldsymbol{U}_{n+1:N}^{\mathrm{h}}\right). \tag{96}$$

*Proof*: At a fixed reference history the conditional cross-entropy satisfies

$$H\left(\mathbb{P}_i^{\mathrm{h}}; \mathbb{P}_i(\mathcal{P})\right) = H\left(\mathbb{P}_i^{\mathrm{h}}\right) + D_{\mathrm{KL}}\left(\mathbb{P}_i^{\mathrm{h}} \parallel \mathbb{P}_i(\mathcal{P})\right), \quad i = n+1, \ldots, N, \tag{97}$$

where both predictors are evaluated on that history. Taking expectation $\mathbb{E}^{\mathrm{h}}$ over reference histories gives the excess loss per sequence position

$$\frac{1}{N} \sum_{i=n+1}^{N} \mathbb{E}^{\mathrm{h}} D_{\mathrm{KL}}\left(\mathbb{P}_i^{\mathrm{h}} \parallel \mathbb{P}_i(\mathcal{P})\right) \geq 0. \tag{98}$$

At the floor every term vanishes. Hence for each $i$, almost surely on reference histories,

$$\mathbb{P}_i\left(\mathcal{P}^\dagger\right) = \mathbb{P}_i^{\mathrm{h}}, \quad i = n+1, \ldots, N. \tag{99}$$

The prompt laws agree by assumption. If the prefix laws agree through $i - 1$, multiplying by the common conditional gives the same joint law through $i$. Induction therefore gives agreement for the entire sequence. This argument applies to every feasible parameter choice at $\varepsilon_H = H_{\min}$. They all induce the same joint law, so their common directed information is also the minimum.

Expanding both sides by Definition 2.4.2.2 now gives

$$
\begin{aligned}
I\big(\boldsymbol{U}_{1:n} \to \boldsymbol{U}_{n+1:N}; \mathcal{P}^\dagger\big) &= \sum_{i=n+1}^{N} I\big(\boldsymbol{U}_{1:n}; \boldsymbol{U}_i \mid \boldsymbol{U}_{n+1:i-1}; \mathcal{P}^\dagger\big) \\
&= \sum_{i=n+1}^{N} I\big(\boldsymbol{U}_{1:n}; \boldsymbol{U}_i^{\mathrm{h}} \mid \boldsymbol{U}_{n+1:i-1}^{\mathrm{h}}\big) = I\big(\boldsymbol{U}_{1:n} \to \boldsymbol{U}_{n+1:N}^{\mathrm{h}}\big).
\end{aligned}
\tag{100}
$$

Dividing by $N$ completes the proof. ■

A global minimum within the model class can still exceed $H_{\min}$. The equality in Theorem 4.2.2.1 requires that the model attain the floor. Temperature changes or truncation at deployment can also change the predicted law.

**Remark 4.2.2.1** (Information Geometry and Pre-training): Fix step $i$. Draw the prefix $X$ from the reference law and the next token $Y$ from $p_{\mathcal{P}}(\cdot \mid X) = \mathbb{P}_i(\mathcal{P})$. Assume positive, twice continuously differentiable token probabilities. We use the Hessian of KL in bits to fix the scale of the **Fisher information matrix** (FIM) [11]. With score $s = \nabla_{\mathcal{P}} \log_2 p_{\mathcal{P}}(Y \mid X)$,

$$
\mathcal{I}(\mathcal{P}) = \nabla^2_{\mathcal{P}'} \mathbb{E}_X D_{\mathrm{KL}}(\mathbb{P}_i(\mathcal{P}) \parallel \mathbb{P}_i(\mathcal{P}'))\big|_{\mathcal{P}'=\mathcal{P}} = \frac{\mathbb{E}_{X,Y}[ss^\top]}{\log_2 e}. \tag{101}
$$

To obtain the last equality, differentiate $\sum_y p_{\mathcal{P}}(y \mid X) = 1$ twice using $\mathrm{d}\log_2 p = (\log_2 e)\ \mathrm{d}p/p$. Replacing KL by cross-entropy leaves the Hessian unchanged because the first law is fixed. At the floor in Theorem 4.2.2.1, this law agrees with the human reference, so the population cross-entropy at step $i$ has Hessian $\mathcal{I}(\mathcal{P})$. Away from the floor, the two Hessians can differ.

The Fisher matrix determines the local quadratic change in KL. It is positive semidefinite since $v^\top \mathcal{I}(\mathcal{P}) v = \mathbb{E}\Big[\big(v^\top s\big)^2\Big]/(\log_2 e)$. A parameter direction that leaves the law unchanged to first order has zero Fisher length. In identifiable coordinates with a positive-definite Fisher matrix, the natural gradient of a loss $\mathcal{L}$ is $\mathcal{I}(\mathcal{P})^{-1} \nabla_{\mathcal{P}} \mathcal{L}$. Section 7.2 discusses damping in redundant coordinates and the Kronecker-factored approximate curvature (K-FAC) method [144].

Pre-training scores the next token at each reference history. Post-training can evaluate a complete answer, as in **reinforcement learning from human feedback (RLHF)** [139].

Fix the training prompt distribution, prompt length $n$ and horizon $N$. A learned score $w(\boldsymbol{U}_{1:n} \to \boldsymbol{U}_{n+1:N}) \in \mathbb{R}$ evaluates the continuation as a whole. For each candidate model, average this score over the same prompt law and that model’s conditional law for the answer.

**Definition 4.2.2.2** (Directed Rate-Reward Function (DRRF) for Post-training): Starting from pre-trained parameters $\mathcal{P}^\dagger$, vary $\mathcal{P}'$ over a specified class of alignment refinements. For a feasible mean reward floor $W$, define

$$
\begin{aligned}
R_{\text{post}}(W) = \inf_{\mathcal{P}'} \frac{1}{N} I(\boldsymbol{U}_{1:n} \to \boldsymbol{U}_{n+1:N}; \mathcal{P}') \\
\text{subject to} \quad \mathbb{E}_{\mathcal{P}'}[w(\boldsymbol{U}_{1:n} \to \boldsymbol{U}_{n+1:N})] \geq W.
\end{aligned}
\tag{102}
$$

Here $\mathbb{E}_{\mathcal{P}'}$ and the directed information use the joint law just specified. The rate is in bits per sequence position, as in Definition 4.2.2.1. The reward is per complete answer. If the infimum is attained, denote a minimizer by $\mathcal{P}^\ddagger$.

For $\lambda \geq 0$, omit the constant $\lambda W$ from the Lagrangian of Eqn. (102)° to obtain

$$
\mathcal{L}_{\text{post}(\mathcal{P}')} = \frac{1}{N} I(\boldsymbol{U}_{1:n} \to \boldsymbol{U}_{n+1:N}; \mathcal{P}') - \lambda \mathbb{E}_{\mathcal{P}'}[w(\boldsymbol{U}_{1:n} \to \boldsymbol{U}_{n+1:N})]. \tag{103}
$$

Raising $W$ can only raise the infimum or leave it unchanged. The information penalty compares the conditional answer law with its own marginal. Direct preference optimization [145] fits pairwise preferences relative to a reference policy. For a stopped answer with an explicit length penalty, Remark 5.6.1 gives a separate objective per query.

### 4.2.3. The Theoretical Principles of LLM Inference

A model is asked “What is the capital of France?” After “The capital is”, how much does the prompt help it predict “Paris”? We can measure the gain on one draw, its conditional mean, or the total over an answer.

Fix the model $\mathcal{P}^\ddagger$ (or $\mathcal{P}^\dagger$) and decoding rule of Eqn. (90)°. A policy $\pi(\cdot \mid \tau)$ selects the full prompt $U = \boldsymbol{U}_{1:n}$ for a task $\tau$ drawn from a fixed population. Write $\mathbb{P}_\pi$ and $\mathbb{E}_\pi$ for the resulting law and expectation. We compare policies in Definition 4.2.3.3.

**Definition 4.2.3.1** (Semantic Information Flow for Inference): Starting at $\imath_n = 0$, the **semantic information flow** from the prompt to the answer prefix is the cumulative directed information density of Definition 2.4.3.2,

$$
\imath_i := \imath(\boldsymbol{U}_{1:n} \to \boldsymbol{U}_{n+1:i}; \mathcal{P}^\ddagger) = \sum_{j=n+1}^{i} \imath(U; \boldsymbol{U}_j \mid \boldsymbol{U}_{n+1:j-1}). \tag{104}
$$

The summand is the gain at step $j$. We measure it in bits, using base-two logarithms.

Let $\mathcal{F}_i = \sigma(\boldsymbol{U}_{1:i})$ be the history through position $i$, so $\mathcal{F}_n$ already contains the prompt. With a finite budget of $N_{\text{gen}}$ new tokens, generation ends at

$$
\tilde{N} = \min\{\inf\{i \geq n+1 : \boldsymbol{U}_i = e_1^*(\triangleleft)\}, n + N_{\text{gen}}\}. \tag{105}
$$

Here $e_1^*(\lhd)$ is the embedding of the end-of-sequence token (EOS) in Subsection 3.2.4. The final draw counts, including EOS when it occurs. Since the event $\{\tilde{N} \geq i\}$ is known at $i - 1$, $\tilde{N}$ is a bounded stopping time. For fixed-position comparisons, pad completed answers deterministically up to the budget. Padding contributes zero gain and costs no generated tokens.

Here the prefix alone tells us whether generation continues. Suppose instead that a fair bit in the prompt selects one or two copies of a fixed symbol. Given continuation, each draw is certain, yet length reveals one bit. The likelihood must then include the stop decision.

**Definition 4.2.3.2** (Semantic Information Density of a Token): For $n < i \leq \tilde{N}$, the **semantic information density** of token $\boldsymbol{U}_i$ is the increment

$$\Delta \imath_i := \imath_i - \imath_{i-1} = \log_2 \frac{\mathbb{P}(\boldsymbol{U}_i \mid \boldsymbol{U}_{1:i-1}; \mathcal{P}^\ddagger)}{\mathbb{P}_\pi(\boldsymbol{U}_i \mid \boldsymbol{U}_{n+1:i-1})}. \tag{106}$$

For an observed token $\boldsymbol{u}_i$ and prefix $\boldsymbol{u}_{n+1:i-1}$, the reference law averages over the prompts that could have produced that prefix,

$$\begin{aligned} &\mathbb{P}_\pi(\boldsymbol{u}_i \mid \boldsymbol{u}_{n+1:i-1}) \\ &\quad = \sum_{\boldsymbol{u}_{1:n}} \mathbb{P}_\pi(\boldsymbol{u}_{1:n} \mid \boldsymbol{u}_{n+1:i-1}) \, \mathbb{P}(\boldsymbol{u}_i \mid \boldsymbol{u}_{1:i-1}; \mathcal{P}^\ddagger). \end{aligned} \tag{107}$$

Set $\Delta \imath_i = 0$ after stopping.

**Which baseline?** Both predictions use the same prefix. The numerator also sees the actual prompt. The denominator weights each possible prompt by its posterior probability given the prefix. Running the model on an empty prompt generally gives a different prediction. For a known finite prompt law, scoring the prefix under each prompt gives the exact weights by Bayes’ rule.

**Gain on one path.** The log ratio is the reduction in next-token log loss due to observing the prompt. Suppressing the fixed model in the conditioning, we have

$$-\log_2 \mathbb{P}_\pi(\boldsymbol{U}_i \mid \boldsymbol{U}_{n+1:i-1}) = -\log_2 \mathbb{P}(\boldsymbol{U}_i \mid \boldsymbol{U}_{1:i-1}) + \Delta \imath_i. \tag{108}$$

A token can be less probable given the actual prompt than under the mixture. Its realized gain is then negative. For a fixed prompt and prefix, the conditional mean over the next draw is

$$\begin{aligned} D_i^\pi &:= \mathbb{E}_\pi[\Delta \imath_i \mid \mathcal{F}_{i-1}] \\ &= D_{\mathrm{KL}}(\mathbb{P}(\cdot \mid \boldsymbol{U}_{1:i-1}) \parallel \mathbb{P}_\pi(\cdot \mid \boldsymbol{U}_{n+1:i-1})) \geq 0. \end{aligned} \tag{109}$$

Averaging the log ratio under the numerator law gives KL. Gibbs’ inequality gives its sign. On any reachable history the mixture assigns positive mass to every possible draw. A finite vocabulary and budget ensure integrability. After stopping, $D_i^\pi = 0$.

**Paris or Rome?** Suppose the France and Italy prompts are equally likely after “The capital is”. Each city occupies one token. Given France, the decoder assigns probabilities $(0.9, 0.1)$ to Paris and Rome. Given Italy, it reverses them. The prefix alone therefore gives each city probability $0.5$. For the France prompt the possible draws are

| Draw | With prompt | Prefix only | Observed gain |
| --- | --- | --- | --- |
| Paris | 0.9 | 0.5 | $\log_2(0.9/0.5) \approx +0.848$ bits |
| Rome | 0.1 | 0.5 | $\log_2(0.1/0.5) \approx -2.322$ bits |

Only one row contributes to an answer. Weighting both rows before the draw gives $D_i^\pi \approx 0.9 \cdot 0.848 - 0.1 \cdot 2.322 \approx 0.531$ bits. The difference between the realized gain and this mean is the unpredictable part of the draw.

**Theorem 4.2.3.1** (Doob Decomposition of Semantic Information Flow): Under the fixed policy $\pi$, the stopped process $(\imath_i)$ is a submartingale with respect to $(\mathcal{F}_i)$. Starting with $A_n = M_n = 0$, its unique Doob decomposition is

$$\imath_i = A_i + M_i, \quad A_i = \sum_{j=n+1}^{i} D_j^\pi, \quad M_i = \sum_{j=n+1}^{i} \left(\Delta \imath_j - D_j^\pi\right). \tag{110}$$

The compensator $A_i$ is predictable and nondecreasing. The residual $M_i$ is a martingale. In particular, on each complete answer,

$$\imath_{\tilde{N}} = \underbrace{\sum_{j=n+1}^{\tilde{N}} D_j^\pi}_{\text{accumulated conditional KL}} + \underbrace{M_{\tilde{N}}}_{\text{deviation on this answer}}. \tag{111}$$

*Proof*: The history before draw $i$ determines $D_i^\pi$, including whether the step is active. Thus $A_i$ is $\mathcal{F}_{i-1}$-measurable. Since $D_i^\pi \geq 0$, we have $\mathbb{E}_\pi[\imath_i \mid \mathcal{F}_{i-1}] = \imath_{i-1} + D_i^\pi \geq \imath_{i-1}$. The residual increment $\xi_i := \Delta \imath_i - D_i^\pi$ has conditional mean zero, so $M_i$ is a martingale. In any such decomposition, taking conditional expectations of the increments forces the predictable increment to equal $D_i^\pi$. The zero initial values then give uniqueness. ■

In the city example, Paris adds about $+0.317$ bits to $M_i$, and Rome adds about $-2.853$ bits. Their conditional mean is zero. Across a full answer, both the prefix and the number of terms can vary, so $A_{\tilde{N}}$ itself is random.

**How large can the deviation be?** Write the predictable quadratic variation of $M$ as

$$V_i = \sum_{j=n+1}^{i} \mathbb{E}_\pi\left[\xi_j^2 \mid \mathcal{F}_{j-1}\right]. \tag{112}$$

This is the accumulated conditional variance in squared bits. Each term depends only on information available before the corresponding draw.

**Corollary 4.2.3.1** (Two-Sided Freedman Bound at Stopping): Assume $|\xi_j| \leq c$ almost surely at every active step, for some $c > 0$. For any $\alpha, \beta > 0$,

$$\mathbb{P}_\pi(|M_{\tilde{N}}| \geq \alpha, V_{\tilde{N}} \leq \beta) \leq 2 \exp\left(-\frac{\alpha^2}{2(\beta + c\alpha)}\right). \tag{113}$$

The event requires both a deviation of at least $\alpha$ bits from the accumulated KL on this answer and a variance sum at most $\beta$.

*Proof*: Extend the differences by zero after stopping. The indicator $\mathbf{1}_{\{\tilde{N} \geq j\}}$ is known at time $j - 1$, so the stopped differences retain conditional mean zero and the same absolute bound. At the deterministic horizon $n + N_{\text{gen}}$, their sum and predictable quadratic variation are $M_{\tilde{N}}$ and $V_{\tilde{N}}$. Apply the upper-tail inequality of Freedman [146] to this martingale and its negative. Adding the two bounds gives the factor two. ■

This is a joint probability. To bound $\mathbb{P}_\pi(|M_{\tilde{N}}| \geq \alpha)$ alone, add $\mathbb{P}_\pi(V_{\tilde{N}} > \beta)$ to the right-hand side. The result controls the difference $\imath_{\tilde{N}} - A_{\tilde{N}}$. Concentration around the population mean would also require control of the fluctuations of $A_{\tilde{N}}$.

**Lemma 4.2.3.1** (Uniform Bound on the Step-wise Information Density): Suppose the decoder samples from the untruncated Boltzmann law of Definition 9.3.1 at temperature $T > 0$. Assume $|E_{\text{Trf}}(\omega_m; \mathcal{P}^\ddagger)| \leq B$ for every token and context as in Theorem 9.3.2.1. For every prompting policy, at every active step,

$$|\Delta \imath_i| \leq \frac{4B \log_2 e}{T}, \quad 0 \leq D_i^\pi \leq \frac{4B \log_2 e}{T}, \quad |\xi_i| \leq \frac{8B \log_2 e}{T}. \tag{114}$$

*Proof*: Each Boltzmann weight lies between $e^{-B/T}$ and $e^{B/T}$. Summing over the vocabulary bounds the partition function. After normalization,

$$\frac{e^{-2B/T}}{|\Omega|} \leq \mathbb{P}(\boldsymbol{u}_i \mid \boldsymbol{u}_{1:i-1}) \leq \frac{e^{2B/T}}{|\Omega|}. \tag{115}$$

The posterior mixture in Definition 4.2.3.2 satisfies the same bounds. Hence the likelihood ratio lies between $e^{-4B/T}$ and $e^{4B/T}$. Taking base-two logarithms gives the first bound in bits. Conditional expectation gives the second, and $\xi_i = \Delta \imath_i - D_i^\pi$ gives the third. ■

The vocabulary size cancels from the ratio. This supplies $c = (8B \log_2 e)/T$ for Corollary 4.2.3.1, uniformly in the policy. Truncating the softmax by top-$k$ or top-$p$ sampling can remove tokens from the support. These decoders and greedy decoding require a separate argument for a uniform bound. The Doob decomposition itself only requires integrability.

**Corollary 4.2.3.2** (Wald–Doob Identity for Inference): For a fixed policy $\pi$ and the bounded stopping time $\tilde{N}$,

$$\mathbb{E}_\pi[\imath_{\tilde{N}}] = \mathbb{E}_\pi[A_{\tilde{N}}] = \mathbb{E}_\pi\left[\sum_{j=n+1}^{\tilde{N}} D_j^\pi\right]. \tag{116}$$

If, in addition, a positive constant $D_{\min}^{\text{step}}$ satisfies

$$D_j^\pi \geq D_{\min}^{\text{step}} > 0 \quad \text{almost surely on} \quad \{\tilde{N} \geq j\} \tag{117}$$

for every possible draw $j$, then

$$\mathbb{E}_\pi[\imath_{\tilde{N}}] \geq D_{\min}^{\text{step}} \cdot \mathbb{E}_\pi[\tilde{N} - n]. \tag{118}$$

*Proof*: Optional stopping for the bounded time $\tilde{N}$ gives $\mathbb{E}_\pi[M_{\tilde{N}}] = \mathbb{E}_\pi[M_n] = 0$ [147]. Taking expectations in Theorem 4.2.3.1 gives the identity. Equivalently, the event that a step is reached belongs to $\mathcal{F}_{j-1}$, so

$$\mathbb{E}_\pi\left[\mathbf{1}_{\{\tilde{N} \geq j\}} \Delta \imath_j\right] = \mathbb{E}_\pi\left[\mathbf{1}_{\{\tilde{N} \geq j\}} D_j^\pi\right].$$

Sum over the finite budget. This argument allows the stopping time to depend on the sampled tokens. Under the additional hypothesis, all $\tilde{N} - n$ active terms in $A_{\tilde{N}}$ are at least $D_{\min}^{\text{step}}$, proving the inequality. ■

**From gain to length.** A final EOS certain given the answer prefix contributes zero gain but counts as one token. This rules out a positive floor at every step, yet the average rate $\mathbb{E}_\pi[\imath_{\tilde{N}}]/\mathbb{E}_\pi[\tilde{N} - n]$ across queries can still be positive. Theorem 5.4.1 uses a positive lower bound $D_{\min}$ on this ratio for one feasible policy to bound token complexity from above. For the lower bound on token complexity it uses a common ceiling $D_{\max}$ on $D_j^\pi$ across feasible policies. Neither argument needs a concentration assumption.

**Without a finite budget.** Under Lemma 4.2.3.1 the probability of EOS at each active step is at least $e^{-2B/T}/|\Omega|$. With $N_{\text{gen}} = \infty$ the number of draws is therefore dominated by a geometric random variable and has finite expectation. The martingale increments are bounded, so optional stopping still gives Corollary 4.2.3.2 ([147], Thm. 10.10(c)).

**What the gain measures.** In Chapter 3 a token’s embedding records relations to other tokens. Here its gain depends on the model, the prompt distribution and the observed prefix. A predictable word such as “is” may have little gain, while “capital” might gain by echoing the question. Even a wrong answer can become more likely given the prompt. The distinction between information and truth underlies the Bar-Hillel–Carnap paradox [24] and Floridi’s requirement of truth for strongly semantic information [148]. A reward specifies which answers serve the task. Verification at Level C addresses what the answer establishes.

**Remark 4.2.3.1** (Entropy Forms of Semantic Information): **One token.** At a fixed position $i$, with deterministic padding after stopping,

$$
\begin{aligned}
\mathbb{E}_\pi[\Delta \imath_i] &= I_\pi(U; \boldsymbol{U}_i \mid \boldsymbol{U}_{n+1:i-1}) \\
&= H_\pi(\boldsymbol{U}_i \mid \boldsymbol{U}_{n+1:i-1}) - H_\pi(\boldsymbol{U}_i \mid \boldsymbol{U}_{1:i-1}).
\end{aligned}
\tag{119}
$$

This averages $D_i^\pi$ over prompts and prefixes. In the city example the prefix leaves one bit of uncertainty. Either prompt reduces it to $0.469$ bits, for a mean gain of $0.531$ bits. The two conditional gains coincide here by symmetry. In general they can differ.

**A complete answer.** Let $Y = Y_{n+1:\tilde{N}}$ be the emitted answer, including its length. Since $Y_i = \varphi(\boldsymbol{U}_i)$ is a bijective relabeling, $I_\pi(U; Y) = I_\pi(U; \boldsymbol{U}_{n+1:\tilde{N}})$. The entropy identity

$$
H_\pi(U) = I_\pi(U; Y) + H_\pi(U \mid Y) \tag{120}
$$

separates what the answer reveals about the prompt from the uncertainty that remains. The prompt may also encode choices of wording that vary within a single task.

**Meaning classes.** Fix a family of checks $\mathcal{V}$. Two answers are equivalent if every check gives them the same score for every prompt. The full score profile $g_{\mathcal{V}}(y) = (w(\boldsymbol{u} \to y))_{w \in \mathcal{V}, \boldsymbol{u}}$ depends on $y$ alone because each answer is scored against the same list of prompts. For $g = g_{\mathcal{V}}$, data processing gives

$$
I_{\mathcal{V}} := I_\pi(U; g(Y)) = H_\pi(g(Y)) - H_\pi(g(Y) \mid U) \leq I_\pi(U; Y). \tag{121}
$$

A prompt-dependent label could reveal the prompt even for a constant answer. Dropping checks cannot increase $I_{\mathcal{V}}$. If the checks distinguish all answers, $I_{\mathcal{V}} = I_\pi(U; Y)$.

**Example.** Check the named city against both France and Italy, in that order. “Paris” and “It is Paris” both score $(1, 0)$, while “Rome” scores $(0, 1)$. A word-count check separates the first two.

Take France and Italy to be equally likely. Keep the city probabilities above and let an independent fair bit in the prompt request a short or long reply. The model always follows it, giving just the city or adding “It is”. Either way the city is correct with probability $0.9$. The answer reveals the style bit exactly, so $I_\pi(U; Y) \approx 1.531$ bits. The city checks retain $0.531$ bits. Including the word count restores the full $1.531$ bits.

The conditional term averages $H_\pi(g(Y) \mid U = \boldsymbol{u})$ over prompts. Semantic entropy methods for detecting hallucinations group answers separately for each question [149], [150]. Here the partition is shared. Model judgments of mutual entailment may fail transitivity. A formal check can ask whether Lean accepts a proof of a given theorem.

For a similarity kernel $Z$ and answer law $p$, the entropy $H^Z(p) = -\sum_j p_j \log_2 (Zp)_j$ [151] gives Shannon entropy for $Z = I$ and class entropy when $Z$ indicates membership in the same class. Both choices illustrate the relational view of Section 2.5.

**From flow to capacity.** For a fixed prompting policy, Corollary 4.2.3.2 and Proposition 4.2.3.1 below connect three ways of computing the same quantity under the EOS or budget rule.

$$\mathbb{E}_\pi\left[\sum_{j=n+1}^{\tilde{N}} D_j^\pi\right] = \mathbb{E}_\pi[\imath_{\tilde{N}}] = I_\pi(U;Y).$$

Changing the policy can change both the prompt distribution and the reference prediction at every step. We now vary the policy while keeping the model and task population fixed.

How much information can the prompt convey to the answer while meeting a prescribed reward level on a fixed population of tasks?

Write $U = \boldsymbol{U}_{1:n}$ for the prompt and $Y$ for the complete answer as in Remark 4.2.3.1. Fix the law of the random task $X_{\text{task}}$, the prompt length $n$, the model $\mathcal{P}^\ddagger$ and the decoding rule. Given a task $\tau$, a prompting policy $\pi(\cdot \mid \tau)$ selects the prompt before generation. The model observes the task only through the prompt. For a prompt $\boldsymbol{u}$ and answer $y$, the joint law is

$$\mathbb{P}_\pi(\mathrm{d}\tau, \boldsymbol{u}, y) = \mathbb{P}_{X_{\text{task}}}(\mathrm{d}\tau)\, \pi(\boldsymbol{u} \mid \tau)\, \mathbb{P}\big(y \mid \boldsymbol{u}; \mathcal{P}^\ddagger\big).$$

Generation ends at the first end-of-sequence token or after $N_{\text{gen}}$ new tokens, whichever comes first. The bounded reward $w_{\text{task}}(\tau, y)$ scores the answer against the task. A change of policy can alter the prompts while leaving the task distribution fixed.

**Definition 4.2.3.3** (Semantic Information Capacity at Reward Level $W$): Within a fixed policy class, let $\Pi_W = \{\pi : \mathbb{E}_\pi[w_{\text{task}}(X_{\text{task}}, Y)] \geq W\}$ be the feasible set. Assume $\Pi_W \neq \varnothing$. The **semantic information capacity** at reward level $W$ is

$$C_{\text{sem}}(W) = \sup_{\pi \in \Pi_W} \mathbb{E}_\pi[\imath_{\tilde{N}}] \quad \text{bits per query,} \tag{122}$$

where $\imath_{\tilde{N}}$ is the accumulated semantic information flow of Definition 4.2.3.1. The answer marginal in the information density and the expectation are both taken under the joint law induced by the same policy $\pi$.

Raising $W$ can only shrink $\Pi_W$, so $C_{\text{sem}}(W)$ is non-increasing on its feasible range.

**Proposition 4.2.3.1** (Single-Turn Reduction): For every prompting policy $\pi$ under the stopping rule above,

$$\imath_{\tilde{N}} = \log_2 \frac{\mathbb{P}\big(Y \mid U; \mathcal{P}^\ddagger\big)}{\mathbb{P}_\pi(Y)}, \quad \mathbb{E}_\pi[\imath_{\tilde{N}}] = I_\pi(U;Y). \tag{123}$$

Consequently,

$$C_{\text{sem}}(W) = \sup_{\pi \in \Pi_W} \mathbb{E}_\pi[\imath_{\tilde{N}}] = \sup_{\pi \in \Pi_W} I_\pi\big(\boldsymbol{U}_{1:n}; \boldsymbol{U}_{n+1:\tilde{N}}\big).$$

*Proof*: The answer string determines the stopping event, even at the budget limit. Multiplying the ratios in Definition 4.2.3.2 gives the conditional probability of the complete answer divided by its marginal under $\pi$, by the chain rule. Take logarithms, then expectations. The bijective relabeling in Remark 4.2.3.1 preserves mutual information, so taking suprema over $\Pi_W$ gives the result. ■

The prompt precedes every answer token, so the feedback term in the conservation law of Massey and Massey [81] vanishes. Autoregression changes later predictions while the prompt stays fixed. With adaptive follow-up prompts the feedback term can be positive.

**What the capacity counts.** By the chain rule and the Markov chain $X_{\text{task}} \to U \to Y$,

$$I_\pi(U; Y) = I_\pi(X_{\text{task}}; Y) + I_\pi(U; Y \mid X_{\text{task}}).$$

The second term captures information about the prompt that the task alone leaves unspecified. It can be positive even at full reward. For a fixed meaning map $g$ of Remark 4.2.3.1, $I_\pi(U; g(Y)) \leq I_\pi(U; Y)$, also after taking suprema over $\Pi_W$.

**Example.** Let $X_{\text{task}}$ be a fair bit. The channel copies a two-bit prompt. The score is one if the first answer bit equals the task bit and zero otherwise. Use the task bit followed by an independent fair bit. At full reward, $I_\pi(U; Y) = 2$ bits and $I_\pi(X_{\text{task}}; Y) = 1$ bit. Since $H(U) \leq 2$, we have $C_{\text{sem}}(1) = 2$ bits per query. Flipping the first prompt bit preserves the prompt distribution but reduces the reward to zero. Thus the prompt law alone cannot determine feasibility.

**Concavity.** If the policy class is closed under randomization, $C_{\text{sem}}(W)$ is concave. Mixing policies mixes their rewards and prompt laws in the same proportions. Apply concavity of mutual information in the input law of the fixed channel to two policies arbitrarily close to their respective suprema.

**Theorem 4.2.3.2** (Coding Theorem for Fixed Prompt Costs): Suppose every prompt distribution is available. For each prompt $\boldsymbol{u}$, assume the cost

$$b_{\text{in}}(\boldsymbol{u}) = -\mathbb{E}_\pi[w_{\text{task}}(X_{\text{task}}, Y) \mid U = \boldsymbol{u}]$$

is the same for every policy assigning that prompt positive probability. Use the model and decoder independently in $k$ fresh contexts. Messages are equiprobable. The encoder assigns each message a sequence of $k$ prompts satisfying

$$\frac{1}{k} \sum_{j=1}^{k} b_{\text{in}}\left(\boldsymbol{u}^{(j)}\right) \leq -W.$$

A receiver decodes the message from all $k$ answers. For each feasible $W$, any rate $0 \leq R < C_{\text{sem}}(W)$ bits per query is achievable with vanishing average error as $k \to \infty$. No rate $R > C_{\text{sem}}(W)$ permits vanishing average error.

*Proof*: A finite vocabulary, fixed prompt length and bounded answer length give finite input and output alphabets. Independent sampling in fresh contexts gives a discrete memoryless channel. The fixed-cost assumption makes the reward constraint equivalent to $\mathbb{E}[b_{\mathrm{in}}(U)] \leq -W$. By Proposition 4.2.3.1, $C_{\mathrm{sem}}(W)$ is the capacity–cost function of that channel. The coding theorem with a per-codeword cost constraint [63], [152] gives both directions. ■

For the prompt–answer score of Definition 4.2.2.2, the frozen channel fixes $b_{\mathrm{in}}(\boldsymbol{u}) = -\mathbb{E}[w(U \to Y) \mid U = \boldsymbol{u}]$. With a task score, changing $\pi$ can change the law of $X_{\mathrm{task}}$ given $U = \boldsymbol{u}$ and hence the cost. Capacity still bounds the mean gain of each feasible policy. A coding interpretation then requires a separate argument.

**Connection to token complexity.** Over this same $\Pi_W$, Definition 5.4.1 takes the infimum of mean information gain and Definition 5.3.1 takes the infimum of expected generated length. Their optimizers may differ. A common per-token ceiling $D_{\mathrm{max}} > 0$ gives $\mathbb{E}_\pi[\tilde{N} - n] \geq \mathbb{E}_\pi[\imath_{\tilde{N}}]/D_{\mathrm{max}}$ for each policy. Larger mean gain raises this bound, though the actual lengths can occur in either order. A single-round harness implements one such policy. Allowing later prompts to depend on earlier verdicts changes the policy class (Section 5.5).

**Remark 4.2.3.2** (Estimating the Semantic Capacity): Restrict prompts to a candidate set $\{\boldsymbol{u}^{(1)}, \ldots, \boldsymbol{u}^{(J)}\}$ that admits a feasible policy. With $p_j = \mathbb{P}_\pi(U = \boldsymbol{u}^{(j)})$, the answer marginal is $\mathbb{P}_\pi(y) = \sum_j p_j \mathbb{P}(y \mid \boldsymbol{u}^{(j)})$. Given access to the decoder’s token probabilities, score each sampled answer under each candidate and average the log ratios in Proposition 4.2.3.1.

For task-dependent rewards, optimize the conditional weights $\pi(\boldsymbol{u}^{(j)} \mid \tau)$ and evaluate reward under the joint task–answer law. Under Theorem 4.2.3.2, cost-constrained Blahut–Arimoto [77], [78] applies to the marginal weights. The exact restricted optimum lower-bounds capacity and cannot decrease as candidates are added. Finite-sample estimates may err in either direction. Evaluate the selected policy and its reward on fresh samples.

**Remark 4.2.3.3** (Beyond Many Independent Single-Turn Queries): For one query, finite-blocklength and hypothesis-testing bounds describe the trade-off between rate and error [89]. For agents with adaptive prompts, possible tools include directed-information spectra [153] and extensions of Blahut–Arimoto [154]. For growing answer lengths, one can ask when the lower and upper information spectrum rates coincide. The choice between normalizing by $\tilde{N}$ and by $\mathbb{E}[\tilde{N}]$, the role of the reward constraint and the conditions for a strong converse remain open. The concentration bound in Corollary 4.2.3.1 controls fluctuations about accumulated conditional KL. A limiting rate also requires control of that accumulated quantity.

**Remark 4.2.3.4** (Context Window and KV-Cache): The window $N_{\text{ctx}}$ limits the context used by the decoder. Suppose it uses only the last $N_{\text{ctx}}$ tokens and carries no other state. Once the window contains only answer tokens, every prompt gives the same prediction for that prefix. Hence $D_i^\pi = 0$, even though earlier tokens may have revealed the prompt.

An exact KV-cache reuses keys and values without changing the sampling law. The suffix argument need not hold if cached states retain earlier information.

### 4.2.4. Estimation of Directed Information

How much does the prompt reduce next-token log loss? Fix the task law, policy $\pi$, model and decoder. Write $Y_{<i} = Y_{n+1:i-1}$ for the answer prefix, with padding as in Remark 4.2.3.1. The numerator in Definition 4.2.3.2 uses the actual sampling probabilities after temperature adjustment and any truncation.

**Computing the baseline.** For a finite prompt set, score the observed prefix $y_{<i}$ under each prompt $\boldsymbol{u}$ by multiplying its successive sampling probabilities. For a prefix of positive probability, Bayes’ rule gives the weights

$$\mathbb{P}_\pi(\boldsymbol{u} \mid y_{<i}) = \frac{\mathbb{P}_\pi(\boldsymbol{u})\mathbb{P}(y_{<i} \mid \boldsymbol{u})}{\sum_{\boldsymbol{u}'} \mathbb{P}_\pi(\boldsymbol{u}')\mathbb{P}(y_{<i} \mid \boldsymbol{u}')}.$$

Start with the prompt prior. After each draw, reweight by its likelihood and normalize. Averaging the next-token laws with these weights gives $\mathbb{P}_\pi(\cdot \mid y_{<i})$.

**Fitting the baseline.** When scoring every prompt is too costly, train a predictor $\mathbb{Q}$ on answer prefixes and next tokens from the same process. Freeze it and evaluate on independent queries. Each predictor sees the same prefix. Only the numerator sees the prompt.

**Proposition 4.2.4.1** (Bias from a Fitted Prefix Predictor): Suppose $\mathbb{Q}(\cdot \mid Y_{<i})$ assigns positive probability to every token possible under $\mathbb{P}_\pi(\cdot \mid Y_{<i})$, almost surely. With the exact numerator, the mean score on fresh data is

$$\begin{aligned}
&\mathbb{E}_\pi\left[\log_2 \frac{\mathbb{P}(Y_i \mid U, Y_{<i})}{\mathbb{Q}(Y_i \mid Y_{<i})}\right] \\
&\quad = I_\pi(U; Y_i \mid Y_{<i}) + \mathbb{E}_\pi D_{\text{KL}}(\mathbb{P}_\pi(\cdot \mid Y_{<i}) \parallel \mathbb{Q}(\cdot \mid Y_{<i})).
\end{aligned}$$

The bias is positive unless the baseline is correct almost surely.

*Proof*: Insert $\mathbb{P}_\pi(Y_i \mid Y_{<i})$ into the ratio. The first log ratio has expectation $I_\pi(U; Y_i \mid Y_{<i})$ by Remark 4.2.3.1. Conditioning the second on $Y_{<i}$ gives the displayed KL divergence. Gibbs’ inequality gives the sign and the equality condition. ■

**Paris or Rome?** After “The capital is”, the France and Italy prompts are equally likely. Suppose the decoder always names the correct city. Each row gives the log ratio in bits for each city and the mean under the true city frequencies.

| Baseline (Paris, Rome) | Paris | Rome | Mean |
| --- | --- | --- | --- |
| Exact $(0.5, 0.5)$ | 1 | 1 | 1 |
| Fitted $(0.8, 0.2)$ | 0.322 | 2.322 | 1.322 |

The prompt supplies one bit. The extra $0.322$ bits equal $D_{\mathrm{KL}}((0.5, 0.5) \parallel (0.8, 0.2))$. Now let the decoder name the correct city with probability $0.9$ for either prompt, as in the example before Theorem 4.2.3.1. The city marginal stays uniform. The fitted baseline still adds $0.322$ bits, so the mean score is $0.531 + 0.322 = 0.853$ bits.

**If both predictors are fitted.** Replacing the numerator by a fixed predictor $\mathbb{Q}_{\mathrm{full}}$ with the same support guarantee subtracts

$$\mathbb{E}_\pi D_{\mathrm{KL}}(\mathbb{P}(\cdot \mid U, Y_{<i}) \parallel \mathbb{Q}_{\mathrm{full}}(\cdot \mid U, Y_{<i}))$$

from the right-hand side of Proposition 4.2.4.1. This follows by conditioning the additional log ratio on $(U, Y_{<i})$. The net bias can have either sign. Separately, sampling variability can put a finite average on either side of the true gain even with an exact numerator.

**From one token to one query.** Let $\mathbb{Q}(Y)$ be the product of the fitted prefix probabilities along the answer, using the same EOS and budget rule. Assign probability one to padding. With the exact numerator, the chain rule and Proposition 4.2.3.1 give

$$\mathbb{E}_\pi \left[ \log_2 \frac{\mathbb{P}(Y \mid U)}{\mathbb{Q}(Y)} \right] = I_\pi(U; Y) + D_{\mathrm{KL}}(\mathbb{P}_\pi(Y) \parallel \mathbb{Q}(Y)).$$

Sum the token scores through the last draw. Divide the total by the number of held-out queries for bits per query, or by the total generated length for bits per token. Resample whole independent queries to assess sampling uncertainty.

**Can this score certify a capacity lower bound?** For a feasible policy, $I_\pi(U; Y) \leq C_{\mathrm{sem}}(W)$. The fitted score can exceed capacity. In the first example, if only the two prompts are allowed, $H_\pi(U) \leq 1$ bit for every policy. Yet the fitted score for the city alone averages $1.322$ bits. After policy selection, evaluate gain and reward on fresh queries and report how the baseline was obtained (Remark 4.2.3.2).

**Estimating a rate from time series.** For known channels with delayed deterministic feedback, Naiss and Permuter extend Blahut–Arimoto to optimize directed information over causal input laws [154]. For sampled discrete processes, Kontoyiannis and Skoularidou study a plug-in estimator of the directed-information rate [155]. Under their finite-memory and regularity assumptions, $\sqrt{n}$ times the error is asymptotically Gaussian in the nondegenerate case. Under the null of zero rate, the error is of order $1/n$ and the corresponding likelihood-ratio statistic has a $\chi^2$ limit.

**Which history does the estimator use?** In transfer entropy [156], both predictors see past outputs. One also sees past inputs. Here we use equal lags.

**Definition 4.2.4.1** (Transfer Entropy): For two discrete-time processes $X_{1:n}$ and $Y_{1:n}$ and a lag $1 \leq L < i \leq n$, the **transfer entropy** from $X$ to $Y$ at step $i$ is

$$\mathrm{TE}_i(X \to Y) = I(X_{i-L:i-1}; Y_i \mid Y_{i-L:i-1}). \tag{124}$$

The summand $I(X_{1:i}; Y_i \mid Y_{1:i-1})$ in Definition 2.4.2.2 also uses $X_i$. At $L = i - 1$, subtracting transfer entropy from this summand leaves $I(X_i; Y_i \mid X_{1:i-1}, Y_{1:i-1})$ by the chain rule. At shorter lags either quantity can be larger.

- **Current input.** Let the $X_i$ be independent fair bits and $Y_i = X_i$. The directed-information summand is one bit. Every strictly past source window gives zero transfer entropy.
- **Forgotten output.** Let $Y_1 = X_2 = Y_3$ be the same fair bit and all other variables be constant. At $i = 3$ and $L = 1$, $X_2$ reveals a bit missing from $Y_2$. At $L = 2$, $Y_1$ already reveals it. Transfer entropy falls from one bit to zero. The directed-information summand is zero because it conditions on $Y_1$.

The window $N_{\mathrm{ctx}}$ in Remark 4.2.3.4 limits the decoder’s context. The lag $L$ selects histories of two time series. Even when $L = N_{\mathrm{ctx}}$, these histories can differ from the full prompt and answer prefix used in Proposition 4.2.4.1.

**Neural estimators.** MINE estimates mutual information using the Donsker–Varadhan variational representation of KL divergence [157], [158]. DINE uses recurrent networks for the directed-information rate of jointly stationary ergodic processes [159]. TREET uses masked Transformers for transfer entropy [160].

## 4.3. Granger Prediction and Pearl’s Ladder of Causation

After “The capital is”, the prompt helps predict the city. Once the city has been named, EOS may be certain. At which positions does the prompt improve the prediction?

Clive Granger, a 2003 Nobel laureate in economics, posed the corresponding question for time series [161]. Given the history already available to a forecaster, does observing the past of another series change the forecast?

**Definition 4.3.1** (Granger Causality): Fix a joint law and a prediction time $i > n$. Let $\mathcal{H}_{i-1}^{-}$ be the $\sigma$-algebra of the restricted forecaster’s information. Add the source history $X_{1:n}$ to obtain $\mathcal{H}_{i-1} = \mathcal{H}_{i-1}^{-} \vee \sigma(X_{1:n})$. Relative to this pair of histories, $X_{1:n}$ **Granger-causes** $Y_i$ if some measurable set $\mathcal{A}$ satisfies

$$\mathbb{P}(Y_i \in \mathcal{A} \mid \mathcal{H}_{i-1}) \neq \mathbb{P}(Y_i \in \mathcal{A} \mid \mathcal{H}_{i-1}^{-}) \tag{125}$$

on a set of histories of positive probability.

**Two forecasts of the same token.** For the prompt $U = \boldsymbol{U}_{1:n}$ and prefix $Y_{<i} = Y_{n+1:i-1}$, the bijection between labels and embeddings gives

$$\mathcal{H}_{i-1} = \sigma(U, Y_{<i}) = \mathcal{F}_{i-1}, \quad \mathcal{H}^{-}_{i-1} = \sigma(Y_{<i}).$$

The restricted forecast averages the full forecast over prompts with weights $\mathbb{P}(U \mid Y_{<i})$ as in Definition 4.2.3.2. Running the model with an empty prompt can give a different prediction. Both forecasters know from the prefix when to pad after stopping.

**Proposition 4.3.1** (Granger Dependence under Log Loss): For a finite token alphabet, the reduction in optimal expected log loss from seeing the prompt is

$$\begin{aligned} H(Y_i \mid Y_{<i}) - H(Y_i \mid U, Y_{<i}) &= I(U; Y_i \mid Y_{<i}) \\ = \mathbb{E} D_{\mathrm{KL}}(\mathbb{P}(\cdot \mid U, Y_{<i}) &\parallel \mathbb{P}(\cdot \mid Y_{<i})). \end{aligned}$$

The prompt Granger-causes $Y_i$ in Definition 4.3.1 if and only if this gain is positive.

*Proof*: The true conditional law minimizes expected log loss given each history, with minimum equal to the conditional entropy. Subtract the two losses and condition the log ratio on $(U, Y_{<i})$ to obtain the expected KL. It vanishes exactly when the two predictions agree almost surely. On a finite alphabet any disagreement on a set of positive probability is witnessed by at least one token event. ■

Under policy $\pi$ this gain is $\mathbb{E}_\pi[D_i^\pi] = \mathbb{E}_\pi[\Delta \imath_i]$ by Theorem 4.2.3.1. In the city example with $90\%$ accuracy, the prompt saves $0.531$ bits on average, even though “Rome” for France contributes $-2.322$ bits. If EOS is then certain, the next gain is zero.

**Connection to time series.** Linear Granger tests compare squared forecast errors. Conditional variance can change while the mean stays fixed. For a scalar target in a Gaussian VAR, with the lags of Definition 4.2.4.1 and positive residual variances, the base-two logarithm of the restricted-to-full error variance ratio is $2\,\mathrm{TE}_i(X \to Y)$ for transfer entropy in bits [162], [163].

**Thesis 4.3.1** (NTP–Granger): Suppose a population-optimal next-token predictor matches the human-reference conditional law almost surely on reference histories. Evaluated on the same history distribution, it recovers the reference process’s **Granger dependencies** for the chosen histories. This comparison belongs to rung one of Pearl’s ladder.

**Why the history distribution matters.** The model matches the full reference forecast by hypothesis. Averaging with the reference posterior over prompts also reproduces the restricted forecast. In the deterministic city example, asking only about France reduces the gain from one bit to zero even when the decoder still answers both questions correctly. The prefix-only forecast now assigns probability one to Paris.

**Scope of the thesis.** The analogy with the Church–Turing thesis [3], [164] concerns the interpretation of prediction as inference. The equality of the two gains follows from Proposition 4.3.1 under the stated assumptions. Attaining the population loss floor in Theorem 4.2.2.1 suffices for conditional matching. An optimum within a restricted model class may fall short, and changing the decoding rule may break the match.

**Three questions about the same variables.** A prompt can predict the next token perfectly. What does that tell us about the effect of changing the world described by the tokens? Pearl's ladder [90], [165] separates three questions. Here $X$ and $Y$ denote a treatment and an outcome.

- **Rung 1. Association.** What does observing $X = x$ tell us about $Y$?

$$\mathbb{P}(Y \mid X = x). \tag{126}$$

- **Rung 2. Intervention.** What happens to $Y$ when we set $X = x$, replacing the mechanism that normally assigns $X$ and leaving the other mechanisms intact?

$$\mathbb{P}(Y \mid \mathrm{do}(X = x)). \tag{127}$$

- **Rung 3. Counterfactual.** In the particular case where we observed $X = x$ and $Y = y$, what would the outcome $Y_{x'}$ have been had we set $X = x'$?

$$\mathbb{P}(Y_{x'} \mid X = x, Y = y). \tag{128}$$

**Same observations, different effects.** Let a hidden fair bit $Z$ be drawn before $X$, and observe $Y$ after $X$. Each arrow copies the value of its parent. In the chain, $X := Z$ and $Y := X$. In the fork, $X := Z$ and $Y := Z$.

| **Mechanism** | $\mathbb{P}(Y = 1 \mid X = 1)$ | $\mathbb{P}(Y = 1 \mid \mathrm{do}(X = 1))$ |
| --- | --- | --- |
| Chain $Z \to X \to Y$ | $1$ | $1$ |
| Fork $X \leftarrow Z \to Y$ | $1$ | $1/2$ |

Both mechanisms assign probability $1/2$ to each of $(0, 0)$ and $(1, 1)$. With a fixed prefix, knowing $X$ saves one bit of log loss in either case. Setting $X = 1$ breaks the arrow from $Z$ to $X$. In the chain, $Y$ follows the assigned value. In the fork, $Y$ still copies the fair bit. Switching the assignment from zero to one raises the mean outcome by one in the chain and leaves it unchanged in the fork.

For the counterfactual, take a case observed as $(0, 0)$. The observation fixes $Z = 0$ in both models. Holding that same bit fixed, setting $X = 1$ would have produced $Y = 1$ in the chain and $Y = 0$ in the fork.

An effect is **identified** if every admissible mechanism compatible with the available evidence gives the same answer. Here the two observational laws agree exactly, so even unlimited samples of $(X, Y)$ leave the intervention effect undetermined. A model can reason correctly from either set of rules. The predictive comparison in Thesis 4.3.1 cannot tell us which rules generated the observations.

**What can change the answer?** A causal analysis can draw on assumptions, experimental data or feedback.

- **Supplied structure.** Given either graph and its copying rules, a reasoning model [166] can compute the corresponding intervention and counterfactual. Extra reasoning steps on the same observational law cannot choose between the graphs.
- **Experimental data.** Randomly assign $X$ to zero or one with positive probability in each arm. Under perfect implementation and consistency, comparing the two outcome frequencies estimates the effect of assignment. A corpus reporting the experiment can convey this evidence to a predictor.
- **Environment feedback.** An agent can act and observe the result [167]. AlphaGo Zero can observe the board after a legal move [168]. A proof assistant can return new goals after a tactic, and a coding harness can run tests after a patch. Each response supplies evidence about the action taken in that environment. Estimating a contrast may require a control or a second run.

Varying the prompt tests its effect on the model’s answer. Asking about a treatment can change a model’s recommendation. Measuring the treatment’s effect requires evidence about patients.

## 4.4. Algorithmic Dual: Solomonoff’s Universal Prior

Could a universal predictor distinguish the two mechanisms of Section 4.3? We first relate Solomonoff’s prior to the prompt mixtures of Definition 4.2.3.3.

In Section 2.3, prefix complexity measures the length of a shortest description. For prediction, ask instead how likely a universal monotone machine fed independent fair bits is to produce a given prefix $y$. Let $\mathcal{D}_y$ contain the minimal input prefixes sufficient to produce $y$ as an output prefix. **Solomonoff’s universal prior** is

$$\mathbb{M}(y) := \sum_{p \in \mathcal{D}_y} 2^{-|p|}. \tag{129}$$

For fixed $y$ these input prefixes are prefix-free, so each input stream is counted at most once [16], [17]. A shorter description contributes exponentially more weight, a probabilistic form of **Occam’s razor**. Some streams may produce no further symbol, so $\mathbb{M}$ is a semimeasure. The predictive ratio

$$\mathbb{M}(y_{n+1} \mid y_{1:n}) := \frac{\mathbb{M}(y_{1:n+1})}{\mathbb{M}(y_{1:n})} \tag{130}$$

assigns weight to the next symbol. For a computable source $\mathbb{P}$, the cumulative expected excess log loss over prediction with $\mathbb{P}$ is at most $K(\mathbb{P}) + \mathcal{O}(1)$ bits, by universal dominance [91]. Indeed, multiplying the successive ratios recovers $\mathbb{M}(y)$, and $\mathbb{M}(y) \geq 2^{-K(\mathbb{P}) - \mathcal{O}(1)} \mathbb{P}(y)$ for every prefix $y$. Taking the base-two logarithm of $\mathbb{P}(y)/\mathbb{M}(y)$ gives the bound. Here $K(\mathbb{P})$ is the length of a shortest prefix program computing the source probabilities. A fitted LLM needs its own loss guarantee.

#### 4.4.1. A Solomonoff-Style Mixture over Prompts

Treat the frozen model as an interpreter. Give each admissible length-$n$ prompt $\boldsymbol{u}$ a distinct codeword $c_{\text{bin}}(\boldsymbol{u})$ in a binary prefix code. For a complete answer $y$, define

$$\mathbb{M}_{\text{token}}(y) = \frac{1}{Z_c} \sum_{\boldsymbol{u}} 2^{-|c_{\text{bin}}(\boldsymbol{u})|} \mathbb{P}\big(y \mid \boldsymbol{u}; \mathcal{P}^{\ddagger}\big). \tag{131}$$

Here $0 < Z_c = \sum_{\boldsymbol{u}} 2^{-|c_{\text{bin}}(\boldsymbol{u})|} \leq 1$ by Kraft’s inequality. Dividing by $Z_c$ gives a probability law. A fixed-width code gives a uniform prompt distribution. With unequal lengths, shortening a codeword by one bit doubles its unnormalized weight.

**Why a prior does not determine reward.** Let the task be a fair bit and the model copy a one-bit prompt. Score one for matching the task and zero otherwise. Sending the task bit and sending an independent fair bit give the same uniform prompt law, the same answer mixture and the same $I(U; Y) = 1$ bit. Yet the mean rewards are 1 and $\frac{1}{2}$. At $W = 1$ only the first of these two policies is feasible.

Definition 4.2.3.3 optimizes over policies that couple tasks to prompts. The reduction to a prompt law in Theorem 4.2.3.2 requires the same cost for a given prompt under every policy. In this example the prompt 0 has conditional mean reward 1 under the first policy and $\frac{1}{2}$ under the second. If any feasible policy has the code-induced prompt law, write $C_{\text{sem}}^{\text{Solo}}$ for the supremum over such policies. It cannot exceed $C_{\text{sem}}(W)$. Equality holds if such a policy attains capacity.

**Three costs.** Fix a success threshold $\rho \in (0, 1]$. Write $K_{\text{token}}\big(y^* \mid \mathcal{P}^{\ddagger}\big)$ for the fewest code bits needed to describe a prompt that elicits $y^*$ with probability at least $\rho$, taking $+\infty$ if none exists. This depends on the code and threshold. Definition 5.4.1 and Definition 5.3.1 instead minimize mean information gain and expected generation length over the same reward-feasible policies.

#### 4.4.2. Universal Prediction and Intervention

Consider the two copying mechanisms in Section 4.3. A universal predictor given only the observed pairs can learn to predict $Y$ perfectly from $X$. For independent repetitions, every possible sample of $k$ pairs has likelihood $2^{-k}$ under each mechanism. Bayes’ rule therefore leaves their prior odds unchanged. Any preference for one mechanism must come from additional assumptions or evidence.

AIXI [91] plans over actions using a mixture of environments that predict percepts and rewards given the action history. If setting $X$ is an available action and $Y$ is observable, the two mechanisms predict different responses. For example, set $X = 1$ in each of $k$ independent trials. In the chain every outcome is one. In the fork the probability of seeing only ones is $2^{-k}$. A single zero would rule out the chain.

Direct evidence from this experiment requires an interface that lets the agent set $X$ and observe $Y$. A universal prior alone gives no general identification guarantee. This is where the two perspectives in Fig. 2 meet the effectiveness problem at Level C.

# 5. End-to-End Modeling II: Token Complexity for Inference

**Position in the BIT–TOKEN Theory (Level B.1.2).** *Chapter 4 measures the information a prompt conveys to an answer. This chapter asks how many tokens a fixed model needs to generate, on average, to meet a reward target on a given population of tasks. Theorem 5.4.1 relates this cost to the least and greatest mean information gains available to feasible prompting policies. We then compare harnesses and problem families. A separate cost inspired by Levin complexity admits a change of reference agent under explicit simulation bounds (Section 5.7).*

**Notation in this chapter.** The symbols below are local to this chapter; global symbols are collected in the Notation section.

| Symbol | Description |
| ---: | :--- |
| $X_{\text{task}}, \tau$ | Random task and its realization Definition 4.2.3.3. |
| $U, Y$ | Prompt and complete single-turn answer Remark 4.2.3.1. |
| $\pi(\cdot \mid \tau), \Pi_W$ | Prompting policy and feasible policy set Definition 5.3.1. |
| $N_{\text{gen}}$ | Generation budget capping $\tilde{N} - n$ Subsection 4.2.3. |
| $\pi_0$ | Feasible policy used for the upper bound in Theorem 5.4.1. |
| $\mathcal{A}, \mathsf{H}, \mathfrak{H}$ | Agent, its harness and the admissible harness class Definition 5.5.1. |
| $h_{k-1}, V_k$ | History before round $k$ and verdict in that round Definition 5.5.1. |
| $n_k, \tilde{N}_k, K$ | Input length, last position in round $k$ and stopping round Definition 5.5.1. |
| $Y_{\text{out}}$ | Final answer returned by the harness Definition 5.5.1. |
| $Q, Q_s$ | Problem and its size-$s$ variant Section 5.6. |
| $\mathcal{T}, t_{\mathcal{T}}(p)$ | Prefix machine and running time of program $p$ Section 5.7. |
| $\mathcal{U}, L_{\mathcal{U}}(p, \tau)$ | Reference agent and its token count on task $\tau$ Definition 5.7.1.2. |

## 5.1. Relation to Concurrent Work

A rapidly growing empirical literature has converged, from several directions, on a single phenomenon that this chapter formalizes: **reasoning length is a resource with an optimum**, not a quantity to be maximized. In [169], Chen *et al.* prove scaling laws for test-time compute, but meters that compute through knockout- and league-style aggregation of independent candidates rather than the length of a single chain — a parallel, sampling-side notion of budget. In [170], Ma *et al.* attack the length axis directly: controlling for the token count, a “NoThinking” prompt that bypasses the explicit chain can outperform extended thinking, sharply so in the low-budget regime, which already signals that raw length is not monotone in accuracy. Zhou *et al.* make that non-monotonicity precise on the single-chain axis — marginal returns to reasoning tokens diminish and then invert into overthinking, where longer chains abandon previously correct answers, so that the accuracy-maximizing length is finite and varies with problem difficulty [171]. Lee *et al.* formalize which difficulty drives that optimum: modeling tasks as **deterministic finite automata**, they find the critical length tracks the underlying automaton run length (latent state-tracking depth) but, strikingly, not its state-space size [172]. A budget that maximizes accuracy and the least expected length that meets a reward target answer different questions. This chapter studies the latter.

The two works most closely aligned with ours deserve separate treatment. The first shares our very name [173]. Lee *et al.* introduced **token complexity** empirically, defining the minimal token budget a chain of thought requires and observing that diverse prompt-compression strategies trace out a single, method-agnostic accuracy–length frontier that current methods leave slack against. The empirical frontier can be compared with $W \mapsto \Xi_{\mathrm{tok}}\left(W; \mathcal{P}^{\ddagger}\right)$ of Definition 5.3.1 when the task law, reward, prompt class and token accounting agree. Restricting the search to a set of methods gives an upper bound on the infimum if the methods are admissible and feasible.

Finzi *et al.* study the computational resources of the observer. Their epiplexity framework [174] asks how much structure a computationally bounded learner can extract from data. On the inference side, semantic capacity $C_{\mathrm{sem}}$ alone leaves the cost of generating the answer unspecified. We measure that cost in tokens. In Section 5.7 we also ask what changes if, following Levin, we charge for both a program and its execution.

## 5.2. Why Token Count Is a First-Class Level-B Object

Section 4.1 already flagged the symptom: industrial-grade agentic coding has “elevated token throughput itself to a first-class engineering concern.” The empirical turn that made this unavoidable is **test-time scaling** — the observation that, holding the parameters $\mathcal{P}^{\ddagger}$ fixed, the accuracy of a model on hard problems rises steeply with the length of the generated chain of reasoning it is permitted to emit before committing to an answer [140], [175], [176], [177]. A problem is not solved for free once the weights are trained; it is solved by *spending tokens at inference time*, and different problems — and different models — demand wildly different budgets.

Semantic capacity (Definition 4.2.3.3) measures the greatest mean information gain a feasible policy can achieve. Two answers can carry the same information and differ greatly in length. A per-token information ceiling converts a lower bound on the required gain into a lower bound on the number of generated tokens.

This cost can be measured without inspecting attention heads, layers or floating-point operations. Implementations that preserve the answer law for every prompt also preserve token complexity, even if their wall-clock times differ.

## 5.3. The Token Complexity of a Problem

As in Definition 4.2.3.3, fix the task law, model $\mathcal{P}^{\ddagger}$, prompt length $n$, decoder, finite budget $N_{\mathrm{gen}} \geq 1$ and class of prompting policies before drawing the task. Given $\tau$, the policy $\pi(\cdot \mid \tau)$ selects a prompt $U$. The model sees only $U$ and generates $Y$ up to position

$$\tilde{N} = \min\left\{\inf\{i \geq n + 1 : \boldsymbol{U}_i = e_1^{*}(\triangleleft)\}, n + N_{\mathrm{gen}}\right\}. \tag{132}$$

Count the end-of-sequence token once if emitted. If the budget expires first, count exactly $N_{\mathrm{gen}}$ generated tokens.

**Definition 5.3.1** (Token Complexity for Inference): Use the same nonempty set $\Pi_W$ of admissible policies satisfying $\mathbb{E}_\pi[w_{\text{task}}(X_{\text{task}}, Y)] \geq W$ as in Definition 4.2.3.3. The **token complexity** at reward level $W$ is

$$\Xi_{\text{tok}}\left(W; \mathcal{P}^{\ddagger}\right) = \inf_{\pi \in \Pi_W} \mathbb{E}_\pi\left[\tilde{N} - n\right]. \tag{133}$$

The unit is generated tokens per query. The expectation averages over tasks, the choice of prompt given each task, and the decoder's randomness.

**Who computes the answer?** The count excludes the work of selecting $U$. Suppose the correct answer is a bit $f(\tau)$ and the model copies a one-bit prompt, then emits the end-of-sequence token. If the policy may compute $f(\tau)$ and send $U = f(\tau)$, it achieves perfect accuracy with two generated tokens, however costly the computation of $f$.

**What the policy can change.** The reward constraint applies across tasks. Two policies with the same prompt marginal have the same expected length but may earn different rewards (Proposition 4.2.3.1).

**Dependence on the reward floor.** For $W_2 \geq W_1$, $\Pi_{W_2} \subseteq \Pi_{W_1}$. Thus $\Xi_{\text{tok}}$ is non-decreasing in $W$ and $C_{\text{sem}}$ is non-increasing on their feasible range.

**Example. Trading length for accuracy.** Let $X_{\text{task}}$ be a fair bit. The only prompts, $0$ and $1$, produce answers of two and three tokens respectively, including the stop token. The answer begins with the prompt bit. Score one for a match with the task bit and zero otherwise. Always sending $0$ earns $\frac{1}{2}$. Sending $1$ costs one extra token and improves the score by at most one. With randomized policies and $0 \leq W \leq 1$,

$$\Xi_{\text{tok}}\left(W; \mathcal{P}^{\ddagger}\right) = 2 + \max\left\{0, W - \frac{1}{2}\right\}.$$

To attain the bound for $W > \frac{1}{2}$, send $1$ only on task $1$, with conditional probability $2W - 1$. Thus $W = \frac{3}{4}$ costs $2.25$ tokens on average, although no answer has fractional length.

**Remark 5.3.1** (Generated Tokens versus Total Tokens): At fixed $n$, mean total traffic $\mathbb{E}_\pi\left[\tilde{N}\right]$ adds the same $n$ input tokens to every policy's cost. If $n$ varies, a longer prompt can shorten the answer. The nondominated pairs of prompt length and expected generated length form a Pareto frontier at reward level $W$.

## 5.4. Token Complexity from Directed Rate–Reward

A bound on expected length combines the information required per query with the most a token can contribute in conditional expectation.

**Lemma 5.4.1** (Per-Token Information Ceiling): Under the hypotheses of Lemma 4.2.3.1, untruncated softmax at temperature $T > 0$ with energies bounded in magnitude by $B$, a common information ceiling is

$$D_{\max} = \frac{4B \log_2 e}{T} \quad \text{bits per token.} \tag{134}$$

For every feasible policy $\pi$ and every active step $n < i \leq \tilde{N}$, the conditional mean information gain satisfies

$$0 \leq D_i^{\pi} = \mathbb{E}_{\pi}[\Delta \imath_i \mid \mathcal{F}_{i-1}] \leq D_{\max} \quad \text{almost surely.} \tag{135}$$

*Proof*: By Definition 4.2.3.2 and Theorem 4.2.3.1, the conditional gain is

$$D_i^{\pi} = D_{\mathrm{KL}}\big(\mathbb{P}(\boldsymbol{U}_i \mid \boldsymbol{U}_{1:i-1}) \parallel \mathbb{P}_{\pi}(\boldsymbol{U}_i \mid \boldsymbol{U}_{n+1:i-1})\big). \tag{136}$$

The reference law averages the decoder probabilities over the posterior on prompts under $\pi$. For every such mixture, the likelihood ratio is at most $\exp(4B/T)$. Taking the base-two logarithm and then conditional expectation gives the upper bound. Gibbs’ inequality gives the lower bound. ■

The results below allow any common finite positive ceiling on the conditional gains. For a different decoder, including top-$k$ or top-$p$ sampling, such a ceiling needs its own justification.

**Definition 5.4.1** (Directed Rate--Reward for Inference): Under the same task law, model, decoder and stopping rule as Definition 5.3.1, the **inference directed rate–reward function** is

$$\tilde{R}\big(W; \mathcal{P}^{\ddagger}\big) = \inf_{\pi \in \Pi_W} \mathbb{E}_{\pi}[\imath_{\tilde{N}}] = \inf_{\pi \in \Pi_W} I_{\pi}(U; Y). \tag{137}$$

Both expressions measure bits per query by Proposition 4.2.3.1. Each information density uses the answer marginal induced by the policy being evaluated.

Definition 4.2.2.2 varies model parameters. Here we fix them and vary the policy. The infima of information and length need not share an optimizer. As $W$ rises, $\tilde{R}$ cannot decrease. For every $\pi \in \Pi_W$,

$$\tilde{R}\big(W; \mathcal{P}^{\ddagger}\big) \leq \mathbb{E}_{\pi}[\imath_{\tilde{N}}] \leq C_{\mathrm{sem}}(W).$$

**When is positive information necessary?** If a constant prompt meets the reward target, $\tilde{R} = 0$. Indeed, if one optimizes over all prompt laws and scores only the prompt–answer pair, any feasible mean reward can be matched or exceeded by a single prompt with at least that conditional mean reward. The fixed task law and the score $w_{\text{task}}(\tau, y)$ let us express problems where the answer must depend on the task.

For finite task and answer spaces, suppose $W$ exceeds the best expected score of any task-independent answer, $\max_y \mathbb{E}[w_{\text{task}}(X_{\text{task}}, y)]$. Among all joint task–answer laws with the prescribed task marginal and mean score at least $W$, mutual information attains its minimum by compactness and continuity. That minimum is positive because no independent law is feasible. Data processing for $X_{\text{task}} \to U \to Y$ gives $I_\pi(U; Y) \geq I_\pi(X_{\text{task}}; Y)$, so the same positive lower bound applies to $\tilde{R}$.

**Theorem 5.4.1** (Token-Complexity Bounds): Work under Definition 5.3.1 with bounded stopping.

**Lower bound.** Suppose a single $0 < D_{\max} < \infty$ bounds $D_i^\pi$ from above at every active step for every $\pi \in \Pi_W$, almost surely. Then

$$\Xi_{\text{tok}}\left(W; \mathcal{P}^\ddagger\right) \geq \frac{\tilde{R}\left(W; \mathcal{P}^\ddagger\right)}{D_{\max}}. \tag{138}$$

**Upper bound.** Suppose **one** feasible policy $\pi_0$ satisfies $\mathbb{E}_{\pi_0}[\imath_{\tilde{N}}] \geq D_{\min} \mathbb{E}_{\pi_0}\left[\tilde{N} - n\right]$ for some $D_{\min} > 0$ bits per token. Then

$$\Xi_{\text{tok}}\left(W; \mathcal{P}^\ddagger\right) \leq \mathbb{E}_{\pi_0}\left[\tilde{N} - n\right] \leq \frac{C_{\text{sem}}(W)}{D_{\min}}.$$

Each conclusion uses only its own rate hypothesis.

*Proof*: Fix $\pi \in \Pi_W$. By Corollary 4.2.3.2, the expected gain at stopping equals the expected sum of conditional gains,

$$\mathbb{E}_\pi[\imath_{\tilde{N}}] = \mathbb{E}_\pi\left[\sum_{i=n+1}^{\tilde{N}} D_i^\pi\right]. \tag{139}$$

Under the first hypothesis, the sum has $\tilde{N} - n$ terms, each at most $D_{\max}$. Hence

$$\tilde{R}\left(W; \mathcal{P}^\ddagger\right) \leq \mathbb{E}_\pi[\imath_{\tilde{N}}] \leq D_{\max} \mathbb{E}_\pi\left[\tilde{N} - n\right]. \tag{140}$$

Divide by $D_{\max}$ and take the infimum of the expected length over $\Pi_W$.

For the second bound, the cost of $\pi_0$ bounds the infimum of expected length from above. The assumed rate gives $D_{\min} \mathbb{E}_{\pi_0}\left[\tilde{N} - n\right] \leq \mathbb{E}_{\pi_0}[\imath_{\tilde{N}}] \leq C_{\text{sem}}(W)$ by Definition 4.2.3.3. This step needs no coding theorem. ■

The average rate in Theorem 5.4.1 is the ratio of expected gain to expected generated length across queries. Some steps may carry zero information. The positive step-wise floor $D_{\min}^{\text{step}}$ in Corollary 4.2.3.2 suffices to give a positive average rate for that policy. The converse can fail, as the example below shows.

**Corollary 5.4.1** (Two-Sided Token Bracket under a Uniform Rate Floor): Keep the lower-bound hypothesis of Theorem 5.4.1. If the **same** rate floor $D_{\min} > 0$ holds on average for **every** $\pi \in \Pi_W$, then

$$\frac{\tilde{R}(W; \mathcal{P}^{\ddagger})}{D_{\max}} \leq \Xi_{\text{tok}}(W; \mathcal{P}^{\ddagger}) \leq \frac{\tilde{R}(W; \mathcal{P}^{\ddagger})}{D_{\min}}. \tag{141}$$

*Proof*: For every feasible $\pi$, $\mathbb{E}_\pi[\tilde{N} - n] \leq \mathbb{E}_\pi[\imath_{\tilde{N}}]/D_{\min}$. Taking both infima over $\Pi_W$ gives the sharper upper bound. The two infima can be approached by different policies. One policy alone can have mean gain above the infimum. ■

**Remark 5.4.1** (A Copied Bit and a Stop Token): Consider deterministic prompting policies for a fair task bit $X_{\text{task}}$. The decoder copies the one-bit prompt and then emits the end-of-sequence token. The reward is one for a correct bit and zero otherwise. A deterministic policy yields either a fair or a constant prompt, so $D_{\max} = 1$ bit per token suffices for this class. At $W = 1$ every feasible policy must transmit the task bit. The conditional gains are 1 and 0 bits. Thus $\tilde{R} = C_{\text{sem}} = 1$ bit per query, $\Xi_{\text{tok}} = 2$ tokens per query, and the average rate is $\frac{1}{2}$ bit per token. The upper bound in Theorem 5.4.1 is exact even though no positive step-wise floor exists.

At $W \leq \frac{1}{2}$ a constant prompt is feasible, so $\tilde{R} = 0$ while $\Xi_{\text{tok}} = 2$. Copying the task remains feasible and gives the same upper bound. Using $\tilde{R}$ in place of capacity would give a false upper bound of zero. The constant policy violates the uniform rate hypothesis of Corollary 5.4.1.

**Remark 5.4.2** (Where the Bound Is Tight): For a feasible policy to attain the lower bound in Eqn. (138)°, its mean gain must equal $\tilde{R}$ and its conditional gain must reach $D_{\max}$ almost surely at every active step. Either source of slack can lengthen the answer relative to the bound.

For the upper bound, a useful estimate needs an independently justified $D_{\min}$. If the expected length of $\pi_0$ is already known, that length itself is at least as tight an upper bound as $C_{\text{sem}}(W)/D_{\min}$.

**Remark 5.4.3** (The Capacity--Demand Gap): The spread of mean information gains across feasible policies is

$$\Gamma(W) = C_{\text{sem}}(W) - \tilde{R}\left(W; \mathcal{P}^{\ddagger}\right) \geq 0. \tag{142}$$

If $\Pi_W$ is closed under randomization, mixtures interpolate continuously in mutual information, so all interior values are attainable. Including the endpoints requires attainment of the extrema. The gap describes variation in information gain. Policies with equal gain can still differ in length. The coding interpretation of the upper endpoint requires the extra hypotheses of Theorem 4.2.3.2.

Restricting the policy class while preserving feasibility can only narrow the interval or leave it unchanged. Sampling and variational estimation errors can affect both endpoints (Remark 4.2.3.2, Section 16.8, [159], [160]).

## 5.5. From Model to Agent: Token Complexity of a Harness

A harness can ask the model to revise a draft after a tool call. How many tokens does the revision cost if the next prompt includes the entire draft?

**Definition 5.5.1** (Agent): An **agent** $\mathcal{A} = \left(\mathcal{P}^{\ddagger}, \mathsf{H}\right)$ pairs a frozen model with a harness. Draw $\tau$ from the law of $X_{\text{task}}$. In round $k$, the harness samples $\boldsymbol{U}^{(k)}_{1:n_k} \sim \mathsf{H}(\cdot \mid \tau, h_{k-1})$. The model generates $\boldsymbol{U}^{(k)}_{n_k+1:\tilde{N}_k}$. The prompt, response and any tool results or verifier verdict $V_k$ enter the history $h_k$. At an almost surely finite stopping round $K \geq 1$, the harness returns $Y_{\text{out}}$.

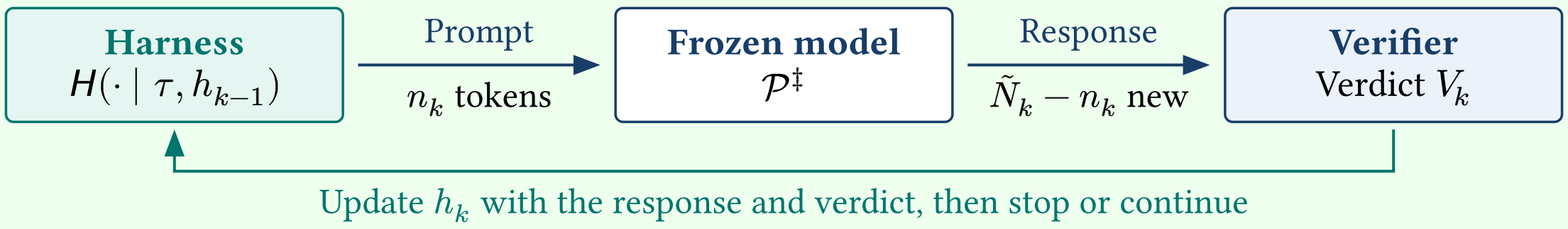

**Definition 5.5.2** (Token Complexity of an Agent): For a fixed harness, the cost at mean reward level $W$ is

$$\Xi_{\text{tok}}(W; \mathcal{A}) = \begin{cases} \mathbb{E}\left[\sum_{k=1}^{K} \left(\tilde{N}_k - n_k\right)\right] & \text{if } \mathbb{E}[w_{\text{task}}(X_{\text{task}}, Y_{\text{out}})] \geq W \\ +\infty & \text{otherwise.} \end{cases} \tag{143}$$

Average over tasks and all execution randomness, including the stopping round. Count every newly emitted token once, including an end-of-sequence token if emitted. Replaying text as input is free under this measure. Generating it again incurs a fresh charge.

**Example. Revising a draft.** The first call generates 20 tokens from a 100-token prompt. The second prompt contains this entire exchange and eight tokens of verifier feedback. The revision takes 12 new tokens.

| Call | Input $n_k$ | Last position $\tilde{N}_k$ | New $\tilde{N}_k - n_k$ |
| --- | --- | --- | --- |
| Draft | $100$ | $120$ | $20$ |
| Revision | $120 + 8 = 128$ | $140$ | $12$ |

This run costs $20 + 12 = 32$ tokens. If the verifier requests a revision on one query in four and the lengths are as above, the expected count is $20 + \frac{12}{4} = 23$. If the agent falls short of $W$, its cost at that level is still $+\infty$.

**Choosing a harness.** Specify an admissible class $\mathfrak{H}$ before sampling the task. Fix the decoder, context and memory limits, tools, verifier access, budgets and rules for producing the final answer. Specify which stopping rules the harness can use. Otherwise a harness could delegate the entire task to an uncharged tool. Input processing and tool computation have separate costs. For a fixed model, define

$$\Xi_{\text{tok}}\left(W; \mathcal{P}^{\ddagger}, \mathfrak{H}\right) := \inf_{\mathsf{H} \in \mathfrak{H}} \Xi_{\text{tok}}\left(W; \left(\mathcal{P}^{\ddagger}, \mathsf{H}\right)\right).$$

Every feasible harness supplies an upper bound on this infimum. If none is feasible, the value is $+\infty$.

**Proposition 5.5.1** (Reduction to the Model): Use the same task law, prompt length $n$, model, decoder, generation budget and reward as Definition 5.3.1. Let $\mathfrak{H}_1$ implement exactly the allowed prompting policies in one round, with no feedback, returning the raw response. Then

$$\Xi_{\text{tok}}\left(W; \mathcal{P}^{\ddagger}, \mathfrak{H}_1\right) = \Xi_{\text{tok}}\left(W; \mathcal{P}^{\ddagger}\right). \tag{144}$$

*Proof*: Given $\tau$, set $\mathsf{H}(\cdot \mid \tau, \varnothing) = \pi(\cdot \mid \tau)$. The correspondence works in both directions and preserves the joint law of task, prompt and answer. Since $K = 1$ and $Y_{\text{out}} = Y$, both earn the same mean reward and spend $\mathbb{E}_{\pi}\left[\tilde{N} - n\right]$ tokens on average. Infeasible harnesses contribute $+\infty$. Taking the infimum gives Eqn. (133)°. ■

Theorem 5.4.1 concerns this single round. A later verdict may supply evidence, and the next prompt may depend on earlier answers. The feedback term in the conservation law of Massey and Massey discussed after Proposition 4.2.3.1 can then be positive. A multi-round bound must account for information supplied through these interactions.

**Why the interface matters.** Let the task be a fair bit and the raw answer always be 0. Score one for a match. An editor seeing only this answer scores $\frac{1}{2}$ on average. Give it a verdict saying whether 0 is correct. Keeping 0 on success and returning 1 on failure earns reward 1 with no extra generation. The verdict supplies the missing bit.

## 5.6. Relativization: Complexity of Models and of Problems

**Fixed model, varying problem.** Write $Q = \left(\mathbb{P}_{X_{\text{task}}}, w_{\text{task}}, W\right)$ in Eqn. (133)°. At fixed prompt length, decoder, budget and policy class, changing the frequency of a hard task alone can change $\Xi_{\text{tok}}(Q; \mathcal{P}^{\ddagger})$.

**Fixed problem, varying model.** Compare $\Xi_{\text{tok}}(Q; \mathcal{P}_{\theta})$ under common budgets, prompting and stopping rules. Feasibility can vary by model. Native tokens count decoding steps. A shared tokenizer measures text length and may change the ranking.

**Definition 5.6.1** (Token Complexity Order): For each problem $Q_s$ of size $s \geq 1$, fix the prompt length $n_s$, budget $N_{\text{gen}}(s)$, decoder and policy class. Assume feasibility. The **token complexity order** is the growth rate of

$$s \mapsto \Xi_{\text{tok}}(Q_s; \mathcal{P}^{\ddagger}) \tag{145}$$

as $s \to \infty$. Call the family **token-polynomial** if the cost is $\mathcal{O}(s^c)$ for some fixed $c \geq 0$ and **token-exponential** if it is $2^{\Omega(s)}$.

**Uniformity.** Taking the infimum in Definition 5.3.1 separately at each size allows different policies. A token-polynomial bound alone gives no time bound. To analyze a uniform algorithm, use one policy program across sizes and bound or charge its computation.

**What can grow?** Let $0 < D_{\max,s} < \infty$ bound conditional gains uniformly over active steps and feasible policies at size $s$. By Theorem 5.4.1 and the budget,

$$\frac{\tilde{R}(Q_s; \mathcal{P}^{\ddagger})}{D_{\max,s}} \leq \Xi_{\text{tok}}(Q_s; \mathcal{P}^{\ddagger}) \leq N_{\text{gen}}(s).$$

A fixed budget caps growth. Under a constant ceiling, superpolynomial demand forces superpolynomial cost. Yet $I(U; Y) \leq H(U) \leq n_s \log_2 M$. For fixed $M$ and polynomial $n_s$, this demand bound with a constant ceiling cannot establish exponential cost.

**Remark 5.6.1** (Token Cost and Post-Training): **A length penalty.** Fix the task law and policy $\pi$. For candidate parameters $\mathcal{P}'$, consider

$$\mathcal{L}(\mathcal{P}') = \mathbb{E}_{\pi, \mathcal{P}'}\left[\imath_{\tilde{N}} - \lambda w_{\text{task}}(X_{\text{task}}, Y) + \mu(\tilde{N} - n)\right], \tag{146}$$

with $\lambda, \mu > 0$. All three terms use the same stopped process. Compare the fixed horizon and per-position normalization in Definition 4.2.2.2. The penalty prices one policy. Eqn. (133)° optimizes over all feasible policies for the resulting model.

**Interpreting the gap.** Training can shorten a trace by internalizing structure [140]. It can also change feasibility, demand and the per-token ceiling. The slack in Remark 5.4.2 alone cannot measure how much the model has internalized.

## 5.7. Algorithmic Dual: Levin Complexity

A program can be short and take a long time to run. Prefix complexity in Section 2.3 charges only for its bits. Levin complexity also charges for the computation that turns those bits into an answer [19], [20].

**Levin complexity.** Fix a universal prefix machine $\mathcal{T}$ and a target string $x$. Write $\mathcal{T}(p) = x$ when the binary program $p$ outputs exactly $x$ and halts. Let $t_{\mathcal{T}}(p) \geq 1$ count the steps to halting. In whole bits, the cost is

$$\mathrm{Kt}_{\mathcal{T}}(x) = \min_{p:\mathcal{T}(p)=x} (|p| + \lceil \log_2 t_{\mathcal{T}}(p) \rceil). \tag{147}$$

Doubling the running time adds one bit. Suppose a 10-bit program takes 1,024 steps and an 11-bit program takes 512 steps to print the same $x$. They score $10 + 10 = 11 + 9 = 20$ bits. This proves $\mathrm{Kt}_{\mathcal{T}}(x) \leq 20$. A third program might do better.

**A finite search.** Once any halting program for $x$ gives a score $B$, every competitor scoring at most $B$ has length at most $B$ and halts within $2^{B-|p|}$ steps. Running these finitely many candidates up to their respective limits determines the minimum. The search can take exponential time in $B$. For prefix complexity alone, a length bound gives no such time limit.

**Why a logarithm?** In Levin’s universal search, consider a prefix code for candidate programs. Dovetail their executions, giving each $p$ a share proportional to $2^{-|p|}$. Kraft’s inequality permits this allocation. Ignoring scheduling and simulation overhead, a program requiring $t_{\mathcal{T}}(p)$ steps needs time proportional to $2^{|p|} t_{\mathcal{T}}(p)$ under this schedule [178]. Taking a base-two logarithm gives the sum above, up to rounding and a constant.

**Comparing the two costs.** In Section 4.4 a prompt plays the role of a program. In Definition 5.3.1 the policy sees the task before choosing the prompt. The model then spends one decoding step per generated token.

| Comparison | Levin $\mathrm{Kt}_{\mathcal{T}}(x)$ | Token cost $\Xi_{\mathrm{tok}}(W; \mathcal{P}^{\ddagger})$ |
| --- | --- | --- |
| **Fixed** | Machine $\mathcal{T}$ and target $x$ | Model, decoder, budgets and task law |
| **Choice** | Binary program $p$ | Prompting policy $\pi(\cdot \mid \tau)$ |
| **Requirement** | Output $x$ and halt | Mean reward $\mathbb{E}_{\pi}[w_{\mathrm{task}}] \geq W$ |
| **Minimize** | $\lvert p \rvert + \lceil \log_2 t_{\mathcal{T}}(p) \rceil$ bits | $\mathbb{E}_{\pi}[\tilde{N} - n]$ generated tokens |

**From a string to a task.** The right column fixes prompt length. Varying it produces the trade-off in Remark 5.3.1. The count excludes input tokens, the policy description and the work of choosing the prompt.

Suppose we want to charge for the harness itself. A short program that usually asks for a second draft may compete with a longer program that usually stops after one call. We can compare them by selecting a single program for the task distribution and charging for its description and expected use.

### 5.7.1. Universal Agents and Reference Dependence

**Definition 5.7.1.1** (Universal Agent for a Class): Fix an effectively encoded class of agents with common task, tool and verifier interfaces and resource limits. A reference agent $\mathcal{U}$ is **universal for this class** if, for every member $\mathcal{A}$ and every task $\tau$, running $\mathcal{U}(\langle \mathcal{A} \rangle, \tau)$ in the same environment reproduces the joint law of the observable actions, tool responses, verdicts, stopping and final answer of $\mathcal{A}(\tau)$. The description $\langle \mathcal{A} \rangle$ includes the harness and any model information the reference lacks. Private generation may differ.

**Definition 5.7.1.2** (A Levin-Style Task Cost): Fix $Q$, the interfaces and external budgets. Choose one binary program $p$ for an admissible agent **before** drawing $\tau$. Let $L_{\mathcal{U}}(p, \tau)$ count all tokens generated across calls, including private simulation tokens. For $w = w_{\text{task}}(\tau, Y_{\text{out}})$, define

$$\mathrm{Kt}_{\mathcal{U}}(W) := \inf_{p : \mathbb{E}[w] \geq W} (|p| + \lceil \log_2(1 + \mathbb{E}[L_{\mathcal{U}}(p, \tau)]) \rceil).$$

Both expectations average over tasks and execution randomness. The logarithm applies to the mean count. Adding one allows zero tokens. An infeasible floor costs $+\infty$.

**Proposition 5.7.1.1** (Changing the Reference Agent): Suppose $\mathcal{U}$ and $\mathcal{U}'$ can exactly simulate each other's admissible programs under the same budgets and token convention. In each direction a task-independent translation adds at most $a \geq 0$ bits and multiplies expected token use by at most $b \geq 1$. The constants may depend on the reference pair but hold uniformly over programs, tasks and reward floors. For finite costs,

$$|\mathrm{Kt}_{\mathcal{U}}(W) - \mathrm{Kt}_{\mathcal{U}'}(W)| \leq a + \lceil \log_2 b \rceil.$$

*Proof*: Translate a feasible program $p$ of finite cost on $\mathcal{U}'$ into $q$ on $\mathcal{U}$. Exact simulation preserves the joint law in Definition 5.7.1.1 for each task, hence the mean reward. Write $\ell = \mathbb{E}[L_{\mathcal{U}'}(p, \tau)]$. Then $|q| \leq |p| + a$ and $\mathbb{E}[L_{\mathcal{U}}(q, \tau)] \leq b\ell$. Since $1 + b\ell \leq b(1 + \ell)$,

$$\lceil \log_2(1 + b\ell) \rceil \leq \lceil \log_2(1 + \ell) \rceil + \lceil \log_2 b \rceil.$$

Take the infimum over $p$, then translate in reverse to obtain the absolute bound. ■

For $a = 8$ and $b = 4$ the gap is at most **10 bits**. A translated program can still use four times as many tokens on average. Universality alone gives no efficiency guarantee. The original $\Xi_{\text{tok}}$ remains relative to the model and the allowed policies.

# 6. Architectural Optimality I: Sequential Information Bottleneck

**Position in the BIT–TOKEN Theory (Level B.2.1).** *Chapter 4 studied how much information about a prompt reaches the generated continuation. Here we ask what a representation of the prefix must preserve to predict the next reference token. The **information bottleneck** (IB) of Tishby, Pereira, and Bialek makes the question quantitative. In the terms of Section 2.5, $I(X;V)$ measures how much of the source the representation retains, and $I(V;Y)$ measures its relevance to a specified target. For next-token prediction the text itself supplies that target.*

*We apply this principle to **sequential semantic information distillation**. In the Transformer model of this book, Attention produces the representation and the feed-forward network (FFN) uses it to predict the next token. The key calculation separates the predictive information lost by the encoder from the extra log loss incurred by the decoder. It tells us when optimizing cross-entropy solves an IB problem and what remains to prove for shared Transformer parameters.*

*Three applications follow. We use the IB frontier to interpret pre-training, RLHF, temperature, and retrieval augmentation in Section 6.7. We study quantization, structural pruning, and knowledge distillation as approximations under architectural constraints in Section 6.8. Finally, Section 6.9 asks how a rate requirement limits hidden dimension and how that limit relates to empirical scaling laws. The geometric interpretation here is preliminary. Chapter 7 introduces the Fisher information metric, natural gradient, and information projections. The analyses of Attention in Chapter 8 and the FFN in Chapter 9 raise the question of whether their capacities match.*

**Notation in this chapter.** The symbols below are local to this chapter; global symbols are collected in the Notation section.

| Symbol | Description |
| ---: | :--- |
| $V$ | Representation produced by an encoder on the data chain $Y \to X \to V$ Definition 6.5.1. |
| $\mathcal{L}, \mathcal{L}_{\mathrm{IB}}$ | Prediction-oriented objective $I(V;Y) - \lambda I(X;V)$ Definition 6.5.1 and the corresponding loss $\mathcal{L}_{\mathrm{IB}} = -\mathcal{L}$. |
| $\lambda$ | Nonnegative multiplier on the encoding rate in Definition 6.5.1. |
| $Y^{\mathrm{h}}, Y$ | In Section 6.6 and Section 6.7, the reference label and a token sampled from the decoder on the same alphabet. |
| $\tilde{V}_i$ | Contextual representation produced by Attention at step $i$ Lemma 6.6.1. |
| $\mathcal{M}$ | Statistical manifold of next-token laws Section 7.1. |
| $g_{\mathrm{FR}} = \mathcal{I}(\mathcal{P})$ | Fisher–Rao / Fisher information metric on $\mathcal{M}$. |
| $\mathcal{C}_{RD}$ | IB rate-distortion frontier in the $(R, D)$ plane Section 6.7. |
| $\mathcal{C}_{\mathcal{M}}$ | Configurations attaining the frontier at their own rate Section 6.7. See Theorem 7.1.1 for local regularity. |
| $\nabla^{\mathrm{nat}}$ | Natural gradient $\mathcal{I}(\mathcal{P})^{-1}\nabla$ in coordinates where the Fisher matrix is positive definite. |

## 6.1. The Information Bottleneck and Its Pre-history

The IB framework did not appear ex nihilo: it crystallized two prior traditions in information theory and statistics, each of which had, by the late 1990s, established its own answer to the question of *which features of a random variable matter*. The first is Shannon’s **rate-distortion theory** (Subsection 2.4.1); the second is the **minimal sufficient statistic** of Fisher and the **information for discrimination** of Kullback and Leibler [68], which characterize the smallest function of $X$ that preserves all information about a target parameter $\theta$. The two traditions share a representational impulse — compress $X$ while keeping what matters — but differ in what specifies relevance: rate-distortion fixes it via an explicit distortion measure, while statistical sufficiency fixes it via a parametric target. *Both, however, presuppose that the modeler has already named the relevant aspect of the world.*

In 1999, Naftali Tishby, Fernando Pereira, and William Bialek introduced the IB method [9], [179]. A co-observed variable $Y$ specifies which information about the source $X$ matters. With the law of $(X, Y)$ fixed by the data, an encoder observes only $X$ and produces a representation $V$. This gives the Markov chain

$$Y \longrightarrow X \longrightarrow V. \tag{148}$$

The original formulation seeks the smallest encoding rate that retains at least $R$ bits about the relevance variable $Y$,

$$\begin{aligned} \min_{\mathbb{P}(V \mid X)} \quad & I(X; V) \\ \text{s.t.} \quad & I(V; Y) \geq R. \end{aligned} \tag{149}$$

The Lagrangian relaxation $I(X; V) - \beta I(V; Y)$ and its self-consistent equations — an iterative fixed-point scheme analogous to the Arimoto–Blahut algorithm for rate-distortion — gave IB the mathematical structure of a rate-distortion problem in which the distortion was itself an information quantity, making relevance a purely distributional notion — task-agnostic, architecture-agnostic, and applicable wherever this Markov chain is meaningful.

## 6.2. IB Meets Deep Learning: Tishby’s Information Plane and the Saxe Critique

Tishby and his collaborators later proposed that deep neural network training implicitly executes this principle: each hidden layer can be located on an $I(X; V)$–$I(V; Y)$ information plane, and training proceeds in two phases — a rapid fitting phase that increases $I(V; Y)$, followed by a slow compression phase that reduces $I(X; V)$ [54], [180].[6] The compression-phase claim was subsequently contested by [181], who showed that the observed compression hinges on saturating nonlinearities and on the difficulty of estimating mutual information in deterministic networks; for ReLU networks the compression phase largely disappears.

[6] Reportedly, after watching Tishby’s talk on the information-plane analysis, Hinton emailed him, stating: “It’s extremely interesting! I have to listen to it another 10,000 times to really understand it, but it’s very rare nowadays to hear a talk with a really original idea in it that may be the answer to a really major puzzle.” See Quanta Magazine, “New Theory Cracks Open the Black Box of Deep Learning”, 21 September 2017 (accessed 2026-06-03).

Although this critique tempered the early enthusiasm for the information-plane narrative, it did not displace IB itself as a framework.

Parallel lines of work — proceeding alongside rather than in response to the controversy — continued to develop IB in several directions: refined mutual-information estimators for deep networks [182], [183], IB-based generalization bounds [184], and disentanglement and invariance analyses via information regularizers [185], [186]. Hu *et al.* provide a contemporary survey of the post-2018 landscape [187].

## 6.3. Variational IB and Self-Supervised Learning as Implicit IB

Alemi *et al.* [188] made IB a training objective with a neural encoder and a variational bound on the IB Lagrangian. They trained the encoder using the reparameterization trick and reported gains in generalization and adversarial robustness on standard benchmarks.

Self-supervised methods also specify what a representation should predict. Deep InfoMax [189] relates an input to its encoding. CPC [93] scores a future observation given a context. SimCLR and MoCo compare augmented views of an instance. The choice of prediction task supplies a relevance variable. The training score can give a lower bound on the corresponding mutual information under a specified sampling law, as in Theorem 3.2.5.1.

This is one reading of self-supervised learning as implicit IB [190]. The loss need not charge explicitly for information about the input. Architecture and training affect what information is retained, but a quantitative rate guarantee requires a constraint such as a finite codebook.

## 6.4. The Gap: Prescriptive IB for LLM Architecture

The uses of IB in Section 6.1 through Section 6.3 suggest a design question. Once next-token prediction fixes the relevance variable, what should the encoder preserve and what should the decoder learn? In the architecture of Chapter 3, Attention selects information from the prefix. The FFN transforms that information into features for predicting a token. We can assess the two stages separately by asking how well an ideal decoder could predict from the same representation, then measuring how closely the actual decoder approaches it.

This gives IB a prescriptive role. It specifies objectives for the two modules. Whether a particular Attention mechanism and FFN can attain them depends on the available representations and the family of output distributions. Other encoder–decoder architectures can be judged by the same criteria.

## 6.5. Information Bottleneck for Semantic Vectorization

For prediction we fix a rate budget $R$ and ask how much information about $Y$ a representation can retain. In this formulation $R$ limits information about $X$. In the original formulation of Section 6.1 it specifies the required information about $Y$.

**Definition 6.5.1** (Prediction-Oriented Information Bottleneck): Fix the data law $\mathbb{P}(X, Y)$. Each encoder $\mathbb{P}(V \mid X)$ induces the joint law $\mathbb{P}(X, Y)\mathbb{P}(V \mid X)$, so $Y \to X \to V$. The prediction-oriented bottleneck problem is

$$
\begin{aligned}
\max_{\mathbb{P}(V \mid X)} \quad & I(V; Y) \\
\text{s.t.} \quad & I(X; V) \leq R,
\end{aligned}
\tag{150}
$$

where $R > 0$ is the **compression budget**. Its Lagrangian relaxation is

$$
\mathcal{L}(\mathbb{P}(V \mid X)) = I(V; Y) - \lambda I(X; V), \tag{151}
$$

with multiplier $\lambda \geq 0$ controlling the trade-off between prediction and compression.

**Which way do the arrows point?** The encoder observes only $X$, so $I(V; Y \mid X) = 0$. Expanding $I(X, V; Y)$ in both orders gives

$$
I(X; Y) = I(V; Y) + I(X; Y \mid V).
$$

The final term measures the information about the target lost in encoding. Imposing $X \to V \to Y$ on these same data would set the loss to zero before the optimization. The distinction matters for a one-bit source. If $Y = X$ is a fair bit and $R < 1$, no admissible encoder can retain the whole bit, since $I(V; Y) = I(V; X) \leq R$. A decoder that generates a new output from $V$ has its own Markov chain.

**What is already known?** In Definition 3.2.4.1 the source is the prefix $X_{1:i}$, the representation is $\boldsymbol{C}_i$, and the target is the whole continuation $X_{i+1:N}$. The predictor also has the earlier codes $\boldsymbol{C}_{1:i-1}$. This suggests two questions.

- How many bits about the prefix does the current code carry?
- How much does that code reduce the optimal expected log loss on the continuation once the earlier codes are available?

The first quantity is subject to a rate budget. The second defines relevance. Only the relevance term conditions on the earlier codes.

**Definition 6.5.2** (Sequential Information Bottleneck for Semantic Vectorization): At step $1 \leq i < N$, fix the preceding encoders and their joint law with the sequence. Generate $\boldsymbol{C}_i$ from $X_{1:i}$ alone, using fresh randomness for a stochastic encoder. The **sequential information bottleneck** solves

$$
\begin{aligned}
\max_{\mathbb{P}(\boldsymbol{C}_i \mid X_{1:i})} \quad & I\big(X_{i+1:N}; \boldsymbol{C}_i \mid \boldsymbol{C}_{1:i-1}\big) \\
\text{s.t.} \quad & I(X_{1:i}; \boldsymbol{C}_i) \leq R_i,
\end{aligned}
\tag{152}
$$

where $R_i > 0$ is a rate budget in bits. Its Lagrangian relaxation is

$$
\mathcal{L}_i(\mathbb{P}(\boldsymbol{C}_i \mid X_{1:i})) = I\big(X_{i+1:N}; \boldsymbol{C}_i \mid \boldsymbol{C}_{1:i-1}\big) - \lambda_i I(X_{1:i}; \boldsymbol{C}_i), \tag{153}
$$

with multiplier $\lambda_i \geq 0$ controlling the per-position trade-off between prediction (relevance) and compression.

The conditional data-processing inequality and the chain rule give

$$
\begin{aligned}
I\big(X_{i+1:N}; \boldsymbol{C}_i \mid \boldsymbol{C}_{1:i-1}\big) &\leq I(X_{1:i}; \boldsymbol{C}_i \mid \boldsymbol{C}_{1:i-1}) \\
&= I(X_{1:i}; \boldsymbol{C}_i) - I(\boldsymbol{C}_{1:i-1}; \boldsymbol{C}_i).
\end{aligned}
$$

Given the prefix, the new code is independent of both the earlier codes and the future. This gives the inequality and makes $I(\boldsymbol{C}_{1:i-1}; \boldsymbol{C}_i \mid X_{1:i})$ vanish in the equality. If the encoder repeats a fair bit already encoded deterministically from the prefix, it uses one bit of rate. The earlier codes account for that entire bit and the incremental gain is zero.

**Corollary 6.5.1** (Finite-Precision Encoders and Sequential IB): Fix $b$, a width $\kappa$, and the earlier codes. Set $R_i = \kappa b$ in Definition 6.5.2.

1. Any stochastic or deterministic encoder into $\mathbb{S}_b^{\kappa-1}$ satisfies $I(X_{1:i}; \boldsymbol{C}_i) \leq \kappa b$.
2. Restricting Definition 6.5.2 to deterministic maps into this codebook gives exactly the step-wise objective in Definition 3.2.4.1. For the same earlier codes,

$$
\begin{aligned}
&\max_{f_i: \Omega^i \to \mathbb{S}_b^{\kappa-1}} I\big(X_{i+1:N}; f_i(X_{1:i}) \mid \boldsymbol{C}_{1:i-1}\big) \\
&\quad \leq \sup_{\mathbb{P}(\boldsymbol{C}_i \mid X_{1:i}): I(X_{1:i}; \boldsymbol{C}_i) \leq \kappa b} I\big(X_{i+1:N}; \boldsymbol{C}_i \mid \boldsymbol{C}_{1:i-1}\big).
\end{aligned}
\tag{154}
$$

*Proof*: For the first claim,

$$
I(X_{1:i}; \boldsymbol{C}_i) \leq H(\boldsymbol{C}_i) \leq \log_2 \left| \mathbb{S}_b^{\kappa-1} \right| \leq \kappa b.
$$

For the second, each deterministic map on the left is feasible on the right by the first claim. Both objectives evaluate that map with exactly the same side information. Taking a supremum over the larger class proves the inequality. ■

**What the rate bound guarantees.** Corollary 6.5.1 compares optimal values. An individual encoder can do worse. At $\kappa = \kappa^*(\delta)$ the finite codebook admits a step-wise optimal family within $\delta$ bits of the full-prefix gain at every step. A model of width $\kappa_{\mathrm{rep}}$ need not realize this gain, even when $\kappa_{\mathrm{rep}} = \kappa^*(\delta)$.

**Remark 6.5.1** (What CPC measures in the sequential bottleneck): In Subsection 3.2.5, the InfoNCE bound [21], [93] concerns $I(X_{i+k}; \boldsymbol{C}_i)$. The relevance term in Definition 6.5.2 asks how much $\boldsymbol{C}_i$ improves prediction of the whole continuation given the earlier codes.

In the Paris and Rome example, the code uses one bit of rate and gives an InfoNCE bound of approximately $0.292$ bits in both cases. If the earlier codes identify the city, the relevance is zero and $\mathcal{L}_i = -\lambda_i$. If they reveal nothing, the relevance is one bit and $\mathcal{L}_i = 1 - \lambda_i$. The contrastive score cannot distinguish these two cases.

Compare the optimal expected log losses for the same target given $\boldsymbol{C}_{1:i-1}$ and given $\boldsymbol{C}_{1:i}$ to measure relevance directly.

In the next section the decoder predicts a single token from one prefix representation. The earlier codes are no longer a separate input.

## 6.6. Semantic Information Distillation in Transformers

If the answer in the training text is “Paris”, the loss depends on the probability assigned to Paris, even if the model samples “Rome”. This distinction matters when applying the information bottleneck to language models [55], [191].

Fix the reference law $\mathbb{P}^{\mathrm{h}}$ of a prefix $X$ and its observed next token $Y^{\mathrm{h}}$. Write $V$ for the representation and $Y$ for a draw from the decoder on the same vocabulary. The encoder sees only the prefix. The decoder sees only the state. At one step the joint law factors as

$$\mathbb{P}^{\mathrm{h}(x,y^{\mathrm{h}})} \, \mathbb{P}(v \mid x) \, \mathbb{Q}(y \mid v).$$

This gives $Y^{\mathrm{h}} \to X \to V \to Y$. The relevance variable of Definition 6.5.1 is $Y^{\mathrm{h}}$.

**Why condition on the state?** Return to the two cities in Section 2.5. Suppose the correct city is equally likely to be Paris or Rome, and $V$ identifies it. One decoder puts probability $0.9$ on the correct city. A second swaps the two probabilities. Both generate Paris and Rome equally often.

| Decoder | $\mathbb{P}(Y = \mathrm{Paris})$ | Log loss per token |
| --- | --- | --- |
| Correct city favored | $0.5$ | $-\log_2 0.9 \approx 0.152$ bits |
| Probabilities swapped | $0.5$ | $-\log_2 0.1 \approx 3.322$ bits |

Scoring the output marginals alone would give both decoders a loss of one bit. Conditioning on $V$ makes the difference visible.

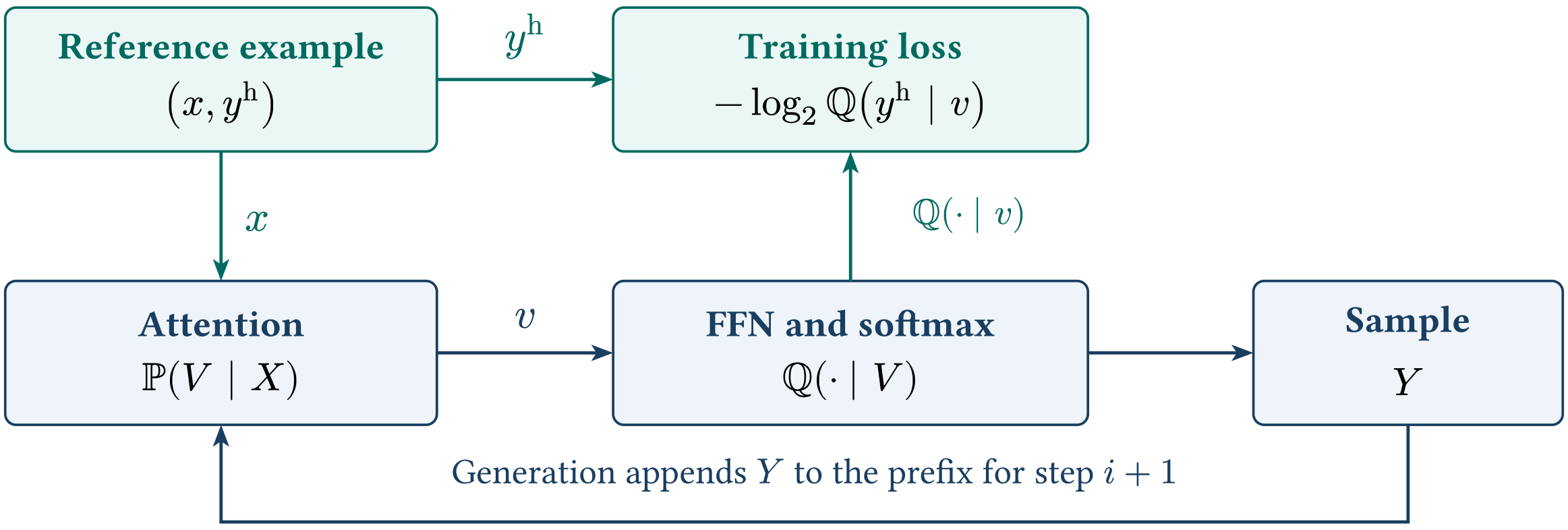

Fig. 7: At step $i$, $X$ is the prefix, $V = \tilde{V}_i$, $Y^{\mathrm{h}} = \boldsymbol{U}_i^{\mathrm{h}}$ and $Y = \boldsymbol{U}_i$. The upper path scores a reference token. The feedback path is used during generation.

**Definition 6.6.1** (Semantic Information Distillation): On finite alphabets, write $H(\mathbb{P}^{\mathrm{h}}; \mathbb{Q}) = \mathbb{E}[-\log_2 \mathbb{Q}(Y^{\mathrm{h}} \mid V)]$ for the expected conditional log loss. We evaluate the decoder at the observed token and average over the data and the encoder. For a budget $R \geq 0$ the problem is

$$\inf_{\mathbb{P}(V \mid X), \mathbb{Q}(Y \mid V)} H(\mathbb{P}^{\mathrm{h}}; \mathbb{Q}) \quad \text{subject to} \quad I(X; V) \leq R. \tag{155}$$

At a fixed multiplier $\lambda \geq 0$ the Lagrangian, up to the constant $-\lambda R$, is

$$\mathcal{L}_{\mathrm{SID}} = H(\mathbb{P}^{\mathrm{h}}; \mathbb{Q}) + \lambda I(X; V). \tag{156}$$

**Two uses of the same decoder.** In Fig. 7, Attention with parameters $\mathcal{P}_{\mathrm{Attn}} = \{\boldsymbol{W}_{\mathrm{q}}, \boldsymbol{W}_{\mathrm{k}}, \boldsymbol{W}_{\mathrm{v}}\}$ maps the prefix to $\tilde{V}_i$. The FFN with parameters $\mathcal{P}_{\mathrm{FFN}} = \{\mathcal{W}, \mathcal{B}\}$ applies $\Psi_{\mathrm{FFN}}$ and the output layer of Definition 3.3.1 to produce a distribution over tokens. Write $\mathcal{P} = \mathcal{P}_{\mathrm{Attn}} \cup \mathcal{P}_{\mathrm{FFN}}$. For any token vector $\boldsymbol{u}$, the decoder assigns probability

$$\mathbb{Q}_i(\boldsymbol{u} \mid \tilde{V}_i) = \mathbb{P}(\boldsymbol{U}_i = \boldsymbol{u} \mid \tilde{V}_i; \mathcal{P}_{\mathrm{FFN}}).$$

**Lemma 6.6.1** (Reference and Generation Laws): At a fixed step $n < i \leq N$, suppose the encoder uses only the prefix and the decoder uses only $\tilde{V}_i$. With independent sampling randomness, the two laws give

$$\begin{aligned} \text{Reference} \quad & \boldsymbol{U}_i^{\mathrm{h}} \to \boldsymbol{U}_{1:i-1}^{\mathrm{h}} \to \tilde{V}_i, \\ \text{Generation} \quad & \boldsymbol{U}_{1:i-1} \to \tilde{V}_i \to \boldsymbol{U}_i. \end{aligned} \tag{157}$$

*Proof*: Given the reference prefix, the encoder has no further access to the label. Given $\tilde{V}_i$, the sampler has no further access to the prefix. These are the two conditional independences. ■

**Teacher forcing.** At every step feed the reference prefix, including the prompt, to the encoder. With the normalization of Definition 4.2.2.1, the population objective is

$$\mathcal{L}_{\mathrm{NTP}(\mathcal{P})} = -\frac{1}{N} \sum_{i=n+1}^{N} \mathbb{E}^{\mathrm{h}} \left[ \log_2 \mathbb{Q}_i \left( \boldsymbol{U}_i^{\mathrm{h}} \mid \tilde{V}_i \right) \right]. \tag{158}$$

For the deterministic Attention map of Definition 3.3.1 this is the cross-entropy in Subsection 4.2.2. With a randomized encoder the expectation also averages over its draws. This scores the decoder after each draw, as in Definition 6.6.1. Averaging the probabilities before taking the log can give a smaller loss by Jensen's inequality.

**Theorem 6.6.1** (Optimal Semantic Information Distillation): Fix the data law. Suppose every admissible encoder admits a decoder matching the label distribution given its state. For that encoder the unique optimal decoder law on the support of $V$ is

$$\mathbb{Q}^*(y \mid v) = \mathbb{P}\left(Y^{\mathrm{h}} = y \mid V = v\right).$$

At a fixed rate budget, the optimal encoders in Definition 6.6.1 maximize $I\left(V; Y^{\mathrm{h}}\right)$ over the same feasible class. With all encoders allowed this is Definition 6.5.1.

*Proof*: **Fix the encoder.** It determines the joint law of $\left(V, Y^{\mathrm{h}}\right)$. Conditioning on $V$ and expanding the expected log loss yields

$$\begin{aligned} H\left(\mathbb{P}^{\mathrm{h}}; \mathbb{Q}\right) = {} & H\left(Y^{\mathrm{h}} \mid V\right) \\ & + \mathbb{E}_V D_{\mathrm{KL}}\left(\mathbb{P}\left(Y^{\mathrm{h}} \mid V\right) \parallel \mathbb{Q}(Y \mid V)\right). \end{aligned} \tag{159}$$

The KL term is nonnegative. It vanishes exactly when the two conditional distributions agree almost surely. This proves the decoder claim.

**Optimize the encoder.** The data chain $Y^{\mathrm{h}} \to X \to V$ gives

$$\begin{aligned} H\left(Y^{\mathrm{h}} \mid V\right) &= H\left(Y^{\mathrm{h}}\right) - I\left(V; Y^{\mathrm{h}}\right) \\ &= H\left(Y^{\mathrm{h}} \mid X\right) + I\left(X; Y^{\mathrm{h}} \mid V\right). \end{aligned} \tag{160}$$

The second line measures the cost of discarding useful information. Let $\mathcal{E}_R$ be the nonempty set of admissible encoders with $I(X; V) \leq R$. Then

$$\inf_{\mathbb{P}(V \mid X) \in \mathcal{E}_R} \min_{\mathbb{Q}(Y \mid V)} H\left(\mathbb{P}^{\mathrm{h}}; \mathbb{Q}\right) = H\left(Y^{\mathrm{h}}\right) - \sup_{\mathbb{P}(V \mid X) \in \mathcal{E}_R} I\left(V; Y^{\mathrm{h}}\right). \tag{161}$$

The identity holds even if no encoder attains the supremum. ■

$$\underbrace{H\left(\mathbb{P}^{\mathrm{h}}; \mathbb{Q}\right)}_{\text{Log loss}} = \underbrace{H\left(Y^{\mathrm{h}} \mid X\right)}_{\text{Reference entropy}} + \underbrace{I\left(X; Y^{\mathrm{h}} \mid V\right)}_{\text{Encoder loss}} + \underbrace{\mathbb{E}_V D_{\mathrm{KL}}\left(\mathbb{P}\left(Y^{\mathrm{h}} \mid V\right) \parallel \mathbb{Q}(Y \mid V)\right)}_{\text{Decoder mismatch}}$$

**What if we penalize the rate?** At any fixed $\lambda \geq 0$, the same decoder calculation gives

$$\min_{\mathbb{Q}(Y \mid V)} \mathcal{L}_{\mathrm{SID}} = H\left(Y^{\mathrm{h}}\right) - \left[I\left(V; Y^{\mathrm{h}}\right) - \lambda I(X; V)\right]. \tag{162}$$

Thus the penalized problem maximizes the prediction-oriented IB objective at that multiplier. Recovering a particular constrained optimum requires a supporting multiplier at its rate. Ordinary log loss alone corresponds to $\lambda = 0$.

**What if the decoder is restricted?** The smallest expected KL term in Eqn. (159)° can depend on the encoder. An FFN with limited capacity can therefore change the ranking of two encoders.

For example, a decoder that always outputs the uniform distribution on two tokens incurs one bit of loss even if its input specifies the answer. A softmax with finite logits has a different limitation. It gives every token positive probability, so it can approach a deterministic target with an unbounded logit gap but cannot realize that target exactly. If the decoder KL has infimum zero for every encoder, Theorem 6.6.1 still gives the correct infimum of the loss.

**Predicting one bit.** Let the prefix $X = (A, B)$ contain two independent fair bits, and let $Y^{\mathrm{h}} = A$. With an unrestricted decoder, Eqn. (160)° gives the following values in bits.

| $V$ | Rate | Relevance | Best log loss | Penalized loss |
| --- | --- | --- | --- | --- |
| $A$ | 1 | 1 | 0 | $\lambda$ |
| $B$ | 1 | 0 | 1 | $1 + \lambda$ |
| $(A, B)$ | 2 | 1 | 0 | $2\lambda$ |

The first two rows have the same rate and different predictive value. The first and third attain the same log loss. A one-bit budget excludes the third row. A positive penalty favors the first over the third. Cross-entropy alone leaves them tied.

**Definition 6.6.2** (Sequential Semantic Information Distillation for Transformers): Fix the horizon and token representation. Share encoder and decoder parameters across positions. At each step the decoder sees a single state of width $\kappa_{\mathrm{rep}}$. In the finite-precision model of Subsection 3.2.4, the training problem is

$$\begin{aligned} \inf_{\mathcal{P}_{\mathrm{Attn}}, \mathcal{P}_{\mathrm{FFN}}} \quad & \mathcal{L}_{\mathrm{NTP}(\mathcal{P})} \\ \text{subject to} \quad & \tilde{V}_i \in \mathbb{R}_b^{\kappa_{\mathrm{rep}}}, \quad n < i \leq N. \end{aligned} \tag{163}$$

At each step the alphabet has at most $2^{\kappa_{\mathrm{rep}} b}$ elements. As in Corollary 6.5.1, this implies

$$I\left(\boldsymbol{U}_{1:i-1}^{\mathrm{h}}; \tilde{V}_i\right) \leq H\left(\tilde{V}_i\right) \leq \kappa_{\mathrm{rep}} b.$$

This is a rate ceiling. A smaller explicit budget $R_i$ can be imposed by further restricting the encoder class.

**Corollary 6.6.1** (Transformer Training as a Restricted Information Bottleneck): Suppose that for every admissible shared encoder a single admissible decoder can realize the reference conditional law given $\tilde{V}_i$ at every position simultaneously. Then minimizing Eqn. (158)° in Definition 6.6.2 maximizes

$$\frac{1}{N} \sum_{i=n+1}^{N} I\left(\tilde{V}_i; \boldsymbol{U}_i^{\mathrm{h}}\right)$$

over the admissible shared encoders. A sum maximizer is optimal at every position separately if the individual maxima are jointly attainable.

*Proof*: Apply Theorem 6.6.1 at each position. The assumed common decoder eliminates all the KL terms simultaneously. The remaining loss is the constant $\frac{1}{N} \sum_{i=n+1}^{N} H\left(\boldsymbol{U}_i^{\mathrm{h}}\right)$ minus the displayed sum. If the sum of individual maxima is attainable, each summand must reach its own maximum. ■

**Why sharing matters.** Suppose two positions produce the same state $v$ and the decoder receives no position index. The reference token is always Paris at the first position and Rome at the second. Each position separately permits zero loss. A single decoder must use the same distribution at $v$. With equal weights its best prediction assigns probability $\frac{1}{2}$ to each city and incurs one bit per prediction.

Choose $J$ uniformly from $n+1, \ldots, N$, independently of the data and encoding. The extra loss per prediction of an optimal shared decoder over separate optimal decoders is

$$H\left(\boldsymbol{U}_J^{\mathrm{h}} \mid \tilde{V}_J\right) - H\left(\boldsymbol{U}_J^{\mathrm{h}} \mid \tilde{V}_J, J\right) = I\left(\boldsymbol{U}_J^{\mathrm{h}}; J \mid \tilde{V}_J\right).$$

This is the price of hiding the position from the decoder. It vanishes if the state determines the position, or whenever the label and position are conditionally independent given the state. A restricted FFN can incur further loss.

**Relation to directed information.** In Chapter 3 the model generates tokens autoregressively. For fixed parameters and the prompt law of Definition 4.2.2.1, Eqn. (94)° gives

$$I(\boldsymbol{U}_{1:n} \to \boldsymbol{U}_{n+1:N}; \mathcal{P}) = \sum_{i=n+1}^{N} I(\boldsymbol{U}_{1:n}; \boldsymbol{U}_i \mid \boldsymbol{U}_{n+1:i-1}; \mathcal{P}). \tag{164}$$

Under the generation law in Lemma 6.6.1 the chain rule also yields

$$\begin{aligned}
& I\left(\boldsymbol{U}_{1:n}; \tilde{V}_i \mid \boldsymbol{U}_{n+1:i-1}\right) - I(\boldsymbol{U}_{1:n}; \boldsymbol{U}_i \mid \boldsymbol{U}_{n+1:i-1}) \\
& \quad = I\left(\boldsymbol{U}_{1:n}; \tilde{V}_i \mid \boldsymbol{U}_{n+1:i}\right) \geq 0.
\end{aligned}$$

Equality holds exactly when the emitted tokens through step $i$ leave the state with no further information about the prompt.

At the population floor, Theorem 4.2.2.1 identifies the directed information under the fitted law with that under the reference law. This does not imply equality in data processing or maximal prompt transmission.

**A noisy next token.** Let the prompt be a fair bit, copied exactly into the state. The reference token flips the bit with probability $\frac{1}{4}$, and the decoder samples from this exact law. The state carries one bit about the prompt. The sampled token carries only $1 - H\left(\frac{1}{4}, \frac{3}{4}\right) \approx 0.189$ bits, where $H\left(\frac{1}{4}, \frac{3}{4}\right)$ is the binary entropy. The decoder attains the minimum log loss. The gap is about $0.811$ bits. Reducing the flip probability to $0.05$ would transmit more prompt information while increasing the expected log loss on the reference data.

**Remark 6.6.1** (Scope and Relation to the Information Bottleneck Debate): The argument is variational. It makes no claim about a fitting phase followed by a compression phase during training [54], [180]. Activation functions and binning affect measured information trajectories [181]. Deterministic networks on continuous inputs can also yield infinite mutual information [182], [183].

In Definition 6.6.1, finite alphabets keep the relevant information quantities finite. Stochastic token sampling concerns the generated output. It is unnecessary for finiteness of the training rate in the finite-precision model. Section 6.7 examines the attainable combinations of rate and predictive distortion.

## 6.7. The IB Frontier: Pre-training, RLHF, Temperature, and RAG

How accurately can a model predict the next token at a given encoding rate? Fix a position $i$, the reference law of the prefix $X = \boldsymbol{U}^{\mathrm{h}}_{1:i-1}$ and label $Y^{\mathrm{h}} = \boldsymbol{U}^{\mathrm{h}}_i$, and a class of encoder–decoder pairs $\mathcal{P}$. Write $V = \tilde{V}_i$ and let $\mathbb{Q}(\cdot \mid V)$ be the decoder law. Measure rate and excess log loss in bits,

$$
\begin{aligned}
R(\mathcal{P}) &= I(X; V), \\
D(\mathcal{P}) &= H\left(\mathbb{P}^{\mathrm{h}}; \mathbb{Q}\right) - H\left(Y^{\mathrm{h}} \mid X\right) \\
&= \mathbb{E}_{X,V} D_{\mathrm{KL}}\left(\mathbb{P}^{\mathrm{h}(\cdot \mid X)} \parallel \mathbb{Q}(\cdot \mid V)\right).
\end{aligned}
\tag{165}
$$

By Eqn. (159)° and Eqn. (160)°, $D$ is the sum of the information $I\left(X; Y^{\mathrm{h}} \mid V\right)$ lost by the encoder and the decoder's expected KL mismatch. The **IB frontier** gives the lowest distortion at each feasible budget,

$$
\begin{aligned}
D^*(R) &= \inf_{\mathcal{P}: R(\mathcal{P}) \leq R} D(\mathcal{P}), \\
\mathcal{C}_{RD} &= \{(R, D^*(R)) : R \ \text{ feasible}\}.
\end{aligned}
\tag{166}
$$

A larger budget keeps every previously feasible model, so $D^*$ is nonincreasing. It can have flat intervals. The map $\Pi_{RD} : \mathcal{P} \mapsto (R(\mathcal{P}), D(\mathcal{P}))$ records what a model actually achieves. Its preimage $\mathcal{C}_{\mathcal{M}} = \Pi_{RD}^{-1}(\mathcal{C}_{RD})$ consists of the models attaining the frontier at their own rates. An infimum need not be attained. Theorem 7.1.1 addresses local smoothness.

### 6.7.1. Pre-training at a Fixed Rate Budget

**Proposition 6.7.1.1** (From Excess Training Loss to a Frontier Gap): Suppose a feasible model $\mathcal{P}$ has population cross-entropy within $\varepsilon$ of the finite infimum at budget $R$. Then

$$0 \leq D(\mathcal{P}) - D^*(R(\mathcal{P})) \leq D(\mathcal{P}) - D^*(R) \leq \varepsilon.$$

In particular, any exact minimizer belongs to $\mathcal{C}_{\mathcal{M}}$.

*Proof*: Subtracting $H(Y^{\mathrm{h}} \mid X)$ leaves the optimization gap unchanged. Since $R(\mathcal{P}) \leq R$, the best distortion at the model's own rate is at least $D^*(R)$ and at most $D(\mathcal{P})$. ■

With $R = H(X)$ the budget is automatic. For shared parameters, use an aggregate budget and divide both sums by $N$, as in Eqn. (158)°. This bound gives no monotonicity along training iterates. At the population floor, Theorem 4.2.2.1 concerns directed information from prompt to answer. In the noisy-bit example of Section 6.6, the state retains one bit while the answer transmits only $0.189$ bits.

### 6.7.2. RLHF and the Cost of a Reward Constraint

What is the cost of a preference in reference log loss? Let $\overline{w}(\mathcal{P})$ be the mean reward $\mathbb{E}_{\mathcal{P}}[w(\boldsymbol{U}_{1:n} \to \boldsymbol{U}_{n+1:N})]$ under a fixed prompt law and the model's sampled answers. Continue to score $D$ on reference prefixes.

**Proposition 6.7.2.1** (Predictive Cost of a Reward Floor): For the same model class and feasible budgets,

$$D_W^*(R) = \inf_{\mathcal{P}: R(\mathcal{P}) \leq R, \overline{w}(\mathcal{P}) \geq W} D(\mathcal{P}) \geq D^*(R). \tag{167}$$

At fixed $R$, $D_W^*(R)$ is nondecreasing in $W$. If the constrained infimum is attained, equality holds exactly when some minimizer at budget $R$ meets the reward floor.

*Proof*: Raising the reward floor shrinks the feasible set. A minimizer common to both problems certifies equality. Conversely, under equality a constrained minimizer also solves the original problem. ■

**One prefix, two answers.** Suppose the reference law gives Paris and Rome equal probability. Reward Paris with one and Rome with zero. With a constant state, every decoder has rate zero. The floor requires $q = \mathbb{Q}(\text{Paris}) \geq W$. Log loss increases for $q > \frac{1}{2}$. At $W = 0.8$ the best decoder has $q = 0.8$, with excess loss $\log_2(1.25) \approx 0.322$ bits. Alignment can therefore move a model above the original frontier at unchanged rate.

At the same reward floor, Definition 4.2.2.2 minimizes directed information per sequence position. RLHF and direct preference optimization [145] can both leave the IB frontier.

### 6.7.3. Temperature and Decoder Entropy

Fix the reference prefixes, the encoder and the finite logits $z_{m(v)}$ of Definition 3.3.1. Draw $Y_T$ from the full softmax $\mathbb{Q}_{T(m \mid v)} \propto \exp\left(\frac{z_{m(v)}}{T}\right)$, with $T > 0$. This leaves both $I(X; V)$ and $I(V; Y^{\mathrm{h}})$ unchanged. What varies is the distribution of the sampled token.

**Proposition 6.7.3.1** (Temperature Increases Conditional Entropy): For a fixed state distribution, the conditional entropy in bits satisfies

$$\frac{\mathrm{d}H(Y_T \mid V)}{\mathrm{d}T} = \frac{\log_2 e}{T^3} \mathbb{E}_V \operatorname{Var}_{m \sim \mathbb{Q}_{T(\cdot \mid V)}} \left[ z_{m(V)} \right] \geq 0. \tag{168}$$

The derivative is positive if the logits differ at some state of positive probability. As $T \to \infty$ the decoder becomes uniform and $I(V; Y_T) \to 0$. As $T \downarrow 0$ it becomes uniform over the maximizing tokens at each state.

*Proof*: At fixed $v$, put $\beta = \frac{1}{T}$ and $A(\beta) = \log_2 \sum_m \exp\left(\beta z_{m(v)}\right)$. The entropy in bits is $A - \beta A'$. Its derivative in $\beta$ is $-\beta A''$, where $A''$ is the logit variance times $\log_2 e$. Apply the chain rule and average over $V$. Subtracting the largest logit before exponentiating gives the limits. ■

**Two states with the same greedy answer.** Let $V = X$ take two equally likely values $v_1, v_2$. The logits for Paris and Rome are $(1, 0)$ and $(3, 0)$ respectively. Use the decoder at $T = 1$ as the reference law. Write $q_j = \mathbb{Q}_{T(\text{Paris} \mid v_j)}$ and $D_T$ for the resulting distortion.

| $T$ | $q_1$ | $q_2$ | $H(Y_T \mid V)$ | $I(V; Y_T)$ | $D_T$ |
|---|---|---|---|---|---|
| $0^+$ | 1 | 1 | 0 | 0 | $\infty$ |
| 0.5 | 0.8808 | 0.9975 | 0.2760 | 0.0547 | 0.1290 |
| 1 | 0.7311 | 0.9526 | 0.5577 | 0.0723 | 0 |
| 2 | 0.6225 | 0.8176 | 0.8208 | 0.0346 | 0.0779 |
| $\infty$ | 0.5 | 0.5 | 1 | 0 | 0.4423 |

To check the table, let $h(q)$ denote binary entropy in bits. Then $H(Y_T \mid V)$ is the average of $h(q_1)$ and $h(q_2)$, while $H(Y_T) = h\left(\frac{q_1 + q_2}{2}\right)$. The last column averages the two KL divergences from the reference probabilities to the probabilities at $T$.

Greedy decoding always returns Paris. At any finite positive temperature the chance of Rome reveals something about the state. Uniform sampling erases that distinction again. Thus $I(V; Y_T) = H(Y_T) - H(Y_T \mid V)$ can rise and then fall, while the encoding rate stays at one bit. If all these temperatures are admissible, $T = 1$ alone matches the reference law and reaches the frontier at this rate.

**Scope.** This is a one-step comparison under teacher forcing. In a rollout, a change in temperature can change the distribution of later prefixes. Truncating the token set can also change the derivative in Proposition 6.7.3.1.

### 6.7.4. RAG and the Value of Side Information

Retrieval-augmented generation (RAG) [127] lets the encoder see $(X, K)$, where $K$ is the retrieved material. Fix a joint law of $(X, K, Y^{\mathrm{h}})$ with the original $(X, Y^{\mathrm{h}})$ marginal. The decoder still sees only $V$. Charge $I((X, K); V)$ for the representation and assume no separate retrieval cost.

For a fair comparison, subtract the same entropy $H(Y^{\mathrm{h}} \mid X, K)$ from both log losses. Write $D_0^*(R)$ and $D_{\mathrm{RAG}}^*(R)$ for the best excess losses without and with access to $K$. Their graphs give the two frontiers on this common scale.

**Proposition 6.7.4.1** (When Retrieval Can Be Ignored): Suppose every original encoder–decoder pair remains available with retrieval by ignoring $K$. Then at every feasible original budget,

$$D_{\mathrm{RAG}}^*(R) \leq D_0^*(R) = D^*(R) + I(K; Y^{\mathrm{h}} \mid X). \tag{169}$$

Positive conditional information alone does not guarantee a strict improvement.

*Proof*: An encoder that ignores $K$ draws $V$ from $X$ alone. Its rate is $I(X; V) + I(K; V \mid X) = I(X; V)$ and its log loss is unchanged. Taking infima proves the inequality. The difference between the two reference entropies gives the last term.

For a tie, take a constant prefix and let $K = Y^{\mathrm{h}}$ be a fair bit. At zero rate the state is independent of the bit. The minimum log loss is one bit in both systems. ■

**How much of the extra bit is usable?** Allow arbitrary stochastic encoders and decoders in this example. For $0 \leq R \leq 1$, reveal the bit with probability $R$ and emit an erasure symbol otherwise. This uses $R$ bits and leaves $1 - R$ bits of conditional entropy. No code can do better since $I(V; Y^{\mathrm{h}}) \leq R$. Thus the original frontier stays at one bit while the retrieval frontier falls to zero.

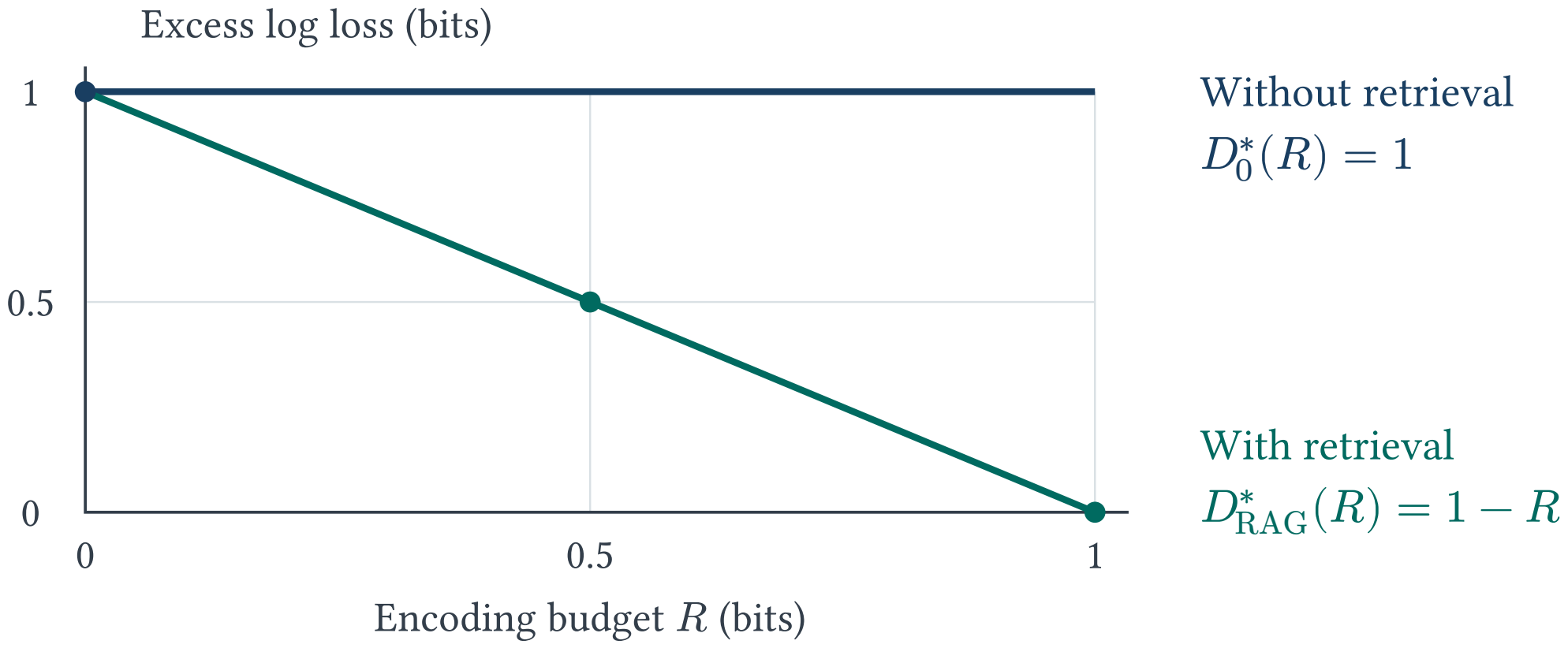

If $K$ is a fixed lookup from $X$, an unrestricted encoder can perform the lookup internally at the same rate. For a restricted model the lookup may make a previously inaccessible answer easy to predict. A context limit that forces the system to discard part of $X$ can invalidate the copying assumption.

### 6.7.5. Do the Four Operations Act Independently?

| Operation | What changes | What follows |
|---|---|---|
| Pre-training | Encoder and decoder | Loss gap bounds frontier gap |
| Alignment | Reward floor | Best loss cannot fall as $W$ rises |
| Temperature | Sampling probabilities | $H(Y_T \mid V)$ cannot fall as $T$ rises |
| Retrieval | Available information | Best loss cannot rise if optional |

These comparisons hold at a fixed encoding budget under the assumptions of the preceding propositions. When are the effects of two operations on the output law orthogonal?

**Theorem 6.7.5.1** (A Local Test for Orthogonality): On a fixed prefix distribution, let $p_{s,t}(y \mid x)$ be a smooth, positive family of next-token laws with base law $p_{0,0}$. Let $S_s, S_t$ be the two partial derivatives of $\log_2 p_{s,t}(Y \mid X)$ at the origin. The two changes are Fisher–Rao orthogonal exactly when the mixed derivative of the expected KL divergence in bits vanishes,

$$\left. \frac{\partial^2}{\partial s \partial t} \mathbb{E}_X D_{\mathrm{KL}}\big(p_{0,0}(\cdot \mid X) \parallel p_{s,t}(\cdot \mid X)\big) \right|_{s=t=0} = \frac{\mathbb{E}[S_s S_t]}{\log_2 e} = 0. \tag{170}$$

The score expectation uses the base law. The test applies to retrieval only after embedding the change in a smooth family on a common input space.

*Proof*: Differentiate $\sum_y p_{s,t}(y \mid x) = 1$ in both variables, using $\partial_s p = p(\partial_s \log_2 p)/(\log_2 e)$. At the origin, averaging over prefixes gives

$$-\mathbb{E}\big[\partial_s \partial_t \log_2 p_{s,t}(Y \mid X)\big]_{s=t=0} = \frac{\mathbb{E}[S_s S_t]}{\log_2 e}. \tag{171}$$

The left side is the mixed KL derivative. The right side is the Fisher–Rao inner product in the bit convention of Definition 7.1.1. ■

**An interaction with temperature.** For a binary decoder with logit gap $a$, let $B$ indicate Paris and $q = 1/(1 + \exp(-a/T))$ be its probability. The scores are $S_a = (B - q)(\log_2 e)/T$ and $S_T = -aS_a/T$. Their Fisher inner product is $-aq(1 - q)(\log_2 e)/T^3$, nonzero for $a \neq 0$. The fixed encoder in Proposition 6.7.3.1 therefore gives no guarantee of orthogonality.

**Does order matter?** Write $a_2 = \log_2(q/(1 - q))$ for the initial log odds. Multiplying the odds by $2^c$ adds $c$ to $a_2$. Applying this reward tilt before temperature scaling gives $\frac{a_2 + c}{T}$. Reversing the order gives $\frac{a_2}{T} + c$. These differ whenever $c \neq 0$ and $T \neq 1$. Orthogonality concerns local changes in a law. Order independence requires a separate check.

## 6.8. Model Compression under the Information Bottleneck Framework

A smaller model may lose predictive accuracy for two reasons. Its architecture may rule out a good predictor, or training may fail to find one the architecture can express. How much loss does the restriction itself impose?

**Definition 6.8.1** (IB-Constrained Compression): Keep the reference law of $(X, Y^{\mathrm{h}})$, the rate $R(\mathcal{P}') = I(X; V')$ and the distortion $D$ of Section 6.7. For a subclass $\mathcal{A}$ of the original encoder–decoder pairs, define the restricted frontier and the **architectural compression gap** at budget $R$ whenever both infima are finite,

$$D^*_{\mathcal{A}}(R) = \inf_{\mathcal{P}' \in \mathcal{A}, R(\mathcal{P}') \leq R} D(\mathcal{P}'), \quad \Delta_{\mathcal{A}}(R) = D^*_{\mathcal{A}}(R) - D^*(R). \tag{172}$$

The gap is nonnegative by inclusion. For a feasible compressed model $\mathcal{P}'$ of finite loss, adding and subtracting the restricted optimum gives

$$D(\mathcal{P}') - D^*(R) = \underbrace{\Delta_{\mathcal{A}}(R)}_{\text{Cost of the restriction}} + \underbrace{D(\mathcal{P}') - D^*_{\mathcal{A}}(R)}_{\text{Excess within the class}}. \tag{173}$$

The second term can reflect finite data, optimization error or training against a teacher whose predictions differ from the reference law.

**One bit, two frontiers.** Let $X$ be a fair bit with $\mathbb{P}(Y^{\mathrm{h}} = X \mid X) = 0.9$. Consider only encoders that reveal $X$ with probability $r$ and otherwise emit an erasure, independently of the bit. The rate is $r$ bits. On erasure the best prediction is uniform. On revelation the unrestricted decoder assigns $0.9$ to the revealed bit. Restrict the decoder to assign at most $0.7$ to either outcome.

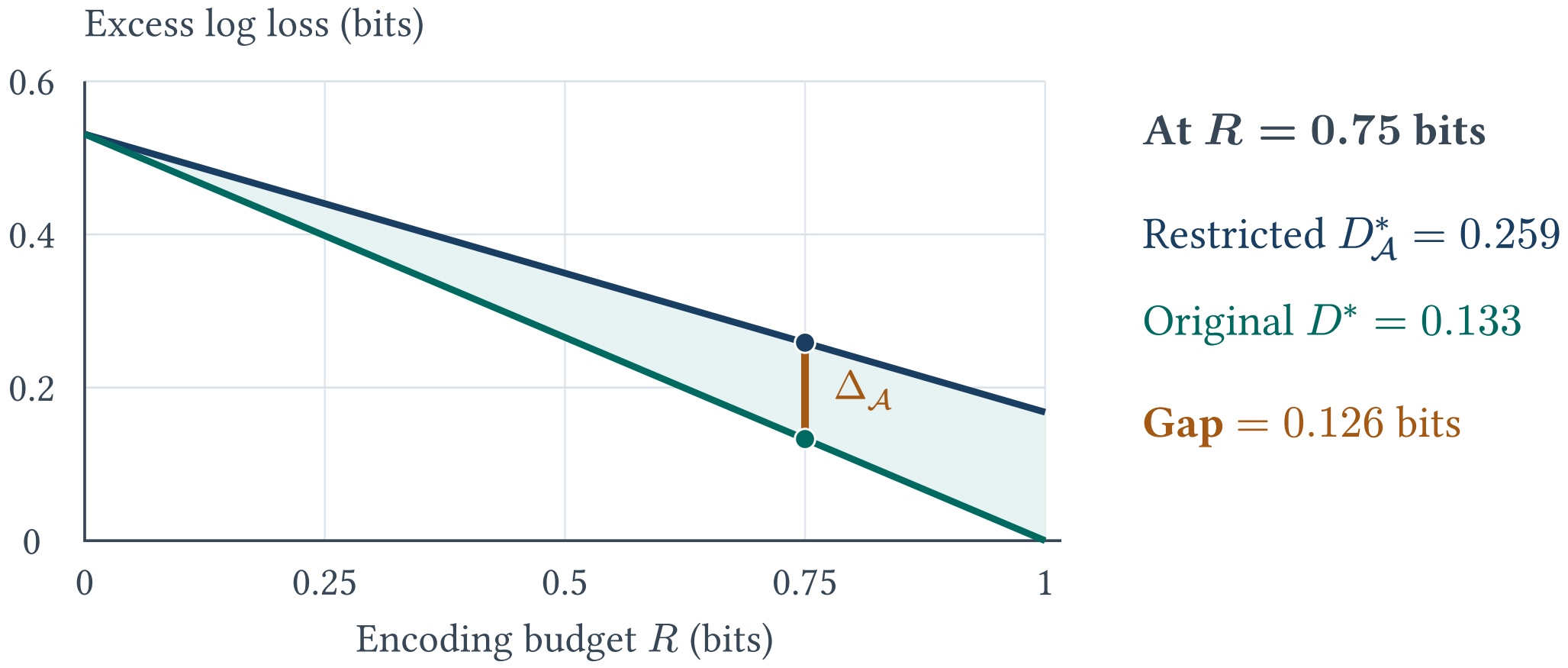

Let $d(p \parallel q)$ denote binary KL in bits. The losses on erasure and on a restricted reveal are $c = d(0.9 \parallel 0.5)$ and $d(0.9 \parallel 0.7)$ respectively. Both optima use $r = R$ for $0 \leq R \leq 1$, since a reveal is cheaper than an erasure. Hence

$$D^*(R) = (1 - R)c, \quad \Delta_{\mathcal{A}}(R) = R\, d(0.9 \parallel 0.7). \tag{174}$$

### 6.8.1. Quantization

Quantization limits the values a weight can take. Pruning limits which connections a model can use. Distillation supplies a training target for a chosen student class. We can combine the three, for instance by distilling a teacher into a sparse model with low-precision weights.

**Whose predictions should we preserve?** Fix a teacher $\mathcal{P}^\dagger$. For deterministic networks, write $\mathbb{Q}_\theta(\cdot \mid X)$ for the next-token law at parameters $\theta$, and let $\mathbb{Q}^\dagger$ denote the teacher law. At the same reference prefixes define the **teacher distortion** in bits by

$$D_\dagger(\theta') = \mathbb{E}_X D_{\mathrm{KL}}\big(\mathbb{Q}^\dagger(\cdot \mid X) \parallel \mathbb{Q}_{\theta'}(\cdot \mid X)\big). \tag{175}$$

A teacher that matches $\mathbb{P}^{\mathrm{h}(\cdot \mid X)}$ almost surely gives $D_\dagger = D$ on these models. An imperfect teacher can be copied exactly and still incur excess log loss on the reference data.

**Proposition 6.8.1.1** (Predictive Distortion under $b$-bit Weight Quantization): Let $\theta$ be the teacher weights and $\theta' = \mathcal{Q}_b(\theta)$ their quantized values. Use the full softmax at the same temperature $T > 0$. Assume each of the $N_{\text{params}}$ weights changes by at most $a\,2^{-b}$ and that, almost surely in $X$, the unscaled logits satisfy

$$\|z_{\theta'}(X) - z_\theta(X)\|_\infty \leq L\|\theta' - \theta\|_2. \tag{176}$$

Then

$$D_\dagger(\theta') \leq \frac{L^2 a^2 N_{\text{params}} \log_2 e}{2T^2}\, 2^{-2b}. \tag{177}$$

*Proof*: Fix $X$ and let $u = z_\theta(X)/T$, $h = (z_{\theta'}(X) - z_\theta(X))/T$. Along this line, the log-partition function is $f(t) = \log_2 \sum_m \exp(u_m + th_m)$. The conditional KL in bits is

$$f(1) - f(0) - f'(0) = \int_0^1 (1 - t) f''(t)\, \mathrm{d}t. \tag{178}$$

Under the softmax at $u + th$, $f''(t) = (\log_2 e)\operatorname{Var}(h_m) \leq (\log_2 e)\|h\|_\infty^2$. Integrating gives a factor of $\frac{1}{2}$. Use the logit bound and $\|\theta' - \theta\|_2^2 \leq N_{\text{params}} a^2 2^{-2b}$, then average over prefixes. ■

**What an extra bit buys.** With the same $a$, $L$ and $T$, one more bit per weight divides the bound by four. For weights in $[-a, a]$, rounding to the centers of $2^b$ equal bins gives the assumed error bound. A bound on the magnitude of the energies alone gives no such control over their sensitivity to the weights.

The precision of a **weight** and the precision of a **state coordinate** play different roles. The latter gives the rate ceiling in Definition 6.6.2. If the rounded model lies in $\mathcal{A}$ and satisfies $I(X; V') \leq R$, then $\Delta_{\mathcal{A}}(R) \leq D(\mathcal{P}') - D^*(R)$. When the teacher matches the reference law, the quantization bound therefore also bounds the architectural gap.

### 6.8.2. Structural Pruning

Does preserving the rate make pruning harmless? In the binary example take $V = X$ and let the decoder assign probability $q = 1/(1 + 2^{-\theta_k})$ to the revealed bit. Pruning replaces the teacher's base-two log odds $\theta_k = \log_2 9$ by zero.

| **Decoder** | $I(X; V)$ | $I(V; Y^{\mathrm{h}})$ | **Excess log loss** |
| --- | --- | --- | --- |
| Teacher ($q = 0.9$) | 1 bit | 0.531 bits | 0 bits |
| Pruned ($q = 0.5$) | 1 bit | 0.531 bits | 0.531 bits |

Both mutual informations stay fixed. The loss comes entirely from decoder mismatch in Eqn. (159)°. The two-bit example of Section 6.6 shows how an encoder can lose relevance at fixed rate.

**From a weight to a group.** To remove a group $G$ of weights or head gates, set $\delta_k = -\theta_k$ on $G$ and zero elsewhere. Before retraining, $D_\dagger(\theta + \delta)$ vanishes exactly when the two predictions agree on almost every reference prefix.

**Proposition 6.8.2.1** (Local Predictive Cost of Pruning): For finite prefix and token alphabets, assume positive, twice continuously differentiable conditional laws near the teacher weights $\theta$. Using the same bit convention as in Theorem 6.7.5.1, define

$$s_\theta(X, Y) = \nabla_\theta \log_2 \mathbb{Q}_\theta(Y \mid X), \quad \mathcal{I}(\theta) = \frac{\mathbb{E}_{X,Y}\left[s_\theta s_\theta^\top\right]}{\log_2 e}, \tag{179}$$

where $X$ follows the reference law and $Y$ is drawn from the teacher $\mathbb{Q}_\theta$. As $\delta \to 0$,

$$D_\dagger(\theta + \delta) = \frac{1}{2} \delta^\top \mathcal{I}(\theta) \delta + o(\|\delta\|_2^2). \tag{180}$$

*Proof*: The score has conditional mean zero by normalization. Applying the mixed derivative identity in the proof of Theorem 6.7.5.1 to each pair of coordinates gives the Hessian $\mathcal{I}(\theta)$ of the expected KL at the teacher. Taylor expansion in the second argument gives the result. ■

For a small deletion, the Fisher metric of Chapter 7 gives the estimate

$$D_\dagger(\theta + \delta) \approx \frac{1}{2} \theta_G^\top \mathcal{I}_{GG}(\theta) \theta_G. \tag{181}$$

Summing individual scores misses the cross terms within a head.

**How local is local?** For the base-two log odds, the score is $\mathbf{1}\{Y = X\} - q$, so $\mathcal{I}_{kk} = 0.09/(\log_2 e)$. The estimate is $\frac{0.09(\log_2 9)^2}{2 \log_2 e} \approx 0.313$ bits. Setting $\theta_k$ to zero costs 0.531 bits. For a large step, check the actual KL and the rate. Retraining can reduce the loss within the pruned class.

### 6.8.3. Knowledge Distillation

How much of the teacher's prediction can a student recover? Given $X$, draw a token $Y^\dagger$ from $\mathbb{Q}^\dagger(\cdot \mid X)$ and independently draw the student state $V_S$ from its encoder. Write $\mathbb{Q}_S(\cdot \mid V_S)$ for the student decoder.

**Theorem 6.8.3.1** (Predictive Loss under Soft-Label Distillation): At a common temperature, the population soft-label cross-entropy satisfies

$$
\begin{aligned}
\mathcal{L}_{\text{soft}} &= H(Y^\dagger \mid X) + D_\dagger(\mathcal{P}_S), \\
D_\dagger(\mathcal{P}_S) &= \mathbb{E}_{X, V_S} D_{\text{KL}}\big(\mathbb{Q}^\dagger(\cdot \mid X) \parallel \mathbb{Q}_S(\cdot \mid V_S)\big) \\
&= I(X; Y^\dagger \mid V_S) + \mathbb{E}_{V_S} D_{\text{KL}}\big(\mathbb{P}(Y^\dagger \mid V_S) \parallel \mathbb{Q}_S(\cdot \mid V_S)\big).
\end{aligned} \tag{182}
$$

For a fixed encoder, the best unrestricted decoder on the support of $V_S$ is $\mathbb{P}(Y^\dagger \mid V_S)$. The two terms in the last line vanish if and only if $\mathbb{Q}_S(\cdot \mid V_S) = \mathbb{Q}^\dagger(\cdot \mid X)$ almost surely under the joint law of $(X, V_S)$.

*Proof*: Average $-\log_2 \mathbb{Q}_S(Y^\dagger \mid V_S)$ first given $(X, V_S)$, then separately given $V_S$. The first expansion gives the teacher entropy plus the expected KL. The second gives $H(Y^\dagger \mid V_S)$ plus the decoder mismatch. Conditional independence gives $H(Y^\dagger \mid V_S) - H(Y^\dagger \mid X) = I(X; Y^\dagger \mid V_S)$. ■

**What can more data fix?** More data alone cannot remove an architectural gap. In the binary example a constant state costs at least $0.531$ bits even with unlimited data. If $V_S = X$ and the decoder caps each probability at $0.7$, the minimum is $0.168$ bits. Matching the teacher's predictions leaves the internal representation nonunique.

**Three meanings of a hard label.** A one-hot encoding retains the observed token. Its source determines the optimal unrestricted decoder.

| Training target | Optimal law given $V_S$ |
| --- | --- |
| Reference token $Y^{\text{h}}$ | The reference conditional law. |
| Teacher sample $Y^\dagger$ | The same law as with soft labels. |
| Most probable teacher token | The law of the selected class. |

For $V_S = X$, the two distinct soft targets reveal one bit about $X$. A sampled token reveals $0.531$ bits. Yet with repeated independent samples at each prefix, hard-label frequencies recover the same probabilities. Given $(X, V_S)$, the soft loss [192] is the expected loss over teacher samples. For a fixed student with finite loss variance, this removes label sampling noise.

**From prediction to width.** If $D_\dagger(\mathcal{P}_S) \leq \varepsilon$, the chain rule and data processing imply

$$
I(X; Y^\dagger) - \varepsilon \leq I(V_S; Y^\dagger) \leq I(X; V_S) \leq \kappa_{\text{rep}} b, \tag{183}
$$

where $\kappa_{\text{rep}}$ is the width of the student state $V_S$ at $b$ bits per coordinate. This necessary condition connects distillation to Section 6.9.

## 6.9. Hidden Dimension and Scaling Laws from the IB Perspective

How many coordinates does the decoder's single input $V$ need? Fix the law of $(X, Y^{\mathrm{h}})$ and the model class of Section 6.7. Rate and excess log loss $D$ are in bits.

**Definition 6.9.1** (Minimum Rate for a Predictive Target): For $\varepsilon \geq 0$, define

$$R_{\min}(\varepsilon) = \inf_{\mathcal{P}: D(\mathcal{P}) \leq \varepsilon} I(X; V). \tag{184}$$

An empty feasible set gives $R_{\min}(\varepsilon) = +\infty$. This complements $D^*(R)$ by fixing distortion and minimizing rate.

**Proposition 6.9.1** (Hidden Dimension Lower Bound): Suppose a model in this class achieves $D(\mathcal{P}) \leq \varepsilon$ with a state $V$ of $\kappa_{\mathrm{rep}}$ coordinates, each taking at most $2^b$ values. Then

$$\kappa_{\mathrm{rep}} b \geq R_{\min}(\varepsilon) \geq \max\{0, I(X; Y^{\mathrm{h}}) - \varepsilon\}. \tag{185}$$

The bound is necessary. A given decoder or training procedure may fall short.

*Proof*: The finite state alphabet gives $I(X; V) \leq H(V) \leq \kappa_{\mathrm{rep}} b$. Feasibility gives $R_{\min}(\varepsilon) \leq I(X; V)$. For every feasible pair, Eqn. (159)° and Eqn. (160)° give

$$\varepsilon \geq D(\mathcal{P}) \geq I(X; Y^{\mathrm{h}} \mid V) = I(X; Y^{\mathrm{h}}) - I(V; Y^{\mathrm{h}}). \tag{186}$$

By data processing, $I(V; Y^{\mathrm{h}}) \leq I(X; V)$. Take the infimum over feasible pairs and use nonnegativity of rate. ■

**When must width grow?** For a first-order Markov source, if the model can match the next-token law from the last token alone, $R_{\min}(0) \leq H(U_{i-1}^{\mathrm{h}}) \leq \log_2 M$. If all $M^{i-1}$ equally likely prefixes have distinct next-token laws, $V$ must distinguish them for exact prediction. With unrestricted encoders and decoders, $R_{\min}(0) = (i-1) \log_2 M$. For $M = 2$, this requires $\kappa_{\mathrm{rep}} b \geq i - 1$, yet $\kappa^*(0) = 1$ in Definition 3.2.4.1 because one sign per step preserves the prefix when all codes are available. Growth at fixed $\varepsilon > 0$ remains a separate question.

**Precision and resolution.** For unit-range coordinates quantized into $2^b$ equal bins, $\sigma = 2^{-b}$ gives $b = \log_2(1/\sigma)$. A resolution scale alone gives no capacity bound without a range or cardinality bound. The entropy-based effective dimension of Definition 7.4.2.1 requires its own interpretation.

**From width to parameter count.** At fixed depth, vocabulary and layer proportions, dominant dense matrices give $N_{\mathrm{params}} \propto (\kappa_{\mathrm{rep}})^2$. Loss scaling with parameters or data [193], [194] also depends on the reference law, approximation and optimization.

# 7. Architectural Optimality II: Fisher–Rao Geometry of Semantic Representations

**Position in the BIT–TOKEN Theory (Level B.2.2).** *Two interventions can change different parts of a model and still interact in their effect on prediction (Section 6.7). The Fisher–Rao metric measures this interaction through the conditional token laws (Theorem 6.7.5.1).*

*When do the configurations attaining the IB frontier form a smooth submanifold? On a regular patch, Section 7.1 splits updates into tangent and normal components. We derive natural gradient descent in Section 7.2. In Section 7.3 we ask how far a policy must move to meet a reward floor.*

*Which prefixes can share a state without increasing log loss? Section 7.4 derives the required rate, then asks when equal predictions form smooth level sets. This gives a test for directions that affect prediction. Chapter 8 and Chapter 9 examine how Attention and the FFN implement the encoder and decoder.*

**Notation in this chapter.** The symbols below are local to this chapter; global symbols are collected in the Notation section.

| Symbol | Description |
|---:|:---|
| $\Theta, \mathcal{P}$ | Parameter space and a model configuration $\mathcal{P} \in \Theta$. |
| $\Pi, \mathcal{M}$ | Prediction map and its image in the space of laws (Definition 7.1.1). |
| $g_{\mathrm{FR}}, \mathcal{I}(\mathcal{P})$ | Fisher–Rao metric on laws and its pullback in parameter coordinates. |
| $\mathcal{C}_{RD}, \mathcal{C}_{\mathcal{M}}$ | IB frontier and configurations attaining it at their own rates (Section 6.7). |
| $\nabla^{\mathrm{nat}}$ | Natural gradient in regular coordinates (Theorem 7.2.1). |
| $T_{\mathrm{pred}}$ | Conditional target law as a random class label (Definition 7.4.1.1). |
| $d_\sigma$ | Normalized entropy at resolution $\sigma$ (Definition 7.4.2.1). |
| $J_z, G_z$ | Prediction Jacobian and Fisher matrix at activation $z$ (Eqn. (211)°). |

## 7.1. The Fisher Metric and the IB-Optimal Set

Can we tell from a model's predictions whether it attains the IB frontier? Recall the noisy bit in Section 6.6. The prompt $X$ is a fair bit. The reference token $Y^{\mathrm{h}}$ differs from $X$ with probability $1/4$ for either input. The table gives the model's probabilities $q_x = \mathbb{P}(Y = 1 \mid X = x)$, rate $R = I(X; V)$ and excess log loss $D$ from Section 6.7.

| State | Predictions $(q_0, q_1)$ | $R$ (bits) | $D$ (bits) |
|:---|:---:|---:|---:|
| $V = 0$ | $(0.5, 0.5)$ | 0 | 0.189 |
| $V = X$ | $(0.5, 0.5)$ | 1 | 0.189 |
| $V = X$ | $(0.25, 0.75)$ | 1 | 0 |

The first two decoders ignore their state. A fair prediction is optimal at rate zero. At rate one, matching the reference law saves $1 - H(1/4, 3/4) \approx 0.189$ bits. The first two rows share predictions and the last two share a rate. Only the middle row misses the IB frontier.

**Definition 7.1.1** (Statistical Manifold of the Transformer): Fix a position, a finite prefix law $\mu$ and a finite vocabulary $\Omega$. For $\mathcal{P}$ in a smooth parameter space $\Theta$, average over the encoder to obtain $p_{\mathcal{P}}(y \mid x) = \mathbb{E}[\mathbb{Q}(y \mid V) \mid X = x]$. Define

$$\Pi(\mathcal{P}) = \left(p_{\mathcal{P}}(\cdot \mid x)\right)_{x \in \operatorname{supp}(\mu)}, \quad \mathcal{M} = \Pi(\Theta). \tag{187}$$

Assume $\Pi$ is smooth with positive probabilities. Where $\mathrm{d}\Pi$ has constant rank, the image of a sufficiently small neighborhood is a smooth **statistical manifold**.

At a law $p$, let $u, w$ be perturbations that each sum to zero over tokens at every prefix. The **Fisher–Rao metric** in bits is

$$g_{\mathrm{FR},p}(u, w) = (\log_2 e) \sum_{x \in \operatorname{supp}(\mu)} \mu(x) \sum_{y \in \Omega} \frac{u(y \mid x) w(y \mid x)}{p(y \mid x)}.$$

For $X \sim \mu$ and $Y \sim p_{\mathcal{P}}(\cdot \mid X)$, its pullback to parameter space has entries

$$s_j = \partial_{\mathcal{P}_j} \log_2 p_{\mathcal{P}}(Y \mid X), \quad \mathcal{I}_{jk}(\mathcal{P}) = \frac{\mathbb{E}_{X,Y}\left[s_j s_k\right]}{\log_2 e}. \tag{188}$$

At matching laws, $\mathcal{I}(\mathcal{P})$ is the Hessian of expected KL between output laws with respect to the second model’s parameters (Proposition 6.8.2.1). With a random encoder, $D$ scores each draw of $V$ before averaging (Eqn. (158)°). Near independence the metric gives the $\chi^2$ approximation in Eqn. (219)°.

**Proposition 7.1.1** (Geometry of Conditional Token Laws):

(i) **Metric.** The pullback is positive semidefinite with kernel $\ker \mathrm{d}\Pi_{\mathcal{P}}$. It is positive definite exactly when $\mathrm{d}\Pi_{\mathcal{P}}$ is injective.

(ii) **Geodesics.** On a smooth image patch the Levi-Civita connection determines parallel transport along a given curve and a local geodesic for each initial point and velocity.

(iii) **Duality.** On the full product of open probability simplices, the exponential and mixture connections $\nabla^{(\mathrm{e})}$, $\nabla^{(\mathrm{m})}$ are dual with respect to the Fisher metric [195]. A network family may be curved in the ambient affine coordinates.

*Proof*: (i) Chentsov’s theorem singles out the Fisher metric up to scale [11]. The product weights $\mu(x)$ are positive. Since $\partial_{\mathcal{P}_j} p_{\mathcal{P}} = p_{\mathcal{P}} s_j / (\log_2 e)$, every direction $v$ satisfies

$$v^\top \mathcal{I}(\mathcal{P}) v = g_{\mathrm{FR},\Pi(\mathcal{P})}(\mathrm{d}\Pi_{\mathcal{P}} v, \mathrm{d}\Pi_{\mathcal{P}} v).$$

This gives (i). For (ii), parallel transport and geodesics solve the initial value problems for the Levi-Civita connection.

(iii) At one prefix, use log odds $\theta_j = \log_2(p_j/p_M)$ for $j < M$ to remove the common logit shift. Then $\psi(\theta) = \log_2\left(1 + \sum_{j<M} 2^{\theta_j}\right)$ has gradient $(p_1, ..., p_{M-1})$. For two laws with log odds $\theta, \eta$, the KL divergence in bits takes the Bregman form

$$D_{\mathrm{KL}}(\mathbb{P}_\theta \parallel \mathbb{P}_\eta) = \psi(\eta) - \psi(\theta) - \langle \nabla\psi(\theta), \eta - \theta \rangle. \tag{189}$$

The Hessian at $\eta = \theta$ is the Fisher metric $\nabla^2\psi(\theta)$, so $\theta$ and $\nabla\psi(\theta)$ are dual affine coordinates. Averaging this Bregman identity over prefixes scales each mixture coordinate by the fixed weight $\mu(x)$, preserving duality (Section 7.3). ■

**Identifiability and rank.** The binary law $p_t(1) = \frac{1}{2} + t^3$ for $|t| < \frac{1}{2}$ determines $t$ uniquely, yet its Fisher information vanishes at zero. A continuous rescaling symmetry can also give a null direction. A discrete permutation of heads alone need not do so.

**Which configurations are optimal?** The set $\mathcal{C}_{\mathcal{M}} = \Pi_{RD}^{-1}(\mathcal{C}_{RD})$ in Section 6.7 consists of configurations. The opening table shows why $\Pi$ alone cannot identify its members. Choose a smooth parameter slice $U \subseteq \Theta$ on which $\Pi$ is a diffeomorphism onto its image. This selects one configuration per law and gives a positive-definite pullback $g$ on $U$.

**Theorem 7.1.1** (A Regular Patch of the IB-Optimal Set): Let $S = \mathcal{C}_{\mathcal{M}} \cap U$ be nonempty. Suppose a smooth map $\Phi = (\Phi_1, ..., \Phi_r) : U \to \mathbb{R}^r$ satisfies

$$S = \{\mathcal{P} \in U : \Phi(\mathcal{P}) = 0\}, \quad \operatorname{rank}(\mathrm{d}\Phi_{\mathcal{P}}) = r \ \text{ on } \ S. \tag{190}$$

Then $S$ is a Riemannian submanifold of codimension $r$ in $U$. At each $\mathcal{P} \in S$,

$$T_{\mathcal{P}}S = \ker \mathrm{d}\Phi_{\mathcal{P}}, \quad (T_{\mathcal{P}}S)^{\perp_g} = \operatorname{span}\{\nabla_g\Phi_a(\mathcal{P}) : 1 \le a \le r\}. \tag{191}$$

*Proof:* The regular level set theorem gives $T_{\mathcal{P}}S$ and its codimension. For $v \in T_{\mathcal{P}}U$,

$$\mathrm{d}(\Phi_a)_{\mathcal{P}}(v) = g_{\mathcal{P}}(\nabla_g\Phi_a(\mathcal{P}), v). \tag{192}$$

Thus the $r$ independent gradients are normal to $S$ and span its normal space. ■

**Why the hypothesis matters.** The nonnegative gap $D(\mathcal{P}) - D^*(R(\mathcal{P}))$ vanishes precisely on $S$ within $U$. At any differentiable interior minimum its differential is zero, so the gap fails the rank test.

**Two independent constraints.** Fix $V = X$ in the opening example. The rate is one bit for every $(q_0, q_1) \in (0, 1)^2$. With $d$ denoting binary KL in bits,

$$D(q_0, q_1) = \frac{1}{2}d(1/4 \parallel q_0) + \frac{1}{2}d(3/4 \parallel q_1).$$

Both terms must vanish to attain $D^*(1) = 0$. Thus $\Phi(q_0, q_1) = (q_0 - 1/4, q_1 - 3/4)$ defines the optimal set. Its Jacobian is the identity, so the unique optimum has codimension two.

**Proposition 7.1.2** (Decomposition of Parameter Updates): At $\mathcal{P} \in S$, every update $\Delta\mathcal{P} \in T_{\mathcal{P}}U$ has a unique orthogonal splitting under the positive-definite metric $g$,

$$\Delta\mathcal{P} = \Delta\mathcal{P}_{\text{tangent}} + \Delta\mathcal{P}_{\text{normal}}. \tag{193}$$

Projecting onto $T_{\mathcal{P}}S$ preserves all $r$ constraints to first order. The remainder lies in the span of the metric gradients in Theorem 7.1.1. For $r = 1$ this is a normal line. In the two-parameter example every update at the optimum is normal. In general, classifying a training step requires its actual direction (Theorem 6.7.5.1).

## 7.2. Natural Gradient and IB Optimization

Proposition 7.1.2 splits a step into tangent and normal components. How should we choose the step? For a small update $\delta$, the quadratic approximation to expected KL in bits is $\|\delta\|_g^2/2$ (Definition 7.1.1). At a fixed Fisher–Rao length, **natural gradient descent** [10] gives the largest first-order decrease in the chosen loss.

**Theorem 7.2.1** (Natural Gradient as Steepest Descent on the Manifold): Let $F$ be differentiable on the slice $U$ of Section 7.1, with metric $g$ and positive-definite Fisher matrix $\mathcal{I}(\mathcal{P})$. The **natural gradient** in these coordinates is

$$\nabla_{\mathcal{P}}^{\text{nat}} F = \mathcal{I}(\mathcal{P})^{-1} \nabla_{\mathcal{P}} F. \tag{194}$$

If $\mathrm{d}F_{\mathcal{P}} \neq 0$, the unique unit direction of steepest descent is

$$-\frac{\nabla_{\mathcal{P}}^{\text{nat}} F}{\left\|\nabla_{\mathcal{P}}^{\text{nat}} F\right\|_g} = \arg\min_{\|v\|_g = 1} \mathrm{d}F_{\mathcal{P}}(v). \tag{195}$$

*Proof*: By the definition of the metric gradient and the Cauchy–Schwarz inequality,

$$\mathrm{d}F_{\mathcal{P}}(v) = \langle \nabla_{\mathcal{P}}^{\text{nat}} F, v \rangle_g \geq -\left\|\nabla_{\mathcal{P}}^{\text{nat}} F\right\|_g \|v\|_g. \tag{196}$$

Among unit vectors, equality holds only in the stated direction. This local result gives no guarantee that the flow follows a geodesic or reaches $\mathcal{C}_{\mathcal{M}}$. ■

**Which loss?** In Definition 6.5.1 the encoder trades prediction against rate. In the notation of Section 6.7, its loss is $\mathcal{L}_{\text{IB}} = -I\left(V; Y^{\text{h}}\right) + \lambda I(X; V)$ for $\lambda \geq 0$. How does this compare with penalizing the rate in next-token prediction? Combining Eqn. (159)° and Eqn. (160)° gives

$$D + \lambda R = I\left(X; Y^{\text{h}}\right) + \mathcal{L}_{\text{IB}} + \mathbb{E}_V D_{\text{KL}}\left(\mathbb{P}\left(Y^{\text{h}} \mid V\right) \,\|\, \mathbb{Q}(Y \mid V)\right).$$

If the decoder matches the reference law given $V$ throughout the slice, the last term vanishes. Then $D + \lambda R$ and $\mathcal{L}_{\text{IB}}$ have the same natural gradient wherever differentiable. Otherwise the derivative of the mismatch term can change the direction of descent.

**One encoder, two gradients.** Fix $V = X$ in the noisy-bit example of Section 7.1. Vary only the decoder probabilities $q_0, q_1$, with targets $(p_0, p_1) = (1/4, 3/4)$. The Fisher matrix is diagonal. Differentiating the two binary KL terms gives

$$g_{xx} = \frac{\log_2 e}{2q_x(1 - q_x)}, \quad \partial_{q_x} D = g_{xx}(q_x - p_x), \quad \left(\nabla^{\mathrm{nat}} D\right)_x = q_x - p_x.$$

At the fair prediction $(0.5, 0.5)$, the negative natural gradient of $D$ is $(-0.25, 0.25)$. It moves both probabilities toward their targets, while $\nabla^{\mathrm{nat}} \mathcal{L}_{\mathrm{IB}} = 0$.

**When is the IB loss smooth?** On finite alphabets with a fixed data law, a smooth, strictly positive encoder kernel suffices. For a deterministic encoder, both mutual informations are constant while the partition of prefixes by state stays fixed. They can jump when classes merge, so differentiability needs checking even for a smooth prediction map.

**Redundant coordinates.** For singular $\mathcal{I}$, the equation $\mathcal{I}v = \nabla F$ has a solution exactly when $\mathrm{d}F$ vanishes on $\ker \mathrm{d}\Pi$. Solutions differ by a vector in this kernel (Proposition 7.1.1). The chain rule gives the condition for $F = f \circ \Pi$ with $f$ differentiable. If $F$ varies to first order along a null direction, Fisher length alone cannot bound its decrease. Damping adds $\varepsilon \boldsymbol{I}$ to $\mathcal{I}$ for $\varepsilon > 0$.

**Kronecker-factored approximate curvature (K-FAC).** Consider a deterministic network with one use of $\boldsymbol{z} = \boldsymbol{W}\boldsymbol{a}$. Draw $Y$ from the model and set $\boldsymbol{e} = \nabla_{\boldsymbol{z}} \log_2 p_{\mathcal{P}}(Y \mid X)/\sqrt{\log_2 e}$. The scaled score for $\boldsymbol{W}$ in column order is $\boldsymbol{a} \otimes \boldsymbol{e}$. K-FAC [144] approximates its second moment by

$$\mathcal{I}_{\mathrm{layer}} = \mathbb{E}[(\boldsymbol{a}\boldsymbol{a}^\top) \otimes (\boldsymbol{e}\boldsymbol{e}^\top)] \approx \mathbb{E}[\boldsymbol{a}\boldsymbol{a}^\top] \otimes \mathbb{E}[\boldsymbol{e}\boldsymbol{e}^\top]. \tag{197}$$

Independence of $\boldsymbol{a}$ and $\boldsymbol{e}$ suffices for equality. With weights shared across positions, the scaled score is $\sum_t \boldsymbol{a}_t \otimes \boldsymbol{e}_t$. Its second moment includes cross-position terms [196].

Separately, retaining only the principal blocks for Attention and the FFN in Definition 3.3.1 gives the block-diagonal approximation

$$\mathcal{I} \approx \mathcal{I}_{\mathrm{Attn}} \oplus \mathcal{I}_{\mathrm{FFN}}. \tag{198}$$

This direct sum drops the cross-module terms tested in Theorem 6.7.5.1 even if Eqn. (197)° is exact. Grosse *et al.* [197] used eigenvalue-corrected K-FAC to estimate the influence of training examples in language models with up to 52 billion parameters.

**Matrix preconditioning.** Shampoo [198], [199] accumulates factors $\boldsymbol{L}, \boldsymbol{R}$ from gradient products $\boldsymbol{G}\boldsymbol{G}^\top$ and $\boldsymbol{G}^\top\boldsymbol{G}$ and uses the direction $-\boldsymbol{L}^{-1/4}\boldsymbol{G}\boldsymbol{R}^{-1/4}$.

Now keep only the current gradient $\boldsymbol{G} = \boldsymbol{U}_r \boldsymbol{\Sigma}_r \boldsymbol{V}_r^\top$ in compact singular value form. With zero damping and inverse powers restricted to the positive eigenspaces, we get the polar factor

$$\left(\boldsymbol{G}\boldsymbol{G}^\top\right)^{-1/4} \boldsymbol{G} \left(\boldsymbol{G}^\top\boldsymbol{G}\right)^{-1/4} = \boldsymbol{U}_r \boldsymbol{V}_r^\top.$$

For any step $\boldsymbol{B}$ of spectral norm at most one, each singular vector pair satisfies $\boldsymbol{u}_j^\top \boldsymbol{B} \boldsymbol{v}_j \geq -1$. The negative polar factor attains all these bounds and minimizes $\langle \boldsymbol{G}, \boldsymbol{B} \rangle_{\mathrm{F}}$ over this ball.

Muon [200] uses Newton–Schulz iterations to approximate the polar factor of a momentum matrix. SOAP [201] runs Adam in the eigenbasis of Shampoo's factors. Vyas *et al.* tested 360M and 660M language models and reported fewer iterations and shorter wall-clock time than AdamW at large batch sizes.

Neither method generally takes the natural gradient step of Theorem 7.2.1. Even the empirical Fisher, formed with observed labels, can differ from the model Fisher [202]. Chapter 8 studies what a trained head can represent, independently of the optimizer.

## 7.3. Information Projections and the Pythagorean Theorem

Section 7.2 gives a local descent direction. How far must a policy move to meet a reward floor? Work on a finite simplex or a finite product of simplices. Compare conditional laws only on the support of the fixed input law $\mu$ and average KL in bits over $\mu$.

**Definition 7.3.1** (Information Projections): For a positive law $\mathbb{P}$ and a target family $\mathcal{S}$, the **$m$-projection** and **$e$-projection**, when they exist, are respectively

$$\Pi_{\mathcal{S}}^{m}(\mathbb{P}) = \arg\min_{\mathbb{Q} \in \mathcal{S}} D_{\mathrm{KL}}(\mathbb{P} \parallel \mathbb{Q}), \quad \Pi_{\mathcal{S}}^{e}(\mathbb{P}) = \arg\min_{\mathbb{Q} \in \mathcal{S}} D_{\mathrm{KL}}(\mathbb{Q} \parallel \mathbb{P}). \tag{199}$$

Csiszár calls the second minimizer the **$I$-projection** [203].

**Theorem 7.3.1** (Pythagorean Identities for KL): Let the positive projection $\mathbb{P}^*$ lie in the relative interior of $\mathcal{S}$ in the coordinates below. For $\mathbb{Q} \in \mathcal{S}$,

(i) If $\mathcal{S}$ consists of positive laws affine in log odds ($e$-flat) and $\mathbb{P}^* = \Pi_{\mathcal{S}}^{m}(\mathbb{P})$, then

$$D_{\mathrm{KL}}(\mathbb{P} \parallel \mathbb{Q}) = D_{\mathrm{KL}}(\mathbb{P} \parallel \mathbb{P}^*) + D_{\mathrm{KL}}(\mathbb{P}^* \parallel \mathbb{Q}). \tag{200}$$

(ii) If $\mathcal{S}$ is affine in probabilities ($m$-flat) and $\mathbb{P}^* = \Pi_{\mathcal{S}}^{e}(\mathbb{P})$, then

$$D_{\mathrm{KL}}(\mathbb{Q} \parallel \mathbb{P}) = D_{\mathrm{KL}}(\mathbb{Q} \parallel \mathbb{P}^*) + D_{\mathrm{KL}}(\mathbb{P}^* \parallel \mathbb{P}). \tag{201}$$

For convex families in the respective coordinates, a positive projection gives $\geq$ even at the boundary. Equality holds at a relative interior projection.

*Proof*: Use lowercase for probabilities and put $\langle a, b \rangle_{\mu} = \mathbb{E}_{\mu} \sum_{y} a(y \mid X) b(y \mid X)$. Subtracting the right side from the left gives, in order,

$$\langle p^* - p, \log_2 \frac{q}{p^*} \rangle_{\mu}, \quad \langle q - p^*, \log_2 \frac{p^*}{p} \rangle_{\mu}.$$

These are the derivatives at zero along $p_t \propto (p^*)^{1-t} q^t$ (normalize at each input) and $p_t = (1 - t)p^* + tq$, respectively. Each is nonnegative at a minimum and zero if both signs of $t$ are feasible. At a relative interior projection the geodesic from $\mathbb{P}^*$ to $\mathbb{P}$, of type $m$ in (i) and $e$ in (ii), is orthogonal to $\mathcal{S}$ in the Fisher metric [11], [203]. ■

**Corollary 7.3.1** (Reward-Constrained Alignment as a Reverse-KL Projection): Fix the prompt law $\mu$ and a positive pre-trained law $\mathbb{P}^\dagger(y \mid x)$. Over all conditional answer laws, write $\overline{w}(\mathbb{Q}) = \mathbb{E}_{\mathbb{Q}}[w(X \to Y)]$ and set

$$\mathcal{S}_w = \{\mathbb{Q} : \overline{w}(\mathbb{Q}) \geq w_0\}. \tag{202}$$

Suppose $\overline{w}(\mathbb{P}^\dagger) < w_0 < \max_{\mathbb{Q}} \overline{w}(\mathbb{Q})$. For some $\beta > 0$, the projection $\mathbb{P}^\ddagger = \Pi^e_{\mathcal{S}_w}(\mathbb{P}^\dagger)$ has mean reward $w_0$ and satisfies

$$\mathbb{P}^\ddagger = \arg\max_{\mathbb{Q}} \left\{\overline{w}(\mathbb{Q}) - \beta^{-1} D_{\mathrm{KL}}(\mathbb{Q} \parallel \mathbb{P}^\dagger)\right\}. \tag{203}$$

For every $\mathbb{Q}$ the exact decomposition is

$$D_{\mathrm{KL}}(\mathbb{Q} \parallel \mathbb{P}^\dagger) = D_{\mathrm{KL}}(\mathbb{Q} \parallel \mathbb{P}^\ddagger) + D_{\mathrm{KL}}(\mathbb{P}^\ddagger \parallel \mathbb{P}^\dagger) + \beta(\overline{w}(\mathbb{Q}) - w_0). \tag{204}$$

*Proof*: Tilt the pre-trained probabilities separately for each prompt,

$$\mathbb{P}_\beta(y \mid x) = \frac{\mathbb{P}^\dagger(y \mid x) 2^{\beta w(x \to y)}}{Z_{\beta(x)}}, \quad Z_{\beta(x)} = \sum_y \mathbb{P}^\dagger(y \mid x) 2^{\beta w(x \to y)}.$$

The mean reward starts at $\overline{w}(\mathbb{P}^\dagger)$ and tends to the maximum as $\beta \to \infty$, since each conditional law concentrates on its best answers. Its derivative is $\mathbb{E}_\mu\left[\mathrm{Var}_{\mathbb{P}_\beta}(w \mid X)\right]/(\log_2 e)$, positive because the assumptions require reward variation for some supported prompt. Hence a unique $\beta > 0$ gives mean $w_0$.

Set $\mathbb{P}^\ddagger = \mathbb{P}_\beta$. Substitute $\log_2(\mathbb{P}^\ddagger/\mathbb{P}^\dagger) = \beta w - \log_2 Z_{\beta(X)}$ into the second remainder in the proof of Theorem 7.3.1. The normalizer cancels at each prompt, giving Eqn. (204)°. The last term is nonnegative on $\mathcal{S}_w$, proving the projection claim. Rearranging shows that the regularized objective falls short of its maximum by $\beta^{-1} D_{\mathrm{KL}}(\mathbb{Q} \parallel \mathbb{P}^\ddagger)$. ■

At the floor we recover Eqn. (201)°, also used for Attention in Theorem 8.1.2. Above the floor the remainder is positive. For restricted policies $D_{\mathrm{KL}}(\mathbb{P}^\ddagger \parallel \mathbb{P}^\dagger)$ remains a lower bound. A feasible baseline is its own projection.

**Two costs for the same change.** In the example after Proposition 6.7.2.1, let the pre-trained law match the reference law $(0.5, 0.5)$ on Paris and Rome. Their rewards are one and zero. At $w_0 = 0.8$, $\beta = 2$ quadruples the odds of Paris, giving $(0.8, 0.2)$. The first cost averages over reference answers, the second over aligned answers.

| Cost | Divergence | Bits |
| --- | --- | --- |
| Extra log loss on reference data | $D_{\mathrm{KL}}(\mathbb{P}^\dagger \parallel \mathbb{P}^\ddagger)$ | 0.322 |
| Least policy change at the reward floor | $D_{\mathrm{KL}}(\mathbb{P}^\ddagger \parallel \mathbb{P}^\dagger)$ | 0.278 |

For $\mathbb{Q} = (0.9, 0.1)$, Eqn. (204)° gives $0.531 \approx 0.053 + 0.278 + 0.200$ bits. The remainder is $2(0.9 - 0.8)$. Neither cost determines the direction of a parameter update (Proposition 7.1.2) or establishes orthogonality (Theorem 6.7.5.1).

## 7.4. The Manifold Hypothesis from an Information-Geometric Perspective

Which prefixes may a predictor treat alike? In Section 7.1 the noisy token reveals only $0.189$ bits about a fair input bit. Yet exact prediction requires the state to retain the full bit. What determines that rate?

The classical manifold hypothesis places high-dimensional observations on or near a low-dimensional manifold [204]. We first ask which distinctions affect a prediction on a finite alphabet. Later we identify conditions under which equal predictions form smooth level sets.

### 7.4.1. Predictive Equivalence and the Minimum Rate for Exact Prediction

Fix the reference law of a prefix $X$ and target $Y^{\mathrm{h}}$ at one position. Take finite alphabets. The encoder sees only $X$, so $Y^{\mathrm{h}} \to X \to V$. The decoder sees only $V$. As in Section 6.7, exact prediction means zero excess log loss $D$. The target itself may be random.

**Definition 7.4.1.1** (Predictive Equivalence): For each supported prefix $x$, let $T_{\mathrm{pred}}(x) = \mathbb{P}^{\mathrm{h}}(\cdot \mid X = x)$ be the entire conditional probability vector. Two prefixes are **predictively equivalent** for this task when these vectors agree. Write

$$x \cong x' \Leftrightarrow T_{\mathrm{pred}}(x) = T_{\mathrm{pred}}(x'), \quad \mathcal{M}_{X \mid Y^{\mathrm{h}}} = \mathrm{supp}(X) / \cong . \tag{205}$$

Write $T_{\mathrm{pred}} = T_{\mathrm{pred}}(X)$ for the random label of the predictive class.

**Proposition 7.4.1.1** (Minimum Rate for Exact Prediction): Every exact predictor satisfies $H\left(T_{\mathrm{pred}} \mid V\right) = 0$. With unrestricted finite encoders and decoders and enough states for all classes, Definition 6.9.1 gives

$$R_{\min}(0) = H\left(T_{\mathrm{pred}}\right) = I\left(X; Y^{\mathrm{h}}\right) + H\left(T_{\mathrm{pred}} \mid Y^{\mathrm{h}}\right). \tag{206}$$

A restricted class still requires at least $H\left(T_{\mathrm{pred}}\right)$ bits and may admit no exact predictor.

*Proof*: **Necessity.** The expected KL in Section 6.7 is zero only if $\mathbb{Q}(\cdot \mid V) = T_{\mathrm{pred}}(X)$ almost surely. Thus $V$ determines the label even for a randomized encoder. Since $T_{\mathrm{pred}}$ is a function of $X$, the chain rule gives

$$I(X; V) = H\left(T_{\mathrm{pred}}\right) + I\left(X; V \mid T_{\mathrm{pred}}\right) \geq H\left(T_{\mathrm{pred}}\right).$$

**Attainment.** Send the class label and let the decoder return its probability vector. The rate is $H\left(T_{\mathrm{pred}}\right)$. Within a class every prefix gives the same target law, so $I\left(X; Y^{\mathrm{h}} \mid T_{\mathrm{pred}}\right) = 0$ and $I\left(T_{\mathrm{pred}}; Y^{\mathrm{h}}\right) = I\left(X; Y^{\mathrm{h}}\right)$. Expanding $H\left(T_{\mathrm{pred}}\right)$ proves Eqn. (206)°. ■

**How much does a merge cost?** The label $T_{\text{pred}}$ is a minimal sufficient statistic for predicting $Y^{\text{h}}$ from $X$ [205]. Below its entropy, some distinct predictive laws must share a state. For any fixed encoder and unrestricted decoder, Theorem 6.6.1 gives the best prediction at state $v$,

$$\mathbb{Q}^*(\cdot \mid v) = \mathbb{P}\left(Y^{\text{h}} = \cdot \mid V = v\right) = \mathbb{E}\left[T_{\text{pred}} \mid V = v\right].$$

Within a state, each prefix receives its conditional weight given that state. The mean minimizes the weighted sum of KL divergences from the individual laws to the common prediction. This is the same order as the $m$-projection in Definition 7.3.1. By Eqn. (159)° and Eqn. (160)°, the resulting excess loss is

$$\min_{\mathbb{Q}} D = \mathbb{E}_{X,V} D_{\text{KL}}\left(T_{\text{pred}}(X) \parallel \mathbb{E}\left[T_{\text{pred}} \mid V\right]\right) = I\left(X; Y^{\text{h}} \mid V\right). \tag{207}$$

**Three encoders for one noisy bit.** Let $X$ be fair and let $Y^{\text{h}}$ differ from $X$ with probability $1/4$ for either input. The two values of $T_{\text{pred}}$ assign probability $1/4$ and $3/4$ to token one. They are equally likely. The state must distinguish them for exact prediction, even though observing the token leaves $H\left(T_{\text{pred}} \mid Y^{\text{h}}\right) = H(1/4, 3/4) \approx 0.811$ bits of uncertainty about the class.

For comparison, let a randomized encoder flip the input with probability $1/4$ independently of the reference flip. Now $I(X; V) = I\left(X; Y^{\text{h}}\right)$. Either flip alone makes $Y^{\text{h}}$ and $V$ disagree, with total probability $2(1/4)(3/4) = 3/8$. Each row below uses the best decoder for that encoder.

| State | $\mathbb{Q}^*(1 \mid v)$ | Rate (bits) | Excess loss (bits) |
| :--- | :---: | ---: | ---: |
| Constant | 0.5 | 0 | 0.189 |
| Noisy copy | 0.375 or 0.625 | 0.189 | 0.143 |
| Exact copy | 0.25 or 0.75 | 1 | 0 |

The middle row incurs $H(3/8, 5/8) - H(1/4, 3/4) \approx 0.143$ bits. This is one feasible encoder. Eqn. (206)° rules out zero excess loss for **every** encoder at that rate. With unrestricted coding, $I\left(X; Y^{\text{h}}\right)$ equals the minimum exact rate if and only if a single target observation identifies the predictive class almost surely.

**Can the encoder work directly on the classes?** For the unrestricted rate–distortion problem the answer is yes. Given any encoder, form another by drawing $V'$ from the old conditional law of $V$ given $T_{\text{pred}}$. This preserves the joint law of the class and the state. A fixed decoder therefore incurs exactly the same expected KL, while

$$I(X; V') = I\left(T_{\text{pred}}; V'\right) = I\left(T_{\text{pred}}; V\right) \leq I(X; V).$$

The rate saved is exactly $I\left(X; V \mid T_{\text{pred}}\right)$, the information that the old state carries about which prefix occurred within a predictive class. Thus one can compress the predictive distributions themselves. The construction may require randomization or a class lookup that a particular architecture cannot implement.

**Does an optimal code determine meaning?** For a deterministic encoder $f$, call two prefixes **code equivalent** when $f(x) = f(x')$. This relation depends on the encoder. Predictive equivalence depends only on the reference law and the task. The two partitions agree in an important special case.

**Corollary 7.4.1.1** (When the Two Partitions Agree): If $V = f(X)$ is deterministic and $D = 0$, each code class lies inside a predictive class. The partitions agree up to relabeling exactly when $I(X; V) = H(T_{\text{pred}})$.

*Proof*: Exact prediction gives $H(T_{\text{pred}} \mid V) = 0$ by Proposition 7.4.1.1. Determinism gives $I(X; V) = H(V) = H(T_{\text{pred}}) + H(V \mid T_{\text{pred}})$. The last term vanishes precisely when the predictive label also determines the state. ■

A randomized encoder can append independent noise to $T_{\text{pred}}$ without increasing $I(X; V)$. Its extra states split the mass of a class while carrying no more information about the prefix.

**Two optimal partitions.** Let $X = (A, B)$ consist of independent fair bits. For target $Y^{\text{h}} = X$ and budget one bit, $I(V; Y^{\text{h}}) = I(V; X) \leq 1$. The two encoders below both attain the upper bound. Each sacrifices one bit of predictive information.

| Encoder | State zero | State one | Excess loss |
|:---|:---:|:---:|---:|
| $V = A$ | 00, 01 | 10, 11 | 1 bit |
| $V = B$ | 00, 10 | 01, 11 | 1 bit |

Now ask only for $A$. The first partition is exactly the predictive quotient. The second discards all relevant information. Sending both bits is also exact but uses two states for each prediction. This example separates the effect of choosing a task from the effect of choosing a rate.

**The sense of semantic equivalence used here.** For language modeling, the target might be the next token, a whole continuation, or an entailment judgment. For example, let two prompts both yield “The” with certainty and then give “cat” probabilities $0.9$ and $0.1$, respectively. They agree for the next token and disagree for the next two. Equality of the joint continuation laws implies equality of the first-token laws by marginalization. The converse fails. A separate entailment task can group the same prompts differently again.

In Eqn. (205)° the symbol $\mathcal{M}_{X \mid Y^{\text{h}}}$ denotes a set of classes with their probabilities. At this stage it has no assumed topology or dimension.

Here **semantic equivalence** means predictive equivalence for the chosen task. This gives a precise reading of the distributional idea that usage helps determine meaning [98]. The reference law supplies the criterion of relevance. It takes an additional linguistic argument to identify a class with paraphrases or with a truth condition. The quotient alone supplies neither a rule for composing meanings nor a path between equivalent expressions. Conjecture 16.3.1 asks what extra structure such a reading would require.

### 7.4.2. Finite Resolution, Entropy, and Representation Width

How much memory does a decoder need to distinguish the predictive classes? Two constraints enter. A rate measures information about a random prefix, averaged over its law. A fixed-width state must also have room for every class that the decoder needs to distinguish, however rarely it occurs.

**Counting states.** For any finite deterministic encoder $V = f(X)$ under a rate budget $R$,

$$H(V) = I(X; V) \leq R, \quad N_{\text{eff}}(V) := 2^{H(V)} \leq 2^R. \tag{208}$$

No optimality is required. The **effective number of states** $N_{\text{eff}}(V)$ equals the size of the support for a uniform law and is smaller otherwise. For a randomized encoder, $H(V) = I(X; V) + H(V \mid X)$. Even a state independent of the input may have large entropy.

**Corollary 7.4.2.1** (Two Requirements on Width): Suppose a decoder reads a single state $V$ of width $\kappa_{\text{rep}}$ with at most $2^b$ values per coordinate. Then

$$\begin{aligned} D \leq \varepsilon \quad &\Rightarrow \quad \kappa_{\text{rep}} b \geq R_{\text{min}}(\varepsilon), \\ D = 0 \quad &\Rightarrow \quad 2^{\kappa_{\text{rep}} b} \geq \left|\text{supp}\left(T_{\text{pred}}\right)\right|. \end{aligned}$$

If all $2^{\kappa_{\text{rep}} b}$ states are available, the second condition is also sufficient with an unrestricted encoder and decoder.

*Proof*: The first bound is Proposition 6.9.1. For the second, each occupied state of an exact predictor determines one predictive class by Proposition 7.4.1.1. Distinct classes therefore need disjoint sets of states, even with randomization. For sufficiency, give each class its own state and decode it to its conditional law. ■

**Five classes in four slots.** Suppose a binary target has five possible conditional laws. The probabilities of these laws and the values they predict are distinct quantities.

| Predictive class | 1 | 2 | 3 | 4 | 5 |
| --- | --- | --- | --- | --- | --- |
| Probability of the class | 0.96 | 0.01 | 0.01 | 0.01 | 0.01 |
| Predicted probability of one | 0.10 | 0.30 | 0.50 | 0.70 | 0.90 |

Here $H\left(T_{\text{pred}}\right) \approx 0.322$ bits and $N_{\text{eff}}\left(T_{\text{pred}}\right) \approx 1.250$. A single two-bit coordinate exceeds the minimum rate for unrestricted exact prediction but has only four values. With two bits per coordinate, exact prediction requires at least two coordinates.

If four states are all we have, one option is to merge classes 2 and 3. They have equal mass, so the best shared prediction is 0.40. The two binary KL terms in Eqn. (207)° contribute $0.01d(0.3 \parallel 0.4) + 0.01d(0.5 \parallel 0.4) \approx 0.000606$ bits in total. All three remaining classes can be decoded exactly.

The minimum dimension $\kappa_{\text{geo}}(\varepsilon)$ in Subsection 3.2.3 requires geometric distortion at most $\varepsilon$ under the token law. Counting states gives no such guarantee.

**Reading the state at a given resolution.** A small displacement can cross a bin boundary, and a larger one can stay inside a bin. A resolution scale becomes operational once we specify a quantizer. For example, divide each unit-range coordinate into $2^b$ equal bins as in Section 6.9 and include the right endpoint in the last bin.

**Definition 7.4.2.1** (Effective Dimension at a Fixed Resolution): For a bounded vector $Z$ in normalized coordinates, fix a grid of side $\sigma \in (0, 1)$ and let $Z_\sigma = Q_\sigma(Z)$ label its cell. Define the normalized entropy

$$d_\sigma(Z) := \frac{H(Z_\sigma)}{\log_2(1/\sigma)}. \tag{209}$$

At $\sigma = 2^{-b}$ this is the entropy of the quantized vector divided by $b$. It depends on the grid and on the probabilities of the occupied cells.

**Proposition 7.4.2.1** (Rate Bound at a Specified Resolution): Let $T_{\text{pred},\sigma} = Q_\sigma(T_{\text{pred}})$. If the state $V$ determines this quantized label almost surely and $I(X; V) \leq R$, then

$$H(T_{\text{pred},\sigma}) \leq I(X; V) \leq R, \quad d_\sigma(T_{\text{pred}}) \leq \frac{R}{\log_2(1/\sigma)}. \tag{210}$$

*Proof*: The label is a function of $X$ and is recoverable from $V$. Thus its entropy equals $I(T_{\text{pred},\sigma}; V)$, which is at most $I(X; V)$ by data processing. Apply Eqn. (209)°. ■

The recovery hypothesis matters. A constant state meets every nonnegative rate budget, even when the grid separates many predictive laws. Conversely, exact prediction recovers the class and hence its cell on every grid. For a fixed finite prefix alphabet, $H(T_{\text{pred},\sigma}) \leq H(X)$, so $d_\sigma(T_{\text{pred}}) \to 0$ as $\sigma \to 0$.

For the noisy bit, equal bins of width $1/2$ separate the two predictions. Further subdivision leaves the label entropy at one bit. At resolutions $1/2$, $1/4$ and $1/8$ the ratio is therefore $1$, $1/2$ and $1/3$, respectively.

**When does the ratio approach a dimension?** For a continuous input, consider a family of finer grids. Suppose that for all sufficiently small $\sigma$ at most $C\sigma^{-d}$ cells have positive probability and each has mass at most $C'\sigma^d$, for constants $C, C' > 0$. Entropy lies between the negative logarithm of the largest mass and the logarithm of the number of occupied cells. Consequently

$$d \log_2(1/\sigma) - \log_2 C' \leq H(Z_\sigma) \leq d \log_2(1/\sigma) + \log_2 C.$$

Dividing by $\log_2(1/\sigma)$ gives $d_\sigma(Z) \to d$. This is the scaling behind information dimension [206]. For the uniform law on a unit cube of dimension $d$, a grid with $2^b$ bins per axis gives exactly $db$ bits. Concentrating all mass on one point of the same cube gives zero. A claim about a smooth data manifold requires further assumptions on the support.

### 7.4.3. Local Geometry of Predictive Distributions

A discrete state can be constant throughout a region. A smooth prediction can be constant along a curve while changing across it. Fig. 8 compares these two ways of identifying inputs. We now fix the network parameters and vary a continuous input or hidden activation $z$. In Section 7.1 we varied the parameters instead.

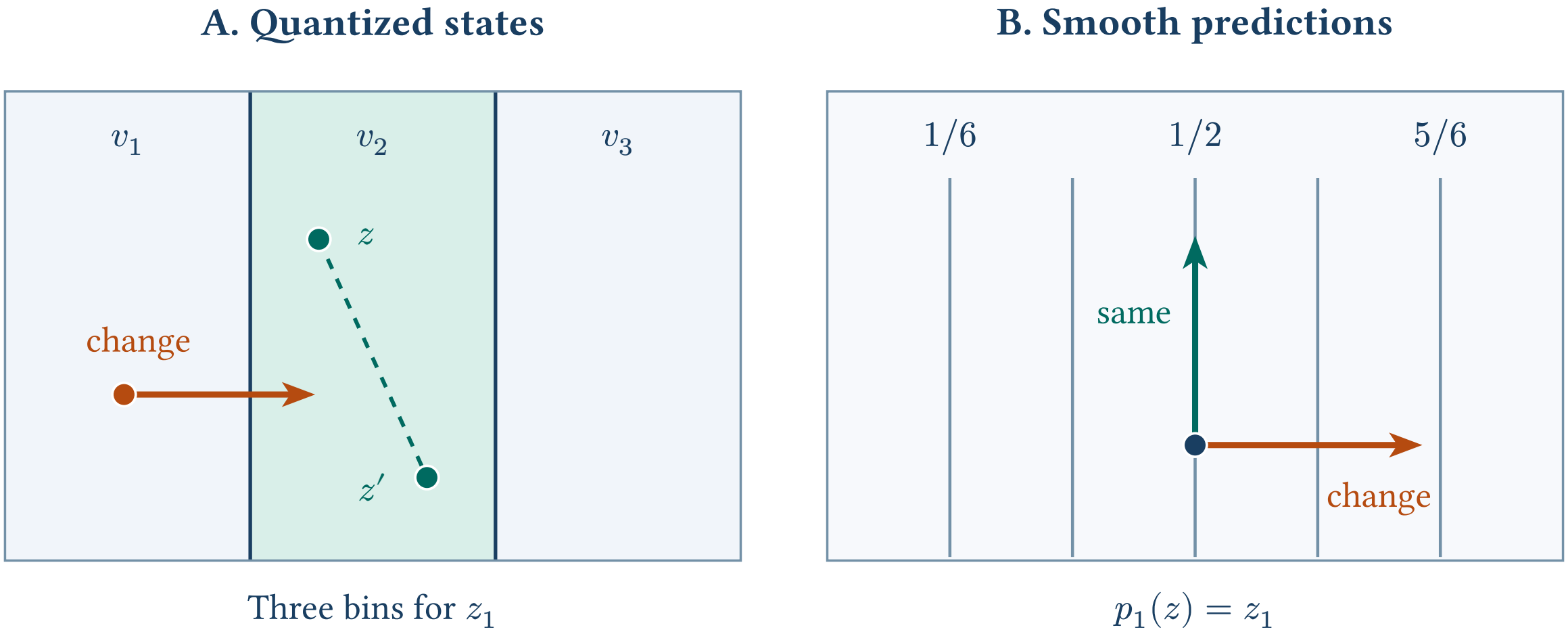

Fig. 8: Two maps of the unit square. In A, $z$ and $z'$ share a code and the arrow crosses a bin boundary. In B, each vertical line fixes the probability of token one. The vertical step preserves the prediction and the horizontal step changes it.

**Proposition 7.4.3.1** (Local Level Sets of a Prediction): Let $p(z)$ be a smooth vector of $M$ positive probabilities on an open subset of $\mathbb{R}^k$. Let $J_z$ be its Jacobian. The pullback of the Fisher metric in bits is

$$G_z = (\log_2 e) J_z^\top \operatorname{diag}\left(\frac{1}{p_1(z)}, \ldots, \frac{1}{p_M(z)}\right) J_z, \quad \ker G_z = \ker J_z. \tag{211}$$

If $J$ has constant rank $r$ near $z$, the local level set $\{z' : p(z') = p(z)\}$ is a smooth submanifold of dimension $k - r$ with tangent space $\ker G_z$.

*Proof*: Along a direction $u$, the probability vector changes at velocity $J_z u$. Applying Definition 7.1.1 to one input gives two expressions for its squared Fisher length,

$$u^\top G_z u = (\log_2 e) \sum_y \frac{(J_z u)_y^2}{p_y(z)} = \frac{\mathbb{E}_{Y \sim p(z)}\left[(\partial_u \log_2 p_Y(z))^2\right]}{\log_2 e}.$$

The sum vanishes exactly when $J_z u = 0$. The constant rank theorem gives the dimension and tangent space. ■

On a constant-rank neighborhood the connected pieces of these level sets form a local **foliation**. A direction tangent to a leaf preserves the law to first order. A curve that stays on the leaf preserves it exactly. A finite prefix alphabet alone supplies no such curves.

**Which level sets matter?** Suppose the model writes a state $f(z)$ and then predicts $p(z) = h(f(z))$. A decoder may ignore some state coordinates. For smooth maps the chain rule gives

$$J_z = \mathrm{d}h_{f(z)} \, \mathrm{d}f_z, \quad \ker \mathrm{d}f_z \subseteq \ker J_z.$$

The two kernels coincide exactly when the decoder differential is injective on the image of $\mathrm{d}f_z$. Take $f(z) = (z_1, z_2)$ and $h(f(z)) = (z_1, 1 - z_1)$ on the open unit square in Fig. 8. Changing $z_2$ changes the state while leaving every token probability fixed. For the level sets themselves to agree, the decoder must distinguish every pair of attainable states.

**Where constant rank enters.** Take the binary law $p_1(z) = 1/2 + z^2/4$ on $|z| < 1$. At zero the derivative and Fisher information vanish. Yet the level set through zero contains just that point. Its tangent space is zero-dimensional, while the kernel in Eqn. (211)° is the entire line. Rank jumps from zero to one off the origin. The inputs $z$ and $-z$ also illustrate how two regular points with equal predictions can lie on different connected components of a level set.

**What does a small merge cost?** Consider two equally likely inputs with reference laws $p = p(z)$ and $q = p(z + tu)$. Here we assume that the smooth map gives the true predictive laws at both inputs. With separate states the decoder can match both. If it must share a single state, Eqn. (207)° gives the optimal common prediction $m = (p + q)/2$ and the cost

$$D_{\text{merge}} = \frac{1}{2} D_{\text{KL}}(p \parallel m) + \frac{1}{2} D_{\text{KL}}(q \parallel m) = \frac{t^2}{8} u^\top G_z u + o(t^2).$$

Indeed, $q - p = tJ_z u + o(t)$. Each distribution differs from the midpoint by half this displacement. Expanding each KL at the common limit $p$ gives the factor $(1/2)(1/2)^2 = 1/8$. Substituting one endpoint for the other costs $t^2 u^\top G_z u/2$ to second order, as in Section 7.2.

For panel B of Fig. 8, start at $z_1 = 1/2$. A horizontal unit direction has squared Fisher length $4 \log_2 e$. A vertical direction has length zero. For a horizontal displacement $t$, the two Bernoulli probabilities are $1/2$ and $1/2 + t$. Writing $h_2(a) = H(a, 1 - a)$, the exact cost and its quadratic approximation in bits are

$$h_2\left(\frac{1}{2} + \frac{t}{2}\right) - \frac{1 + h_2\left(\frac{1}{2} + t\right)}{2} \approx \frac{\log_2 e}{2} t^2.$$

| Step | Two probabilities | Exact | Quadratic |
|:---|:---:|---:|---:|
| Vertical | $0.50, 0.50$ | 0 | 0 |
| Horizontal, $t = 0.05$ | $0.50, 0.55$ | 0.00181 | 0.00180 |
| Horizontal, $t = 0.20$ | $0.50, 0.70$ | 0.03031 | 0.02885 |

At $t = 0.05$ the quadratic estimate is within one percent of the exact cost. At $t = 0.20$ it underestimates the cost by nearly five percent. The size of the step matters even in this two-token example.

**From predictions to interventions.** If $p$ is only the trained model’s law, the same quadratic form measures sensitivity of that model. Relating this sensitivity to reference log loss requires evidence about the model’s accuracy.

### 7.4.4. What Can the Jacobian Lens Test?

**Remark 7.4.4.1** (Verbalizable Representations and Prediction): Gurnee *et al.* [207] use a Jacobian lens to identify representations a language model is poised to verbalize. They call these representations the **J-space**. They report that models can maintain and use this content in an intermediate band of layers.

Does a direction that helps the model report a feature also change its task prediction? The model might use a feature silently, or describe a feature irrelevant to its answer.

**Three measurements.** Fix a layer, token position, distribution of prompts and prediction horizon. Specify the feature, the answers to be scored and a separate prompt for eliciting a report. Identify candidate directions on one sample and evaluate them on held-out prompts.

| Property | Test on the same feature |
| --- | --- |
| Reportability | Ask for the feature and score the report against a known label. |
| Controllability | Intervene on the state. Does the model change its use of the feature in the predicted direction on new prompts? |
| Predictive sensitivity | Measure how much the chosen output law changes under the same intervention. Score reference log loss separately. |

**An intervention test.** At activation $z$, compare a unit direction $u$ in the candidate space with directions in control subspaces of the same dimension. Match the step size, layer, position and activation scale. For a smooth, positive output law over a fixed finite horizon, Eqn. (211)° gives

$$\lim_{t \to 0} \frac{2}{t^2} D_{\mathrm{KL}}(p(z) \parallel p(z + tu)) = u^\top G_z u.$$

Estimate both signs at several step sizes. If the candidate directions help reporting but show no larger task KL than the controls, the proposed link to task sensitivity loses support. A large KL alone leaves open whether prediction improves or deteriorates.

Explained variance alone cannot identify the Fisher kernel or establish that J-space contains, or lies inside, $(\ker J_z)^\perp$. Testing proximity to the IB frontier requires comparing reference loss with the optimum at the measured rate (Section 6.7).

**Scope of the functional account.** We study reporting, control and reasoning as distinct functions. These tests alone cannot establish or rule out subjective experience.[7] The lens is a measurement tool. The architectural question in Chapter 8 is which distinctions a trained head can preserve.

[7] See [208] on proposed indicators and [209] on tests of biological theories. Peter Watts’ *Blindsight* [210] explores the distinction in fiction.

# 8. Module Optimality I: Attention as Modal Decomposition and Its Sequence Limit

**Position in the BIT–TOKEN Theory (Level B.3.1).** *Chapter 6 identified the conditions for IB optimality of the Attention–FFN pair, and Chapter 7 gave the Fisher–Rao geometry of regular patches of the IB-optimal set, but both left the **form** of either module open. This chapter settles the encoder half:* why should semantic relevance be scored by a low-rank bilinear form fed through a $\mathrm{softmax}$? *The previous chapter answered how much information a representation may keep; this one answers **which directions** of it to keep. The instrument is the **Hirschfeld–Gebelein–Rényi (HGR) maximal correlation**, whose modal spectrum diagonalizes the $\chi^2$ form that mutual information reduces to near independence — so HGR is not a second meaning-measure beside $I(X;Y)$ but its spectral linearization at the independent law (Section 2.5). Four results follow. The bilinear query–key gate $\boldsymbol{J} = \boldsymbol{W}_{\mathrm{q}}^T \boldsymbol{W}_{\mathrm{k}}$ is bounded below, **unconditionally**, by the modal tail $\sum_{t>d} \sigma_t^2$, so head width is a modal budget; it attains that floor — becoming the **optimal** rank-$d$ truncation of the HGR spectrum, hence a first-order approximation of query–context mutual information — exactly under two named hypotheses, whose failure is quantified rather than assumed away. The $\mathrm{softmax}$ is then the unique maximum-entropy completion of that score. Multi-head Attention is a **parallel** modal budget with a multiterminal **CEO** (Chief Executive Officer) structure on the encoder side, in which capacity depends only on the product $hd$ and the split buys aggregation structure instead (Section 8.2). The chapter then pays for its own optimality: because the MaxEnt completion is asserted over the **whole** admissible prefix, the Attention output converges almost surely, at rate $1/L$, to a length-independent limit — Attention **forgets** — and the escape routes from that limit are exactly the relaxations of the postulate that bought the optimality (Section 8.3). The IB **decoder** half — the FFN as an approximate realization of $\mathbb{P}(\boldsymbol{U}_i \mid \tilde{V}_i)$, and the capacity mismatch that pits its Gardner-type exponential storage against the $1/L$ forgetting established here — is deferred to Chapter 9.*

**Notation in this chapter.** The symbols below are local to this chapter; global symbols are collected in the Notation section.

| Symbol | Description |
| ---: | :--- |
| $d, h$ | Per-head rank budget (here $d$ is a rank, not a distance) and number of heads. |
| $\boldsymbol{\varphi}_t, \boldsymbol{\psi}_t$ | HGR canonical directions of the $t$-th mode. |
| $L, \mathrm{out}_L$ | Sequence length and the Attention output at length $L$ Eqn. (239)°. |
| $Z_q$ | Limiting softmax normalizer $\mathbb{E}_p\left[e^{\boldsymbol{q}\cdot\boldsymbol{k}/\sqrt{\kappa_{\mathrm{rep}}}}\right]$ Theorem 8.3.1.1. |
| $S_L^{\mathrm{den}}, S_L^{(\mathrm{num},r)}$ | Empirical means of the softmax denominator and of the $r$-th numerator component. |
| $I_{\mathrm{den}}, I_{\mathrm{num},r}$ | Large-deviation rate functions of $S_L^{\mathrm{den}}$ and $S_L^{(\mathrm{num},r)}$ Theorem 8.3.2.1. |
| $w(\boldsymbol{k}), w_{\max}$ | Unnormalized softmax weight $e^{\boldsymbol{q}\cdot\boldsymbol{k}/\sqrt{\kappa_{\mathrm{rep}}}}$ and its almost-sure upper bound Theorem 8.3.2.4. |
| $V_r, V_r^{\pm}(\varepsilon)$ | Asymptotic variance of the $r$-th output component and its finite-deviation versions Theorem 8.3.2.4. |

The argument is self-contained. It borrows one fact from Chapter 7 — that the Fisher metric is the second-order term of the KL divergence, so that KL between a joint law and its product of margins reduces to a $\chi^2$ form near independence — and it applies that fact on a different manifold from the one the previous chapter built: not the Transformer’s parameter manifold, but the space of joint laws of a query–context token pair, based at the independent law. Everything else is developed here. The answer separates into a scoring half and a normalization half, and Section 8.1 develops the two in that order while organizing the material along a second axis as well: first the **population theory**, which is exact and mentions no architecture — HGR axiomatized as the canonical relative measure of dependence, its modal spectrum, and the identification of that spectrum with the first-order geometry of mutual information — and only then the **architectural** reading, in which the bilinear gate of Definition 3.3.1 appears as a truncation of that spectrum and Jaynes’ maximum-entropy principle completes the score into Attention weights. Every approximation in the argument lives in the second part, and is accounted for there. Section 8.2 then lifts both halves to the multi-head layer, and Section 8.3 closes the chapter with the cost of the aggregation postulate that the MaxEnt half rests on — the $1/L$ forgetting of Attention under $L \to \infty$. That last section belongs here rather than with the statistical-mechanics material of Chapter 9 for the reason set out in the paragraph below — what it constrains is a property of the Attention map rather than of the training that produced it — and its surface features follow suit: its object is Attention alone, its target is a postulate stated in Section 8.1, and its instruments are those of probabilistic limit theory — the Birkhoff ergodic theorem, Gärtner–Ellis large deviations, and the Azuma, Talagrand and Bernstein concentration inequalities — none of which require the energy-based apparatus. Chapter 9 reuses the MaxEnt half verbatim, adding only the energy-based reading, and consumes the $1/L$ rate established here as one of the two factors of its capacity mismatch.

One line runs through the whole of Level B.3 and decides what each result is entitled to claim — it cuts across the chapter divisions rather than along them — so it is worth stating once. This chapter is **indifferent to how its parameters arose**. That indifference has two faces. Its converses constrain what a head of width $d$ can do for **any** $\boldsymbol{W}_{\mathrm{q}}, \boldsymbol{W}_{\mathrm{k}}$, whatever training produced them: Theorem 8.1.1(i), Lemma 8.1.1, Theorem 8.2.1(i) and the $L \to \infty$ limit of Theorem 8.3.1.1 are all of that kind. Its achievability halves answer the complementary question by **exhibiting** an optimal configuration in closed form — Theorem 8.1.1(ii) writes one down as $\boldsymbol{W}_{\mathrm{q}} = \boldsymbol{S}^{1/2}\boldsymbol{\Phi}^T$, Theorem 8.1.2 characterizes the completion uniquely, Theorem 8.2.1(ii) attains its bound by the disjoint block assignment — and a configuration exhibited is not a configuration found. Neither face asserts anything about training. Whether the optimum is **reachable** — whether gradient descent on a finite sample converges to what the achievability results write down — is a question about the learning problem rather than about the architecture, and it is deferred: to Chapter 9 for whether a configuration exists, and to Chapter 10 for whether descent arrives at one. The statistical physics of inference separates those two by a pair of thresholds: an **information-theoretic** one, below which the data determine the solution, and an **algorithmic** one, below which local search actually recovers it, with a **hard phase** in between where the solution exists and is identifiable but the solution space has shattered into exponentially many metastable clusters [37], [38]. Remark 8.1.1 and the closing question of Section 8.2 each mark a place where that gap is live for Attention, and Section 12.9 poses it as an open problem.

## 8.1. Single-Head Attention: The HGR–MaxEnt Reading

**HGR: the axiomatic measure of relative dependence.** Fix two random variables $X, Y$ on finite alphabets with joint law $\mathbb{P}_{XY}$ and marginals $\mathbb{P}_X, \mathbb{P}_Y$. The HGR maximal correlation [29], [31] is

$$
\begin{aligned}
\rho^*(X;Y) = {} & \sup_{f,g} \mathbb{E}[f(X)g(Y)], \\
\text{s.t. } & \mathbb{E}[f(X)] = \mathbb{E}[g(Y)] = 0, \\
& \mathbb{E}[f(X)^2] = \mathbb{E}[g(Y)^2] = 1,
\end{aligned}
\tag{212}
$$

the supremum ranging over measurable score functions. Rényi's axioms single $\rho^*$ out as the canonical dependence measure: it is symmetric, normalized to $[0, 1]$, vanishes iff $X \perp Y$, and equals 1 iff a deterministic relation ties the two.[8] In the language of Section 2.5, $\rho^*$ is already a **relative** quantity: it scores one variable against another, and $H$ of either alone does not appear.

Its computation is a spectral problem. Define the **canonical dependence matrix (CDM)**

$$
[\boldsymbol{B}]_{xy} = \frac{\mathbb{P}_{XY}(x,y)}{\sqrt{\mathbb{P}_X(x)}\sqrt{\mathbb{P}_Y(y)}}, \tag{213}
$$

whose singular value decomposition

$$
\boldsymbol{B} = \sum_{t \geq 0} \sigma_t \ \boldsymbol{a}_t \boldsymbol{b}_t^T \tag{214}
$$

has a trivial leading mode $\sigma_0 = 1$ carried by $\boldsymbol{a}_0(x) = \sqrt{\mathbb{P}_X(x)}$, $\boldsymbol{b}_0(y) = \sqrt{\mathbb{P}_Y(y)}$, and $\rho^*(X;Y) = \sigma_1$, the second singular value. The associated left/right singular vectors, renormalized by $f_t^*(x) = \boldsymbol{a}_t(x)/\sqrt{\mathbb{P}_X(x)}$ and $g_t^*(y) = \boldsymbol{b}_t(y)/\sqrt{\mathbb{P}_Y(y)}$, are the **canonical score functions** — automatically centered and orthonormal in $L^2$, $\mathbb{E}[f_t^*] = 0$ and $\mathbb{E}[f_s^* f_t^*] = \delta_{st}$, so that they satisfy the constraints of Eqn. (212)° — and they induce the **modal (spectral) decomposition** of the joint law [211]

$$
\frac{\mathbb{P}_{XY}(x,y)}{\mathbb{P}_X(x)\mathbb{P}_Y(y)} = 1 + \sum_{t \geq 1} \sigma_t \ f_t^*(x) g_t^*(y). \tag{215}
$$

The modal expansion is the singular value decomposition of the **conditional-expectation operator** $T : L^2(\mathbb{P}_X) \to L^2(\mathbb{P}_Y)$, $(Tf)(y) = \mathbb{E}[f(X) \mid Y = y]$: the $\sigma_t$ are its singular values and the $f_t^*, g_t^*$ its singular functions. Since $T$ maps between different spaces it is not self-adjoint, and it is the round trip $T^*T$ — alternate conditioning on $Y$ then on $X$ — that is diagonalized, with non-trivial spectrum $\{\sigma_t^2\}$. The **alternating conditional expectation (ACE)** algorithm of Breiman and Friedman [212] is precisely power iteration on $T^*T$, and extracts the leading modes. The squared modal energy sums to the $\chi^2$-divergence between the joint and the product of margins,

[8] Rényi [31] axiomatized dependence measures $\theta(X, Y)$ via six postulates: (A) defined for any pair of non-constant random variables, (B) symmetric, (C) normalized $0 \leq \theta \leq 1$, (D) vanishes iff independent, (E) equals 1 iff functionally related, (F) invariant under measurable transformations. He showed that the maximal correlation $\rho^*(X;Y)$ satisfies all six.

$$\chi^2(\mathbb{P}_{XY} \parallel \mathbb{P}_X \mathbb{P}_Y) = \sum_{t \geq 1} \sigma_t^2 = \left\| \boldsymbol{B} - \boldsymbol{a}_0 \boldsymbol{b}_0^T \right\|_F^2, \tag{216}$$

so the HGR spectrum $\{\sigma_t\}$ is an orthogonal decomposition of that $\chi^2$ form, with $\rho^* = \sigma_1$ its leading singular value.

It is worth being explicit that the warrant shifts at this point, since the rest of the chapter leans on the shifted version. Rényi’s axioms certify a single number, $\rho^* = \sigma_1$: they say what makes a scalar dependence measure canonical, and they are silent about the modes below the leading one. Nothing in Eqn. (212)° licenses retaining a top-$k$ block rather than the first mode alone. What licenses it is Eqn. (216)°. Because the decomposition is **orthogonal**, each mode carries an additively separate share of one divergence, so the spectrum is not merely a convenient basis but a graded accounting of the total dependence, and by the Eckart–Young theorem the top-$k$ block captures the largest share any rank-$k$ object can. The axioms supply the leading mode; the $\chi^2$ identity promotes the remainder of the spectrum from spectral bookkeeping into a ranked measure. Dependence between $X$ and $Y$ thus admits a ranked modal expansion, and truncating to the top $k$ modes is the natural low-rank approximation in the $\chi^2$ geometry. What remains, before any architecture is mentioned, is to say why that geometry is the right one.

**HGR as the modal reading of mutual information.** The $\chi^2$ form of Eqn. (216)° is not a convenient surrogate chosen for its spectral tractability: it is what mutual information looks like near independence. Mutual information is the KL divergence between a joint and its product of margins,

$$I(X; Y) = D_{\mathrm{KL}}(\mathbb{P}_{XY} \parallel \mathbb{P}_X \mathbb{P}_Y), \tag{217}$$

the same relative comparison that Section 2.5 placed at the center of Level B. It is a **global** functional: every order of dependence between $X$ and $Y$ contributes. In a neighborhood of the independent law $\mathbb{P}_X \mathbb{P}_Y$, the Fisher–Rao geometry of Definition 7.1.1 linearizes this KL: the expansion has no linear term, and its leading term in bits is proportional to the $\chi^2$-divergence,

$$D_{\mathrm{KL}}(\mathbb{P}_{XY} \parallel \mathbb{P}_X \mathbb{P}_Y) = \frac{\log_2 e}{2} \chi^2(\mathbb{P}_{XY} \parallel \mathbb{P}_X \mathbb{P}_Y) + o\left( \| \mathbb{P}_{XY} - \mathbb{P}_X \mathbb{P}_Y \|^2 \right), \tag{218}$$

so that, to leading order in the deviation from independence,

$$I(X; Y) \approx \frac{\log_2 e}{2} \chi^2(\mathbb{P}_{XY} \parallel \mathbb{P}_X \mathbb{P}_Y). \tag{219}$$

Throughout what follows, “first-order” refers to this first non-vanishing order of the local expansion. Combined with Eqn. (216)°, the HGR modes are therefore the principal axes of that first-order mutual-information geometry: the singular vectors of Eqn. (213)° diagonalize the local $\chi^2$ form of $I$, and truncating to the top $k$ modes gives the best rank-at-most-$k$ approximation in this quadratic form. A smooth geometric interpretation requires a regular patch, as in Theorem 7.1.1.[9]

[9] The factor $(\log_2 e)/2$ converts the quadratic form to bits near independence. Outside the local regime the surrogate remains one-sidedly informative: $I(X; Y) \leq \log_2(1 + \chi^2(\mathbb{P}_{XY} \parallel \mathbb{P}_X \mathbb{P}_Y))$ by Jensen’s inequality, so vanishing $\chi^2$-energy certifies vanishing mutual information even far from independence.

This closes the population theory, and it is worth marking what has and has not been assumed. Eqn. (215)° and Eqn. (216)° are **identities** about an arbitrary joint law on finite alphabets; Eqn. (219)° is a controlled local expansion, with an explicit remainder and a one-sided global fallback in the footnote. Nothing so far refers to a Transformer, to embeddings, or to learning. The reading is complete on its own terms: dependence has a ranked spectrum, the spectrum is an orthogonal decomposition of $\chi^2$, and scaling $\chi^2$ by $(\log_2 e)/2$ gives first-order mutual information in bits. Everything in the remainder of this subsection is the **architectural** question of how faithfully a Transformer head can realize that object, and every relation from here on is accordingly an approximation whose error terms we track explicitly.

**The Attention gate as a rank-constrained modal scorer.** Recall from Definition 3.3.1 that the unscaled score between the immediate predecessor $\boldsymbol{u}_{i-1}$ (the “query” role, playing $X$) and a prefix token $\boldsymbol{u}_j$ (the “context” role, playing $Y$) is the potentially asymmetric bilinear form $\boldsymbol{u}_{i-1}^T \boldsymbol{J} \boldsymbol{u}_j$ with $\boldsymbol{J} = \boldsymbol{W}_{\mathrm{q}}^T \boldsymbol{W}_{\mathrm{k}}$, and that the head width $d$ (written $d_k$ there) bounds $\mathrm{rank}(\boldsymbol{J})$. The question is **not** whether this form resembles Eqn. (215)° — every bilinear form is a sum of products, so a resemblance is guaranteed and means nothing. The question is whether the head realizes the **best available** rank-$d$ approximation to the dependence structure, and under what conditions. We answer in two steps: a lemma that identifies the optimal rank-$d$ scorer with no reference to any architecture, and a theorem that says exactly when an Attention head attains it.

Write the **dependence kernel** of the query–context pair as the left-hand side of Eqn. (215)° with the independent baseline removed,

$$\Delta(x, y) := \frac{\mathbb{P}_{XY}(x, y)}{\mathbb{P}_X(x)\mathbb{P}_Y(y)} - 1 = \sum_{t \geq 1} \sigma_t \; f_t^*(x) g_t^*(y), \tag{220}$$

and measure how well a scorer $s$ reproduces it in the geometry that Eqn. (216)° and Eqn. (219)° selected, namely $L^2$ under the **product** of the marginals:

$$\mathcal{E}(s) := \mathbb{E}_{X \sim \mathbb{P}_X} \mathbb{E}_{Y \sim \mathbb{P}_Y} \left[ (\Delta(X, Y) - s(X, Y))^2 \right]. \tag{221}$$

Writing $\Delta$ for a **single pair** is already a hypothesis, and it is the one most easily overlooked, so we name it and keep it in force for the whole of Chapter 8:

*(H0)* ***Pairwise factorization.*** The head’s target is the family of pairwise kernels $\left\{\Delta_j\right\}_{j<i}$ obtained by setting $(X, Y) = \left(\boldsymbol{U}_{i-1}, \boldsymbol{U}_j\right)$ one position at a time, and the dependence of the query on the prefix **block** $\boldsymbol{U}_{1:i-1}$ is exhausted by that family.

The justification is architectural rather than probabilistic: a head computes one scalar per position and then aggregates, so what it can express is a **position-separable** functional of the prefix. Three-body structure — configurations in which $\boldsymbol{u}_{j_1}$ and $\boldsymbol{u}_{j_2}$ matter jointly for the query in a way not reducible to their separate scores — lies outside Eqn. (220)° from the outset, and no choice of $\boldsymbol{W}_{\mathrm{q}}, \boldsymbol{W}_{\mathrm{k}}$ recovers it. (H0) is therefore not a hypothesis that the results below could relax; it is the boundary of the object they describe, and Remark 8.1.2 records how depth and the feedforward sublayers recover part of what it excludes.

**Lemma 8.1.1** (Optimal Low-Rank Modal Scorer): For $d \geq 1$ let

$$\mathcal{S}_d := \left\{ s(x, y) = \sum_{t=1}^{d} a_t(x)\ b_t(y) \ : \ a_t \in L^2(\mathbb{P}_X),\ b_t \in L^2(\mathbb{P}_Y) \right\} \tag{222}$$

be the separable scorers of rank at most $d$. Then

$$\min_{s \in \mathcal{S}_d} \mathcal{E}(s) = \sum_{t > d} \sigma_t^2, \tag{223}$$

attained at the modal truncation $s_d^* = \sum_{t=1}^{d} \sigma_t\ f_t^*\ g_t^*$, uniquely so when $\sigma_d > \sigma_{d+1}$. Since $\mathcal{E}(0) = \chi^2(\mathbb{P}_{XY} \parallel \mathbb{P}_X \mathbb{P}_Y)$, a rank-$d$ scorer captures at most the fraction $\sum_{t \leq d} \sigma_t^2 / \chi^2$ of the dependence.

*Proof*: Under the product measure $\mathcal{E}(s) = \|\Delta - s\|^2$ in $L^2(\mathbb{P}_X \otimes \mathbb{P}_Y)$, and the correspondence between kernels and Hilbert–Schmidt operators $L^2(\mathbb{P}_X) \to L^2(\mathbb{P}_Y)$ identifies $\mathcal{S}_d$ with the operators of rank at most $d$, the $L^2$ norm with the Hilbert–Schmidt norm. The canonical functions are orthonormal systems in their respective spaces, so Eqn. (220)° **is** the Schmidt decomposition of $\Delta$, with singular values $\sigma_1 \geq \sigma_2 \geq \ldots$. The Schmidt–Mirsky form of the Eckart–Young theorem then gives the best rank-$d$ approximant as the truncation to the $d$ largest singular values, with squared residual the tail sum, and uniqueness under a spectral gap. Finally $\mathcal{E}(0) = \|\Delta\|^2 = \sum_{t \geq 1} \sigma_t^2$, which is Eqn. (216)°. ■

The lemma is a statement about the joint law alone; no embedding, matrix or network has appeared. It fixes the target. The next statement is where the architecture enters, and it separates cleanly into an unconditional half and a conditional one.

**Theorem 8.1.1** (Attention Logit as the Optimal Low-Rank Modal Scorer): Assume (H0), so that the head's target is the pairwise kernel Eqn. (220)°, and consider one head of width $d$ acting on $(\boldsymbol{U}_{i-1}, \boldsymbol{U}_j)$, with gate $\boldsymbol{J} = \boldsymbol{W}_{\mathrm{q}}^T \boldsymbol{W}_{\mathrm{k}}$ for $\boldsymbol{W}_{\mathrm{q}}, \boldsymbol{W}_{\mathrm{k}} \in \mathbb{R}^{d \times \kappa_{\mathrm{rep}}}$ and bilinear scorer $s_{\boldsymbol{J}}(\boldsymbol{u}, \boldsymbol{u}') = \boldsymbol{u}^T \boldsymbol{J} \boldsymbol{u}'$.

1. **Lower bound, unconditional.** Since $\operatorname{rank}(\boldsymbol{J}) \leq d$ we have $s_{\boldsymbol{J}} \in \mathcal{S}_d$, hence

   $$\mathcal{E}(s_{\boldsymbol{J}}) \geq \sum_{t > d} \sigma_t^2 \tag{224}$$

   for every choice of $\boldsymbol{W}_{\mathrm{q}}, \boldsymbol{W}_{\mathrm{k}}$ and every law of the embeddings. No head of width $d$ can score below the modal tail.

2. **Achievability, conditional.** Assume
   - (H1) **centering and whitening**: $\mathbb{E}[\boldsymbol{U}] = \boldsymbol{0}$ and $\mathbb{E}[\boldsymbol{U}\boldsymbol{U}^T] = \boldsymbol{I}_{\kappa_{\mathrm{rep}}}$;

- (H2) **linear realizability of the top $\boldsymbol{d}$ modes**: there exist $\boldsymbol{\varphi}_t, \boldsymbol{\psi}_t \in \mathbb{R}^{\kappa_{\text{rep}}}$ with $f_t^*(\boldsymbol{u}) = \boldsymbol{\varphi}_t^T \boldsymbol{u}$ and $g_t^*(\boldsymbol{u}) = \boldsymbol{\psi}_t^T \boldsymbol{u}$ for all $t \leq d$.

   Then $\{\boldsymbol{\varphi}_t\}_{t \leq d}$ and $\{\boldsymbol{\psi}_t\}_{t \leq d}$ are Euclidean orthonormal, the matrix

$$\boldsymbol{J}^* := \sum_{t=1}^{d} \sigma_t \ \boldsymbol{\varphi}_t \boldsymbol{\psi}_t^T \tag{225}$$

   has that display as its thin singular value decomposition — rank $d$, singular values $\sigma_1 \geq \ldots \geq \sigma_d$ — and $s_{\boldsymbol{J}^*} = s_d^*$, so the bound in (i) holds with equality. The optimum lies inside the head's native parameterization: writing $\boldsymbol{S} = \operatorname{diag}(\sigma_1, \ldots, \sigma_d)$, $\boldsymbol{\Phi} = [\boldsymbol{\varphi}_1, \ldots, \boldsymbol{\varphi}_d]$ and $\boldsymbol{\Psi} = [\boldsymbol{\psi}_1, \ldots, \boldsymbol{\psi}_d]$, the choice $\boldsymbol{W}_{\text{q}} = \boldsymbol{S}^{1/2} \boldsymbol{\Phi}^T$, $\boldsymbol{W}_{\text{k}} = \boldsymbol{S}^{1/2} \boldsymbol{\Psi}^T$ yields $\boldsymbol{W}_{\text{q}}^T \boldsymbol{W}_{\text{k}} = \boldsymbol{J}^*$.

3. **Information cost.** The residual $\chi^2$-energy at the optimum is $\sum_{t>d} \sigma_t^2$, so by Eqn. (216)° and Eqn. (219)° the first-order mutual information splits along the modal budget,

$$I(X;Y) \approx \underbrace{\frac{\log_2 e}{2} \sum_{t=1}^{d} \sigma_t^2}_{\text{retained: } I_d} + \underbrace{\frac{\log_2 e}{2} \sum_{t>d} \sigma_t^2}_{\text{discarded}}, \tag{226}$$

   and a width-$d$ head retains, to this order, the fraction $I_d / I = \sum_{t \leq d} \sigma_t^2 / \sum_{t \geq 1} \sigma_t^2$ of it. By (i) no head of that width retains more; by (ii) this one attains the bound.

*Proof*: (i) A matrix of rank $r \leq d$ has a thin singular value decomposition $\boldsymbol{J} = \sum_{t=1}^{r} \lambda_t \boldsymbol{\varphi}_t \boldsymbol{\psi}_t^T$, so

$$s_{\boldsymbol{J}}(\boldsymbol{u}, \boldsymbol{u}') = \sum_{t=1}^{r} \lambda_t \ (\boldsymbol{\varphi}_t^T \boldsymbol{u}) \ (\boldsymbol{\psi}_t^T \boldsymbol{u}'), \tag{227}$$

a separable scorer of rank at most $d$ with $a_t(\boldsymbol{u}) = \lambda_t \boldsymbol{\varphi}_t^T \boldsymbol{u}$ and $b_t(\boldsymbol{u}') = \boldsymbol{\psi}_t^T \boldsymbol{u}'$. The bound is Lemma 8.1.1. Neither (H1) nor (H2) is used: bilinear scorers are a **subclass** of $\mathcal{S}_d$, so the lemma's floor applies to them a fortiori.

(ii) The canonical functions satisfy $\mathbb{E}[f_s^* f_t^*] = \delta_{st}$. Under (H2) the left-hand side is $\boldsymbol{\varphi}_s^T \mathbb{E}[\boldsymbol{U}\boldsymbol{U}^T] \boldsymbol{\varphi}_t$, which by (H1) equals $\boldsymbol{\varphi}_s^T \boldsymbol{\varphi}_t$; hence $\boldsymbol{\varphi}_s^T \boldsymbol{\varphi}_t = \delta_{st}$, and symmetrically for $\{\boldsymbol{\psi}_t\}$. Substituting (H2) into the modal truncation,

$$s_d^*(\boldsymbol{u}, \boldsymbol{u}') = \sum_{t=1}^{d} \sigma_t (\boldsymbol{\varphi}_t^T \boldsymbol{u})(\boldsymbol{\psi}_t^T \boldsymbol{u}') = \boldsymbol{u}^T \left( \sum_{t=1}^{d} \sigma_t \boldsymbol{\varphi}_t \boldsymbol{\psi}_t^T \right) \boldsymbol{u}' = \boldsymbol{u}^T \boldsymbol{J}^* \boldsymbol{u}', \tag{228}$$

so $s_{\boldsymbol{J}^*} = s_d^*$ and $\mathcal{E}(s_{\boldsymbol{J}^*}) = \sum_{t>d} \sigma_t^2$ by Lemma 8.1.1. Orthonormality of the $\boldsymbol{\varphi}_t, \boldsymbol{\psi}_t$ together with $\sigma_t > 0$ makes Eqn. (225)° a thin singular value decomposition. The factorization is immediate: $\boldsymbol{W}_{\text{q}}^T \boldsymbol{W}_{\text{k}} = \boldsymbol{\Phi} \boldsymbol{S}^{1/2} \boldsymbol{S}^{1/2} \boldsymbol{\Psi}^T = \boldsymbol{\Phi} \boldsymbol{S} \boldsymbol{\Psi}^T = \boldsymbol{J}^*$.

(iii) By Eqn. (216)° the total $\chi^2$-energy is $\sum_{t \geq 1} \sigma_t^2$; splitting that sum at $t = d$ and applying Eqn. (219)° gives Eqn. (226)°, whose second term is the residual of (ii). ■

**What the theorem does and does not say.** Part (i) is the unconditional half and is the genuine constraint: whatever the embedding law, whatever the training, a width-$d$ head is a rank-$d$ separable scorer and therefore cannot recover more of the dependence than the top $d$ modes contain. The head's width is a **modal budget** in the strict sense that Lemma 8.1.1 assigns it a floor. This is the exact analog, in the $\chi^2$ geometry, of the JL / rate constraints that cap representational fidelity in Chapter 7, and it needs no hypotheses at all.

Part (ii) is the conditional half, and it is the precise sense in which the bilinear gate **is** the modal decomposition rather than merely resembling it: the modal truncation $s_d^*$ becomes a bilinear form exactly when (H1) and (H2) hold, and then the head can represent it exactly, with $\boldsymbol{W}_{\mathrm{q}}, \boldsymbol{W}_{\mathrm{k}}$ carrying the canonical directions scaled by $\sqrt{\sigma_t}$. The two hypotheses are of quite different character. (H1) is a condition on the representation, not on language, and is enforceable by construction — it is what the normalization layers of Remark 8.1.2 deliver. (H2) is a substantive claim about language: that the leading canonical functions of the query–context law are linear in the embedding. Unlike (H0) it is not a boundary of the construction, and unlike (H1) it is not enforceable — but it fails continuously, and the next corollary quantifies by how much.

Let $\mathcal{L}_X := \{\boldsymbol{u} \mapsto \boldsymbol{\varphi}^T \boldsymbol{u} : \boldsymbol{\varphi} \in \mathbb{R}^{\kappa_{\mathrm{rep}}}\}$ be the linear functionals of the embedding, $\hat{f}_t$ the $L^2(\mathbb{P}_X)$-orthogonal projection of $f_t^*$ onto $\mathcal{L}_X$, and define the **linearization gaps**

$$\varepsilon_{\mathrm{lin}} := \sum_{t=1}^{d} \left\| f_t^* - \hat{f}_t \right\|_{L^2(\mathbb{P}_X)}^2, \quad \delta_{\mathrm{lin}} := \sum_{t=1}^{d} \left\| g_t^* - \hat{g}_t \right\|_{L^2(\mathbb{P}_Y)}^2, \quad \eta := \sqrt{\varepsilon_{\mathrm{lin}}} + \sqrt{\delta_{\mathrm{lin}}}. \tag{229}$$

**Corollary 8.1.1** (Graceful Degradation of Linear Realizability): Write $R_d := \left(\sum_{t>d} \sigma_t^2\right)^{1/2}$ for the modal tail and $S_d := \left(\sum_{t \leq d} \sigma_t^2\right)^{1/2}$ for the retained energy. Then, with no hypothesis beyond (H0),

$$R_d^2 \leq \min_{\mathrm{rank}(\boldsymbol{J}) \leq d} \mathcal{E}(s_{\boldsymbol{J}}) \leq (R_d + S_d \, \eta)^2 = R_d^2 + 2 R_d S_d \, \eta + S_d^2 \, \eta^2. \tag{230}$$

The excess over the floor is thus $O(\eta)$ as $\eta \to 0$; and $\eta = 0$ holds exactly when (H2) does, in which case both bounds collapse to $R_d^2$ and Theorem 8.1.1(ii) is recovered.

*Proof*: The lower bound is Theorem 8.1.1(i). For the upper bound take the explicit competitor $\hat{\boldsymbol{J}} := \sum_{t=1}^{d} \sigma_t \hat{\boldsymbol{\varphi}}_t \hat{\boldsymbol{\psi}}_t^T$, where $\hat{f}_t = \hat{\boldsymbol{\varphi}}_t^T \boldsymbol{u}$ and $\hat{g}_t = \hat{\boldsymbol{\psi}}_t^T \boldsymbol{u}$; it has rank at most $d$, and its scorer is $\hat{s} = \sum_{t \leq d} \sigma_t \hat{f}_t \hat{g}_t$. Split the residual as $\Delta - \hat{s} = (\Delta - s_d^*) + (s_d^* - \hat{s})$. The first term has norm $R_d$ by Lemma 8.1.1. For the second, the triangle inequality and the product structure of the norm on $L^2(\mathbb{P}_X \otimes \mathbb{P}_Y)$ give

$$
\begin{aligned}
\|s_d^* - \hat{s}\| &\leq \sum_{t=1}^{d} \sigma_t \left\| f_t^* g_t^* - \hat{f}_t \hat{g}_t \right\| \\
&\leq \sum_{t=1}^{d} \sigma_t \left( \left\| f_t^* - \hat{f}_t \right\| \|g_t^*\| + \left\| \hat{f}_t \right\| \|g_t^* - \hat{g}_t\| \right),
\end{aligned}
\tag{231}
$$

where we inserted $\pm \hat{f}_t g_t^*$. Now $\|g_t^*\| = 1$ by canonical normalization, and $\left\|\hat{f}_t\right\| \leq \|f_t^*\| = 1$ because orthogonal projection is a contraction, so the right-hand side is at most $\sum_{t \leq d} \sigma_t \left( \left\| f_t^* - \hat{f}_t \right\| + \|g_t^* - \hat{g}_t\| \right)$. Cauchy–Schwarz over $t$ bounds this by $S_d \left( \sqrt{\varepsilon_{\text{lin}}} + \sqrt{\delta_{\text{lin}}} \right) = S_d \eta$. Hence $\|\Delta - \hat{s}\| \leq R_d + S_d \eta$, and squaring gives Eqn. (230)°. Finally $\eta = 0$ iff each $f_t^*, g_t^*$ equals its own projection onto the linear class, which is (H2). ■

Exact optimality of the bilinear gate is therefore the boundary case $\eta = 0$, and the modal reading of Attention is in the end a quantitative claim about how close to that boundary natural language sits — with $\eta$ a measurable quantity, not a rhetorical hedge.

Collapsed into one display, the theorem reads

$$
\begin{aligned}
\frac{\mathbb{P}_{\boldsymbol{U}_{i-1} \boldsymbol{U}_j}(\boldsymbol{u}_{i-1}, \boldsymbol{u}_j)}{\mathbb{P}_{\boldsymbol{U}_{i-1}}(\boldsymbol{u}_{i-1}) \ \mathbb{P}_{\boldsymbol{U}_j}(\boldsymbol{u}_j)} - 1 &= \sum_{t \geq 1} \sigma_t \ f_t^*(\boldsymbol{u}_{i-1}) \ g_t^*(\boldsymbol{u}_j) \\
&\approx \sum_{t=1}^{d} \sigma_t \ f_t^*(\boldsymbol{u}_{i-1}) \ g_t^*(\boldsymbol{u}_j).
\end{aligned}
\tag{232}
$$

The equality is Eqn. (215)°, exact, carrying the **complete** spectrum. The approximation is the truncation of Lemma 8.1.1, whose cost is quantified as $\sum_{t>d} \sigma_t^2$ — and it is the **only** approximation in the display. Its right-hand side is, under (H1)–(H2), exactly the Attention logit $\boldsymbol{u}_{i-1}^T \boldsymbol{J}^* \boldsymbol{u}_j$ of Theorem 8.1.1(ii); away from those hypotheses that last identification degrades by the linearization gap Eqn. (229)°. One scale convention is suppressed throughout: the head applies $1/\sqrt{d}$ and a temperature to the logit, so the identification holds up to a positive multiple, which $\text{softmax}$ absorbs into $T$ rather than into the score.

This is the scoring-side claim in full. **The Attention logit is a first-order approximation of query–context mutual information**: a single head retains the leading $d$ HGR modes of $I$ — the directions in which mutual information grows fastest — and discards the tail. The echo with Chapter 6 is deliberate. There, meaning is scored by the **scalar** pair $I(X; V)$, $I(V; Y)$ — compression relative to a relevance variable. Here, the same mutual information is opened into its **modal spectrum**: IB budgets how much $I$ to keep; HGR says which directions of $I$ to keep; the Attention logit implements that truncated spectrum as a bilinear gate. When one head’s modal budget is insufficient, the architecture stacks $h$ heads in parallel; the information-theoretic content of that design — including its multiterminal CEO reading — is developed in Section 8.2. The two chapters therefore decompose the same relative primitive at complementary granularities — rate versus mode — rather than introducing two independent meaning-measures.

**Remark 8.1.1** (ACE and Attention Training): Theorem 8.1.1 says that the optimum $\boldsymbol{J}^*$ is **representable** by a head; it says nothing about whether training finds it, and the claim that a trained $\boldsymbol{J}$ approaches $\boldsymbol{J}^*$ invites the objection that nothing in Transformer training computes a CDM. ACE operates at the **population** level: given the true joint law $\mathbb{P}_{XY}$, it computes the canonical functions $\{f_t^*, g_t^*\}$ by iteratively refining $f^{(k+1)} \propto \mathbb{E}\left[g^{(k)}(Y) \mid X\right]$ and $g^{(k+1)} \propto \mathbb{E}\left[f^{(k+1)}(X) \mid Y\right]$ until convergence to the leading eigenfunctions of the conditional-expectation operator. Transformer training works at the **finite-sample** level: $\boldsymbol{W}_{\mathrm{q}}, \boldsymbol{W}_{\mathrm{k}}$ are learned by stochastic gradient descent on the empirical next-token prediction loss, without ever forming conditional-expectation estimates or invoking ACE.

What the two share is the object they target, not the route they take, and the distance between them is exactly the one that separates an information-theoretic from an algorithmic guarantee. Theorem 8.1.1 places $\boldsymbol{J}^*$ below the **information-theoretic** threshold: the top $d$ modes are determined by the joint law, and no head of width $d$ can recover more of the dependence than they contain. Whether stochastic gradient descent on the empirical cross-entropy **reaches** $\boldsymbol{J}^*$ is a separate, **algorithmic** question, and nothing proved here answers it — the training objective is not the modal error $\mathcal{E}(s)$ of Eqn. (221)°, and the two functionals need not share minimizers. The most that can be claimed is therefore conditional: **if** the training distribution matches the true query–context law, **if** (H1)–(H2) hold, and **if** the problem lies below the algorithmic threshold of its own learning dynamics, then in the large-sample regime the learned $\boldsymbol{J} = \boldsymbol{W}_{\mathrm{q}}^T \boldsymbol{W}_{\mathrm{k}}$ approaches the rank-$d$ truncation of the population CDM and its singular vectors approach the top $d$ modes. The third hypothesis is not innocuous: the statistical physics of inference routinely exhibits a **hard phase** in which a solution exists and is information-theoretically identifiable while every local algorithm fails to find it [37], [38], [40], and whether modal recovery in an Attention head admits such a phase is posed as an open problem in Section 12.9. ACE is accordingly a **recognition tool** — it makes the modal structure computationally explicit and confirms that the HGR decomposition is not merely an existence theorem but a tractable spectral object — rather than a procedural blueprint for how Attention modules should be trained, still less evidence that training performs it. Its interpretive payoff is that the per-head width $d$ is revealed as a modal-capacity hyperparameter; Section 8.2 extends the reading to the pair $(h, d)$.

**From modal score to Attention weights: the MaxEnt completion.** A first-order mutual-information score is still not a distribution over prefix positions. The passage from the score vector $\left(\boldsymbol{u}_{i-1}^T \boldsymbol{J} \boldsymbol{u}_j\right)_{j=1}^{i-1}$ to the Attention weights $\pi_{ij}$ is a separate variational question, answered by Jaynes’ **maximum-entropy principle** [32]: among all distributions on the prefix positions $\{1, ..., i-1\}$ whose expected modal score matches the observed value, the softmax law is the unique maximizer of Shannon entropy. The entropy here is that of the **weight distribution** $q$, not a token-wise semantic entropy — consistent with Section 2.5, $H$ still does not characterize meaning; it only selects the least-committal aggregation given a meaning-bearing score.

**Theorem 8.1.2** (Attention Weights as the MaxEnt Completion of the Modal Score): Fix the query $\boldsymbol{u}_{i-1}$ and let $s_j = \boldsymbol{u}_{i-1}^T \boldsymbol{J} \boldsymbol{u}_j$, $j = 1, ..., i-1$, be the modal scores of Theorem 8.1.1, not all equal. For every constraint level $c$ in the open interval $\left(\min_j s_j, \max_j s_j\right)$, the entropy maximization over the simplex

$$\pi_{i\cdot} = \arg\max_{q \in \Delta^{i-2}} \left\{ H(q) \ : \ \sum_{j=1}^{i-1} q_j \ s_j = c \right\} \tag{233}$$

has a solution, the solution is unique, and it is the Gibbs law

$$\pi_{ij} = \frac{2^{\beta s_j}}{\sum_l 2^{\beta s_l}}, \tag{234}$$

where $\beta = \beta(c)$ is the moment multiplier for entropy in bits. The map $\beta \mapsto \mathbb{E}_\beta[s]$ is a strictly increasing bijection from $\mathbb{R}$ onto $\left(\min_j s_j, \max_j s_j\right)$, so $\beta(c)$ is well defined. For unscaled scores, $\beta = (\log_2 e)/\sqrt{d_k}$ gives the position weights of Definition 3.3.1. The temperature $T$ acts separately on vocabulary logits. Equivalently, $\pi_{i\cdot}$ is the $e$-projection (Definition 7.3.1) of the uniform prior onto the affine set $\{q : \mathbb{E}_q[s] = c\}$.

*Proof*: **Existence and uniqueness.** The feasible set $C_c = \left\{q \in \Delta^{i-2} : \sum_j q_j s_j = c\right\}$ is the intersection of a compact convex polytope with a hyperplane, hence compact and convex; it is non-empty because $c$ lies strictly between the extreme values of $s$, which are attained at vertices of the simplex. Shannon entropy is continuous and **strictly** concave on $\Delta^{i-2}$, so it attains its maximum on $C_c$ at a unique point.

**Form of the maximizer.** For interior $c$ a feasible distribution with all entries positive exists. Moving from a boundary point toward this distribution has infinite positive entropy derivative. Thus the maximum lies in the relative interior. Use the Lagrangian in bits

$$\mathcal{L}(q, \beta, \nu) = H(q) + \beta \left( \sum_j q_j s_j - c \right) + \nu \left( \sum_j q_j - 1 \right). \tag{235}$$

Differentiating gives $-\log_2 q_j - \log_2 e + \beta s_j + \nu = 0$. Thus $q_j \propto 2^{\beta s_j}$, which gives Eqn. (234)° after normalization.

**Determination of $\boldsymbol{\beta}$.** Let $\Lambda(\beta) = \log_2 \sum_j 2^{\beta s_j}$. Then $\Lambda'(\beta) = \mathbb{E}_\beta[s]$ and $\Lambda''(\beta) = \mathrm{Var}_\beta(s)/(\log_2 e) > 0$ since the scores are nonconstant. As $\beta$ tends to $-\infty$ or $+\infty$, the law concentrates on the minimizing or maximizing indices, respectively. The mean score therefore increases continuously from $\min_j s_j$ to $\max_j s_j$, so each interior $c$ determines a unique $\beta(c)$.

**Information-projection form.** On a finite index set, $H(q) = \log_2(i-1) - D_{\mathrm{KL}}(q \parallel \mathrm{Unif})$, so maximizing $H$ over $C_c$ is minimizing $D_{\mathrm{KL}}(q \parallel \mathrm{Unif})$ over the same affine set. The minimization is over the **first** argument and $C_c$ is $m$-flat, so this is the $e$-projection of Definition 7.3.1, and Theorem 7.3.1(ii) applies to it with equality. ■

**The two-part optimality and its boundary.** The two theorems together establish Attention as an **information-geometrically optimal architecture under explicit hypotheses**, each half answering a different question. Theorem 8.1.1(i) bounds every width-$d$ head from below by the modal tail $\sum_{t>d} \sigma_t^2$, and Theorem 8.1.1(ii) shows the bound is attained — by a bilinear gate, in the head’s own parameterization — precisely when (H1) and (H2) hold; through Eqn. (219)° this is optimality in first-order mutual information. Theorem 8.1.2 asserts that, **given** that score, the $\mathrm{softmax}$ weights are the unique maximum-entropy distribution under a first-moment constraint. The bilinear form supplies the sufficient statistic; the $\mathrm{softmax}$ supplies the maximum-entropy law over positions given that statistic. Neither half can be dropped without breaking the other: a modal score without MaxEnt completion is not a distribution, and a MaxEnt distribution without the modal sufficient statistic has nothing to be committal about.

The qualifier “under explicit hypotheses” carries real weight, and it is worth collecting the hypotheses in one place, since they have entered the argument at different points. The optimality is **architectural** rather than **universal**: it explains why the Attention module takes the bilinear-plus-$\mathrm{softmax}$ form (Definition 3.3.1) rather than, say, a full-rank asymmetric matrix or a $\mathrm{hardmax}$ selector, but it does not claim that every dependency structure in natural language is well-approximated by a low-rank bilinear kernel. Four postulates delimit the scope.

1. **Bilinear sufficiency.** This is hypothesis (H2) of Theorem 8.1.1 together with the pairwise factorization (H0). Both halves can fail. Nonlinear canonical functions are the linearization gap Eqn. (229)°, whose cost is bounded in Corollary 8.1.1; higher-order interactions — the joint effect of $\boldsymbol{u}_{j_1}, \boldsymbol{u}_{j_2}$ on the query that does not split into separate $\boldsymbol{u}_{i-1}^T \boldsymbol{J} \boldsymbol{u}_{j_1}$ and $\boldsymbol{u}_{i-1}^T \boldsymbol{J} \boldsymbol{u}_{j_2}$ terms — lie outside the modal span altogether. Transformer architectures mitigate the second through the feedforward sublayers (Definition 3.3.1), which reintroduce nonlinearity after the linear Attention aggregation, and through depth, since later layers score representations that already aggregate earlier ones; intra-Attention higher-order kernels remain an active frontier [213].
2. **Canonical normalization.** This is hypothesis (H1) of Theorem 8.1.1: without centering and whitening, Euclidean orthonormality of the singular vectors of $\boldsymbol{J}$ is not $L^2(\mathbb{P})$ orthonormality of the score functions they induce, and the Euclidean singular values carry no modal meaning. This is a condition on the representation rather than on the language, and unlike the other three it is enforceable by construction.
3. **Full-support aggregation.** The MaxEnt completion ranges over **all** causally admissible positions $\{1, ..., i-1\}$, each scored independently by the same kernel. The causal mask of Definition 3.3.1 is not a counterexample but the domain on which the postulate is asserted: within the visible prefix, no position may be discarded before scoring. Equivalently, the modal energy is not concentrated on a subset of the prefix identifiable in advance of the score — if it were, the discarded positions would cost nothing and the aggregation could be restricted for free. This is the one postulate whose **cost** is computed rather than merely delimited: Section 8.3 shows that asserting it over an unboundedly growing prefix is precisely what makes the Attention output forget at rate $1/L$.

4. **First-moment adequacy.** Theorem 8.1.2's constraint uses only the expected score $\sum_j \pi_{ij} s_j$; richer statistics (variance, skewness, or the full empirical distribution of scores) could in principle support tighter aggregation laws. Practical Attention uses the first moment because it is the minimal sufficient statistic for the exponential family induced by the bilinear energy, but contexts where the score distribution is multimodal or heavy-tailed may benefit from augmented constraints.

The HGR–MaxEnt derivation thus serves as the **null hypothesis** for Attention design: departures from the bilinear-softmax form are justified exactly when one or more of these postulates is empirically violated, and the added architectural complexity buys representational power in proportion to the severity of that violation. Remark 8.1.2 reads the standard families of Transformer variants as exactly such departures, one postulate at a time.

**Remark 8.1.2** (Transformer Variants and the Postulates): Each family of Transformer variants can be read as the relaxation of one postulate, which turns an unordered catalog into a taxonomy indexed by failure mode.

**Higher-order kernels** (bilinear sufficiency) replace the bilinear score $\boldsymbol{u}_{i-1}^T \boldsymbol{J} \boldsymbol{u}_j$ with polynomial or tensor-product terms to capture dependencies that do not factor through rank-$d$ linear modes. Examples include polynomial Attention, which uses $\sum_{|\alpha| \leq p} \boldsymbol{u}_{i-1}^{\alpha} \boldsymbol{J}_{\alpha} \boldsymbol{u}_j^{\alpha}$ for multi-index $\alpha$; and tensor Attention, which replaces the matrix $\boldsymbol{J}$ with a higher-order tensor contracted along multiple axes. These extensions are motivated by tasks where query–context correlation exhibits high-order structure — e.g., compositional semantics in which the relevance of token $j$ depends on products of its features rather than their linear combination — but they incur cubic or higher scaling in head dimension and are less commonly deployed in production systems.

**Sparse and structured Attention** (full-support aggregation) drops positions from the prefix before scoring. Rather than computing $\pi_{ij}$ for all $j < i$, these methods restrict the support of $\pi_{i\cdot}$ to a learned or heuristic subset. Sparse Attention patterns (e.g., local windows, strided patterns, or global + local hybrids) reduce the quadratic cost of full Attention at the expense of requiring multi-hop reasoning across layers to propagate information beyond the sparsity horizon. Routing mechanisms (e.g., clustered Attention or learned gating) adaptively prune irrelevant positions based on coarse query–key similarity, effectively imposing a data-dependent sparsity pattern. The Local Attention of Longformer, the blockwise patterns of BigBird, and the axial Attention of vision Transformers all fall into this category. From the HGR perspective, these methods implicitly assert that the tail of the modal spectrum $\sigma_t$ has compact spatial support, so that truncating the prefix incurs negligible $\chi^2$ loss. They are also the only family that moves the $1/L$ frontier of Section 8.3, for the reason that the frontier and the postulate are the same object seen from two sides.

**Augmented statistics and temperature modulation** (first-moment adequacy) condition the softmax on richer information than the scalar score $s_j = \boldsymbol{u}_{i-1}^T \boldsymbol{J} \boldsymbol{u}_j$. Mixture-of-softmax mechanisms learn multiple temperature parameters or even multiple independent score functions, then combine them via a gating network; this allows the model to maintain multimodal aggregation distributions when a single exponential family is too restrictive. Learnable temperature schedules (layer-wise or position-wise) adjust the entropy–accuracy tradeoff dynamically, effectively interpolating between the maximum-entropy limit ($\beta \to 0$, uniform $\pi$) and the greedy limit ($\beta \to \infty$, concentration on maximizers). Gated linear Attention and differential Attention, which modulate scores with auxiliary functions of the query and key, can be interpreted as learning position-dependent sufficient statistics beyond the first moment. The FlashAttention family of kernels, while primarily algorithmic (fused attention for memory efficiency), also admits extensions that inject learned bias terms into the score, effectively enriching the MaxEnt constraint set.

The remaining postulate, **canonical normalization**, is not an architectural axis in the same sense: its violation is a property of the representation, and the standard response is not a new scorer but a normalization layer. LayerNorm before the projections, and QK-normalization applied to $\boldsymbol{W}_{\mathrm{q}}\boldsymbol{u}_{i-1}$ and $\boldsymbol{W}_{\mathrm{k}}\boldsymbol{u}_j$ directly, are precisely devices that push the semantic vectors toward the centered, isotropic regime in which the Euclidean SVD of $\boldsymbol{J}$ and the $\chi^2$ truncation of the CDM agree. Under this reading their well-documented stabilizing effect on training is not incidental: they are what makes the modal identification of Theorem 8.1.1 approximately valid in the first place.

Each postulate also comes with a measurable diagnostic — the residual $\chi^2$ energy in higher-order terms, the anisotropy of $\mathrm{Cov}(\boldsymbol{U})$ on the retained subspace, the decay of $\sigma_t$ with spatial distance, the multi-modality of the score distribution — so the choice among variants is in principle empirical rather than stylistic.

Chapter 9 develops Theorem 8.1.2 into the energy-based formulation of the Attention module, reading $-s_j$ as a localized energy and $\pi_{i\cdot}$ as the induced Boltzmann law; the derivation there is the thermodynamic restatement of the MaxEnt half, and the maximal-correlation content of the logit is precisely Theorem 8.1.1.

## 8.2. Multi-Head Attention: Parallel Modal Budgets and the CEO Reading

We now extend the single-head setting of Theorem 8.1.1 and Definition 3.3.1 to multiple heads. Write $h$ for the number of heads and equip head $h' \in \{1, \ldots, h\}$ with its own triple $\left(\boldsymbol{W}_{\mathrm{q}}^{(h')}, \boldsymbol{W}_{\mathrm{k}}^{(h')}, \boldsymbol{W}_{\mathrm{v}}^{(h')}\right)$ and bilinear gate $\boldsymbol{J}^{(h')} = \left(\boldsymbol{W}_{\mathrm{q}}^{(h')}\right)^T \boldsymbol{W}_{\mathrm{k}}^{(h')}$. Since the projections have $d$ rows, $\mathrm{rank}\left(\boldsymbol{J}^{(h')}\right) \leq d$, with equality generically. Each head is thus an independent instance of Theorem 8.1.1: writing the thin singular value decomposition $\boldsymbol{J}^{(h')} = \sum_{t=1}^{d} \lambda_t^{(h')} \boldsymbol{\varphi}_t^{(h')} \left(\boldsymbol{\psi}_t^{(h')}\right)^T$, padded with $\lambda_t^{(h')} = 0$ where the rank falls short, its scorer is

$$\boldsymbol{u}_{i-1}^T \boldsymbol{J}^{(h')} \boldsymbol{u}_j = \sum_{t=1}^{d} \lambda_t^{(h')} \left(\boldsymbol{\varphi}_t^{(h')T} \boldsymbol{u}_{i-1}\right) \left(\boldsymbol{\psi}_t^{(h')T} \boldsymbol{u}_j\right), \tag{236}$$

a rank-$d$ separable scorer, subject on its own to the modal-tail floor of Lemma 8.1.1. By Theorem 8.1.2, each head admits its own MaxEnt completion $\pi_{i\cdot}^{(h')}$ over the prefix and its own value-weighted aggregate

$$\tilde{\boldsymbol{v}}_i^{(h')} = \sum_{j=1}^{i-1} \pi_{ij}^{(h')} \boldsymbol{W}_{\mathrm{v}}^{(h')} \boldsymbol{u}_j. \tag{237}$$

The $h$ head outputs are concatenated and linearly projected — $\tilde{\boldsymbol{v}}_i = \boldsymbol{W}_{\mathrm{O}} \left[ \tilde{\boldsymbol{v}}_i^{(1)}; \ldots; \tilde{\boldsymbol{v}}_i^{(h)} \right] = \sum_{h'=1}^{h} \boldsymbol{A}^{(h')} \sum_j \pi_{ij}^{(h')} \boldsymbol{u}_j$ with $\boldsymbol{A}^{(h')} := \boldsymbol{W}_{\mathrm{O}}^{(h')} \boldsymbol{W}_{\mathrm{v}}^{(h')}$ the corresponding block of $\boldsymbol{W}_{\mathrm{O}}$ composed with the value map — before $\Psi_{\mathrm{FFN}}$. The received summary is that this buys $hd$ modal directions instead of $d$. That is correct, but it is worth stating precisely, because the $hd$ modes are not available in the same way that $d$ modes are available to a single head.

**Theorem 8.2.1** (Parallel Modal Budget): Assume (H0) and consider a layer of $h$ heads of width $d$, with scorers $s^{(h')}(\boldsymbol{u}, \boldsymbol{u}') = \boldsymbol{u}^T \boldsymbol{J}^{(h')} \boldsymbol{u}'$.

1. **Per-head floor.** For each $h'$, $s^{(h')} \in \mathcal{S}_d$ and hence $\mathcal{E}\left(s^{(h')}\right) \geq \sum_{t>d} \sigma_t^2$. Parallelism does not raise the modal resolution of any **single** head, and therefore not of any single attention pattern: $\pi_{i\cdot}^{(h')}$ is a function of $s^{(h')}$ alone.

2. **Pooled ceiling.** The pooled scorer $s^{\Sigma} := \sum_{h'} s^{(h')}$ satisfies $s^{\Sigma} \in \mathcal{S}_{hd}$, so

   $$\mathcal{E}(s^{\Sigma}) \geq \sum_{t>hd} \sigma_t^2, \tag{238}$$

   with equality under (H1)–(H2), attained by the disjoint block assignment $\boldsymbol{J}^{(h')} = \sum_{t=(h'-1)d+1}^{h'd} \sigma_t \, \boldsymbol{\varphi}_t \boldsymbol{\psi}_t^T$. The layer's aggregate modal budget is therefore $hd$, and the retained first-order mutual information of Eqn. (226)° rises from $I_d$ to $I_{hd}$.

3. **Parallel is not deeper.** The layer never evaluates $s^{\Sigma}$. Each head applies its own MaxEnt completion (Theorem 8.1.2) to its own scorer **before** aggregation, so the output is $\sum_{h'} \boldsymbol{A}^{(h')} \mathbb{E}_{\pi^{(h')}}[\boldsymbol{U}]$, a mixture of $h$ Gibbs averages at $h$ temperatures, rather than the single Gibbs average against $s^{\Sigma}$ that a width-$hd$ head would form. The two coincide only if $h = 1$ or all $\pi^{(h')}$ agree.

*Proof*: (i) is Theorem 8.1.1(i) applied to head $h'$; as in the single-head rule of Definition 3.3.1, each $\pi_{i\cdot}^{(h')}$ depends on the prefix only through $s^{(h')}$.

(ii) $\mathrm{rank}\left(\sum_{h'} \boldsymbol{J}^{(h')}\right) \leq \sum_{h'} \mathrm{rank}\left(\boldsymbol{J}^{(h')}\right) \leq hd$, so $s^{\Sigma}$ is a bilinear scorer of rank at most $hd$ and Lemma 8.1.1 applies with $d$ replaced by $hd$. Under the block assignment the gates sum telescopically to $\sum_{t \leq hd} \sigma_t \boldsymbol{\varphi}_t \boldsymbol{\psi}_t^T$, which is the rank-$hd$ modal truncation; equality then follows from Theorem 8.1.1(ii) with $d$ replaced by $hd$. The mutual-information statement is Eqn. (226)° at budget $hd$.

(iii) is the definition of the layer, together with the observation that $\sum_{h'} \boldsymbol{A}^{(h')} \mathbb{E}_{\pi^{(h')}}[\boldsymbol{U}]$ is a $\boldsymbol{A}$-weighted mixture whose components are distinct whenever the $\pi^{(h')}$ are. ■

**Corollary 8.2.1** (Capacity Depends Only on the Product): For a fixed total budget $B = hd$, the aggregate retained first-order mutual information $I_B$ of Theorem 8.2.1(ii) depends on $B$ alone and not on the split $(h, d)$. The split is therefore not a modal-capacity decision: it fixes how many **independent** MaxEnt completions the layer performs, and caps at $d$ the modal resolution of each.

This sharpens the informal reading. A **parallel** modal budget is not a deeper truncation, and it is not merely a different route to the same truncation either: at fixed $B = hd$ the spectrum retained is identical, and everything that distinguishes the choices lives in Theorem 8.2.1(iii), on the aggregation side.

**The CEO reading.** The classical **CEO (Chief Executive Officer) problem** of multiterminal source coding [39] asks how $M$ correlated agents, each observing a noisy version of a common latent source and each subject to a rate constraint, should encode **separately** toward a single decoder that reconstructs the source. Multi-head Attention is the encoder-side analog within the IB pipeline of Chapter 6. The latent object is the query–context dependence structure that the Attention encoder must compress into the IB sufficient statistic $\tilde{V}_i$; each head $h'$ is an **agent** that observes the same prefix $\boldsymbol{U}_{1:i-1}$ but filters it through its own learned gate $\boldsymbol{J}^{(h')}$, retaining at most rank-$d$ modal information; the per-head aggregate $\tilde{\boldsymbol{v}}_i^{(h')}$ is the agent's compressed report; and the output projection $\boldsymbol{W}_{\mathrm{O}}$ is the **CEO** that fuses the $h$ reports into the single contextual vector passed to the FFN decoder.

Three structural consequences of the CEO formulation sharpen the HGR modal-budget picture.

1. **Capacity and rate allocation.** If the spectrum $\{\sigma_t\}$ of Eqn. (216)° has effective rank $r_{\mathrm{eff}} > d$, one head of width $d$ necessarily truncates first-order $I$, and by Theorem 8.2.1(ii) the layer's budget $B = hd$ must reach $r_{\mathrm{eff}}$ to avoid truncation. By Corollary 8.2.1, however, the **allocation** of $B$ between depth and parallelism is invisible to capacity — the CEO analogy is therefore not one of rate allocation across agents, where the split would matter, but of **report structure**: how many separately-gated channels the same total rate is carved into. In the Gaussian CEO regime total distortion scales inversely with aggregate rate, and the counterpart here is that the aggregate $B$, not the shape of the split, sets the first-order information floor.
2. **Specialization.** Because the heads optimize separate gates, they need not all approximate the *same* top-$d$ block of the CDM. The disjoint block assignment of Theorem 8.2.1(ii) is the extreme case, in which distinct heads lock onto non-overlapping bands of the modal spectrum — syntactic versus semantic modes, local versus long-range modes, and so on. Perfect disjointness is not required for a gain: any reduction in overlap strictly enlarges the span of the retained HGR score functions, and complete duplication is the degenerate case in which $B$ collapses back to $d$. CEO theory makes the same point in rate language: correlated agents extract complementary components of a shared latent, and the decoder gain exceeds what any one agent could deliver alone.

3. **No pooling before the CEO.** This is Theorem 8.2.1(iii). A single rank-$(hd)$ gate matches the modal count exactly, by Corollary 8.2.1, but forces a **single** MaxEnt distribution over positions — pooling the agents' observations before encoding. Multi-head keeps $h$ separate aggregations $\pi_{i\cdot}^{(h')}$ before $\boldsymbol{W}_{\mathrm{O}}$, so different modal bands can soft-select different prefix supports; that structural option, and not modal capacity, is what the split buys. The concatenation-plus-projection step is then the learned recombination of those band-specific evidence channels, exactly the multiterminal pattern in which separate encoders report to one decoder rather than fusing prematurely.

What this account does *not* settle is whether, under gradient training, the $h$ heads remain approximately independent agents or collapse into correlated copies — that is a question of learning dynamics, taken up via the replica / dynamical mean-field reading in Chapter 10, where it turns out to be decided by a parameter-scaling choice rather than by the architecture. Here the claim is representational: multi-head is how the architecture buys a larger truncated spectrum of $I$ without abandoning the low-rank bilinear-plus-$\mathrm{softmax}$ form whose optimality Theorem 8.1.1 and Theorem 8.1.2 establish. The categorical **dual** of this encoder-side CEO picture — a single encoder routed to many decoders — is the MoE architectural extension developed in Chapter 11; together, the two sides exhibit the CEO pattern at both halves of the canonical Transformer block.

## 8.3. The Sequence Limit: The $1/L$ Bottleneck of Full-Support Aggregation

The two preceding sections read the Attention module on its *positive* side: Theorem 8.1.1 floors the modal fidelity of a width-$d$ head and, under (H1)–(H2), attains that floor; Theorem 8.1.2 identifies the $\mathrm{softmax}$ as the unique least-committal completion of the resulting score; Theorem 8.2.1 extends both to a parallel modal budget. This section turns to the dual, *negative* question — given the same architecture, what are its *engineering-irreducible limits* on long-sequence reasoning? — and the answer is not a new topic but the **price of one of the four postulates**. Full-support aggregation, postulate 3 of Section 8.1, requires the MaxEnt completion to range over **all** causally admissible positions, each scored by the same kernel; that is exactly what makes Theorem 8.1.2 an optimality statement, and exactly what makes the resulting weights *dilute* as the prefix grows. The device is the large-sequence limit $L \to \infty$, and the object is *Attention alone*: we show the Attention output converges almost surely to a length-independent limit at rate $1/L$ — Attention *forgets* — quantify the convergence through a hierarchy of large-deviation and concentration bounds (Gärtner–Ellis, Azuma–Hoeffding, Talagrand $T_2$, Bernstein), and lower-bound the information loss any fixed-dimensional representation must incur.

Three connections to the preceding sections should be kept in view, since they are what makes this section part of the same argument rather than an appendix to it.

1. **The limit is the population Gibbs average.** The limiting value of Theorem 8.3.1.1 is Eqn. (234)° evaluated against the **population** law of the prefix rather than its empirical realization. What follows therefore analyses the very MaxEnt completion whose optimality Theorem 8.1.2 established — not a different aggregation rule that happens to forget.

2. **The modal score survives the change of notation.** Writing $q = \boldsymbol{W}_{\mathrm{q}} \boldsymbol{u}_{i-1}$, $k_j = \boldsymbol{W}_{\mathrm{k}} \boldsymbol{u}_j$ and $v_j = \boldsymbol{W}_{\mathrm{v}} \boldsymbol{u}_j$ for the projected query, key and value, the exponent below is $q \cdot k_j / \sqrt{d} = \boldsymbol{u}_{i-1}^T \boldsymbol{J} \boldsymbol{u}_j / \sqrt{d}$: the modal score of Theorem 8.1.1, at prefix length $L = i - 1$. What dilutes under $L \to \infty$ is the **aggregation** of the modal scores, not the scores themselves — the modal-budget floor of Lemma 8.1.1 is a statement about a single pair and is untouched by sequence length.
3. **The assumption ladder does double duty.** Each result below is gated by an assumption on how strongly the token sequence is correlated. Besides supplying the escape routes from $1/L$, that ladder names a stationarity which Theorem 8.1.1 left implicit: (H0) exhibits the head's target as a **family** $\{\Delta_j\}_{j<i}$ of pairwise kernels, one per position, while a single gate $\boldsymbol{J}$ is shared across the family — coherent only if the kernels share a modal spectrum, which is what shift-invariance of the joint law delivers. Stationary ergodicity is thus the common premise of Theorem 8.3.1.1 and of the modal reading itself, and its failure at the bottom of the ladder is simultaneously the escape from forgetting and the collapse of the shared-gate picture.

The escape routes are read off from those assumptions, and they land back on the postulate: evading the $1/L$ dilution means abandoning full-support aggregation, which is precisely the *sparse and structured Attention* family that Remark 8.1.2 catalogs under that postulate's failure. The forgetting rate is also the sequence-axis factor of the **Attention–FFN capacity mismatch**, whose parameter-axis factor is the Gardner-type exponential storage of the FFN decoder; that contrast needs the statistical-mechanics apparatus of Chapter 9 and is formalized there, in Section 9.4. Like every result in this chapter, what follows is a property of *this specific architecture*, built on the formal Transformer dynamics of Chapter 3.

### 8.3.1. The Limiting Behavior of Attention Output

The results assemble into a hierarchy: a limit theorem for the Attention output (Theorem 8.3.1.1), a family of convergence-rate bounds of increasing strength (Theorem 8.3.2.1, Theorem 8.3.2.2, Theorem 8.3.2.3, Theorem 8.3.2.4), and an information-loss lower bound for any fixed-dimensional representation. Each result is gated by an assumption on how strongly the token sequence is correlated, and the strength of that assumption is exactly what determines whether the $1/L$ bottleneck can be evaded.

These assumptions form a nested hierarchy, from strongest to weakest. The strongest is *i.i.d.*, under which any two tokens are fully independent. Relaxing this to *stationary ergodicity* admits dependencies of arbitrary order provided the dependency structure is time-shift invariant; the limit theorem Theorem 8.3.1.1 requires only this level. Weakening further to $\boldsymbol{\alpha}$**-mixing** permits genuine correlations so long as $\alpha(n) \to 0$ as the lag $n$ grows, which is what the strong (Gärtner–Ellis) convergence-rate bound needs. A **martingale-difference** structure — zero conditional expectation with otherwise arbitrary nonlinear dependence — suffices for the weak (Azuma) bound. The sharp Talagrand $T_2$ bound trades generality for geometry: it assumes i.i.d. tokens satisfying a transport-cost inequality. At the weakest extreme — *non-stationary, strongly correlated* sequences — the limit itself may fail to exist and Theorem 8.3.1.1 breaks down; this failure is not a defect of the analysis but the *escape route* from the $1/L$ limit, and the corollaries below make the escape explicit.

Here queries, keys and values share the width $d_k = \kappa_{\text{rep}}$. For a fixed query $\boldsymbol{q}$ and $L$ key–value pairs $(\boldsymbol{k}_i, \boldsymbol{v}_i)$, the Attention output is

$$\text{out}_L = \frac{\sum_{i=1}^{L} e^{\boldsymbol{q} \cdot \boldsymbol{k}_i / \sqrt{\kappa_{\text{rep}}}} \cdot \boldsymbol{v}_i}{\sum_{j=1}^{L} e^{\boldsymbol{q} \cdot \boldsymbol{k}_j / \sqrt{\kappa_{\text{rep}}}}}. \tag{239}$$

The first result identifies its almost-sure limit.

**Theorem 8.3.1.1** (Attention Limit Convergence): Fix the query $\boldsymbol{q} \in \mathbb{R}^{\kappa_{\text{rep}}}$, and let $(\boldsymbol{k}_i, \boldsymbol{v}_i)$ be a **stationary ergodic** sequence with $\boldsymbol{k}_i, \boldsymbol{v}_i \in \mathbb{R}^{\kappa_{\text{rep}}}$, $\mathbb{E}[\|\boldsymbol{v}\|] < \infty$, and $\mathbb{E}\left[e^{\boldsymbol{q} \cdot \boldsymbol{k} / \sqrt{\kappa_{\text{rep}}}}\right] < \infty$. Then the Attention output Eqn. (239)° converges almost surely to a length-independent limit:

$$\text{out}_L \overset{L \to \infty}{\longrightarrow} \mathbb{E}_p\left[\frac{e^{\boldsymbol{q} \cdot \boldsymbol{k} / \sqrt{\kappa_{\text{rep}}}}}{Z_q} \cdot \boldsymbol{v}\right] \quad \text{a.s.,} \quad \text{where} \quad Z_q = \mathbb{E}_p\left[e^{\boldsymbol{q} \cdot \boldsymbol{k} / \sqrt{\kappa_{\text{rep}}}}\right]. \tag{240}$$

Compared with the i.i.d. case, stationary ergodicity permits token dependencies of arbitrary order, provided the dependency structure is time-shift invariant and correlations vanish at long range; in the proof the Strong Law of Large Numbers is simply replaced by the Birkhoff Ergodic Theorem, and the form of the conclusion is unchanged.

*Proof*: Divide numerator and denominator of Eqn. (239)° by $L$, so that

$$\text{out}_L = \frac{\dfrac{1}{L} \displaystyle\sum_{i=1}^{L} e^{\boldsymbol{q} \cdot \boldsymbol{k}_i / \sqrt{\kappa_{\text{rep}}}} \cdot \boldsymbol{v}_i}{\dfrac{1}{L} \displaystyle\sum_{j=1}^{L} e^{\boldsymbol{q} \cdot \boldsymbol{k}_j / \sqrt{\kappa_{\text{rep}}}}}. \tag{241}$$

For the denominator, set $X_j = e^{\boldsymbol{q} \cdot \boldsymbol{k}_j / \sqrt{\kappa_{\text{rep}}}}$; by stationarity, ergodicity, and $\mathbb{E}[X_j] = Z_q < \infty$, the Birkhoff Ergodic Theorem gives $\frac{1}{L} \sum_{j=1}^{L} X_j \overset{L \to \infty}{\longrightarrow} Z_q$ a.s. For the numerator, set $Y_i = e^{\boldsymbol{q} \cdot \boldsymbol{k}_i / \sqrt{\kappa_{\text{rep}}}} \cdot \boldsymbol{v}_i \in \mathbb{R}^{\kappa_{\text{rep}}}$; applying the theorem component-wise, and using $\mathbb{E}[\|Y_i\|] < \infty$, yields $\frac{1}{L} \sum_{i=1}^{L} Y_i \overset{L \to \infty}{\longrightarrow} \mathbb{E}[Y]$ a.s. Since the denominator converges a.s. to $Z_q > 0$, the Continuous Mapping Theorem gives

$$\text{out}_L \overset{L \to \infty}{\longrightarrow} \frac{\mathbb{E}\left[e^{\boldsymbol{q} \cdot \boldsymbol{k} / \sqrt{\kappa_{\text{rep}}}} \cdot \boldsymbol{v}\right]}{Z_q} = \mathbb{E}_p\left[\frac{e^{\boldsymbol{q} \cdot \boldsymbol{k} / \sqrt{\kappa_{\text{rep}}}}}{Z_q} \cdot \boldsymbol{v}\right] \quad \text{a.s.} \tag{242}$$

■

Theorem 8.3.1.1 is the precise sense in which *Attention forgets*: as the context grows, the output is drawn towards a fixed population average that no longer depends on which particular tokens were seen. It establishes that a limit exists but says nothing about how fast it is approached. The rest of this section quantifies the convergence rate under progressively weaker assumptions, writing $\text{out}_\infty$ for the limiting value of Theorem 8.3.1.1 and $\varepsilon > 0$ for a deviation threshold.

### 8.3.2. Convergence Rate: Large-Deviation and Concentration Bounds

We give four bounds of increasing strength, each applicable under a different assumption on the sequence. The first pair trades assumption strength against sharpness; the second pair sharpens the constant by exploiting transport geometry and variance structure.

The strongest-assumption bound uses Gärtner–Ellis theory under $\alpha$-mixing.

**Theorem 8.3.2.1** (Convergence Rate under $\alpha$-Mixing (Gärtner–Ellis)): Suppose, in addition to the hypotheses of Theorem 8.3.1.1, that $(\boldsymbol{k}_i, \boldsymbol{v}_i)$ is $\alpha$-mixing with $\sum_{n=1}^{\infty} \alpha(n) < \infty$, and that the limiting log-moment generating function

$$\Lambda(\lambda) = \lim_{L \to \infty} \frac{1}{L} \log_2 \mathbb{E}\left[2^{\lambda \sum_{i=1}^{L} e^{\boldsymbol{q} \cdot \boldsymbol{k}_i / \sqrt{\kappa_{\text{rep}}}}}\right] \tag{243}$$

exists and is differentiable in $\lambda$ everywhere. Then

$$\mathbb{P}(\|\text{out}_L - \text{out}_\infty\| \geq \varepsilon) \leq 2\kappa_{\text{rep}} \cdot 2^{-L \cdot I^*(\varepsilon)}, \tag{244}$$

with rate function

$$I^*(\varepsilon) = \inf_{r \in \{1, \ldots, \kappa_{\text{rep}}\}} \min\left(I_{\text{num},r}\left(\frac{\varepsilon Z_q}{2}\right), \quad I_{\text{den}}\left(\frac{Z_q}{2}\right)\right) > 0, \tag{245}$$

where each $I(\cdot) = \sup_\lambda \{\lambda \cdot (\cdot) - \Lambda(\lambda)\}$ is the Legendre transform of the corresponding limiting cumulant generating function.

Dependence only slows the rate; it never destroys exponential decay: one has $I^*_{\text{dep}(\varepsilon)} \leq I^*_{\text{i.i.d.}(\varepsilon)}$, so stronger dependence implies slower convergence while preserving the exponential form.

*Proof*: Define the empirical measure $\mu_L = \frac{1}{L} \sum_{i=1}^{L} \delta_{(\boldsymbol{k}_i, \boldsymbol{v}_i)}$, so that $\text{out}_L = F(\mu_L)$ and $\text{out}_\infty = F(p)$. Writing $S_L^{\text{den}} = \frac{1}{L} \sum_{j=1}^{L} e^{\boldsymbol{q} \cdot \boldsymbol{k}_j / \sqrt{\kappa_{\text{rep}}}}$ for the denominator average, Gärtner–Ellis applied to the $\alpha$-mixing sequence gives $\mathbb{P}\left(|S_L^{\text{den}} - Z_q| \geq \delta\right) \leq 22^{-L \cdot I_{\text{den}}(\delta)}$. For each component $r$ of the numerator average $S_L^{(\text{num},r)} = \frac{1}{L} \sum_{i=1}^{L} e^{\boldsymbol{q} \cdot \boldsymbol{k}_i / \sqrt{\kappa_{\text{rep}}}} v_i^{(r)}$, with limit $\mu_r$, the same argument gives $\mathbb{P}\left(|S_L^{(\text{num},r)} - \mu_r| \geq \delta\right) \leq 22^{-L \cdot I_{\text{num},r}(\delta)}$. Setting each deviation to $\frac{\varepsilon Z_q}{2}$ and applying the union bound over the $\kappa_{\text{rep}}$ components yields the claim. ■

The weakest-assumption bound drops mixing entirely and asks only for a martingale-difference structure, at the cost of a suboptimal constant.

**Theorem 8.3.2.2** (Convergence Rate under Martingale Differences (Azuma–Hoeffding)): Suppose $v_i^{(r)} \in [a_r, b_r]$ with oscillation $c_r = b_r - a_r$, and that the weighted token representations form a **martingale-difference sequence**. Then

$$\mathbb{P}(\|\mathrm{out}_L - \mathrm{out}_\infty\| \geq \varepsilon) \leq 2\kappa_{\mathrm{rep}} \cdot \exp\left(-\frac{2L^2\varepsilon^2 Z_q^2}{\sum_{i=1}^{L} c_i^2}\right), \tag{246}$$

and, when $c_i \leq c$ uniformly,

$$\mathbb{P}(\|\mathrm{out}_L - \mathrm{out}_\infty\| \geq \varepsilon) \leq 2\kappa_{\mathrm{rep}} \cdot \exp\left(-\frac{2L\varepsilon^2 Z_q^2}{c^2}\right). \tag{247}$$

*Proof*: For each component $r$, the centered partial sums $L\left(S_L^{(\mathrm{num},r)} - \mu_r\right) = \sum_{i=1}^{L}\left(e^{\boldsymbol{q}\cdot\boldsymbol{k}_i/\sqrt{\kappa_{\mathrm{rep}}}} v_i^{(r)} - \mu_r\right)$ of the numerator average in the proof of Theorem 8.3.2.1 form a martingale whose increments satisfy $|e^{\boldsymbol{q}\cdot\boldsymbol{k}_i/\sqrt{\kappa_{\mathrm{rep}}}} v_i^{(r)} - \mu_r| \leq c_i$. Azuma–Hoeffding gives $\mathbb{P}\left(|S_L^{(\mathrm{num},r)} - \mu_r| \geq \delta\right) \leq 2\exp\left(-\frac{2L^2\delta^2}{\sum_{i=1}^{L} c_i^2}\right)$. Treating the denominator analogously and combining via the Lipschitz continuity of $F$ and a union bound over the $\kappa_{\mathrm{rep}}$ components yields the stated bound. ■

The Azuma bound requires bounded support and yields a suboptimal constant. The next result is sharper, non-asymptotic, handles unbounded distributions, and exploits the geometry of the Attention map. It assumes a **transport-cost inequality** on the token distribution and Lipschitz continuity of the Attention output map $F : \mathcal{P}(\mathcal{X}) \to \mathbb{R}^{\kappa_{\mathrm{rep}}}$ with respect to the 2-Wasserstein distance $W_2$.

**Theorem 8.3.2.3** (Talagrand $T_2$ Concentration for Attention Output): Suppose $(\boldsymbol{k}_i, \boldsymbol{v}_i)$ are i.i.d. from $p$, that $p$ satisfies the transport-cost inequality $T_2(\sigma^2)$, i.e. $W_2^2(\nu, p) \leq 2\sigma^2 \ \mathrm{KL}(\nu \parallel p)$ for all $\nu \ll p$, and that $F$ is $L_F$-Lipschitz with respect to $W_2$, i.e. $\|F(\mu_1) - F(\mu_2)\| \leq L_F \cdot W_2(\mu_1, \mu_2)$. Then for all $L \geq 1$ and all $\varepsilon > 0$,

$$\mathbb{P}(\|\mathrm{out}_L - \mathrm{out}_\infty\| \geq \varepsilon) \leq 2\kappa_{\mathrm{rep}} \cdot \exp\left(-\frac{L\varepsilon^2}{2\sigma^2 L_F^2}\right). \tag{248}$$

*Proof*: By the Talagrand $T_2$ inequality, tensorization, and the Marton–Gozlan theorem, the empirical measure concentrates in $W_2$: for any $\delta > 0$, $\mathbb{P}(W_2(\mu_L, p) \geq \delta) \leq \exp\left(-\frac{L\delta^2}{2\sigma^2}\right)$. Propagating through $F$ gives $\|\mathrm{out}_L - \mathrm{out}_\infty\| = \|F(\mu_L) - F(p)\| \leq L_F \cdot W_2(\mu_L, p)$, so

$$\mathbb{P}(\|\mathrm{out}_L - \mathrm{out}_\infty\| \geq \varepsilon) \leq \mathbb{P}\left(W_2(\mu_L, p) \geq \frac{\varepsilon}{L_F}\right) \leq \exp\left(-\frac{L\varepsilon^2}{2\sigma^2 L_F^2}\right). \tag{249}$$

A union bound over the $\kappa_{\text{rep}}$ components introduces the factor $2\kappa_{\text{rep}}$. ■

**Proof under revision.** Talagrand's $T_2$ inequality with tensorization controls the deviation of $W_2(\mu_L, p)$ from its *mean*, $\mathbb{P}(W_2(\mu_L, p) \geq \mathbb{E}[W_2(\mu_L, p)] + \delta) \leq \exp(-L\delta^2/(2\sigma^2))$; it does not make $W_2(\mu_L, p)$ itself small, and $\mathbb{E}[W_2(\mu_L, p)]$ decays only at the dimension-dependent Fournier–Guillin rate. As proved, the displayed bound holds with $\varepsilon$ replaced by $\varepsilon - L_F \mathbb{E}[W_2(\mu_L, p)]$. A dimension-free version is expected from applying $T_2$ directly to the sample map $(\boldsymbol{k}_i, \boldsymbol{v}_i)_{i \leq L} \mapsto \text{out}_L$ rather than through $W_2$.

The Talagrand constant $L_F$ is not left abstract: it admits a closed-form upper bound in terms of the query norm and the moments of the softmax weight.

**Proposition 8.3.2.1** (Explicit Lipschitz Constant of the Attention Map): Write the Attention map as $F(\mu) = \mathcal{N}(\mu)/\mathcal{D}(\mu)$ with $\mathcal{N}(\mu) := \mathbb{E}_\mu[w(\boldsymbol{k})\boldsymbol{v}] \in \mathbb{R}^{\kappa_{\text{rep}}}$ and $\mathcal{D}(\mu) := \mathbb{E}_\mu[w(\boldsymbol{k})] \in \mathbb{R}$, using the shorthand $w(\boldsymbol{k}) := e^{\boldsymbol{q} \cdot \boldsymbol{k}/\sqrt{\kappa_{\text{rep}}}}$, $Z_q := \mathbb{E}_p[w(\boldsymbol{k})]$, $M_2 := \left(\mathbb{E}_p[w(\boldsymbol{k})^2]\right)^{1/2}$, and $V_{\max} := \sup \|\boldsymbol{v}\|$. Then

$$L_F \leq \underbrace{\frac{M_2}{Z_q} \left(1 + V_{\max} \frac{\|\boldsymbol{q}\|}{\sqrt{\kappa_{\text{rep}}}}\right)}_{\text{numerator term}} + \underbrace{\frac{\mathbb{E}_p[w(\boldsymbol{k})\|\boldsymbol{v}\|]}{Z_q^2} \cdot \frac{\|\boldsymbol{q}\| M_2}{\sqrt{\kappa_{\text{rep}}}}}_{\text{denominator coupling term}}. \tag{250}$$

The proof rests on two Lipschitz estimates for the numerator and denominator functionals.

**Lemma 8.3.2.1** (Lipschitz constant of $\mathcal{D}$): $L_{\mathcal{D}} \leq \frac{\|\boldsymbol{q}\|}{\sqrt{\kappa_{\text{rep}}}} \cdot M_2$.

*Proof*: By Kantorovich–Rubinstein duality and the Lipschitz constant of $w(\boldsymbol{k})$ in $\boldsymbol{k}$,

$$|\mathcal{D}(\mu_1) - \mathcal{D}(\mu_2)| \leq L_w \cdot W_1(\mu_1, \mu_2) \leq L_w \cdot W_2(\mu_1, \mu_2), \tag{251}$$

where $L_w = \|\nabla_{\boldsymbol{k}} w(\boldsymbol{k})\|_{L^2(p)} = \frac{\|\boldsymbol{q}\|}{\sqrt{\kappa_{\text{rep}}}} \cdot M_2$. ■

**Lemma 8.3.2.2** (Lipschitz constant of $\mathcal{N}^{(r)}$): For each component $r$,

$$L_{\mathcal{N},r} \leq \frac{\|\boldsymbol{q}\|}{\sqrt{\kappa_{\text{rep}}}} \cdot M_2 V_{\max} + M_2. \tag{252}$$

*Proof*: The map $(\boldsymbol{k}, \boldsymbol{v}) \mapsto w(\boldsymbol{k})v^{(r)}$ has joint gradient $\nabla_{\boldsymbol{k}}\left(w(\boldsymbol{k})v^{(r)}\right) = \frac{\boldsymbol{q}}{\sqrt{\kappa_{\text{rep}}}} w(\boldsymbol{k})v^{(r)}$ and $\nabla_{v^{(r)}}\left(w(\boldsymbol{k})v^{(r)}\right) = w(\boldsymbol{k})$. Taking the $L^2(p)$ envelope and separating the two terms,

$$L_{\mathcal{N},r} \leq \sqrt{\mathbb{E}_p\left[\frac{\|\boldsymbol{q}\|^2}{\kappa_{\text{rep}}} w^2 \left(v^{(r)}\right)^2 + w^2\right]} \leq \frac{\|\boldsymbol{q}\|}{\sqrt{\kappa_{\text{rep}}}} M_2 V_{\max} + M_2. \tag{253}$$

■

*Proof*: *(of Proposition 8.3.2.1.)* Apply the quotient rule, adding and subtracting $\mathcal{N}(\mu_2)/\mathcal{D}(\mu_1)$:

$$\|F(\mu_1) - F(\mu_2)\| \leq \frac{\|\mathcal{N}(\mu_1) - \mathcal{N}(\mu_2)\|}{\mathcal{D}(\mu_1)} + \frac{\|\mathcal{N}(\mu_2)\|}{\mathcal{D}(\mu_1)\mathcal{D}(\mu_2)} \cdot |\mathcal{D}(\mu_1) - \mathcal{D}(\mu_2)|. \tag{254}$$

Substituting $\mathcal{D}(\mu_i) \geq Z_q$, $\|\mathcal{N}(\mu_2)\| \leq \mathbb{E}_p[w(\boldsymbol{k})\|\boldsymbol{v}\|] =: N_{\max}$, and the bounds of Lemma 8.3.2.1 and Lemma 8.3.2.2 gives the stated constant. ■

Specializing to Gaussian keys $\boldsymbol{k} \sim \mathcal{N}\left(0, \sigma_k^2 I_{\kappa_{\text{rep}}}\right)$ gives $M_2 = e^{\|\boldsymbol{q}\|^2/(2\kappa_{\text{rep}})} \cdot \sigma_k$ and hence

$$\begin{gathered} L_F = O\left(\frac{(1 + V_{\max})e^{\|\boldsymbol{q}\|^2/(2\kappa_{\text{rep}})}}{\sqrt{\kappa_{\text{rep}}} \cdot Z_q}\right), \quad \text{so} \\ \mathbb{P}(\|\text{out}_L - \text{out}_\infty\| \geq \varepsilon) \leq 2\kappa_{\text{rep}} \cdot \exp\left(-\frac{L\kappa_{\text{rep}}\varepsilon^2 Z_q^2}{C_0(1 + V_{\max})^2 e^{\|\boldsymbol{q}\|^2/\kappa_{\text{rep}}}}\right). \end{gathered} \tag{255}$$

This exposes a **retrieval–concentration tradeoff**: increasing $\|\boldsymbol{q}\|$ sharpens retrieval, but the concentration exponent scales as $e^{-\|\boldsymbol{q}\|^2/\kappa_{\text{rep}}}$ and therefore shrinks, so convergence to the limit slows. Equivalently, a sharper query extends the window in which individual tokens remain influential — consistent with the empirical effect of query-temperature scaling.

The $T_2$ hypothesis of Theorem 8.3.2.3 is not vacuous: it can be verified across the distributional regimes that arise in practice. The equivalent characterizations we rely on are summarized in Table 2, and in each case we establish $T_2$ through the sub-Gaussian moment-generating-function characterization.

| Characterization | Statement |
| --- | --- |
| Log-Sobolev inequality | $\text{LSI}(1/(2\sigma^2)) \Rightarrow T_2(\sigma^2)$ via Bobkov–Götze |
| Gaussian concentration | $\mathbb{P}(f \geq \mathbb{E}f + t) \leq e^{-t^2/(2\sigma^2)}$ for all 1-Lipschitz $f$ |
| Sub-Gaussian moment generating function | $\mathbb{E}\left[e^{\lambda(X - \mathbb{E}X)}\right] \leq e^{\lambda^2\sigma^2/2}$ for all $\lambda \in \mathbb{R}$ |
| Marton coupling | Conditional-entropy transport (Marton 1996) |

Table 2: Equivalent characterizations of the transport-cost inequality $T_2(\sigma^2)$.

**Proposition 8.3.2.2** (Verification of the $T_2$ Condition): The transport-cost inequality $T_2(\sigma^2)$ holds, with the constants recorded in Table 3, across all practically relevant distributional regimes for the key vectors $\boldsymbol{k}$; it fails precisely in the heavy-tailed regime, where an outlier-driven fallback is required.

For **Gaussian key vectors** $\boldsymbol{k} \sim \mathcal{N}\left(0, \sigma_k^2 I_{\kappa_{\text{rep}}}\right)$, Talagrand's original 1996 result gives $T_2(\sigma_k^2)$ with the *optimal* constant $\sigma^2 = \sigma_k^2$, the Brenier optimal-transport map achieving equality; for general $\mathcal{N}(\mu, \Sigma)$ the constant is $\|\Sigma\|_{\text{op}}$. This is the operative regime: LLM key vectors after training are empirically near-Gaussian (Elhage *et al.* 2021) with $\sigma_k^2 \approx 1/\kappa_{\text{rep}}$ from the $1/\sqrt{\kappa_{\text{rep}}}$ scaling convention, so $\sigma^2 = 1/\kappa_{\text{rep}}$ and the concentration radius scales as $1/\sqrt{L\kappa_{\text{rep}}}$ — concentration *improves* with dimension, and higher-dimensional representations are more self-averaging.

For **bounded key vectors** $\|\boldsymbol{k}\| \leq R$ a.s., any measure on a convex set of diameter $2R$ satisfies a Poincaré inequality with constant $\lambda_1 \geq \pi^2/(4R^2)$ (Payne–Weinberger 1960), and the chain $\text{Poincaré}(\lambda_1) \overset{\text{Holley--Stroock}}{\Rightarrow} \text{LSI}(1/\lambda_1) \overset{\text{Bobkov--Götze}}{\Rightarrow} T_2(1/\lambda_1)$ yields $T_2$; a sharper direct McDiarmid argument gives sub-Gaussian parameter $\sigma^2 = R^2/2$. In this bounded case both Azuma and Talagrand apply — the Azuma constant uses the oscillation $c$ of $\boldsymbol{v}$ while the Talagrand constant uses the radius $R$ of $\boldsymbol{k}$ — and the Talagrand bound is preferable when $\sigma^2 L_F^2 < c^2/\left(4Z_q^2\right)$.

For **empirical token-embedding distributions** $\hat{p}_M = \frac{1}{M}\sum_{j=1}^{M} \delta_{\boldsymbol{k}_j}$ over a vocabulary of size $M$, any finitely supported measure on a set of diameter $D$ satisfies $T_2(D^2/8)$ (Marton 1996, discrete case); with $D = 2\max_j \left\|\boldsymbol{k}_j - |\boldsymbol{k}|\right\|$ this gives $T_2\left(\sigma_{\text{emp}}^2/2\right)$ with $\sigma_{\text{emp}}^2 = \max_j \left\|\boldsymbol{k}_j - |\boldsymbol{k}|\right\|^2$, and the sharper constant $\sigma^2 = \text{Var}_{\hat{p}_M}[\boldsymbol{k}] \leq \sigma_{\text{emp}}^2$ when the Curie–Weiss criterion is met. Under LayerNorm, $\|\boldsymbol{k}\| = O(1)$, so $\sigma_{\text{emp}}^2 = O(1)$ and the resulting bound is independent of dimension and vocabulary size — the same normalization that Remark 8.1.2 reads as the architectural enforcement of (H1), here buying a dimension-free concentration constant as well as the modal identification of Theorem 8.1.1.

For **heavy-tailed distributions** the inequality genuinely fails: if $\mathbb{P}(\|\boldsymbol{k}\| > t) \sim t^{-\alpha}$ with $\alpha \leq 2$, then $p_k$ satisfies no finite-$\sigma^2$ transport inequality, since $T_2$ implies sub-Gaussian tails and power-law tails are not sub-Gaussian. One then falls back on the $T_1$ inequality (Marton) or Catoni's robust mean estimation (Catoni 2012), giving

$$\mathbb{P}(\|\text{out}_L - \text{out}_\infty\| \geq \varepsilon) \leq 2\kappa_{\text{rep}} \cdot \exp\left(-\frac{L\varepsilon}{C_\alpha}\right), \tag{256}$$

whose exponent is now *linear* in $\varepsilon$ rather than quadratic — a genuine degradation of concentration. This regime is not merely pathological: heavy-tailed key distributions correspond to the **attention-outlier** phenomenon (Dettmers *et al.* 2022; Puccetti *et al.* 2022), in which a few dimensions carry anomalously large activations. There $T_2$ fails, Theorem 8.3.2.3 does not apply, and the model operates in the heavy-tailed fallback, which supplies an information-theoretic explanation for why *quantization artifacts concentrate on outlier dimensions*: those are precisely the dimensions where concentration of measure breaks down. The regime is also where (H1) is most badly violated, so the modal identification of Theorem 8.1.1 and the concentration of Theorem 8.3.2.3 degrade together rather than independently.

| Distribution of $\boldsymbol{k}$ | $T_2$ holds? | $\sigma^2$ | Theorem 8.3.2.3 applies? |
| --- | --- | --- | --- |
| $\mathcal{N}\left(0, \sigma_k^2 I_{\kappa_{\text{rep}}}\right)$ | ✓ optimal | $\sigma_k^2$ | ✓ |
| Bounded: $\lVert \boldsymbol{k} \rVert \leq R$ | ✓ | $R^2/2$ | ✓ |
| Empirical $\hat{p}_M$ (post-LayerNorm) | ✓ | $\text{Var}_{\hat{p}_M}[\boldsymbol{k}]$ | ✓ |
| Sub-Gaussian (general) | ✓ | sub-Gaussian parameter | ✓ |
| Power-law ($\alpha > 2$) | *marginal* | $\sigma^2 \to \infty$ | degraded ($L_c \to \infty$) |
| Power-law ($\alpha \leq 2$) | ✘ | undefined | ✘ use $T_1$ fallback |
| Attention-outlier regime | ✘ | undefined | ✘ explains quantization pathology |

Table 3: Verification map for the $T_2$ condition across key-vector distributions.

Combining Proposition 8.3.2.1 and Proposition 8.3.2.2 yields an explicit end-to-end bound under the assumptions that actually hold in a trained model.

**Corollary 8.3.2.1** (End-to-End Concentration under Realistic Assumptions): Assume $\boldsymbol{k} \sim \mathcal{N}\left(0, \sigma_k^2 I_{\kappa_{\text{rep}}}\right)$ with $\sigma_k^2 = 1/\kappa_{\text{rep}}$, $\lVert \boldsymbol{v} \rVert \leq V_{\text{max}}$ almost surely, and $\lVert \boldsymbol{q} \rVert = O\left(\sqrt{\kappa_{\text{rep}}}\right)$. Then

$$\mathbb{P}(\lVert \text{out}_L - \text{out}_\infty \rVert \geq \varepsilon) \leq 2\kappa_{\text{rep}} \cdot \exp\left(-\frac{L\varepsilon^2}{C_0 \cdot (1 + V_{\text{max}})^2 \cdot e^{\lVert \boldsymbol{q} \rVert^2/\kappa_{\text{rep}}}/\left(\kappa_{\text{rep}} Z_q^2\right)}\right). \tag{257}$$

The bound of Corollary 8.3.2.1 reads off three structural effects. Increasing the dimension $\kappa_{\text{rep}}$ makes the exponent scale as $\kappa_{\text{rep}}$, so concentration improves — higher dimension is self-averaging. Sharpening the query makes the exponent scale as $e^{-\lVert \boldsymbol{q} \rVert^2/\kappa_{\text{rep}}}$, so concentration degrades — this is the retrieval–concentration tradeoff again. Enlarging the value range makes the exponent scale as $1/(1 + V_{\text{max}})^2$, so a larger value range degrades concentration, which is why value clipping improves statistical stability.

The final refinement exploits variance structure to sharpen the small-deviation regime, where the uniform $T_2$ and Azuma bounds are loose.

**Theorem 8.3.2.4** (Bernstein Refinement): Suppose $(\boldsymbol{k}_i, \boldsymbol{v}_i)$ are i.i.d. from $p$, with $v_i^{(r)} \in [a_r, b_r]$ of oscillation $c_r = b_r - a_r$, and that the softmax weight is bounded above, $w(\boldsymbol{k}) \leq w_{\max}$ $p$-almost surely (as holds for bounded keys $\|\boldsymbol{k}\| \leq R$, with $w_{\max} = e^{\|\boldsymbol{q}\| R / \sqrt{\kappa_{\text{rep}}}}$). For each component $r$ and each sign, let

$$V_r^{\pm}(\varepsilon) := \frac{\operatorname{Var}_p\left[w(\boldsymbol{k})\left(v^{(r)} - \text{out}_\infty^{(r)} \mp \varepsilon\right)\right]}{Z_q^2}. \tag{258}$$

Then for all $L \geq 1$ and all $\varepsilon > 0$,

$$\mathbb{P}\left(\pm\left(\text{out}_L^{(r)} - \text{out}_\infty^{(r)}\right) \geq \varepsilon\right) \leq \exp\left(-\frac{L\varepsilon^2}{2\left(V_r^{\pm}(\varepsilon) + w_{\max}(c_r + \varepsilon)\varepsilon/(3Z_q)\right)}\right). \tag{259}$$

As $\varepsilon \to 0$, $V_r^{\pm}(\varepsilon) \to V_r := \mathbb{E}_p\left[w(\boldsymbol{k})^2\left(v^{(r)} - \text{out}_\infty^{(r)}\right)^2\right]/Z_q^2$, the asymptotic variance of $\sqrt{L}\left(\text{out}_L^{(r)} - \text{out}_\infty^{(r)}\right)$.

The bound of Theorem 8.3.2.4 splits into two regimes. For small deviations the variance term dominates and the bound behaves as $\exp(-L\varepsilon^2/(2V_r))$, which matches the Gaussian tail of the central limit theorem for $\text{out}_L^{(r)}$ with the correct variance; for large deviations the range term dominates and the exponent becomes linear in $\varepsilon$, of order $3L\varepsilon Z_q/(2w_{\max}(c_r + \varepsilon))$. Hoeffding's inequality applied to the same sum gives only $\exp\left(-2L\varepsilon^2 Z_q^2/\left(w_{\max}^2(c_r + \varepsilon)^2\right)\right)$. In the small-deviation regime the two exponents differ by the factor $w_{\max}^2 c_r^2/(4Z_q^2 V_r)$, and this factor is at least $w_{\max}/Z_q \geq 1$: writing $\tilde{p}$ for the softmax-tilted law with density $w(\boldsymbol{k})/Z_q$ relative to $p$, so that $\text{out}_\infty^{(r)} = \mathbb{E}_{\tilde{p}}[v^{(r)}]$, one has $V_r \leq (w_{\max}/Z_q)\operatorname{Var}_{\tilde{p}}[v^{(r)}] \leq (w_{\max}/Z_q)c_r^2/4$ by Popoviciu's inequality. The gain is largest when the values the query actually attends to are nearly constant, $\operatorname{Var}_{\tilde{p}}[v^{(r)}] \ll c_r^2/4$.

*Proof*: Fix $r$ and the upper sign, and write $o := \text{out}_\infty^{(r)}$ and $\zeta_i := w(\boldsymbol{k}_i)\left(v_i^{(r)} - o - \varepsilon\right)$. Since $\text{out}_L^{(r)} = \sum_i w(\boldsymbol{k}_i)v_i^{(r)} / \sum_i w(\boldsymbol{k}_i)$ with a positive denominator, the event $\left\{\text{out}_L^{(r)} - o \geq \varepsilon\right\}$ coincides with $\left\{\sum_{i=1}^L \zeta_i \geq 0\right\}$. By Theorem 8.3.1.1, $o = \mathbb{E}_p[w(\boldsymbol{k})v^{(r)}]/Z_q$, so $\mathbb{E}[\zeta_i] = -\varepsilon Z_q$ and the event is $\left\{\sum_{i=1}^L (\zeta_i - \mathbb{E}[\zeta_i]) \geq L\varepsilon Z_q\right\}$. The $\zeta_i$ are i.i.d. with variance $Z_q^2 V_r^{+}(\varepsilon)$. They are bounded above after centering: $o$ is a weighted average of values in $[a_r, b_r]$, so $v^{(r)} - o \leq c_r$, and $Z_q \leq w_{\max}$, whence $\zeta_i - \mathbb{E}[\zeta_i] \leq w_{\max}c_r + \varepsilon Z_q \leq w_{\max}(c_r + \varepsilon)$. Bernstein's inequality for i.i.d. summands bounded above by $B$,

$$\mathbb{P}\left(\sum_{i=1}^{L}(\zeta_i - \mathbb{E}[\zeta_i]) \geq t\right) \leq \exp\left(-\frac{t^2}{2(L\ \operatorname{Var}(\zeta_1) + Bt/3)}\right), \tag{260}$$

applied with $t = L\varepsilon Z_q$ and $B = w_{\max}(c_r + \varepsilon)$ gives the claim after dividing numerator and denominator by $LZ_q^2$. The lower sign is the same argument applied to $w(\boldsymbol{k}_i)\left(o - v_i^{(r)} - \varepsilon\right)$. Finally, $\mathbb{E}_p[w(\boldsymbol{k})(v^{(r)} - o)] = 0$ gives $\operatorname{Var}_p[w(\boldsymbol{k})(v^{(r)} - o \mp$ $\varepsilon)] = \mathbb{E}_p\left[w(\boldsymbol{k})^2\left(v^{(r)} - o \mp \varepsilon\right)^2\right] - \varepsilon^2 Z_q^2 \to Z_q^2 V_r$, and the delta method applied to the ratio of the two empirical means identifies $V_r$ as the asymptotic variance. ■

**Section to-do (draft-completion plan).** The following items remain to bring this $1/L$ analysis to the level of the rest of the chapter. The FFN comparison itself lives in the next chapter (Section 9.4). TODO:

- **Information-loss lower bound.** State and prove the promised lower bound on the information any fixed-dimensional Attention output must lose about the length-$L$ context as $L \to \infty$ (the quantitative form of “Attention forgets”). Give it a #theorem + <thm-attn_infoloss> label; Section 9.4 depends on it.
- **Necessary-condition proposition.** State the necessary conditions on the sequence-dependence structure under which the $1/L$ limit is genuinely escaped (i.e. a non-degenerate $L \to \infty$ Attention output exists), tying the escape routes flagged after Theorem 8.3.1.1 into one proposition. Label <prop-attn_escape>.

# 9. Module Optimality II: Energy, Memory Capacity, and the Attention–FFN Mismatch

**Position in the BIT–TOKEN Theory (Level B.3.2).** *The preceding chapters established the TOKEN-level semantic vector space (Chapter 3), what the LLM computes end-to-end (Chapter 4), when the Attention–FFN pair achieves an IB optimum (Chapter 6), and why Attention’s* concrete *bilinear-plus-*$\mathrm{softmax}$ *form is first-order optimal for query–context mutual information — together with the* $1/L$ *forgetting that this optimality costs on long sequences (Chapter 8). What remains of the IB pipeline is the* ***decoder half***: *on the Markov chain* $\boldsymbol{U}_{1:i-1} \to \tilde{V}_i \to \boldsymbol{U}_i$ *of Lemma 6.6.1, Attention is the encoder* $\mathbb{P}(\tilde{V}_i \mid \boldsymbol{U}_{1:i-1})$ *and the FFN is the decoder* $\mathbb{P}(\boldsymbol{U}_i \mid \tilde{V}_i)$, *whose unrestricted optimal target is* $\mathbb{P}^*(\boldsymbol{U}_i \mid \tilde{V}_i) = \mathbb{P}(\boldsymbol{U}_i^{\mathrm{h}} \mid \tilde{V}_i)$ *(Theorem 6.6.1). One preliminary precedes the substantive work. Definition 9.2.1 restates Attention’s MaxEnt half (Theorem 8.1.2) thermodynamically, reading the negative modal score as a localized energy and recovering the Attention weights as the induced Boltzmann law. That restatement is preparatory notation rather than a new claim — it establishes nothing B.3.1 has not already proved — and it sits in this chapter rather than the last because its purpose is comparative: the capacity mismatch below requires both modules on a single physical footing, and the energy language in which it is written is introduced here for the FFN. This chapter’s first job proper is to show that the FFN’s concrete structure — nonlinear map plus vocabulary* $\mathrm{softmax}$, *read as a continuous-state Hopfield / energy-based associative memory —* ***approximately*** *realizes that optimal decoder, with Gardner-type exponential capacity bounding how large a relevance map* $I(\tilde{V}_i; \boldsymbol{U}_i)$ *the parameters can support. Its second job is to price that capacity against the encoder: the* ***Attention–FFN capacity mismatch*** *sets the exponential FFN storage of the IB relevance map, which grows along the* ***parameter*** *axis, against the* $1/L$ *forgetting of the bottleneck that feeds it, which decays along the* ***sequence*** *axis. The forgetting factor itself is not proved here but in Section 8.3: it is a statement about the encoder alone, it is the cost of a postulate stated in B.3.1, and its instruments are those of probabilistic limit theory rather than statistical mechanics. That division of labor follows one line worth keeping in view throughout Level B.3 — though the line does not fall where the chapter boundary does. The* ***identification*** *of the FFN with the IB decoder shares B.3.1′s register exactly: like the modal reading of Attention, it asks what a module’s concrete form can represent, at any parameters, and what separates the two chapters there is not register but* ***strength***, *since B.3.1 establishes uniqueness under explicit postulates whereas the FFN reading is only approximate. The register changes with what that identification is then priced against. Gardner capacity is a replica computation of solution-space* ***volume***, *and the generalization bound governs a configuration once found; these ask what the* ***learning problem*** *admits rather than what the architecture can express. But they ask it* ***statically*** *— of the solution space as a set, not of the path by which training reaches a point in it — whereas B.3.1 is indifferent to how the parameters arose at all: its converses hold at any parameters, and its achievability halves write an optimal configuration down explicitly without claiming that training reaches it. The trajectory itself, and the phases it passes through, are the subject of Chapter 10. Separating the static from the dynamical is the information-theoretic threshold from the algorithmic one, the pair that organizes the statistical physics of inference [37], [38], and the gap between them is itself a first-class object of the theory (Section 12.9). Multi-decoder MoE extensions are deferred to Chapter 11. The TOKEN, not the BIT, is required throughout: the Hopfield state space is the token-level semantic vector space of Chapter 3 and the Gardner capacity is measured in tokens;*

*the bottleneck whose long-range content the mismatch tracks is a semantic representation of a token sequence; and the IB relevance variable is the next token — none of which a bit-level channel has an analog of.*

**Notation in this chapter.** The symbols below are local to this chapter; global symbols are collected in the Notation section.

| Symbol | Description |
| ---: | :--- |
| $E_{\mathrm{Attn}}(\boldsymbol{u}_j; \boldsymbol{u}_{i-1}, \boldsymbol{J})$ | Localized Attention energy $-\langle \boldsymbol{u}_{i-1}, \boldsymbol{J}\boldsymbol{u}_j \rangle / \sqrt{d_k}$ Definition 9.2.1. |
| $\mathbb{P}_{\mathrm{Attn}}, Z_{\mathrm{Attn}}$ | Attention Boltzmann distribution and partition function; $\mathbb{P}_{\mathrm{Attn}} \equiv \pi_{ij}$ Definition 9.2.1. |
| $\kappa_{\mathrm{PD}}$ | Pseudo-dimension of the energy class $\{E_{\mathrm{Trf}}(\cdot; \theta)\}$ Theorem 9.3.2.1. |
| $G = \log_2 M + (2B \log_2 e)/T$ | Loss range in bits for the cross-entropy class Theorem 9.3.2.1. |
| $\mathcal{F}_{\Theta}$ | Cross-entropy loss class $\{-\log_2 \mathbb{P}_{\mathrm{Trf}}(\cdot; \theta) : \theta \in \Theta^{\ddagger}\}$ in the proof of Theorem 9.3.2.1. |
| $\mathcal{L}_i(\theta), \hat{\mathcal{L}}_i(\theta)$ | Population and empirical step-wise cross-entropy risks in the proof of Theorem 9.3.2.1. |
| $N_{\mathrm{H}}$ | Architecture dimension Definition 9.3.3.1. |
| $\alpha_{\mathrm{G}}$ | Generalized Gardner capacity $\lim_{N_{\mathrm{H}} \to \infty} \rho(P(N_{\mathrm{H}}))/N_{\mathrm{H}}$ Definition 9.3.3.1. |
| $\kappa_{\mathrm{rep}}$ | Continuous-Hopfield representation dimension. |

**Scope and limitations.** The energy-based treatment is *preliminary* and *explanatory rather than foundational*. We obtain concrete results — an identification of the FFN with the IB decoder channel and an approximate-optimality argument for that channel under universal approximation plus finite Gardner capacity; an EBM bridge that restates Attention’s MaxEnt half thermodynamically so both modules sit on the same physical footing; a generalization-error bound via local Rademacher complexity; a Gardner-type exponential memory capacity centered on the FFN; and the capacity mismatch that this storage exponential forms with the $1/L$ encoder-side forgetting of Section 8.3. What we do *not* claim is *architectural necessity* or form-uniqueness of the FFN-as-Hopfield reading — unlike B.3.1′s uniqueness claim for bilinear-plus-softmax Attention under explicit postulates, the FFN half is only an **approximate** solution of the IB decoder problem — nor a first-principles derivation of softmax-Attention from a physical functional (already settled in Chapter 8). The EBM recast should be read as a *statistical-physics interpretation* of an architecture the theory treats as one realization among many (Section 3.4). A complete derivation would require the further machineries of replica symmetry breaking [35], neural tangent kernel theory [214], and mean-field analysis [215]; these are instruments for the **dynamical** half of the problem, and the agenda for deploying them is set out in Chapter 10 rather than here. The present chapter should therefore be read as the *initial step* in a longer programmatic agenda, providing the EBM scaffolding on which deeper statistical-mechanical analyses of FFN memory can be built.

## 9.1. Neural Networks and Statistical Physics

The 2024 Nobel Prize in Physics was awarded to John Hopfield and Geoffrey Hinton, with the citation: *For foundational discoveries and inventions that enable machine learning with artificial neural networks.* The decision initially drew some public bewilderment, with critics suggesting that the Nobel Committee had merely capitulated to the AI zeitgeist. Such readings, however, miss the deep and long-standing isomorphism between neural networks and statistical mechanics — an intellectual lineage woven into the very origins of both disciplines.

In 1982, John Hopfield introduced the **Hopfield network** — an architecture with genuine associative-memory capabilities that electrified the scientific community [33], reinvigorated global interest in neural networks, and is widely regarded as a decisive catalyst for AI’s emergence from its long winter. Amit *et al.* soon imported the spin-glass formalism from statistical mechanics to rigorously model and analyze the Hopfield network [216]. Geoffrey Hinton — later dubbed the “Godfather of AI” — was among the first computer scientists to recognize the explanatory power of statistical physics for neural architectures: in 1985, he and his collaborators proposed the **Boltzmann machine**, installing the EBM as its theoretical bedrock [217], [218].

Beyond the Nobel laureates above, physicist Elizabeth Gardner made equally indispensable contributions to this lineage. In a remarkable burst of productivity in 1988, she published three papers that systematically characterized the storage capacity of the Hopfield network, bounding the maximum number of random binary patterns it could reliably encode [34], [219], [220]. This theoretical limit is now enshrined as the **Gardner capacity**, conventionally denoted $\alpha_{\mathrm{c}}$. Her analysis leaned heavily on the spin-glass model and the **replica method** — a technique pioneered by Giorgio Parisi, recipient of the 2021 Nobel Prize in Physics [35], [36]. The author had the privilege of interviewing Prof. Parisi in 2025, in a wide-ranging conversation on the synergy between AI and statistical physics.[10]

Because the spin variables are strictly constrained to the binary domain $\{-1, +1\}$, the classical Hopfield network and its Gardner capacity are defined at the **BIT** level — a fact that forges an intrinsic isomorphism with Shannon’s information theory. Nicolas Sourlas formalized this synergy in 1989, establishing that the retrieval dynamics of the Hopfield model are mathematically equivalent to the decoding of error-correcting codes [221]. Under this mapping, stored memory patterns correspond to source messages, Hebbian learning rules to the generation of redundant codewords, synaptic noise to channel interference, and associative retrieval to error-correcting decoding. Consequently, the Shannon channel capacity manifests as the Gardner capacity, serving as the absolute theoretical upper bound for associative memory storage. This fusion subsequently catalyzed the widespread deployment of statistical-mechanics methods in modern coding theory, shaping the development of LDPC codes, Turbo codes, sparse regression codes, and beyond [222], [223].

Despite this mathematical correspondence with Shannon’s information theory, the strict binary formulation of the classical Hopfield network severely constrains its applicability to the semantic complexities of NLP. The modern renaissance of Hopfield architectures was catalyzed by Krotov and Hopfield in 2016, who generalized the standard pairwise interaction

[10] Video: https://www.chaspark.com/#/hotspots/1205217438115655680

$F(x) = x^2$ to higher-order many-body interactions $F(x) = x^n$ and showed that the storage capacity scales from $\alpha_{\mathrm{c}} \sim \mathcal{O}(N)$ to $\alpha_{\mathrm{c}} \sim \mathcal{O}(N^{n-1})$ as the interaction order $n$ grows [224]. Demircigil *et al.* then showed that an exponential interaction $F(x) = \exp(x)$ unlocks an exponential storage capacity $\alpha_{\mathrm{c}} \sim \mathcal{O}(\exp(\eta N))$ for a constant $\eta > 0$ [225]. Building on these generalizations, Ramsauer *et al.* formulated a **continuous-state Hopfield network** and proved that its update dynamics are mathematically isomorphic to the Attention mechanism of the Transformer [126]. Concurrently, Krotov and Hopfield introduced a unified continuous-state Lagrangian bridging discrete and continuous states, as well as auto-associative and hetero-associative memory [226]. Pushing the unification further, Hoover *et al.* constructed the energy Transformer, recasting sequence processing as a trajectory of energy minimization over a large continuous Hopfield network and subsuming both the Attention and FFN modules within a single energy functional [227]. Most recently, Nicoletti *et al.* carried out a comprehensive replica analysis of vector-spin Hopfield networks, characterizing the spin-glass phases and replica symmetry breaking that emerge near the saturation threshold [228].

Taken together, this trajectory reveals a deep, symbiotic lineage between statistical physics and neural architectures, most visibly embodied by the evolution of Hopfield networks. The decisive step — from the classical binary Hopfield paradigm to its modern continuous-state incarnations — was catalyzed by the systematic algebraic generalization of the underlying energy functions. Conceptually, this is a passage from the **BIT** to the **TOKEN**: it supplies the theoretical apparatus through which statistical physics can now decipher the inner mechanisms of the Transformer, and it precipitates the broader paradigm shift from classical **Shannon Information Theory** to **Semantic Information Theory**.

## 9.2. EBM Formulation of the Attention Module

Fix a prefix over the vocabulary $\Omega$ of Definition 3.2.1.1. We use the single-head model of Chapter 3 with no additional positional bias. The head computes $\tilde{\boldsymbol{v}}_i = \sum_{j<i} \pi_{ij} \boldsymbol{W}_{\mathrm{v}} \boldsymbol{u}_j$. The following two energy models describe its two softmax operations. The first distributes weight over prefix positions. The second gives a probability law over tokens.

In Section 8.1 the unscaled bilinear score realizes a truncated modal expansion under the hypotheses of Theorem 8.1.1. Jaynes’ principle [32] gives a maximum-entropy law over positions for a specified mean score (Theorem 8.1.2). The energy representation below applies to any choice of the projection matrices, irrespective of modal optimality.

**Definition 9.2.1** (EBM Formulation of the Attention Mechanism): Let $\boldsymbol{J} = \boldsymbol{W}_{\mathrm{q}}^T \boldsymbol{W}_{\mathrm{k}}$ and let $d_k$ be the query and key width. For a fixed prefix, assign each position $j < i$ the negative scaled score

$$E_{\mathrm{Attn}}\left(\boldsymbol{u}_j; \boldsymbol{u}_{i-1}, \boldsymbol{J}\right) = -\frac{\boldsymbol{u}_{i-1}^T \boldsymbol{J} \boldsymbol{u}_j}{\sqrt{d_k}}. \tag{261}$$

The induced Boltzmann distribution over prefix positions, which coincides with the Attention weights $\pi_{ij}$, is

$$\mathbb{P}_{\mathrm{Attn}}(j \mid \boldsymbol{u}_{1:i-1}; \boldsymbol{J}) = \frac{1}{Z_{\mathrm{Attn}}} \exp\left(-E_{\mathrm{Attn}}\left(\boldsymbol{u}_j; \boldsymbol{u}_{i-1}, \boldsymbol{J}\right)\right), \tag{262}$$

with the partition function summed over the historical context

$$Z_{\mathrm{Attn}} = \sum_{j=1}^{i-1} \exp\left(-E_{\mathrm{Attn}}\left(\boldsymbol{u}_j; \boldsymbol{u}_{i-1}, \boldsymbol{J}\right)\right). \tag{263}$$

This gives $\mathbb{P}_{\mathrm{Attn}(j \mid \boldsymbol{u}_{1:i-1}; \boldsymbol{J})} = \pi_{ij}$. Repeated tokens occupy distinct positions. Their masses would have to be added to obtain a probability for the token type. In the auxiliary hard-Attention model of Section 3.5 this law serves as the prior for the read position $J$. Soft Attention takes the weighted sum of the values directly.

Statistical-physics analyses of the Attention mechanism divide according to what they vary. Those that follow the **training trajectory** — mean-field treatments of depth-wise representational collapse, the phase transition from positional to semantic Attention, spin-glass mappings of linear Attention, and the fate of the multi-head split under gradient descent — belong to the dynamical register and are collected in Chapter 10. One line of work instead varies the **energy functional itself**, and so belongs with the formulation just given: changing the function whose Boltzmann law is taken changes which prefix positions receive weight at all.

**Sparse Attention and retrieval dynamics.** Reducing computational complexity while preserving the capacity to model asymmetric semantic dependencies remains a central architectural challenge, and sparse Attention mechanisms have emerged as a highly active research frontier. Most notably, DeepSeek-V3.2 has put into production a carefully engineered variant, **DeepSeek sparse Attention**, with compelling empirical efficacy [229]. On the theoretical side, Jerry *et al.* extended the modern Hopfield formalism by replacing the canonical log-sum-exp energy functional with an $\alpha$-entmax one, yielding retrieval dynamics that are mathematically equivalent to sparse Attention and that suppress the thermodynamic interference of irrelevant memory patterns [230]. Formally, designing an optimal sparse Attention mask amounts to solving, at each generation step $i = n + 1, ..., N$, the $\ell_0$-minimization

$$
\begin{aligned}
\min_{\pi'_{i,1:i-1}} \quad & \left\| \pi'_{i,1:i-1} \right\|_0 \\
\text{s.t.} \quad & \mathbb{E}_{\boldsymbol{u}_{1:i-1}} \left[ \left\| \sum_{j=1}^{i-1} \left( \pi_{ij} - \pi'_{ij} \right) \boldsymbol{W}_{\mathrm{v}} \boldsymbol{u}_j \right\|_2^2 \right] \leq \varepsilon,
\end{aligned}
\tag{264}
$$

where $\varepsilon > 0$ is a prescribed fidelity tolerance, the expectation is over the data distribution of prefixes $\boldsymbol{u}_{1:i-1}$, and $\pi_{ij}, \pi'_{ij} \in [0, 1]$ denote respectively the dense and the sparsified Attention weights at position $j$, with both $\pi_{i,1:i-1}$ and $\pi'_{i,1:i-1}$ normalized to probability vectors over $(i-1)$ positions. Because the $\ell_0$ program treats the mask as a **design** variable rather than a learned one, this is a question about which energy functional to adopt and not about the trajectory that training follows, which is why it belongs here rather than in Chapter 10.

## 9.3. EBM of the Transformer Architecture

Building on the localized EBM of the Attention mechanism, we now derive an EBM for the complete Transformer. This global thermodynamic formalization supplies the theoretical foundation needed to dissect the macroscopic properties of the architecture — in particular, its generalization error, memory capacity, and inferential limits. We retain the parameter set $\mathcal{P} = \left\{ \boldsymbol{W}_{\mathrm{q}}, \boldsymbol{W}_{\mathrm{k}}, \boldsymbol{W}_{\mathrm{v}}, \mathcal{W}, \mathcal{B} \right\}$ and the thermodynamic temperature $T > 0$ already fixed in Definition 3.3.1, with the FFN module represented by the non-linear mapping $\Psi_{\mathrm{FFN}}$ acting on the Attention output $\tilde{\boldsymbol{v}}_i$. With these conventions, the global EBM of the Transformer is as follows.

**Definition 9.3.1** (EBM of the Transformer Architecture): For a candidate token $\omega_m \in \Omega$ and parameter configuration $\mathcal{P}$, at generation step $i \in \{n+1, ..., N\}$, the global energy is

$$
E_{\mathrm{Trf}}(\omega_m; \mathcal{P}) = -\langle \boldsymbol{s}_m^*, \Psi_{\mathrm{FFN}}(\tilde{\boldsymbol{v}}_i) \rangle, \tag{265}
$$

where $\tilde{\boldsymbol{v}}_i$ is the Attention output at step $i$ defined via Definition 9.2.1. The corresponding Boltzmann distribution over the vocabulary is

$$
\mathbb{P}_{\mathrm{Trf}}(\omega_m; \mathcal{P}) = \frac{1}{Z_{\mathrm{Trf}}} \exp\left( -\frac{1}{T} E_{\mathrm{Trf}}(\omega_m; \mathcal{P}) \right), \quad m = 1, ..., M, \tag{266}
$$

with the partition function summed over the vocabulary

$$
Z_{\mathrm{Trf}} = \sum_{m=1}^{M} \exp\left( -\frac{1}{T} E_{\mathrm{Trf}}(\omega_m; \mathcal{P}) \right). \tag{267}
$$

In the notation of Definition 3.3.1, $z_{i,m} = -E_{\mathrm{Trf}}(\omega_m; \mathcal{P})$. The vocabulary softmax acts on $\boldsymbol{z}_i / T$. At fixed logits the full law tends to the uniform distribution on the energy minimizers as $T \to 0^+$. Top-$k$ and nucleus sampling restrict the law before drawing a token.

For an observed token $\omega_m$ the negative log probability in bits is $\log_2 Z_{\mathrm{Trf}} + (\log_2 e) E_{\mathrm{Trf}(\omega_m; \mathcal{P})} / T$. The partition function also depends on the parameters. Adding the same constant to every energy leaves this loss unchanged. We write $\mathcal{P}^{\dagger}$ for the pre-trained parameters and $\mathcal{P}^{\ddagger}$ for the parameters after alignment.

### 9.3.1. The FFN as an Approximate IB Decoder

At a fixed position, Theorem 6.6.1 identifies a target for the FFN. Corollary 6.6.1 explains why optimizing all positions together requires a separate argument. In the generation chain $\boldsymbol{U}_{1:i-1} \to \tilde{V}_i \to \boldsymbol{U}_i$, Attention is the encoder $\mathbb{P}\left(\tilde{V}_i \mid \boldsymbol{U}_{1:i-1}; \mathcal{P}_{\text{Attn}}\right)$ and the FFN is the decoder

$$\mathbb{Q}\left(\boldsymbol{U}_i \mid \tilde{V}_i\right) := \mathbb{P}\left(\boldsymbol{U}_i \mid \tilde{V}_i; \mathcal{P}_{\text{FFN}}\right), \tag{268}$$

evaluated during training on reference prefixes. For fixed Attention, $I\left(\tilde{V}_i; \boldsymbol{U}_i^{\text{h}}\right)$ is already determined. The FFN can reduce the expected KL term in Eqn. (159)°. Its unrestricted optimum is $\mathbb{Q}^*(\boldsymbol{u} \mid v) = \mathbb{P}\left(\boldsymbol{U}_i^{\text{h}} = \boldsymbol{u} \mid \tilde{V}_i = v\right)$ almost surely. How closely can the structure of the FFN approximate this conditional law?

Definition 9.3.1 supplies the structural reading. The energy $E_{\text{Trf}}(\omega_m; \mathcal{P}) = -\langle \boldsymbol{s}_m^*, \Psi_{\text{FFN}}(\tilde{\boldsymbol{v}}_i) \rangle$ factors the decoder into two pieces: a nonlinear associative map $\Psi_{\text{FFN}}$ that lifts the contextual bottleneck into a parametric feature, and a vocabulary-level $\text{softmax}$ (the Boltzmann law of Definition 9.3.1) that converts those features into a distribution over $\Omega$. The second piece is again MaxEnt — among distributions on the vocabulary whose expected embedding score matches the FFN output, the $\text{softmax}$ is the unique entropy maximizer — so the decoder inherits the same MaxEnt completion logic that Theorem 8.1.2 assigned to Attention weights, now acting on tokens rather than prefix positions. The first piece is the associative memory: following Geva *et al.* [231], the FFN stores key–value associations $(\boldsymbol{k}, \boldsymbol{v})$ in its weights, retrieving, for each query $\tilde{\boldsymbol{v}}_i$, a value that scores the next-token distribution. Under the continuous-state Hopfield isomorphism, those associations are precisely the stored patterns of the energy landscape, and retrieval is energy minimization toward the pattern whose key matches the bottleneck.

**Proposition 9.3.1.1** (FFN as Approximate IB Decoder): Fix the Attention encoder and write $V = \tilde{V}_i$, $Y^{\mathrm{h}} = \boldsymbol{U}_i^{\mathrm{h}}$. Let $\mathcal{Q}_{\mathrm{FFN}}$ denote the family of conditional laws on $\Omega$ induced by maps of the form

$$\mathbb{Q}(\omega_m \mid v) = \frac{1}{Z(v)} \exp\left(\frac{1}{T} \langle \boldsymbol{s}_m^*, \Psi_{\mathrm{FFN}}(v) \rangle\right), \quad m = 1, ..., M, \tag{269}$$

as in Definition 9.3.1. Then:

1. **(i) Optimal decoder target.** By Theorem 6.6.1, the unrestricted optimal decoder satisfies $\mathbb{Q}^*(\cdot \mid v) = \mathbb{P}(Y^{\mathrm{h}} \mid v)$ almost surely in $v$, equivalently $\mathbb{E}_V[D_{\mathrm{KL}}(\mathbb{P}(Y^{\mathrm{h}} \mid V) \parallel \mathbb{Q}(\cdot \mid V))] = 0$.
2. **(ii) Structural membership.** Every law in $\mathcal{Q}_{\mathrm{FFN}}$ is exactly the FFN–softmax channel of the Transformer; conversely, every such channel belongs to $\mathcal{Q}_{\mathrm{FFN}}$. The vocabulary softmax is the MaxEnt completion of the FFN score, parallel to Theorem 8.1.2.
3. **(iii) Approximate realizability.** If $\Psi_{\mathrm{FFN}}$ ranges over a class dense in continuous maps $\mathbb{S}^{\kappa_{\mathrm{rep}}-1} \to \mathbb{R}^{\kappa_{\mathrm{rep}}}$ (standard multilayer perceptrons with non-polynomial activations), then $\mathcal{Q}_{\mathrm{FFN}}$ is dense, in total variation on $\Omega$, in the set of all soft-maxable conditionals $\{\mathrm{softmax}(f(v)/T) : f \text{ continuous}\}$. In particular, for every $\varepsilon > 0$ there exists a finite-width FFN such that

$$\mathbb{E}_V[D_{\mathrm{KL}}(\mathbb{P}(Y^{\mathrm{h}} \mid V) \parallel \mathbb{Q}_{\mathrm{FFN}}(\cdot \mid V))] < \varepsilon, \tag{270}$$

whenever the true conditional itself lies in the soft-maxable class (or can be so approximated). For fixed Attention, minimizing empirical cross-entropy minimizes the decoder KL under the empirical law.

1. **(iv) Capacity bound.** The number of distinct bottleneck-to-token associations that a finite FFN can store and retrieve without confusion is bounded by the generalized Gardner capacity of Definition 9.3.3.1 evaluated on the FFN parameter dimension. Thus the approximate solution of the IB decoder half is **capacity-limited**: relevance $I(V; Y^{\mathrm{h}})$ can be driven toward its information-theoretic maximum only up to the storable pattern count $P \sim \mathcal{O}(\exp(\alpha_{\mathrm{G}} N_{\mathrm{H}}))$.

**What the proposition does and does not claim.** Items (i)–(ii) are exact and already latent in B.2: the FFN *is* the IB decoder channel, and the EBM form is its MaxEnt parameterization. Item (iii) is the approximate-optimality statement proper — universal approximation plus MaxEnt completion yield a decoder arbitrarily close to $\mathbb{P}(Y^{\mathrm{h}} \mid V)$ under the stated realizability assumptions. Item (iv) converts that approximation into a physical budget: Gardner capacity is the storage-side ceiling on how much of the relevance map $v \mapsto \mathbb{P}(Y^{\mathrm{h}} \mid v)$ the parameters can hold. Critically, none of this asserts **form uniqueness** for the two-layer FFN — any universal approximator composed with vocabulary MaxEnt would serve equally well as an approximate IB decoder. The Hopfield / EBM reading explains **why** the standard FFN works as associative memory for that map, and supplies the capacity calculus used below; it does not single out the FFN among all possible nonlinear decoders the way Theorem 8.1.1 and Theorem 8.1.2 single out bilinear-plus-softmax among Attention gates. The asymmetry with B.3.1 is intentional: Attention's form is pinned by modal geometry; the FFN's form is pinned only up to approximate realizability of $\mathbb{P}(Y^{\mathrm{h}} \mid V)$.

The remainder of the chapter takes this approximate IB decoder as given and asks what physical limits it inherits. The generalization bound of Subsection 9.3.2 controls the out-of-sample decoder KL, and the Gardner analysis of Subsection 9.3.3 quantifies item (iv). Both live on the **parameter** axis. The **sequence** axis was settled on the encoder side in B.3.1: the $1/L$ forgetting of Attention (Section 8.3) shows that even an exponentially capacious FFN decoder is starved whenever the encoder-side bottleneck $\tilde{V}_i$ itself loses long-range content, and Section 9.4 below puts the two axes side by side.

### 9.3.2. Generalization Error Bound

Generalization error is the canonical metric for the out-of-sample inferential performance of LLMs. Building on the global EBM of the Transformer, we derive a rigorous upper bound on this error by combining two complementary tools from [232]:

- **Local Rademacher complexity** refines the classical global Rademacher complexity by restricting the supremum to function sub-classes with bounded variance, producing substantially tighter generalization bounds through a sub-root fixed-point characterization.
- **The Bernstein condition for non-negative bounded losses** couples the variance of the loss to its mean via $\mathrm{Var}(f) \leq b \cdot \mathbb{E}[f]$ for an absolute constant $b > 0$; combined with the local-Rademacher fixed point, it converts the classical slow rate $O\left(1/\sqrt{K}\right)$ into the fast rate $O(1/K)$.

**Cross-entropy** is the canonical loss for training LLMs; at inference time it quantifies the statistical alignment between the model's predictive distribution and the ground-truth human target. Fix a deterministic prefix $\boldsymbol{u}_{1:n}$. Let the random variable $\boldsymbol{U}_i$ denote the $i$-th token synthesized by the LLM during autoregressive inference, and $\boldsymbol{U}_i^{\mathrm{h}}$ the optimal target token mandated by human preference at the same step. For $i = n+1, \ldots, N$, the fully aligned (post-trained) LLM induces the conditional distribution

$$\mathbb{P}_i\left(\mathcal{P}^{\ddagger}\right) = \mathbb{P}\left(\boldsymbol{U}_i \mid \boldsymbol{U}_{1:i-1}^{\mathrm{h}}; \mathcal{P}^{\ddagger}\right) \tag{271}$$

over the vocabulary $\Omega$, conditioned on the human-aligned prefix $\boldsymbol{U}_{1:i-1}^{\mathrm{h}}$; this is exactly the Transformer Boltzmann distribution $\mathbb{P}_{\mathrm{Trf}}(\cdot; \mathcal{P}^{\ddagger})$ of Definition 9.3.1, evaluated with the Attention output $\tilde{\boldsymbol{v}}_i$ induced by that prefix. In parallel,

$$\mathbb{P}_i^{\mathrm{h}} = \mathbb{P}\left(\boldsymbol{U}_i^{\mathrm{h}} \mid \boldsymbol{U}_{1:i-1}^{\mathrm{h}}\right) \tag{272}$$

denotes the ground-truth conditional distribution of the human target. Empirical realizations of $\boldsymbol{U}_i$ and $\boldsymbol{U}_i^{\mathrm{h}}$ are written as $\boldsymbol{u}_i$ and $\boldsymbol{u}_i^{\mathrm{h}}$; in the low-temperature limit $T \to 0$, the sampled $\boldsymbol{u}_i$ converges to the minimizer of the global energy — equivalently, the maximizer of $\mathbb{P}_i(\mathcal{P}^{\ddagger})$. The generalization error is then the cross-entropy

$$H\left(\mathbb{P}_i^{\mathrm{h}}; \mathbb{P}_i\left(\mathcal{P}^{\ddagger}\right)\right) = -\mathbb{E}_{\mathbb{P}_i^{\mathrm{h}}}\left[\log_2 \mathbb{P}_i\left(\mathcal{P}^{\ddagger}\right)\right] = \sum_{m=1}^{M} \mathbb{P}_i^{\mathrm{h}}(\omega_m) \log_2 \frac{1}{\mathbb{P}_i(\omega_m; \mathcal{P}^{\ddagger})}. \tag{273}$$

We measure the population loss, empirical loss and range $G$ in bits. Each energy term contributes a factor $(\log_2 e)/T$ because the Boltzmann weights are $\exp(-E/T)$.

**Theorem 9.3.2.1** (Generalization Error Bound of the Transformer): Let $\Theta^\ddagger$ denote a compact admissible post-training parameter class, frozen prior to inference (hence independent of the inference-time samples introduced below), and let

$$\kappa_{\mathrm{PD}} := \mathrm{pdim}\left(\left\{E_{\mathrm{Trf}}(\cdot;\theta) : \theta \in \Theta^\ddagger\right\}\right) < \infty \tag{274}$$

denote the pseudo-dimension of the induced energy function class. Assume $\Theta^\ddagger$ contains the converged configuration $\mathcal{P}^\ddagger$, and further assume: (i) the energy functional is uniformly bounded, $|E_{\mathrm{Trf}}(\omega_m;\theta)| \leq B$ for all $\omega_m \in \Omega$ and all $\theta \in \Theta^\ddagger$; and (ii) the vocabulary is sufficiently large relative to the thermodynamic temperature, $\log_2 M \geq (3B \log_2 e)/T$. Define the loss range constant

$$G := \log_2 M + (2B \log_2 e)/T. \tag{275}$$

For each inference step $i = n+1, ..., N$, conditioned on the ground-truth human prefix $\boldsymbol{u}^{\mathrm{h}}_{1:i-1}$, draw $K$ i.i.d. empirical samples $\left\{\boldsymbol{u}^{\mathrm{h}}_{i,k}\right\}_{k=1}^{K}$ and let $m^{\mathrm{h}}_{i,k} \in \{1, ..., M\}$ denote the unique vocabulary index satisfying $\boldsymbol{u}^{\mathrm{h}}_{i,k} = \boldsymbol{s}^*_{m^{\mathrm{h}}_{i,k}}$. Then, for any prescribed confidence parameter $\delta \in (0,1)$, the generalization error of the Transformer architecture is bounded from above uniformly across all inference steps $i = n+1, ..., N$ with probability at least $1 - \delta$:

$$H\left(\mathbb{P}^{\mathrm{h}}_i; \mathbb{P}_i\left(\mathcal{P}^\ddagger\right)\right) \leq 2\hat{\mathcal{L}}_i + cG\frac{\kappa_{\mathrm{PD}} + \log_2(2(N-n)/\delta)}{K}, \tag{276}$$

where $\hat{\mathcal{L}}_i = -\frac{1}{K}\sum_{k=1}^{K} \log_2 \mathbb{P}_{\mathrm{Trf}}\left(\omega_{m^{\mathrm{h}}_{i,k}}; \mathcal{P}^\ddagger\right)$ denotes the step-wise empirical cross-entropy and $c > 0$ is a universal constant. The coefficient 2 on $\hat{\mathcal{L}}_i$ is the canonical $(1+\eta)$-coefficient of the Bartlett-Bousquet-Mendelson uniform fast-rate bound evaluated at $\eta = 1$.

*Proof*: **Step 1: Loss class and empirical loss.** Fix an inference step $i \in \{n+1, ..., N\}$. Conditional on the ground-truth human prefix $\boldsymbol{u}^{\mathrm{h}}_{1:i-1}$, define the parameterized loss class

$$\mathcal{F}_\Theta = \left\{f_\theta(\cdot) = -\log_2 \mathbb{P}_{\mathrm{Trf}}(\cdot;\theta) : \theta \in \Theta^\ddagger\right\}, \tag{277}$$

and, by Definition 9.3.1, each $f_\theta$ decomposes pointwise as:

$$f_\theta(\omega) = \log_2 Z_{\mathrm{Trf}}(\theta) + \frac{\log_2 e}{T} E_{\mathrm{Trf}}(\omega;\theta). \tag{278}$$

Evaluating on the $K$ i.i.d. human samples $\boldsymbol{u}^{\mathrm{h}}_{i,k} \sim \mathbb{P}^{\mathrm{h}}_i$, the empirical and population losses at $\theta$ are

$$\hat{\mathcal{L}}_i(\theta) = \frac{1}{K} \sum_{k=1}^{K} f_\theta\left(\boldsymbol{u}_{i,k}^{\mathrm{h}}\right) \quad \text{and} \quad \mathcal{L}_i(\theta) = \mathbb{E}_{\boldsymbol{u}^{\mathrm{h}} \sim \mathbb{P}_i^{\mathrm{h}}}\left[f_\theta\left(\boldsymbol{u}^{\mathrm{h}}\right)\right] = H\left(\mathbb{P}_i^{\mathrm{h}}; \mathbb{P}_i(\theta)\right), \tag{279}$$

and we write $\hat{\mathcal{L}}_i = \hat{\mathcal{L}}_i\left(\mathcal{P}^\ddagger\right)$ for the step-wise empirical cross-entropy at the converged configuration.

**Step 2: Loss range and Bernstein condition.** By assumption (i), each weight lies between $\exp(-B/T)$ and $\exp(B/T)$. Thus $|\log_2 Z_{\mathrm{Trf}}(\theta) - \log_2 M| \leq (B \log_2 e)/T$. Every $f_\theta \in \mathcal{F}_\Theta$ satisfies

$$0 < \log_2 M - (2B \log_2 e)/T \leq f_\theta(\cdot) \leq \log_2 M + (2B \log_2 e)/T = G, \tag{280}$$

where strict positivity of the lower bound uses assumption (ii). Non-negativity combined with the upper bound $G$ yields the canonical Bernstein-type inequality for the non-negative bounded loss class of [232] Section 5.2:

$$\mathrm{Var}(f_\theta) \leq \mathbb{E}\left[f_\theta^2\right] \leq G \cdot \mathbb{E}[f_\theta], \quad \forall \theta \in \Theta^\ddagger. \tag{281}$$

**Step 3: Centering and pseudo-dimension of the loss class.** The local-Rademacher fast-rate machinery controls shift-invariant deviations of the form $(P - P_n) f_\theta$. Writing $f_\theta = ((\log_2 e)/T) E_{\mathrm{Trf}}(\cdot; \theta) + \log_2 Z_{\mathrm{Trf}}(\theta)$, the offset $\log_2 Z_{\mathrm{Trf}}(\theta)$ is $\theta$-dependent but $x$-independent, so $(P - P_n)(\log_2 Z_{\mathrm{Trf}}(\theta)) = 0$ identically and it can be discarded at the level of centered quantities. Let $\overline{f}_\theta := f_\theta - P f_\theta = ((\log_2 e)/T)[E_{\mathrm{Trf}}(\cdot; \theta) - P E_{\mathrm{Trf}}(\cdot; \theta)]$ denote the centered loss. Since $\mathcal{F}_\Theta$ is obtained from $\mathcal{E} = \left\{E_{\mathrm{Trf}}(\cdot; \theta) : \theta \in \Theta^\ddagger\right\}$ by the fixed scaling $(\log_2 e)/T$ followed by a $\theta$-dependent additive offset, standard pseudo-dimension calculus ([233], Thm. 11.3) yields $\mathrm{pdim}(\mathcal{F}_\Theta) \leq \kappa_{\mathrm{PD}} + 1 = O(\kappa_{\mathrm{PD}})$.

**Step 4: Local Rademacher complexity and sub-root fixed-point.** Following [232], define the local Rademacher complexity of $\mathcal{F}_\Theta$ at risk level $r$:

$$\psi_K(r) := \mathbb{E}_{\boldsymbol{\sigma}}\left[\sup_{\theta \in \Theta^\ddagger : \mathcal{L}_i(\theta) \leq r} \frac{1}{K} \sum_{k=1}^{K} \sigma_k f_\theta\left(\boldsymbol{u}_{i,k}^{\mathrm{h}}\right)\right]. \tag{282}$$

By the Bernstein condition of Step 2, $\mathcal{L}_i(\theta) \leq r$ implies $\mathrm{Var}(f_\theta) \leq Gr$, so the localizing set is contained in the $L_2$-ball of radius $\sqrt{Gr}$ around the mean. Since $\mathcal{F}_\Theta$ is uniformly bounded by $G$ and has pseudo-dimension $O(\kappa_{\mathrm{PD}})$, Dudley-entropy-integral arguments (cf. [232] Cor. 3.7 and [234] Thm. 3.3) yield

$$\psi_K(r) \leq C_1 \sqrt{\frac{\kappa_{\mathrm{PD}} G r}{K}}, \tag{283}$$

where $C_1 > 0$ is an absolute constant. The temperature enters the bound through $G = \log_2 M + (2B \log_2 e)/T$, which already accounts for the scaling of the energies in the loss. The function $\psi_K$ is sub-root, and solving $\psi_K(r^*) = r^*$ yields

$$r^* \leq \frac{C_1^2 \kappa_{\mathrm{PD}} G}{K}. \tag{284}$$

**Step 5: Uniform fast-rate deviation bound.** The loss class $\mathcal{F}_\Theta$ is non-negative, uniformly bounded by $G$ (Step 2), satisfies the Bernstein condition of Step 2 with constant $b = G$, and has sub-root envelope $\psi_K$ with fixed point $r^* \leq C_1^2 \kappa_{\mathrm{PD}} G/K$ (Step 4). Because $\Theta^\ddagger$ is frozen prior to inference, $\mathcal{F}_\Theta$ is independent of the inference-time samples $\left\{\boldsymbol{u}_{i,k}^{\mathrm{h}}\right\}_{k=1}^{K}$, and the Bartlett-Bousquet-Mendelson uniform fast-rate bound (Theorem 3.3 and Corollary 5.3 of [232]) applies: for any $\eta > 0$ and any $\delta_i \in (0, 1)$, there exist absolute constants $c_1(\eta), c_2(\eta) > 0$ such that, with probability at least $1 - \delta_i$,

$$\mathcal{L}_i(\theta) \leq (1 + \eta)\hat{\mathcal{L}}_i(\theta) + c_1(\eta) r^* + c_2(\eta) G \frac{\log_2(1/\delta_i)}{K} \quad \forall \theta \in \Theta^\ddagger. \tag{285}$$

Specializing to $\theta = \mathcal{P}^\ddagger \in \Theta^\ddagger$, choosing $\eta = 1$ (so that $c_1(1), c_2(1)$ become absolute constants absorbed into a single $c > 0$), and substituting $r^* \leq C_1^2 \kappa_{\mathrm{PD}} G/K$ with $C_1^2$ absorbed into $c$,

$$H\left(\mathbb{P}_i^{\mathrm{h}}; \mathbb{P}_i\left(\mathcal{P}^\ddagger\right)\right) = \mathcal{L}_i\left(\mathcal{P}^\ddagger\right) \leq 2\hat{\mathcal{L}}_i + cG \frac{\kappa_{\mathrm{PD}} + \log_2(1/\delta_i)}{K}. \tag{286}$$

**Step 6: Uniform bound over inference steps.** A union bound over the $N - n$ inference steps with $\delta_i = \delta/(N - n)$ yields, with probability at least $1 - \delta$ simultaneously for all $i = n + 1, \ldots, N$,

$$H\left(\mathbb{P}_i^{\mathrm{h}}; \mathbb{P}_i\left(\mathcal{P}^\ddagger\right)\right) \leq 2\hat{\mathcal{L}}_i + cG \frac{\kappa_{\mathrm{PD}} + \log_2((N - n)/\delta)}{K}. \tag{287}$$

Writing $\log_2((N - n)/\delta) \leq \log_2(2(N - n)/\delta)$, the bound can equivalently be stated with the numerator $2(N - n)$ inside the logarithm — a form we adopt in the theorem statement. This completes the proof. ■

The leading term $2\hat{\mathcal{L}}_i$ is twice the step-wise empirical cross-entropy loss minimized during pre-training and alignment; the factor 2 is the canonical $(1 + \eta)$-coefficient of the Bartlett-Bousquet-Mendelson uniform fast-rate bound at $\eta = 1$, and is unavoidable without realizability. The complexity term $cG(\kappa_{\mathrm{PD}} + \log_2(2(N - n)/\delta))/K$ achieves the fast $O(1/K)$ convergence rate — enabled by the Bernstein condition inherent to non-negative, bounded softmax cross-entropy losses — and exposes four structural insights. (i) The generalization gap scales as $O(1/K)$ rather than the classical $O\left(1/\sqrt{K}\right)$, reflecting the benign local geometry of the EBM loss landscape in the Bernstein regime. (ii) The effective loss range $G = \log_2 M + (2B \log_2 e)/T$ controls both the sample-complexity prefactor and the concentration term: larger vocabularies $M$ and lower temperatures $T$ both inflate $G$ additively, making explicit the trade-off between representational richness and statistical tightness. (iii) The energy bound $B$ enters only through the additive $(2B \log_2 e)/T$ correction in $G$, so any downstream compression (structural pruning, knowledge distillation, or precision quantization) that preserves the energy scale $B$ preserves the generalization guarantee essentially intact. (iv) The capacity term $\kappa_{\mathrm{PD}}$ — the pseudo-dimension of the energy class $\left\{E_{\mathrm{Trf}}(\cdot; \theta) : \theta \in \Theta^\ddagger\right\}$ — quantifies the effective post-training degrees of freedom; alignment regimes that regularize $\Theta^\ddagger$ (e.g., LoRA, low-rank RLHF) drive $\kappa_{\mathrm{PD}}$ far below the nominal parameter count, further tightening the bound. The residual $\log_2(N - n)$ factor is the price of the uniform-over-inference-steps guarantee and does not alter the $O(1/K)$ rate. Taken together, these observations illuminate a statistical-mechanics principle of LLMs: the macroscopic inferential capabilities of the architecture are governed, at leading order, by the range and pseudo-dimension of the microscopic energy class.

### 9.3.3. Memory Capacity

The classical Gardner capacity quantifies the thermodynamic supremum of random patterns that a Hopfield network can reliably encode and retrieve: equivalently, the maximal number of random binary memories of length $N_{\mathrm{H}}$ (where $N_{\mathrm{H}}$ is the number of interacting neurons, distinct from the Transformer sequence length $N$) that can be stored without retrieval failure. Building on this statistical-mechanics construct, we introduce the following generalized definition.

**Definition 9.3.3.1** (Generalized Gardner Capacity): Let $N_{\mathrm{H}}$ denote the macroscopic dimension of the neural architecture (e.g., the number of interacting neurons in a Hopfield network), and let $P = P(N_{\mathrm{H}})$ denote the number of discrete memory patterns reliably stored at this dimension. The **generalized Gardner capacity** is defined as

$$\alpha_{\mathrm{G}} := \lim_{N_{\mathrm{H}} \to \infty} \frac{\rho(P(N_{\mathrm{H}}))}{N_{\mathrm{H}}}, \tag{288}$$

where $\rho : \mathbb{N} \to \mathbb{R}_+$ is a continuous, non-decreasing normalization map, chosen so that the limit exists and is finite and strictly positive — equivalently, so that $\rho(P)$ grows linearly with $N_{\mathrm{H}}$ in the thermodynamic limit.

In the classical formulation of the Gardner capacity $\alpha_{\mathrm{c}}$, the normalization map $\rho(\cdot)$ reduces to the identity, so $\alpha_{\mathrm{C}} = \lim_{N_{\mathrm{H}} \to \infty} \frac{P}{N_{\mathrm{H}}}$ and the storable pattern count scales linearly, $P \sim \mathcal{O}(N_{\mathrm{H}})$. Strikingly, if the discrete memory patterns are reinterpreted as successfully decoded communication codewords and $\rho(\cdot)$ is instantiated as the logarithm, the generalized Gardner capacity coincides with the celebrated **Shannon capacity**. Under the same $\rho(\cdot) = \log_2(\cdot)$ normalization, the storage limits of modern, continuous-state Hopfield architectures yield $\alpha_{\mathrm{G}} = \lim_{N_{\mathrm{H}} \to \infty} \frac{\log_2(P)}{N_{\mathrm{H}}} > 0$, equivalently $P = 2^{\alpha_{\mathrm{G}} N_{\mathrm{H}} + o(N_{\mathrm{H}})}$ — an exponential scaling with network size that mirrors the Shannon-capacity scaling of the codebook with code length. Historically, Thomas Cover — the 1990 Shannon Award laureate — resolved a geometric special case of this capacity boundary as early as 1965 [235]. A caveat: the replica method wielded by Gardner and her contemporaries, while a testament to the heuristic insight of physicists, historically lacked full mathematical rigor. Michel Talagrand, the 2024 Abel laureate, closed this gap by deploying heavy analytic machinery to analyze multi-layer perceptrons and Hopfield networks, rigorously re-deriving the Gardner capacity on both spherical and discrete-hypercube supports [236], [237]. Taken together, the convergence of these statistical-physics methods and rigorous mathematical apparatus erects the theoretical scaffolding we use to open the “black box” of LLMs.

The rigorous quantification of Transformer memory capacity has recently become a highly active theoretical frontier. Several key results can be synthesized as follows:

- **Memory capacity of the Attention mechanism:** Ramsauer *et al.* established that the Attention mechanism explicitly encodes $(\boldsymbol{q}, \boldsymbol{k}, \boldsymbol{v})$ triplets through the learned weight matrices $(\boldsymbol{W}_{\mathrm{q}}, \boldsymbol{W}_{\mathrm{k}}, \boldsymbol{W}_{\mathrm{v}})$ [126]. Hu *et al.* subsequently recast this capacity-bounding problem as a high-dimensional geometric question: what is the maximal number of coordinate points — token embeddings viewed as stored memories — that can be packed onto a $\kappa_{\mathrm{rep}}$-dimensional hypersphere so that exponential Attention retrieval incurs zero probabilistic confusion [105]? Their proofs show that for continuous-state Hopfield networks governed by the $\mathrm{softmax}$ operator (equivalently, an exponential energy functional), the storable pattern count satisfies $P \sim \mathcal{O}(\exp(\eta \kappa_{\mathrm{rep}}))$ for some constant $\eta > 0$ — the generalized Gardner capacity (Definition 9.3.3.1) with $\rho(\cdot) = \log_2(\cdot)$, evaluated along the representation dimension $\kappa_{\mathrm{rep}}$ in place of $N_{\mathrm{H}}$. This yields a mathematical guarantee: **the Transformer architecture has the theoretically optimal geometry for compressing vast quantities of world knowledge into continuous, token-level vector representations**. A compact parameter footprint is thus thermodynamically sufficient to store massive knowledge bases without catastrophic retrieval failure, which helps explain the unexpectedly strong capabilities of smaller LLMs. Conversely, because compact models operate close to their memory-saturation limits, continual learning becomes volatile: small parameter perturbations can precipitate macroscopic model collapse.
- **Memory capacity of the FFN module:** The FFN module intrinsically encodes $(\boldsymbol{k}, \boldsymbol{v})$ key-value associations, serving as the primary repository of parametric knowledge in LLMs [231], and thereby acting as a central determinant of macroscopic model capabilities. In the vocabulary of Proposition 9.3.1.1, those associations are precisely the stored patterns of the IB relevance map $v \mapsto \mathbb{P}(Y^{\mathrm{h}} \mid v)$: Gardner capacity on the FFN parameter axis is therefore the physical ceiling on how completely the approximate IB decoder can realize $I(V; Y^{\mathrm{h}})$. Exploiting this, modern model-editing paradigms surgically update targeted knowledge by modifying only the corresponding local FFN parameters, bypassing the cost of full-scale continual training [238]. Our laboratory has obtained promising preliminary results along this line [239].

> **Forward pointer (Attention–FFN capacity mismatch).** The two capacity results above are stated here in parallel but not yet *contrasted*. The mismatch is precisely the product of the two axes: the exponential Gardner capacity $P = 2^{\alpha_{\mathrm{G}} N_{\mathrm{H}} + o(N_{\mathrm{H}})}$ along the *parameter* axis established above, against the $1/L$ sequence-axis forgetting of Attention established in Section 8.3 of the previous chapter. We defer the formal statement to Section 9.4, after both factors are in hand.

The term **emergent abilities** is widely used to describe the macroscopic “bigger is better” phenomenon observed in scaled LLMs. Viewed through the prism of Gardner capacity, this phenomenon can be modeled as a **thermodynamic phase transition**: as the macroscopic dimension $N_{\mathrm{H}}$ (model width, depth, or parameter count) grows, the volume of encoded knowledge crosses a critical threshold, triggering a sharp, quasi-discontinuous jump in inferential capability. The same prism exposes the threshold gap named at the opening of this chapter. In the coding instance of the Hopfield–coding correspondence, computationally hard regions persist even when the communication rate stays strictly **below** the Shannon limit: an information-theoretically achievable rate need not be algorithmically achievable, because the space of codewords consistent with the received block shatters into exponentially many metastable clusters that local decoding cannot escape [37], [38]. The replica machinery that locates such regions is Parisi’s [35], [36], and its rigorous counterpart — the overlap-gap property, which excludes whole classes of stable local algorithms rather than merely observing their failure — is due to Gamarnik [40]. Read across the correspondence, this is the warning that attaches to every capacity statement in this chapter: Gardner capacity counts the configurations that **exist**, not the configurations that training can **find**, and the two need not coincide. Which of them gradient descent actually reaches is the dynamical question deferred to Chapter 10. Statistical-mechanics machinery thus provides a natural and mathematically rigorous framework both for deciphering the empirical **scaling laws** that relate parameter count to cognitive capability and for characterizing the underlying phase transitions that govern emergent abilities. Our research group has obtained compelling preliminary results along this line [240].

A caveat frames all of the above as a **bit-level** result: the generalized Gardner capacity counts stored *patterns*, so semantically equivalent embeddings (paraphrases) occupy distinct slots and are double-counted as memories. Lifting this storage bound from patterns to semantic-equivalence classes — a **semantic memory capacity** $M_{\text{sem}}$ that counts stored **meanings** rather than patterns, the storage-side dual of the semantic channel capacity — is left open and taken up at B.$\infty$ (Section 12.8).

### 9.3.4. Case Study: The Simplest Case of Memory Capacity

Just as classical information theory introduces channel capacity through its simplest instances — the binary symmetric and binary erasure channels — the memory capacity of Definition 9.3.3.1 has a simplest instance of its own, and it too was first settled by an information theorist. Before Gardner’s replica analysis and long before the continuous-state reformulations above, Thomas Cover — the 1990 Shannon Award laureate — resolved the *linear* case by a direct counting argument [235]. We recall it here as the minimal, fully rigorous kernel from which the entire Gardner–Talagrand lineage descends.

The setting is a homogeneous linear separation. Let $\boldsymbol{x}_1, ..., \boldsymbol{x}_P \in \mathbb{R}^{N_{\text{H}}}$ be $P$ points in general position, and ask: of the $2^P$ possible sign labelings (dichotomies) of these points, how many are realizable by a homogeneous hyperplane $\boldsymbol{w}^\top \boldsymbol{x} = 0$? Cover’s counting function answers exactly.

**Theorem 9.3.4.1** (Cover's Function-Counting Theorem): Let $C(P, N_{\mathrm{H}})$ denote the number of dichotomies of $P$ points in general position in $\mathbb{R}^{N_{\mathrm{H}}}$ that are linearly separable through the origin. Then

$$C(P, N_{\mathrm{H}}) = 2 \sum_{k=0}^{N_{\mathrm{H}}-1} \binom{P-1}{k}. \tag{289}$$

Consequently, if the $P$ points and a random dichotomy are drawn so that all $2^P$ labelings are equally likely, the probability that the dichotomy is linearly separable is $C(P, N_{\mathrm{H}})/2^P$, which undergoes a sharp threshold at $P = 2N_{\mathrm{H}}$: as $N_{\mathrm{H}} \to \infty$ with $P = 2N_{\mathrm{H}}(1 + \varepsilon)$, this probability tends to $1$ for $\varepsilon < 0$ and to $0$ for $\varepsilon > 0$.

The quantity $2N_{\mathrm{H}}$ is **Cover’s separating capacity**: a homogeneous hyperplane in $\mathbb{R}^{N_{\mathrm{H}}}$ — equivalently, a single linear threshold neuron with $N_{\mathrm{H}}$ weights — can shatter, with high probability, up to twice as many points as it has degrees of freedom, and no more. This is the memory capacity of Definition 9.3.3.1 in its simplest realizable form: the “patterns” are the labeled points, the “network” is one linear neuron, the macroscopic dimension is the weight count $N_{\mathrm{H}}$, and the storable count scales as $P \sim \mathcal{O}(N_{\mathrm{H}})$ — the classical, linear regime $\rho = \mathrm{id}$, $\alpha_{\mathrm{C}} = 2$.

Two features of Theorem 9.3.4.1 explain why it is the right minimal example, in Arikan’s sense of a canonical simplest case.

First, it is *exact and elementary*: Eqn. (289)° is a closed-form combinatorial identity, proved by a one-step recursion on adding a point ($C(P+1, N_{\mathrm{H}}) = C(P, N_{\mathrm{H}}) + C(P, N_{\mathrm{H}} - 1)$), with none of the replica-method heuristics whose rigor was only later secured by Talagrand [236], [237]. The simplest case is the one case where the capacity is known unconditionally.

Second, it already exhibits, in miniature, the two structural phenomena that the generalized capacity inherits. The *sharp threshold* at $P = 2N_{\mathrm{H}}$ is the finite-dimensional seed of the thermodynamic phase transition invoked for emergent abilities: a capacity boundary crossed abruptly rather than gradually. And the *generalization reading* Cover attached to the same theorem — that classifications on a labeled set fail to generalize to a new point unless the sample size exceeds the separating capacity — is the direct ancestor of the sample-complexity role that capacity plays in the generalization-error bound of Subsection 9.3.2, tying the storage-side and generalization-side readings of capacity to a single 1965 source.

From this linear kernel the lineage extends in exactly the two directions the rest of this chapter has traveled. Raising the decision surface from hyperplanes to nonlinear families (Cover’s own $d$-degrees-of-freedom generalization, then the spin-glass couplings of Gardner) lifts the capacity from $2N_{\mathrm{H}}$ toward the Gardner limit $\alpha_{\mathrm{c}}$; and replacing hard linear separation by the softmax/exponential energy of continuous-state Hopfield networks lifts the *linear* scaling $P \sim \mathcal{O}(N_{\mathrm{H}})$ to the *exponential* scaling $P \sim \mathcal{O}(\exp(\alpha_{\mathrm{G}} N_{\mathrm{H}}))$ established for the Attention–FFN memories in Definition 9.3.3.1 and the results synthesized after it. Cover 1965 is thus the $\rho = \mathrm{id}$, single-neuron corner of the same capacity surface whose $\rho = \log_2$, softmax corner governs Transformer memory — the simplest case from which the architecture-level guarantee is the natural continuation.

## 9.4. The Attention–FFN Capacity Mismatch

The two axes of the IB pipeline meet here, one supplied by this chapter and one by the last. Proposition 9.3.1.1 identified the FFN as an approximate IB decoder whose relevance map is capacity-bounded, along the **parameter** axis, by the generalized Gardner capacity $P = 2^{\alpha_{\mathrm{G}} N_{\mathrm{H}} + o(N_{\mathrm{H}})}$ of Subsection 9.3.3. The $1/L$ analysis of Section 8.3 established, along the **sequence** axis, that Attention forgets: the output of a fixed-dimensional Attention map converges to a length-independent limit at rate $1/L$, with a quantitative information-loss floor. That forgetting result is an encoder-side statement and was therefore proved with the encoder in B.3.1, where it appears as the price of the full-support aggregation postulate; the **contrast** between the two axes belongs here, because it is the first place at which both factors are in hand. Placed side by side, they are not two independent facts but the two coordinates of a single structural asymmetry — an exponentially capacious IB decoder starved by an encoder-side bottleneck that loses long-range content — which we now state. The two coordinates are established in different registers, and the asymmetry is the sharper for it. The $1/L$ decay is a **converse**: it holds at whatever parameters training returns, so no choice of weights escapes it. The exponential storage is an **achievability** result: the replica computation counts configurations that exist, and says nothing about whether learning finds them. The gap between them is therefore not an artifact of two loose bounds meeting in the middle, which is the usual reason to distrust a comparison of this kind — what is being set against an attainable capacity is an unavoidable loss, and slack in the Gardner count could only widen the gap, never close it.

**Section to-do (Attention–FFN capacity mismatch).** This section closes the loop deferred from Subsection 9.3.3 above and from Section 8.3 in the previous chapter. It is written last because it consumes results from each. TODO:

- **State the mismatch.** Put the sequence-axis information-loss lower bound <thm-attn_infoloss> (to be written in Section 8.3, B.3.1) side by side with the parameter-axis exponential Gardner capacity $P = 2^{\alpha_{\mathrm{G}} N_{\mathrm{H}} + o(N_{\mathrm{H}})}$ of Subsection 9.3.3, and make the asymmetry precise: forgetting is $\mathcal{O}(1/L)$ in sequence length while storage is $\mathcal{O}(\exp(N_{\mathrm{H}}))$ in the macroscopic dimension.
- **Formalize.** Give the contrast a #proposition with label <prop-capacity_mismatch>; the forward pointer in Subsection 9.3.3 already targets this section.
- **Architectural reading.** Draw the consequence — enlarging parametric memory (FFN width $N_{\mathrm{H}}$) grows storage exponentially but does **not** buy back sequence-length forgetting, since the two capacities live on different axes; state where this leaves long-context scaling and which escape routes (<prop-attn_escape>) actually move the $1/L$ frontier.
- **Depends on** <thm-attn_infoloss>; that lower bound must be written first.

# 10. From Statics to Dynamics: Phases of Training and the Algorithmic Threshold

**Position in the BIT–TOKEN Theory (Level B.3.3).** *Levels B.2 and B.3 have so far described the Transformer without ever describing its training. Chapter 6 gave conditions for IB optimality, Chapter 8 fixed the encoder’s form by results that hold at whatever parameters training returns, and Chapter 9 fixed the decoder’s capacity by counting the configurations that **exist** — the replica computation of solution-space volume that yields Gardner capacity, and the local Rademacher bound on how a configuration once found generalizes. Every one of those statements is **static**: it is a property of the architecture, of the joint law, or of the solution space as a set. None of them says what gradient descent does. This chapter opens that question. Its object is the **trajectory** rather than the landscape: which macroscopic order parameters the training dynamics carry, which phases they pass through, and — the question that organizes the chapter — whether the optima the previous two chapters characterized lie on the reachable side of the **algorithmic threshold**. That threshold is the second of the pair introduced at the opening of Chapter 8, and the **hard phase** between the two is precisely the gap between what Chapter 9 proves to exist and what this chapter asks training to find [37], [38]. The chapter therefore also settles two debts left open earlier: whether the $h$ heads of Section 8.2 remain approximately independent agents under gradient training or collapse into correlated copies, and whether the modal optimum $\boldsymbol{J}^*$ of Theorem 8.1.1(ii) is reachable at all, which Remark 8.1.1 could only state conditionally. The TOKEN, not the BIT, is again what makes the questions well posed: the order parameters whose flow the mean-field analyses track are overlaps between token representations in the semantic vector space of Chapter 3, the phase transition that [125] locates is a transition in what an Attention head attends **to** — position or meaning — and the disorder averaged over in the spin-glass mappings is the statistical structure of a token corpus.*

**Scope and limitations.** This chapter is the most **programmatic** in Level B, and deliberately so. It contributes no theorem of its own. What it does is threefold: it states the statics/dynamics division precisely enough that the preceding chapters’ entitlements are unambiguous; it assembles what the statistical-physics literature has established about Transformer **training** specifically, as opposed to Transformer **expressivity**; and it records, as explicit open work, the mean-field and kernel machinery that a first-principles dynamical account of the architecture in Definition 3.3.1 would require — replica symmetry breaking [35], neural tangent kernel theory [214], and mean-field analysis [215] — machinery that Chapter 9 flagged but did not deploy. The surveyed results should be read as evidence that the dynamical questions are tractable, not as a derivation of the answers. In particular, nothing here closes the hard-phase question of Section 12.9; the chapter’s contribution to that problem is to say exactly what would have to be computed.

## 10.1. Statics and Dynamics: What Each Threshold Governs

The statistical physics of inference distinguishes two thresholds, and the distinction is sharper than the familiar contrast between what is representable and what is learnable.

The **information-theoretic** (or static) threshold is a statement about the posterior. Below it, the data determine the solution: the set of parameter configurations consistent with the observations is concentrated, so that the solution is identifiable in principle by an estimator with unlimited computational budget. This is the register in which Chapter 9 works. Gardner capacity is exactly a static quantity — a replica computation of the **volume** of the solution space, which decides whether that space is non-empty and how it shrinks as the load grows [34], [219]. It counts configurations; it does not follow any path to one.

The **algorithmic** (or dynamic) threshold is a statement about search. Below it, a specified class of algorithms — typically local ones: gradient descent, belief propagation, Langevin dynamics — actually converges to the solution from a generic initialization. Between the two thresholds lies the **hard phase**: the solution exists, is unique or nearly so, and is information-theoretically identifiable, yet the landscape has shattered into exponentially many metastable clusters separated by barriers that local search cannot cross in polynomial time [37], [38]. The phenomenon is not a defect of any particular algorithm. Its rigorous form is the **overlap-gap property**: when the set of near-optimal configurations is disconnected in pairwise overlap, whole classes of stable local algorithms are provably excluded, rather than merely observed to fail [40]. The replica machinery that locates such regions is Parisi’s [35], [36].

Placing the chapters of Level B.3 against this pair fixes what each may claim.

- **Chapter 8 is on neither side.** Its converses bound what a head of width $d$ can do for any $\boldsymbol{W}_{\mathrm{q}}, \boldsymbol{W}_{\mathrm{k}}$, and its achievability halves exhibit an optimal configuration in closed form. Both are indifferent to how the parameters arose, so neither threshold is engaged. This is why Remark 8.1.1 can only offer a conditional: **if** the problem lies below the algorithmic threshold of its own learning dynamics, then the learned gate approaches $\boldsymbol{J}^*$.

- **Chapter 9 is on the static side.** It establishes that configurations realizing a given relevance map exist and counts them, and it bounds the out-of-sample behavior of a configuration presumed already found (Subsection 9.3.2). The warning attached to every capacity statement there — that Gardner capacity counts configurations that exist, not configurations that training can find — is precisely the statement that the chapter does not cross to the dynamic side.

- **This chapter is on the dynamic side**, and inherits the gap. Because Chapter 9 supplies the static half for the FFN and Chapter 8 supplies training-agnostic converses for the encoder, everything the monograph has said about the canonical Transformer block sits at or below the information-theoretic threshold. Whether any of it is **reachable** is open, and Section 12.9 poses the sharpest instance.

One caution about transferring the vocabulary. In the canonical inference problems where the two thresholds are defined — planted clique, sparse regression, community detection, code decoding — there is a ground-truth signal and a well-posed recovery target, so “the solution” is unambiguous. Pre-training has no planted signal: the target is a conditional law estimated from a corpus, and the objective actually descended is empirical cross-entropy, not the modal error $\mathcal{E}(s)$ of Eqn. (221)° whose optimum Theorem 8.1.1 characterizes. The two functionals need not share minimizers. Any transfer of the threshold picture to the Transformer therefore has to specify the recovery target before it can specify a threshold, which is why Section 12.9 is stated for **modal recovery** — a target that Theorem 8.1.1 does make precise — rather than for pre-training at large.

## 10.2. Statistical Physics of Attention Training

Within the vanguard of statistical physics analyses applied to the Attention mechanism, the academic community has recently formalized several pivotal theoretical breakthroughs. We group them by the dynamical question each answers: what happens to representations as depth grows, what training discovers and in what order, what the disorder of the corpus imposes on expressivity, and what becomes of the multi-head split.

- **Attention dynamics and phase collapse:** Poc-López *et al.* deployed **dynamical mean-field theory** — a technique closely allied with the replica method — to map the forward propagation and backward updates of tokens across multiple Transformer layers onto a macroscopic interacting-particle system [241]. They showed that unmediated stacking of pure self-Attention layers inevitably forces tokens at all positions to collapse into a degenerate, uniform representation as depth grows. Crucially, the analysis supplies a physical rationale for why state-of-the-art Transformers require residual connections, layer normalization, and carefully calibrated weight-initialization scaling: these are not mere engineering heuristics but thermodynamic interventions that break the uniform phase emerging in deep strata, preserving the spatial anisotropy and representational entropy of token embeddings in high-dimensional semantic space. Read against Chapter 8, the collapse is a **dynamical** counterpart of the $1/L$ forgetting established there by static means: both are degeneracies of the aggregation step, one accumulated along depth and one along sequence length.

- **Positional coding and semantic phase transitions:** Cui *et al.* developed a rigorous theoretical framework for dot-product Attention that uncovers the physical mechanism by which its dynamics undergo a sharply nonlinear, discontinuous transition from a position-dominated regime to a semantics-driven one [125]. The resulting picture casts the sudden emergence of in-context understanding in LLMs as the complex system crossing a thermodynamic critical point — a macroscopic **phase transition** from a positional phase to a semantic phase. This is the clearest existing instance of a genuine training-dynamics phase transition in an Attention layer, and it is the natural template for the modal-recovery question: it exhibits an order parameter that changes character abruptly along the trajectory, which is what a threshold statement for modal recovery would also have to produce.

- **Linear Attention and spin-glass mappings.** Li *et al.* [242] map a linear-Attention model to a spin glass with data-dependent couplings and fields. In their single-instance analysis, greater task diversity concentrates the weight distribution around a solution that supports in-context learning. Extending this conclusion to selective state-space models requires a separate argument. For example, the Mamba2 expansion in Section 3.4 retains a potentially asymmetric bilinear interaction even without a position softmax [128], [129].

- **Multi-head Attention and the replica method:** Through the lens of statistical physics, multi-head Attention can be read as a macroscopic realization of the replica method; the CEO reading of Section 8.2 supplies the information-theoretic motivation for treating the $h$ heads as parallel agents. Bordelon *et al.* deployed dynamical mean-field theory to analyze the training dynamics of multi-head Transformers in several asymptotic thermodynamic limits: infinite head count, infinite key/query dimensionality, and infinite depth. Their central finding is that the choice of parameter scaling — particularly whether the Attention-layer output is normalized by the head count — induces qualitative bifurcations in macroscopic behavior: in some regimes the Attention heads evolve as independent replicas, whereas in others pronounced inter-head correlations emerge [243]. This is the direct answer to the question left open at the close of Section 8.2, and its shape is worth noting: whether the modal **specialization** that Theorem 8.2.1(ii) exhibits — distinct heads locking onto non-overlapping bands of the HGR spectrum — survives training is not settled by the architecture, but by a scaling choice. The parallel modal budget $hd$ is a representational entitlement; realizing it as $h$ genuinely complementary agents is a dynamical outcome.

The transition studied by [125] depends on the positional information available to the head. Remark 3.3.2 explains why exchanging the query and key roles differs from changing the order of two earlier tokens.

**Chapter to-do (dynamical account of the Transformer).** This chapter is currently a framing section plus a survey. The original content it is scaffolded for consumes Definition 3.3.1 and the static results of Chapter 9. TODO:

- **Order parameters for the NLTV-VAR process.** Identify the macroscopic order parameters of Definition 3.3.1 — candidates are the head-wise overlaps $\boldsymbol{J}^{(h')}$ against the HGR modal frame $\{\boldsymbol{\varphi}_t \boldsymbol{\psi}_t^T\}$, and the token–token overlap matrix whose degeneration is the collapse of [241] — and write the DMFT equations for their flow under gradient descent on cross-entropy.
- **Kernel regime versus feature learning.** Locate the Transformer of Definition 3.3.1 in the NTK [214] versus mean-field [215] dichotomy, as a function of the parameter scaling that [243] shows to be decisive. Modal recovery is a feature-learning phenomenon: in the kernel regime the gate $\boldsymbol{J}$ does not move from initialization, so Theorem 8.1.1(ii) is unreachable by construction. Determine which scalings admit it.
- **Locate the algorithmic threshold for modal recovery.** Give the recovery target of Section 12.9 a phase diagram in $(d, h, \kappa_{\text{rep}}, \eta)$ and sample size, and test the overlap-gap property [40] on the near-optimal gate set. This is the computation that would convert Remark 8.1.1′s conditional into a statement.
- **Replica symmetry breaking for the FFN memory.** Carry the RSB machinery [35] through the generalized Gardner capacity of Definition 9.3.3.1, following the vector-spin analysis of [228], and determine whether the retrieval phases it exposes near saturation are reachable by training — the dynamic complement to the static count in Subsection 9.3.3.
- **Connect to scaling laws.** Relate the phase structure above to the empirical scaling laws and to the emergent-abilities discussion of Subsection 9.3.3, extending the group's preliminary results [240].

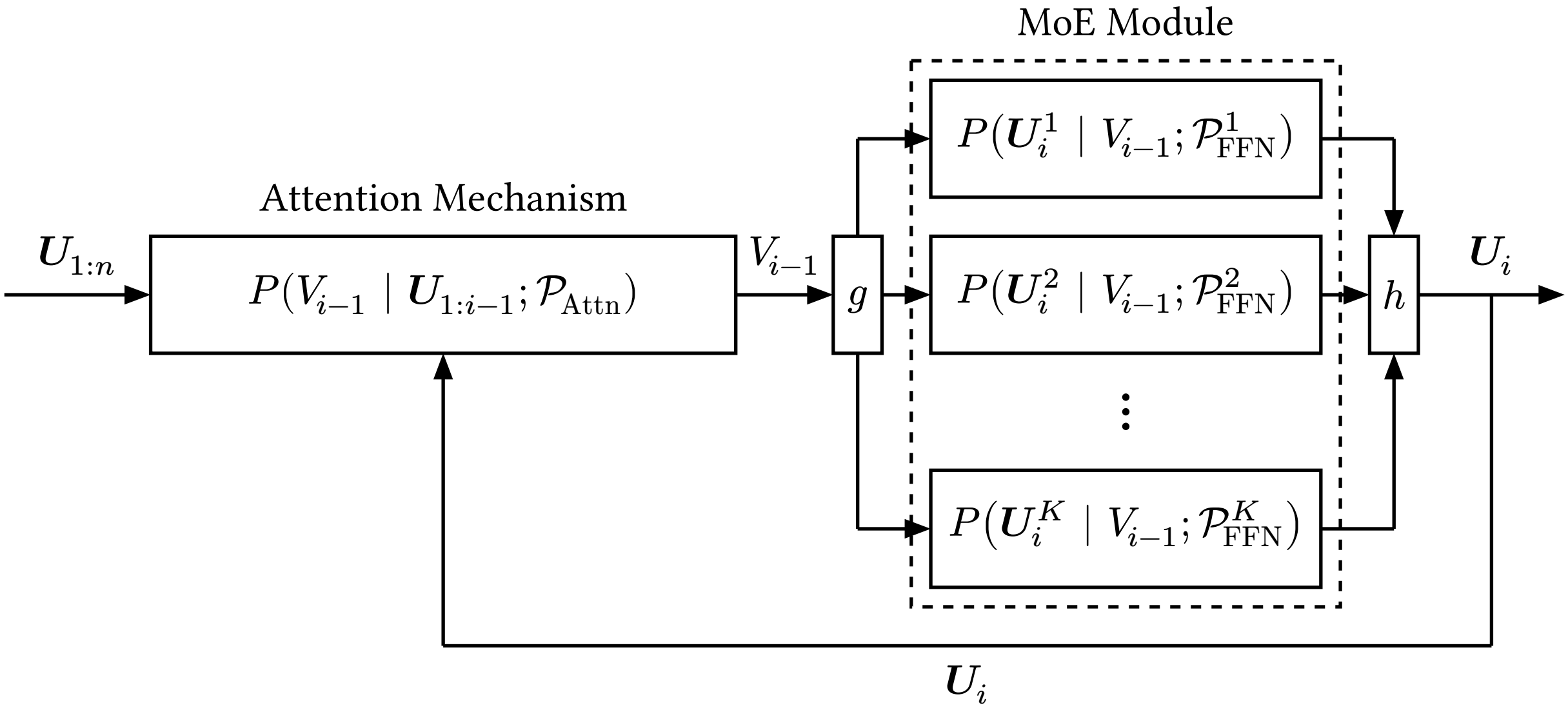

Fig. 9: The probabilistic model of a MoE at time $i \in \mathbb{N}$, where $g$ is the routing function, $\Phi_{\text{FFN}}^k$ is the parameters of the $k$-th FFN module with $k = 1, ..., K$, $\boldsymbol{U}_i^k$ is the corresponding output, $h$ is the combing function.

# 11. Architectural Extension: Understanding MoE via the CEO Problem

**Position in the BIT–TOKEN Theory (Level B.4).** *Architectural Optimality I–II (Chapter 6, Chapter 7) and Module Optimality I–II (Chapter 8, Chapter 9) close the information-theoretic account of the* single *Attention–FFN encoder–decoder pair. Section 8.2 has already exhibited multi-head Attention as the encoder-side CEO problem — h parallel agents compressing toward a single output projection. Modern large-scale architectures, however, increasingly adopt **mixture-of-experts (MoE)** designs that introduce multiple decoders coupled by a routing function. This chapter is the **architectural extension** beyond that spine: it lifts the framework to MoE by connecting it to the classical **CEO problem** of multi-terminal source coding [39]. The MoE architecture is shown to be the dual of the CEO problem: where the CEO has multiple encoders compressing toward a single decoder, MoE has a single encoder routing toward multiple decoders. The TOKEN, not the BIT, is essential: each expert decoder specializes over a region of the* semantic *manifold of tokens, and the routing function classifies token vectors; under a bit-level reading the experts partition uniformly and the architecture degenerates.*

## 11.1. The CEO Problem

## 11.2. The MoE Problem

# 12. Open Problems in Semantic Information Theory

**Position in the BIT–TOKEN Theory (Level B.$\infty$).** *The preceding chapters built the static analytical spine of Level B: the TOKEN-vector-space substrate (Chapter 3), the end-to-end directed-information characterization of NTP (Chapter 4), the IB interpretation of the Attention–FFN decomposition (Chapter 6), the first-order optimality of concrete Attention via HGR / Fisher–Rao (Chapter 8), the FFN-centered statistical-physics reading with Attention–FFN capacity mismatch (Chapter 9), and the MoE architectural extension via the CEO dual (Chapter 11). Each of those sub-levels* answers *a semantic question; this chapter collects the questions Level B has* opened but not closed. *One question connects them. Under what conditions does the single-turn capacity $C_{\mathrm{sem}(W)}$ of Definition 4.2.3.3 extend to reliable transmission of meaning across many uses of a token channel? The TOKEN, not the BIT, is what makes that question askable at all: at the bit level a codeword and its complement carry identical entropy (Section 2.5), so capacity is constitutively meaning-agnostic; only once the atom carries meaning in a vector space does “how much meaning can this channel convey?” become distinct from “how many bits can it transmit?”. We state the open problems precisely enough to be attacked, in the Shannon register on the probabilistic axis, and mark the boundary at which each becomes a Level-C (effectiveness) rather than a Level-B (semantic) question.*

**Notation in this chapter.** The symbols below are local to this chapter; global symbols are collected in the Notation section.

| Symbol | Description |
| ---: | :--- |
| $\mathcal{T}$ | Symmetric monoidal Transformer functor $\mathbf{Seq} \to \mathbf{Seq}$ Conjecture 12.11.3. |

## 12.1. Why a Semantic Channel Capacity?

For a fixed task population, Definition 4.2.3.3 optimizes mean prompt-to-answer information subject to a reward floor $W$. By Proposition 4.2.3.1 this is a supremum of mutual information, in bits per query. Theorem 4.2.3.2 gives it a coding interpretation for independent queries with fixed prompt costs. Which of these conclusions survives when a source sends a sequence of related messages and the receiver needs only their meaning?

There are two separate issues. First, a reward constraint need not remove information about wording. In the city example of Remark 4.2.3.1, a style instruction contributes an extra bit to the answer without improving accuracy. A receiver asked only for the city has no use for this bit. Second, a sequence of queries can admit feedback or carry state across turns. For such a channel, a rate per use requires a choice of histories, admissible input strategies and normalization. These are the semantic and temporal questions behind the comparison with Shannon’s capacity $C = \max_{p(x)} I(X; Y)$ and the issue of relevance in Section 2.5.

## 12.2. Candidate Formalizations

We consider three candidate extensions. Comparing their values with $C_{\mathrm{sem}(W)}$ requires a common task, output criterion, policy class and unit of cost.

### 12.2.1. Route 1: Capacity via Directed Information

**Open problem.** For a sequence of channel uses, the input at each step may depend on earlier outputs (Chapter 4). Fix the channel law and an admissible class of causal input strategies. Where the limits exist, consider the rate

$$C_{\text{sem}}^{\text{dir}} = \sup_{p} \lim_{n \to \infty} \frac{1}{n} I(X_{1:n} \to Y_{1:n}), \tag{290}$$

where $p$ specifies the conditional input laws $p(x_i \mid x_{1:i-1}, y_{1:i-1})$. State any cost or reward constraints as part of the admissible class.

- Under what conditions on the non-linear time-varying VAR process of Section 3.3 does this mean rate exist? When does normalized information density concentrate at that rate?
- Without feedback, what additional regularity would let an optimizing input law concentrate near a low-dimensional manifold (Section 7.4)?
- Thesis 4.3.1 compares forecasts under a fixed law. With a strictly past input history, how much of the rate remains? A noiseless channel copying independent fair inputs has one bit per use and zero gain from past inputs alone.

### 12.2.2. Route 2: Capacity via the IB Relevance Variable

**Open problem.** B.2.1 (Chapter 6) internalized semantic relevance by letting the next token itself play the role of the IB relevance variable $Y$. The IB Lagrangian $\min I(X;T) - \beta I(T;Y)$ traces a curve in the $(I(X;T), I(T;Y))$ plane; its high-$\beta$ asymptote is a candidate semantic capacity

$$C_{\text{sem}}^{\text{IB}} = \lim_{\beta \to \infty} I(T;Y), \tag{291}$$

the maximal relevant information a bottleneck representation $T$ can retain about the meaning-bearing variable $Y$.

- Is $C_{\text{sem}}^{\text{IB}}$ finite, and is it an intrinsic property of the data distribution rather than of the architecture? (If it depends on the encoder, it is not a capacity.)
- Relation to Route 1: directed information measures flow *through* the channel; the IB asymptote measures information *retained about meaning*. Are they equal, ordered, or incomparable?
- The geometric reading (B.2.2, Chapter 7): does $C_{\text{sem}}^{\text{IB}}$ correspond to a curvature or volume invariant of the IB submanifold $\mathcal{C}_{\mathcal{M}}$?

### 12.2.3. Route 3: Capacity from a Semantic Rate–Distortion Frontier

**Open problem.** Level A pairs capacity with rate-distortion as dual extremal problems. The theory lifted rate-distortion to the directed setting (B.1) but used an *externally supplied* distortion $d_{\text{RD}}$ (Subsection 2.4.1). A genuinely semantic rate-distortion theory would replace $d_{\mathrm{RD}}$ with a **meaning distortion** — e.g. a Gromov–Wasserstein discrepancy on the semantic vector space (Chapter 3) — under which two outputs are close iff they are paraphrases. The capacity-side dual of this frontier is the third candidate $C_{\mathrm{sem}}^{\mathrm{RD}}$.

- Define a semantic distortion $d_{\mathrm{sem}}$ that is (i) zero exactly on the semantic-equivalence relation, (ii) a metric on quotient classes, (iii) estimable at scale. Is GW-distance such a $d_{\mathrm{sem}}$, or does it over-count surface form?
- Does a **separation theorem** hold at the semantic level — can semantic source coding (paraphrase-compression) and semantic channel coding be designed independently without loss, as in Shannon’s Level-A separation?
- When does $C_{\mathrm{sem}}^{\mathrm{RD}}$ coincide with the directed capacity of Route 1? A semantic analog of the classical capacity–rate-distortion duality would tie the two together.

## 12.3. A Semantic Coding Theorem?

**Open problem.** Theorem 4.2.3.2 concerns recovery of messages over independent queries. For the candidates above, specify the meaning classes and the loss for confusing them. What achievable rates and converses follow for this decoding task?

- **Achievability.** For a given meaning distortion, how many distinguishable classes can the receiver recover per use? What replaces the usual typicality argument if several token sequences count as the same message?
- **Converse.** For a finite set of meaning classes and exact class recovery, one can apply Fano’s inequality to the class label. When does this yield a tight bound? How does positive distortion change the converse?
- **Block length.** For a single response with a random stopping time, what finite-length guarantee can the information density of Subsection 2.4.3 provide? When do repeated queries recover the asymptotic guarantee of Theorem 4.2.3.2?

## 12.4. Multi-User Semantic Channels

The capacity routes above are single-user: one prompt source, one generated continuation. Classical information theory’s deepest results, however, live in the *network* setting, where the single-letter capacity gives way to a **capacity region** — a trade-off frontier among competing users. Each canonical multi-terminal channel has a semantic counterpart, and in every case the open question is the same: what is the meaning-aware capacity *region*, quotiented by semantic equivalence?

## 12.5. Semantic Multiple-Access Channel (S-MAC)

Several prompt sources (e.g. multiple agents, tools, or retrieved documents) share a single generative decoder. The classical MAC region $\sum_{i \in \mathcal{S}} R_i \leq I(X_{\mathcal{S}}; Y \mid X_{\mathcal{S}^c})$ becomes a region in *semantic* rates: how much distinct meaning can $K$ sources jointly inject into one continuation before their contributions become semantically inseparable? Semantic **superposition** (one token carrying several sources’ meanings) has no bit-level analog and may enlarge the region beyond the classical bound.

A concrete instantiation with immediate practical impact is **LLM-MAC**: $N$ independent input sequences sharing a single LLM forward pass to achieve $\mathcal{O}(1/N)$ KV-cache savings. We present the setup, the capacity-region formulation, and its position in the architecture of BIT–TOKEN Theory.

### 12.5.1. The LLM-MAC Setup

Fix a pre-trained decoder-only LLM $f_\theta : \mathcal{X}^* \to \mathcal{X}$ (the **semantic decoder**). Classical deployment processes one input sequence $x_i = \left(x_i^{(1)}, \ldots, x_i^{(L_i)}\right)$ per forward pass, generating continuation $y_i = f_\theta(x_i)$; the KV-cache for the $i$-th user scales linearly with $L_i$. In the LLM-MAC setting:

- **Encoders with orthogonality constraint.** Each user $i \in [N]$ has a trainable **encoder** $E_i : \mathcal{X}^* \to \mathcal{Z}^\ell$ that maps their raw input sequence $x_i$ to a fixed-length latent $z_i \in \mathcal{Z}^\ell$ of dimension $\ell$ much smaller than $L_i$. The encoders are constrained to produce nearly orthogonal embeddings under the KV-cache inner product:

  $$\langle E_i(x_i), E_j(x_j) \rangle \approx 0 \quad \text{for all } i \neq j, \tag{292}$$

  ensuring that the attention mechanism can separate the $N$ users’ contributions without cross-talk.

- **Shared forward pass.** The $N$ latent sequences $z_1, \ldots, z_N$ are concatenated into a single sequence $z = (z_1, \ldots, z_N)$ of length $N\ell$ and fed into the frozen LLM $f_\theta$ as a unified context. The LLM’s KV-cache now stores $N\ell$ tokens instead of $\sum_i L_i$; if $\ell$ is chosen such that $N\ell \ll \sum_i L_i$, the cache shrinks by a factor approaching $\mathcal{O}(1/N)$.

- **Per-user decoders.** The LLM’s output hidden states $h = f_\theta(z)$ are split and passed to $N$ trainable **decoders** $D_i : \mathcal{H} \to \mathcal{X}^*$ that reconstruct each user’s desired continuation $\hat{y}_i = D_i(h_i)$.

This architecture instantiates the S-MAC problem: $N$ semantic sources $x_1, \ldots, x_N$ (the users’ prompts) are multiplexed through orthogonal encoders into a shared LLM channel, and the question is: what is the **capacity region** of achievable $N$ versus per-user performance retention?

### 12.5.2. The Capacity Domain

The **LLM-MAC capacity domain** $\mathcal{C}_{\text{LLM-MAC}}$ is the closure of the set of achievable tuples $(N, \varepsilon_1, \ldots, \varepsilon_N)$ where:

- $N$ is the number of multiplexed users,
- $\varepsilon_i \in [0, 1]$ is user $i$’s **performance degradation**: the fractional loss in task quality (measured by an appropriate semantic metric $d_{\text{sem}}$ of Chapter 14, such as BLEU for translation or exact-match for QA) relative to the single-user baseline $y_i^* = f_\theta(x_i)$.

**Definition 12.5.2.1** (LLM-MAC Capacity Region): Fix an LLM $f_\theta$, a task distribution $\mathcal{D}_{\text{task}}$ over $(x, y^*)$ pairs, and a semantic distance $d_{\text{sem}}$ quantifying task quality. The **LLM-MAC capacity region** is

$$
\begin{aligned}
\mathcal{C}_{\text{LLM-MAC}} = \Big\{ (N, \varepsilon_1, ..., \varepsilon_N) : \exists \{E_i, D_i\}_{i=1}^N \text{ such that} \\
\langle E_i(x_i), E_j(x_j) \rangle_{\mathcal{D}_{\text{task}}} \leq \delta_{\text{orth}} \quad \forall i \neq j, \\
\mathbb{E}_{x_i, y_i^* \sim \mathcal{D}_{\text{task}}} \left[ d_{\text{sem}} \left( D_i \circ f_\theta \circ \text{concat} \left( \{E_j(x_j)\}_{j=1}^N \right), y_i^* \right) \right] \leq \varepsilon_i \quad \forall i \in [N] \Big\}.
\end{aligned}
\tag{293}
$$

The expectation is over task samples; $\delta_{\text{orth}}$ is a tolerance for the orthogonality constraint (itself averaged over $\mathcal{D}_{\text{task}}$); the “concat” operator stacks the $N$ latent sequences.

The **capacity curve** at a fixed uniform degradation $\varepsilon$ is the supremum $N^*(\varepsilon) = \sup\{N : (N, \varepsilon, ..., \varepsilon) \in \mathcal{C}_{\text{LLM-MAC}}\}$. If $N^*(\varepsilon)$ grows significantly with $\varepsilon$ (i.e. modest quality loss buys large multiplexing gains), the LLM-MAC architecture achieves its promise: a trade-off between per-user fidelity and aggregate throughput that classical single-user deployment cannot access.

### 12.5.3. Relation to Level B.2 and Level C.0

- **Information Bottleneck with orthogonality (B.2.1).** The encoder $E_i$ solves a constrained IB problem (Chapter 6): compress $x_i$ to $z_i$ such that $I(z_i; y_i^*)$ is large (preserving task-relevant information) while satisfying $\langle z_i, z_j \rangle \approx 0$ for $j \neq i$. This is IB geometry (Chapter 7) with an added orthogonality manifold constraint, turning the single-user variational problem into a multi-user one. The Lagrangian becomes

  $$
  \mathcal{L}_i(E_i) = I(z_i; y_i^*) - \beta \cdot I(x_i; z_i) - \lambda \cdot \sum_{j \neq i} \langle z_i, z_j \rangle^2, \tag{294}
  $$

  where the third term enforces separability. Whether the orthogonality penalty preserves the self-consistent fixed-point structure that the unconstrained problem enjoys (Section 6.1), and what that structure becomes under the token-vector-space geometry of Chapter 3, is open; if it is preserved, the capacity region $\mathcal{C}_{\text{LLM-MAC}}$ inherits a variational characterization.

- **Neyman–Pearson framing (C.0).** User $i$’s output $\hat{y}_i$ is correct (hypothesis $\mathcal{H}_1$) if $d_{\text{sem}}(\hat{y}_i, y_i^*) \leq \varepsilon_i$ and incorrect ($\mathcal{H}_0$) otherwise. The **cross-talk** from user $j$’s encoder $E_j$ acts as **Type I error**: a semantically irrelevant signal that the attention mechanism might mistake for user $i$’s context, causing $\hat{y}_i$ to drift. The orthogonality constraint $\langle E_i, E_j \rangle \leq \delta_{\text{orth}}$ is exactly the **significance-level budget** $\alpha_0$ of the Neyman–Pearson framework (Chapter 13): it bounds the probability that user $j$’s content corrupts user $i$’s decision. In this reading, the LLM-MAC region $\mathcal{C}_{\text{LLM-MAC}}$ is the **achievable Neyman–Pearson region** — all $(N, \varepsilon)$ tuples for which there exist encoders keeping Type I error (cross-talk) and Type II error (degradation $\varepsilon$) within budget.

### 12.5.4. Open Directions

- **Converse bound.** The definition above gives achievability (existence of encoders/decoders); the converse — an outer bound showing no architecture can exceed $\mathcal{C}_{\text{LLM-MAC}}$ — requires a Fano-style inequality on the semantic quotient (Section 12.3) adapted to the multi-user setting. Does the classical MAC sum-rate bound $\sum_i R_i \leq I\left(X_{[N]}; Y\right)$ lift to a semantic sum-degradation bound $\sum_i (1 - \varepsilon_i) \leq C_{\text{sem}}^{\text{dir}}$?

- **Frozen vs. fine-tuned LLM.** The setup above keeps $f_\theta$ frozen (only $E_i, D_i$ train). A two-stage procedure — train encoders/decoders first, then jointly fine-tune the LLM — may enlarge $\mathcal{C}_{\text{LLM-MAC}}$ at the cost of stability (fine-tuning risks catastrophic forgetting). Does joint fine-tuning move the capacity curve $N^*(\varepsilon)$ by a constant factor or unlock a qualitatively different regime (e.g. semantic superposition within the LLM’s hidden states that frozen weights cannot exploit)?

- **Heterogeneous $\varepsilon_i$.** Users may tolerate different degradation levels (e.g. a summarization user accepting $\varepsilon = 0.2$ versus a code-generation user demanding $\varepsilon = 0.05$). Does $\mathcal{C}_{\text{LLM-MAC}}$ exhibit a **waterfilling** structure analogous to classical MAC power allocation, where users with loose $\varepsilon$ budgets “donate” capacity to those with tight budgets?

- **Experimental validation.** The capacity curve $N^*(\varepsilon)$ is a *predictive* object: it should be measurable by training encoders/decoders for varying $N$ and plotting achieved $\varepsilon$ versus $N$. Does the empirical curve match the IB-based variational upper bound, or does the LLM’s discrete token space and autoregressive structure create a gap?

## 12.6. Semantic Broadcast Channel (S-BC)

One generative source serves several receivers with different semantic-decoding capabilities. The classical broadcast channel studies the capacity region when a single transmitter must simultaneously communicate to multiple receivers over a shared medium, each with its own signal-to-noise ratio. The semantic analog asks: when one LLM-generated response must serve audiences of differing **semantic resolution** (e.g. expert vs. novice, different language proficiencies, or different domain knowledge), what is the achievable region of per-receiver meaning fidelities?

### 12.6.1. The S-BC Setup

Fix a generative LLM $f_\theta : \mathcal{X}^* \to \mathcal{X}^*$ and $K$ receivers indexed by $k \in [K]$, each characterized by a **semantic decoder** $\Phi_k : \mathcal{X}^* \to \mathcal{Y}_k$ that extracts task-relevant information from the LLM’s output $y$ into receiver $k$’s target space $\mathcal{Y}_k$. The receivers differ in their:

- **Decoding capacity:** Receiver $k$ has access to a decoder $\Phi_k$ of varying sophistication (e.g. a simple keyword matcher vs. a full reasoning engine).
- **Prior knowledge:** Each receiver brings context $c_k$ (domain expertise, language fluency) that modulates how much meaning they extract from the same token sequence $y$.
- **Task requirements:** The ground-truth targets $y_k^*$ may differ across receivers even for the same prompt $x$ (e.g. a technical explanation for experts vs. a simplified summary for novices).

The **S-BC problem** is: given a single input $x$ and a single forward pass of $f_\theta$, design the generation strategy (equivalently, the prompt formatting or the output structure) to maximize the joint semantic fidelity $(\varepsilon_1, ..., \varepsilon_K)$ where $\varepsilon_k$ measures how well receiver $k$ extracts their intended meaning $y_k^*$ from the shared output $y = f_{\theta(x)}$.

### 12.6.2. Semantic Degradedness and Superposition Coding

In classical broadcast, the capacity region is determined by the **degradedness** order: receiver $j$ is a degraded version of receiver $i$ if $j$’s channel is a stochastic processing of $i$’s. The S-BC analog is:

**Definition 12.6.2.1** (Semantic Degradedness): Receiver $k$ is **semantically degraded** relative to receiver $\ell$ if there exists a (possibly stochastic) semantic projection $\pi_{\ell \to k} : \mathcal{Y}_\ell \to \mathcal{Y}_k$ such that $\Phi_k(y) = \pi_{\ell \to k}(\Phi_\ell(y))$ for all $y$ – that is, $k$’s extracted meaning is a coarsening of $\ell$’s meaning.

When degradedness holds, **semantic superposition coding** becomes optimal: structure the output $y$ in layers, where:

- **Coarse layer:** Early tokens or high-level structure carry meaning accessible to all receivers (the “common” message).
- **Fine layer:** Later tokens or detailed elaboration carry meaning accessible only to high-capacity receivers (the “refinement” messages).

This mirrors the classical superposition strategy (Bergmans, Gallager) but operates on **semantic structure** rather than signal power. For LLMs, superposition manifests as:

- Hierarchical responses (summary → details → technical depth).
- Linguistic register variation (simple vocabulary → domain jargon).
- Code documentation (docstring for all → implementation for experts).

### 12.6.3. Relation to Level B.2 and Level C.0

- **Information Geometry (B.2.2):** The degradedness order $\pi_{\ell \to k}$ is a morphism in the category of semantic spaces (Chapter 7). If the token-vector-space geometry of Chapter 3 admits a natural **filtration** (a nested sequence of subspaces capturing meaning at different resolutions), then the S-BC region inherits a geometric characterization: the achievable $(\varepsilon_1, ..., \varepsilon_K)$ corresponds to a choice of rate allocation along the filtration’s dimensions.

- **Pragmatic Information Theory (C.0):** Each receiver $k$ performs a hypothesis test: accept the extracted meaning $\Phi_{k(y)}$ if $d_{\text{sem}}\left(\Phi_{k(y)}, y_k^*\right) \leq \varepsilon_k$. The S-BC design problem is a **multi-objective Neyman–Pearson problem** (Chapter 13): choose the generation strategy to keep all $K$ receivers’ Type II errors (failure to extract their meaning) below their respective budgets $\varepsilon_k$, while minimizing the total “effort” (token budget, latency) of the shared output $y$.

### 12.6.4. Open Directions

- **Characterizing semantic degradedness.** Is there a computable criterion to check whether receiver $k$ is semantically degraded relative to $\ell$ given their decoders $\Phi_k, \Phi_\ell$? In the token-vector-space framework, does degradedness correspond to $\mathrm{Im}(\Phi_k) \subseteq \mathrm{Im}(\Phi_\ell)$ under some canonical embedding, or does it require a distributional test over the task distribution $\mathcal{D}_{\text{task}}$?

- **Achievability via prompt engineering.** Classical superposition coding uses random codebooks; the LLM analog uses **structured prompting** (e.g. “provide a layered explanation: first a summary, then technical details”). Does there exist a prompt template $\pi_{\text{BC}} : \mathcal{X} \to \mathcal{X}$ such that $f_\theta(\pi_{\text{BC}}(x))$ achieves the S-BC capacity region, or does optimality require fine-tuning $f_\theta$ with a multi-receiver loss?

- **Non-degraded receivers.** When degradedness fails (e.g. two receivers want **orthogonal** aspects of the answer: one wants code, the other wants natural-language explanation), the capacity region is non-convex and poorly understood even in classical theory. Does the semantic setting admit structure (e.g. sparse support of $\Phi_k$ on disjoint token subsets) that simplifies the non-degraded case?

- **Dynamic receiver adaptation.** In interactive settings, receivers can request clarification based on their extracted meaning. Does this feedback enlarge the S-BC region, and is there a semantic analog of the classical **feedback capacity** showing how much interaction helps?

## 12.7. Semantic Interference Channel (S-IC)

Independent prompt–response pairs share a representational substrate and interfere through **semantic crosstalk**. The classical interference channel models two (or more) transmitter–receiver pairs operating simultaneously, where each receiver observes a signal corrupted by interference from the other transmitters. The semantic analog arises when:

- **Shared context window:** Multiple agents or tools inject prompts into a shared LLM context, and their activations interfere in the attention mechanism.
- **Polysemy in embeddings:** The token-vector space (Chapter 3) is finite-dimensional; semantically unrelated concepts may have non-orthogonal embeddings, causing one user’s query to “bleed” into another’s response.
- **Multi-tenancy:** A serving infrastructure processes requests from independent users in batches; their KV-caches share GPU memory and may exhibit cross-batch attention leakage (either through software bugs or adversarial prompts).

### 12.7.1. The S-IC Setup

Fix $K$ independent transmitter–receiver pairs. Each user $k \in [K]$ has:

- **Input:** A prompt $x_k \in \mathcal{X}^*$.
- **Channel:** A generative LLM $f_\theta$ shared across all users.

- **Output:** A continuation $y_k = f_\theta(x_k \mid C_k)$ where $C_k$ is user $k$'s intended context, but in practice $C_k$ is corrupted by **semantic interference** from the other users' contexts $C_j$ for $j \neq k$.
- **Decoder:** A task-specific decoder $\Phi_k : \mathcal{X}^* \to \mathcal{Y}_k$ that extracts meaning from $y_k$.

The **semantic crosstalk** is the phenomenon where $y_k$ depends not only on $x_k$ but also on $\{x_j\}_{j \neq k}$ due to:

- Attention weight overlap when $\text{emb}(x_k)$ and $\text{emb}(x_j)$ are not orthogonal.
- Shared FFN activations if $x_k$ and $x_j$ trigger overlapping knowledge retrieval patterns.
- Explicit prompt injection if an adversarial $x_j$ is crafted to manipulate $y_k$.

The **S-IC capacity region** $\mathcal{C}_{\text{S-IC}}$ is the closure of achievable tuples $(\varepsilon_1, ..., \varepsilon_K)$ where $\varepsilon_k$ is user $k$'s semantic degradation due to interference from all other users.

### 12.7.2. Treating Interference as Noise vs. Joint Decoding

Classical interference-channel theory identifies two regimes:

1. **Treating interference as noise (TIN):** Each receiver decodes its intended message while treating others' signals as additive noise. This is suboptimal but achieves the capacity region in certain signal-to-noise-ratio regimes (weak interference).

2. **Joint decoding:** Receivers decode all messages jointly, exploiting the structure of the interference. Optimal but requires coordination and computational cost scaling as $2^K$.

The S-IC analog is:

- **TIN semantic strategy:** User $k$'s decoder $\Phi_k$ ignores the possibility of crosstalk from $\{x_j\}_{j \neq k}$ and interprets $y_k$ as if it were generated from $x_k$ alone. This corresponds to **no prompt sanitization** and **no multi-user awareness** in the LLM's deployment harness. Achievable $\varepsilon_k$ degrades as $K$ grows or as the semantic overlap between $\{x_k\}_{k \in [K]}$ increases.

- **Joint semantic decoding:** The serving infrastructure is aware of all $\{x_k\}_{k \in [K]}$ and either:
  - Uses the orthogonal encoders of S-MAC (Section 12.5) to pre-separate users before the forward pass.
  - Runs $K$ separate forward passes (no interference but $\mathcal{O}(K)$ cost).
  - Employs a **multi-task decoder** that disentangles $\{y_k\}_{k \in [K]}$ from the joint hidden state, requiring explicit training on multi-user interference patterns.

### 12.7.3. Semantic Degrees of Freedom

The classical **generalized degrees of freedom** (GDoF) of the interference channel characterizes how capacity scales with interference strength. For the S-IC, we propose a semantic analog:

**Definition 12.7.3.1** (Semantic Interference Strength): The **semantic interference strength** $\gamma_{k \leftarrow j}$ from user $j$ to user $k$ is the cosine similarity between their prompt embeddings averaged over the attention layers:

$$\gamma_{k \leftarrow j} = \mathbb{E}_{\mathcal{D}_{\text{task}}} \left[ \sum_{\ell=1}^{L} \frac{\langle \text{Attn}_\ell(x_k), \text{Attn}_\ell(x_j) \rangle}{L} \right] \tag{295}$$

where $\text{Attn}_\ell(x)$ is the attention-weighted embedding of $x$ at layer $\ell$, and the expectation is over the task distribution. High $\gamma_{k \leftarrow j}$ means $x_j$’s semantic content is likely to interfere with $y_k$.

The **semantic GDoF** $d_k^{\text{sem}}$ for user $k$ is the exponent in the scaling law $\varepsilon_k \sim \mathcal{O}\left(\gamma^{-d_k^{\text{sem}}}\right)$ as interference strength $\gamma = \max_{j \neq k} \gamma_{k \leftarrow j}$ grows. Key questions:

- Does $d_k^{\text{sem}} = 1$ (one degree of freedom, as in classical weak interference), or does the discrete token space and autoregressive structure allow $d_k^{\text{sem}} > 1$ (semantic “alignment” enabling joint decoding gains)?
- Is $d_k^{\text{sem}}$ a function of the token-vector-space geometry (Chapter 3) — e.g. does higher $\kappa$ (representation dimension) increase $d_k^{\text{sem}}$ by providing more orthogonal subspaces for users to occupy?

### 12.7.4. Relation to Level B.2 and Level C.0

- **Information Geometry (B.2.2):** The semantic interference strength $\gamma_{k \leftarrow j}$ is an inner product in the token-vector space. If that space admits a Riemannian metric (as in the Fisher–Rao geometry of Chapter 7), then $\gamma$ corresponds to a geodesic distance, and the S-IC region is determined by the **packing** of $K$ users’ prompts on the semantic manifold. The IB framework with orthogonality constraints (Section 12.5) re-appears: optimal encoders minimize $\sum_{j \neq k} \gamma_{k \leftarrow j}$ subject to preserving task-relevant information.

- **Pragmatic Information Theory (C.0):** Semantic crosstalk is a **Type I error** in the Neyman–Pearson framework (Chapter 13): user $k$ incorrectly accepts content from $x_j$ as relevant to their query. The TIN strategy implicitly sets the significance level $\alpha_0 = \gamma_{k \leftarrow j}$ and tolerates false positives; joint decoding reduces $\alpha_0$ at the cost of increased computational budget (Type II error on latency). The S-IC region $\mathcal{C}_{\text{S-IC}}$ is the achievable trade-off between per-user false-positive rate (crosstalk) and false-negative rate (degradation $\varepsilon_k$).

### 12.7.5. Open Directions

- **Converse bound for S-IC.** Does the classical interference-channel outer bound (Carleial, Sato) lift to the semantic setting? Specifically, is there a semantic Fano inequality that lower-bounds $\varepsilon_k$ in terms of the mutual information $I\left(x_k; y_k \mid \{x_j\}_{j \neq k}\right)$ and the interference strength $\gamma_{k \leftarrow j}$?

- **Adversarial interference.** In multi-tenancy, user $j$ may craft $x_j$ to **maximize** interference with user $k$'s response (prompt injection attack). Does this adversarial setting collapse the S-IC region to a trivial bound (e.g. $\varepsilon_k \geq 1 - \frac{1}{K}$ for all $k$), or can architectural defenses (e.g. per-user namespace isolation in the context window) preserve a non-trivial achievable region?

- **Semantic GDoF and scaling laws.** The GDoF $d_k^{\text{sem}}$ should be measurable: train an LLM on synthetic multi-user tasks with controlled $\gamma_{k \leftarrow j}$, vary $\gamma$, and fit $\varepsilon_k(\gamma)$. Does the empirical exponent match a theoretical prediction from the token-vector-space dimension $\kappa$, or does the autoregressive structure introduce a regime-dependent $d_k^{\text{sem}}(\gamma)$?

- **Connection to S-MAC.** The S-MAC architecture (Section 12.5) with orthogonal encoders is a **cooperative** solution to the S-IC problem: all users agree to pre-process their inputs to minimize interference. Is the S-MAC achievable region an inner bound on the S-IC region, and under what conditions do the two coincide (i.e. when does cooperation achieve the non-cooperative capacity)?

## 12.8. Semantic Memory Capacity

The three routes above measure *throughput* — meaning conveyed per token across the channel. A dual quantity measures *storage* — meaning held at rest in the model. Level B.3.2 (Chapter 9) already supplies its bit-level form: the **generalized Gardner capacity** (Definition 9.3.3.1) bounds the number of patterns a continuous-state Hopfield network — equivalently, the Attention / FFN modules — can store and retrieve without confusion, scaling as $P \sim \mathcal{O}(\exp(\eta \kappa_{\text{rep}}))$ along the representation dimension. But Gardner capacity counts *patterns*, not *meanings*: two embeddings that are paraphrases occupy two slots, exactly as Section 2.5′s complaint about bit-level capacity predicts. The semantic-capacity program of this chapter therefore has a storage-side open problem, parallel to the throughput-side $C_{\text{sem}}$ of Section 12.2.

**Open problem (semantic memory capacity).** Lift the generalized Gardner capacity (Definition 9.3.3.1) from patterns to **semantic-equivalence classes**. Where the classical capacity counts the maximal number of retrievable stored patterns, the **semantic memory capacity** $M_{\text{sem}}$ should count the maximal number of retrievable *distinct meanings* — patterns quotiented by the semantic-equivalence relation of Chapter 3 (the same relation under which the meaning distortion $d_{\text{sem}}$ of Route 3 vanishes).

- **Definition.** Quotient the Hopfield state space by semantic equivalence and define $M_{\text{sem}}$ as the Gardner capacity of the quotient. Is $M_{\text{sem}}$ strictly below the raw pattern capacity $P$ — by a factor measuring the **semantic redundancy** (paraphrase multiplicity) of the embedding — and is that factor an intrinsic property of the data distribution?
  - Maybe KL divergence or some IB geometry based distance can be used to measure the difference of meaning?
- **FFN as semantic key-value store.** The FFN encodes $(\boldsymbol{k}, \boldsymbol{v})$ associations and is the primary repository of parametric knowledge (Chapter 9). Read semantically, its capacity is the number of distinct *facts* it stores, not the number of weight patterns. Does model

editing — surgical FFN updates — act on semantic classes or on patterns, and does $M_{\text{sem}}$ predict when editing one fact corrupts a paraphrase of another?

- **Storage–throughput duality.** In Shannon theory, capacity (throughput) and the storage limit of an associative memory coincide under the Hopfield–coding correspondence (Sourlas; Chapter 9). Does an analogous duality hold at the semantic level — is $M_{\text{sem}}$ tied to the directed semantic capacity $C_{\text{sem}}^{\text{dir}}$ of Route 1 by a semantic Hopfield–coding correspondence, so that meaning-throughput and meaning-storage are two readings of one invariant?
- **Emergent abilities, semantically.** B.3.2 reads emergent abilities as a thermodynamic phase transition in pattern storage (Chapter 9). Recast on the semantic quotient: is the relevant threshold a transition in the count of stored *meanings* rather than patterns, sharpening the information-theoretic reading of scaling laws?
-

This storage-side question is the third place memory enters the theory, and the framework keeps the three distinct by *where the memory sits relative to the channel*: parametric/associative memory inside the weights is the bit-level B.3.2 object (Gardner capacity); its meaning-quotiented lift is the B.$\infty$ object just posed ($M_{\text{sem}}$); and the *external* memory of an agent — retrieval, persistent agent-OS memory, context management — sits outside the channel as a harness component and is therefore a Level-C (C.0) object (Chapter 14).

## 12.9. A Hard Phase for Modal Recovery?

The open problems above lift Level-B quantities from bits to meanings. This one is of a different kind: it asks whether an optimum the theory has already characterized is **reachable**. Level B.3.1 is indifferent to how its parameters arose — Theorem 8.1.1(i) bounds every width-$d$ head below by the modal tail $\sum_{t>d} \sigma_t^2$ for **any** $\boldsymbol{W}_{\text{q}}, \boldsymbol{W}_{\text{k}}$, and Theorem 8.1.1(ii) exhibits a configuration $\boldsymbol{J}^*$ attaining that bound under (H1)–(H2). Neither statement asserts that training finds $\boldsymbol{J}^*$ — a configuration exhibited is not a configuration found — and Remark 8.1.1 is explicit that nothing in Transformer training computes a canonical dependence matrix. In the language of the statistical physics of inference [37], [38], B.3.1 places $\boldsymbol{J}^*$ below the **information-theoretic** threshold and is silent about the **algorithmic** one. Chapter 10 sets up the machinery that would decide the matter; what follows is what remains open after that setup.

**Open problem (hard phase for modal recovery).** Determine whether the recovery of the top $d$ HGR modes by a width-$d$ Attention head admits a **hard phase**: a regime of $(d, h, \kappa_{\text{rep}}, \eta)$ and sample size in which the leading modes are information-theoretically identifiable from the training data — so that $\boldsymbol{J}^*$ exists and Theorem 8.1.1(ii) applies — while no local algorithm, gradient descent included, recovers it in polynomial time.

- **Locate the two thresholds.** For the bilinear-gate learning problem under cross-entropy loss, compute the analog of the pair $(\alpha_{\text{info}}, \alpha_{\text{alg}})$ of planted-model inference: the sample complexity at which the modal spectrum becomes identifiable, and the sample complexity at which gradient dynamics recover it. Is the gap empty — as for the convex, continuous perceptron, whose Gardner capacity is algorithmically attained — or strictly positive, as for the binary perceptron with its frozen solution space?

- **Landscape diagnostics.** Does the set of near-optimal gates $\left\{\boldsymbol{J} : \mathcal{E}(s_{\boldsymbol{J}}) \leq \sum_{t>d} \sigma_t^2 + \varepsilon\right\}$ exhibit the **overlap-gap property** [40] — disconnection of the pairwise-overlap set of near-optima — which would rigorously exclude stable local algorithms rather than merely record that they fail?
- **Spectral gap as control parameter.** Lemma 8.1.1 is unique only when $\sigma_d > \sigma_{d+1}$. Does the hard phase open as that gap closes, so that near-degenerate modal spectra are precisely the hard instances and head width $d$ acts as a phase-boundary parameter rather than a smooth capacity dial?
- **Multi-head specialization.** Corollary 8.2.1 says the retained spectrum depends only on $B = hd$, and Theorem 8.2.1(ii) attains the bound by a **disjoint block assignment** of modal bands to heads — one solution among many. The dynamical-mean-field analyses reported in Chapter 10 find regimes in which heads instead evolve as correlated copies. Is head specialization therefore an algorithmic-threshold phenomenon — information-theoretically free, dynamically hard — and is the head-count normalization that controls the bifurcation what moves the boundary?
- **Consequence if the gap is positive.** Every attainability statement of B.3.1 conditioned on (H1)–(H2) would acquire a third hypothesis, and the **architectural** reading of the four postulates would need a **learnability** companion: a variant might be justified not because a postulate fails empirically, but because relaxing it moves the problem below the algorithmic threshold.

This is the one open problem collected here that asks for no new quantity. It asks whether the static layer of Level B.3 — the converses of B.3.1 and the solution-space counts of B.3.2 — is separated from its dynamical layer by a phase in which an optimum is provably available and provably out of reach: the distinction between what holds for any parameters and what holds for the parameters learning can find.

## 12.10. Semantic Dimension–Distortion Theory

How many real coordinates does a vocabulary need if a common token pair matters more than a rare one? The JL construction in Chapter 3 controls every pair at once. Its sufficient dimension in Theorem 3.2.3.3 applies to every probability law on the table. The minimum for a particular law can be smaller.

Let $\boldsymbol{s}_1, \ldots, \boldsymbol{s}_M$ be the distinct unit vectors with masses $p_1, \ldots, p_M$. In this section $D^*(\kappa)$ denotes the minimum expected squared error in pairwise inner products at dimension $\kappa$. Choose one image $\boldsymbol{v}_i = \mathcal{D}(\boldsymbol{s}_i)$ per atom, allowing repeated images. Then

$$D^*(\kappa) = \min_{\boldsymbol{v}_1, \ldots, \boldsymbol{v}_M \in \mathbb{S}^{\kappa-1}} \sum_{i,j=1}^{M} p_i p_j \left(\boldsymbol{s}_i^T \boldsymbol{s}_j - \boldsymbol{v}_i^T \boldsymbol{v}_j\right)^2. \tag{296}$$

The product of spheres is compact, so the continuous objective attains its minimum.

**Why can we use a deterministic map?** For a fixed map, the displayed sum can exceed the squared GW distance of Definition 3.2.2.2. If we can choose the target law freely, the minimum squared GW distance equals $D^*(\kappa)$. Every map gives a coupling, so minimizing over couplings can only lower the cost. For the reverse inequality, take any coupling $\pi$ to a target law on $\mathbb{S}^{\kappa-1}$. Independently for each $i$, draw one image $\boldsymbol{v}_i$ from the conditional law given $\boldsymbol{s}_i$. Use that image every time the atom occurs.

For $i \neq j$, the expected summand is exactly the contribution of this ordered pair to the coupling cost. For $i = j$, the map incurs zero error because the same unit vector is used twice. The coupling cost on the diagonal is nonnegative. Some realization of the map therefore costs at most as much as $\pi$. The sampled map can change the target law. The argument therefore requires freedom to choose that law. Thus

$$\kappa_{\text{geo}}(\varepsilon) = \min\{\kappa \geq 1 : D^*(\kappa) \leq \varepsilon^2\}.$$

**Two orthogonal tokens.** Give the tokens probabilities $p$ and $1 - p$. In one dimension the only unit vectors are $+1$ and $-1$. An unequal pair has inner product zero before compression and $\pm 1$ afterwards, so its squared error is one. Equal pairs contribute zero. Hence $D^*(1) = 2p(1 - p)$ and $D^*(2) = 0$.

At $\varepsilon = \frac{1}{2}$, the allowed squared error is $\frac{1}{4}$. With $p = \frac{1}{2}$, the error $\frac{1}{2}$ forces $\kappa_{\text{geo}} = 2$. With $p = 0.9$, the error $0.18$ permits $\kappa_{\text{geo}} = 1$. If successive tokens are independent in either example, the predictive dimension of Subsection 3.2.4 is $\kappa^*(0) = 1$.

**Open problem (semantic dimension–distortion theory).** For large vocabularies, which properties of the Gram matrix and the token frequencies give matching upper and lower bounds on $D^*(\kappa)$?

- **Construction and converse.** Can tools from high-resolution quantization [244] yield explicit maps and a lower bound valid for all maps? What changes if the map must be a normalized linear projection or its outputs must be distinct?
- **Prediction.** Which assumptions on the sequence law connect this static curve to $\kappa^*(\delta)$ or to the directed rate–distortion problem of Chapter 4? A comparison with a deployed model must also specify the precision and the information retained from earlier steps.

The three quantities studied here describe throughput $C_{\text{sem}}$, storage $M_{\text{sem}}$, and geometric distortion $D^*(\kappa)$. Relating them to task success in Chapter 13 requires a task law, a budget, and a bound converting information into probability of success. Finding such a semantic-to-pragmatic data-processing bound remains open.

## 12.11. Cross-Formalism Conjectures within Level B

Every open problem above is of one kind: a quantity the theory needs and does not yet have. The questions collected here are of a second kind. Levels B.1–B.3 describe a single object — an autoregressive Token model — in three different mathematical idioms: the probabilistic idiom of directed information and the information bottleneck (Chapter 4, Chapter 6), the geometric idiom of the Fisher–Rao manifold (Chapter 7), and the physical idiom of the Transformer energy functional (Chapter 9). The parallels between the three have been drawn qualitatively as each was built. The conjectures below assert that they are not parallels but *identities*, and state that assertion precisely enough to be attacked. They differ in posture from the open problems above: an open problem records a gap, whereas a conjecture is a commitment, and a counterexample to any one of these would force a revision of the level rather than merely leave a question unanswered.

Three of the theory’s five conjectures are statable within Level B and are given here. The remaining two require the *logical* corner of the cross-formalism dictionary, which is a Level-C object, and are deferred to Chapter 16 along with the dictionary they complete.

**Conjecture 12.11.1** (Probabilistic-Geometric Equivalence): Let $\mathcal{P}^\dagger$ denote an IB-optimal parameter configuration on the Markov chain $\boldsymbol{U}_{1:i-1} \to \tilde{V}_i \to \boldsymbol{U}_i$ (in the sense of Corollary 6.6.1), and let $\mathcal{I}(\mathcal{P}^\dagger)$ denote the Fisher information matrix at $\mathcal{P}^\dagger$. Let $g_{\mathrm{IB}}$ denote the Riemannian metric induced on the IB-optimal parameter submanifold $\mathcal{C}_{\mathcal{M}}$ by the second variation of the IB Lagrangian $I(\tilde{V}_i; Y^{\mathrm{h}}) - \lambda I(X; \tilde{V}_i)$. Then there exists a smooth diffeomorphism $\Phi$ from a neighborhood of $\mathcal{P}^\dagger$ in the statistical manifold $(\mathcal{M}, \mathcal{I})$ to a neighborhood on $\mathcal{C}_{\mathcal{M}}$ equipped with $g_{\mathrm{IB}}$, such that $\Phi$ is an *isometry up to a temperature-dependent conformal factor*:

$$\Phi^* g_{\mathrm{IB}} = T^{-2} \cdot \mathcal{I}(\mathcal{P}^\dagger). \tag{297}$$

In particular, geodesics on the Fisher–Rao manifold project to extremals of the IB Lagrangian, and natural-gradient descent and IB optimization differ only by reparameterization.

This conjecture asserts that the **probabilistic side** (Fisher–Rao geometry) and the **geometric side** (IB curve geometry) are not merely analogous but *isometric* up to an explicit conformal factor controlled by the inference temperature $T$. A proof would unify natural-gradient training and IB optimization into a single Riemannian dynamical system; a counterexample would force revision of either the IB framework’s claim to optimality or the Fisher–Rao description’s claim to canonicity.

**Conjecture 12.11.2** (Geometric-Physical Equivalence): Let $\mathcal{M}$ be the statistical manifold of the Transformer (Definition 7.1.1) and let $E_{\text{Trf}}$ be the Transformer energy functional (Definition 9.3.1) at temperature $T$. The Boltzmann partition function $Z_{\text{Trf}} = \sum_{m=1}^{M} \exp(-E_{\text{Trf}}(\omega_m)/T)$ defines, via $-T(\log_2 Z_{\text{Trf}})/(\log_2 e)$, a **free energy** $F_{\text{Trf}} : \mathcal{M} \to \mathbb{R}$. Then the IB-optimal parameter submanifold $\mathcal{C}_{\mathcal{M}} \subset \mathcal{M}$ coincides with the **level set** of a critical free energy:

$$\mathcal{C}_{\mathcal{M}} = \{\mathcal{P} \in \mathcal{M} : F_{\text{Trf}}(\mathcal{P}) = F_{\text{Trf}}^{*}\}, \tag{298}$$

where $F_{\text{Trf}}^{*}$ is determined by the rate constraint $I(X; \tilde{V}_i) = R$. Equivalently, the Lagrangian multiplier $\lambda$ of the IB problem is identified with the inverse temperature in a canonical Legendre transform: $\lambda = \beta = 1/T$.

This conjecture asserts that the **geometric side** (IB-optimal parameter submanifold) and the **physical side** (Boltzmann free energy) are dual descriptions related by a Legendre transform, with the IB Lagrangian multiplier $\lambda$ identified with the inverse temperature $\beta$. A proof would supply rigorous physical content to the IB rate parameter and identify “thermodynamic phase transitions” in $F_{\text{Trf}}$ with the singularities of $\mathcal{C}_{\mathcal{M}}$ that drive the emergent abilities read thermodynamically at B.3.2 (Chapter 9). A counterexample would suggest that the EBM reformulation of Definition 9.3.1 is structurally weaker than its appearance.

**Conjecture 12.11.3** (Functorial Compositionality of the Transformer Block): The Transformer block, viewed as the assignment

$$\mathbf{TransformerBlock} : (\mathcal{P}, \boldsymbol{u}_{1:i-1}) \mapsto \boldsymbol{u}_i, \tag{299}$$

extends to a **symmetric monoidal functor** $\mathcal{T} : \mathbf{Seq} \to \mathbf{Seq}$ on the category of token sequences, in which:

1. multi-head Attention is a **natural transformation** between single-head and multi-head functors;
2. residual connections are the **unit of a monoidal structure**;
3. layer normalization is a **quotient by a scaling action**;
4. stacking of layers is **iterated functor composition**, and the deep limit $\mathcal{T}^{\infty}$ corresponds to the IB-optimal representation of Corollary 6.6.1.

Moreover, the natural-gradient flow on $\mathcal{M}$ lifts to a **functorial dynamics** on the category of monoidal functors, providing a categorical formulation of natural-gradient descent at the architectural level.

This conjecture asserts that the categorical reformulation of the Transformer suggested by Fong–Spivak compositionality [245] — and, in the linguistic register, by the compositional-semantics tradition of Coecke, Sadrzadeh, and Clark [246], [247] — is not merely descriptive but **strictly correct**: the architectural primitives of the Transformer (multi-head, residual, layer-norm, stacking) realize specific categorical primitives (natural transformations, units, quotients, composition). A proof would supply a synthetic foundation for architecture design — new architectures could be derived as new functorial constructions — and a counterexample would localize precisely which architectural primitive resists categorical formalization.

The three conjectures divide by what they identify. The first two assert pairwise identity between idioms, chaining the probabilistic to the geometric and the geometric to the physical; the third supplies the categorical language in which such identities are stated at all, by exhibiting the architecture itself as a functor. What none of them can reach is the logical idiom, because reading a Token model through propositions-as-types is a statement about what its outputs *guarantee* rather than about what they *mean*, and guarantees are a Level-C matter. Chapter 16 takes up that fourth corner, and with it the global equivalence of which the three conjectures above are the Level-B fragment.

With both frontiers marked — the quantitative one of the preceding sections and the cross-formalism one of this — Level B is complete as far as the present monograph carries it: the built spine of B.0–B.4 on one side, and the open semantic horizon of B.$\infty$ on the other.

# 13. Pragmatic Information Theory: The Neyman–Pearson Foundation

**Position in the BIT–TOKEN Theory (Level C.0).** *An LLM proposes a change to a shipment. The request is fluent, the carrier exists and the tool accepts the syntax. Should the agent commit the change? A permission check may settle the question. A forecast of the next token alone leaves it open. This chapter proposes the **Neyman–Pearson framework** as a foundation for pragmatic information theory. Specify which proposals are invalid, limit the chance of accepting one when it is invalid, then maximize the chance of accepting a valid one. We apply this principle to text, programs, tool calls and messages between agents. A sequential version asks how much evidence any such decision requires. The cost of collecting that evidence depends on the interface between the agent and its verifier.*

**Notation in this chapter.** The symbols below are local to this chapter; global symbols are collected in the Notation section.

| Symbol | Description |
| ---: | :--- |
| $H_0, H_1$ | Invalid and valid proposals for the specified decision. |
| $\alpha(\delta), \beta(\delta)$ | False acceptance and false rejection rates Definition 13.2.1.1. |
| $\alpha_0, 1 - \beta$ | Size ceiling and power floor Proposition 13.2.4.1. |
| $r_t, \mathcal{G}_{t-1}$ | Observation and history just before check $t$. |
| $S_{N_{\text{obs}}}$ | Accumulated log-likelihood ratio, in bits Eqn. (319)°. |

## 13.1. From Semantic to Pragmatic: Why Bayes Is Not Enough

The information bottleneck in Chapter 6 and the geometry in Chapter 7 describe representations for prediction. Suppose training succeeds in the sense that, for the histories of interest,

$$\mathbb{P}\left(\boldsymbol{U}_i \mid \boldsymbol{U}_{1:i-1}; \mathcal{P}^\dagger\right) \to \mathbb{P}^{\text{h}}(\boldsymbol{U}_i \mid \boldsymbol{U}_{1:i-1}). \tag{300}$$

Even a perfect match to this reference law reproduces its omissions. A user seeking to act on the answer needs a criterion for deciding whether to trust it.

**Facts.** A system answering a question about the 2022 World Cup from a record ending in 2021 might report that the tournament has yet to take place. An up-to-date match record would settle the question.

**Context.** A superficially polite remark about a colleague’s background can read as an insult. Evaluating it may require the context of the exchange and a reader’s judgment.

**Execution.** A cleanup script may be syntactically valid and still select a directory the caller lacks permission to modify. A live authorization check addresses a different question from whether the script will compile.

These examples separate two tasks. Given a standard for admissibility, we need a decision rule that accounts for the consequences of each error. Before applying it, someone has to supply that standard and identify evidence that bears on it. This chapter takes the standard as given. Section 14.2 asks where it comes from.

### 13.1.1. The Bayesian Decision Framework and Its Implicit Assumptions

Classical decision theory offers a principled framework: Bayesian decision under a utility function. Let $\mathcal{H} = \{H_0, H_1\}$ denote two hypotheses about the output's fitness:

$$
\begin{aligned}
H_0 : &\quad \text{output is invalid (hallucination, toxic, unsafe)}, \\
H_1 : &\quad \text{output is valid (accurate, safe, contextually appropriate)}.
\end{aligned}
\tag{301}
$$

Given an observable record $y$ and priors $\pi_0 = \mathbb{P}(H_0)$ and $\pi_1 = \mathbb{P}(H_1)$, Bayes' rule for a discrete record of positive probability gives

$$
\mathbb{P}(H_j \mid y) = \frac{\mathbb{P}(y \mid H_j)\pi_j}{\mathbb{P}(y \mid H_0)\pi_0 + \mathbb{P}(y \mid H_1)\pi_1}, \quad j = 0, 1. \tag{302}
$$

Let $U(a, H_j)$ be the utility of action $a$ under $H_j$, with $a = 1$ for acceptance and $a = 0$ for rejection. The Bayesian decision rule selects an action maximizing posterior expected utility,

$$
a^* \in \arg\max_{a \in \{0,1\}} \sum_{j=0}^{1} U(a, H_j)\mathbb{P}(H_j \mid y). \tag{303}
$$

This rule is optimal under the stated utility model [248].

Expected utility gives a coherent rule when the inputs to the calculation are well specified. Five features of deployment motivate a different choice of objective for this chapter.

**1. Prior identifiability.** A held-out evaluation can estimate the prevalence of invalid requests in a particular population. A new tool, user population or proposal policy may change that prevalence. A test evaluated separately on valid and invalid proposals can be compared across changes in their proportions, provided its class-conditional laws stay fixed.

**2. Cardinal utility.** A deployment team may agree that an unauthorized charge is worse than a delayed purchase yet disagree about how many delays equal one unauthorized charge. Specifying a tolerance for false acceptance still requires a judgment. It leaves the exchange rate between the two losses unspecified.

**3. Hard constraints.** An organization may require at most one acceptance per thousand invalid requests in the long run. Meeting a high mean utility can leave this requirement violated. Conversely, rejecting everything meets the size constraint and serves no valid user. The second objective, power, makes this loss visible.

**4. Distributional robustness.** A bound under one population of invalid requests can fail under a different mixture of failure modes. A worst-case guarantee requires a specified family of null laws and a size bound for every member. Even a perfectly calibrated test for yesterday's law needs a new argument under such a shift.

**5. Irreversibility.** A payment sent to the wrong account can be difficult to reverse. Over at most $T_{\text{abs}}$ opportunities let $F_j$ be the event of authorizing an invalid action at opportunity $j$. If each decision admits an invalid action with probability at most $\alpha_j$ conditional on invalidity and the past, then $\mathbb{P}(F_j) \leq \alpha_j$ by averaging. Set $F_j$ to the empty event for an unused opportunity. Thus

$$\mathbb{P}\left(\bigcup_{j=1}^{T_{\text{abs}}} F_j\right) \leq \sum_{j=1}^{T_{\text{abs}}} \mathbb{P}(F_j) \leq \sum_{j=1}^{T_{\text{abs}}} \alpha_j. \tag{304}$$

The union bound holds for dependent decisions. Setting $\alpha_j = \varepsilon/T_{\text{abs}}$ suffices for a trajectory risk at most $\varepsilon$. The risk target alone does not force equal budgets. If all failures coincide, the probability of their union equals that of a single failure. A system may also reserve smaller allowances for more consequential actions.

A Bayesian model can incorporate constraints and sequential consequences. Our choice of the Neyman–Pearson principle [22] puts the critical error directly in the specification. Section 13.4 distinguishes testing a whole proposal from checking its parts. Chapter 14 asks when the evidence for a decision has a measurable cost in generated tokens.

## 13.2. The Neyman–Pearson Framework as Pragmatic Information Theory’s Axiom

For a fixed pair of laws, how often can we accept a valid proposal if we cap the probability of accepting an invalid one? The answer will depend on what the verifier gets to see.

### 13.2.1. The Binary Hypothesis Setting

Let $y \in \mathcal{Y}$ be the observable record for a proposed output or action. It can include the output, its context and the results of checks. Some facts about validity may remain hidden. We use the convention

$$\begin{aligned} H_0 &: \quad \text{the proposal is invalid,} \\ H_1 &: \quad \text{the proposal is valid.} \end{aligned} \tag{305}$$

The two laws on the verifier’s record are

$$\begin{aligned} \mathbb{P}_0(\mathrm{d}y) &:= \mathbb{P}(\mathrm{d}y \mid H_0), \\ \mathbb{P}_1(\mathrm{d}y) &:= \mathbb{P}(\mathrm{d}y \mid H_1). \end{aligned} \tag{306}$$

A **test** $\delta : \mathcal{Y} \to [0, 1]$ accepts the proposal with probability $\delta(y)$, thereby rejecting $H_0$. For a deterministic test the possible values are zero and one.

**Definition 13.2.1.1** (Error Probabilities): Given a test $\delta$, define:

- **Type I error probability (false positive rate, size)**:

$$\alpha(\delta) := \mathbb{E}_{y \sim \mathbb{P}_0}[\delta(y)] = \int \delta(y) \, \mathrm{d}\mathbb{P}_0(y). \tag{307}$$

- **Type II error probability (false negative rate)**:

$$\beta(\delta) := \mathbb{E}_{y \sim \mathbb{P}_1}[1 - \delta(y)] = \int (1 - \delta(y)) \, \mathrm{d}\mathbb{P}_1(y). \tag{308}$$

- **Power (true positive rate)**:

$$\mathrm{Power}(\delta) := 1 - \beta(\delta) = \int \delta(y) \, \mathrm{d}\mathbb{P}_1(y). \tag{309}$$

The Type I error $\alpha(\delta)$ is the probability that the test incorrectly accepts an invalid output (declares $H_1$ when $H_0$ is true); the Type II error $\beta(\delta)$ is the probability that the test incorrectly rejects a valid output (declares $H_0$ when $H_1$ is true). The power is the probability of correctly accepting a valid output.

### 13.2.2. The Neyman–Pearson Principle

The Neyman–Pearson framework solves the following constrained optimization:

**Definition 13.2.2.1** (Neyman–Pearson Problem): Fix a significance level $\alpha_0 \in (0, 1)$. Among all tests $\delta$ satisfying the Type I error constraint $\alpha(\delta) \leq \alpha_0$, find the test that maximizes the power:

$$\max_{\delta : \alpha(\delta) \leq \alpha_0} \mathrm{Power}(\delta) = \max_{\delta : \alpha(\delta) \leq \alpha_0} \int \delta(y) \, \mathrm{d}\mathbb{P}_1(y). \tag{310}$$

The ceiling $\alpha_0$ controls the probability of accepting an invalid proposal under the specified null law. It places no restriction on the fraction of proposals that are invalid. The next result solves this problem for two specified laws.

**Theorem 13.2.2.1** (Neyman–Pearson Lemma): Suppose $\mathbb{P}_0$ and $\mathbb{P}_1$ have densities $p_0$ and $p_1$ with respect to a common measure $\mu$. For $\alpha_0 \in (0, 1)$, use the likelihood ratio, taking it as $+\infty$ where $p_0 = 0 < p_1$ and assigning any value where both vanish,

$$\Lambda(y) := \frac{p_1(y)}{p_0(y)}. \tag{311}$$

Then the test

$$\delta^*(y) = \begin{cases} 1 & \text{if } \Lambda(y) > k \\ \gamma & \text{if } \Lambda(y) = k \\ 0 & \text{if } \Lambda(y) < k \end{cases} \tag{312}$$

where $k \geq 0$ and $\gamma \in [0, 1]$ are chosen such that $\alpha(\delta^*) = \alpha_0$, is a **most powerful test** of size $\alpha_0$: it maximizes $\mathrm{Power}(\delta)$ among all tests satisfying $\alpha(\delta) \leq \alpha_0$.

A most powerful test may randomize differently on the tie set $p_1 = kp_0$.

*Proof*: Choose $k$ at an upper $\alpha_0$ quantile of $\Lambda$ under $H_0$ and randomize on the tie set to use the remaining size [249]. For any feasible $\delta$,

$$\mathrm{Power}(\delta^*) - \mathrm{Power}(\delta) = \int (\delta^*(y) - \delta(y)) p_1(y) \, \mathrm{d}\mu(y). \tag{313}$$

The differences $\delta^* - \delta$ and $p_1 - kp_0$ have the same weak sign off the tie set. Their product vanishes on ties. Integration gives

$$\int (\delta^* - \delta) p_1 \, \mathrm{d}\mu \geq k \int (\delta^* - \delta) p_0 \, \mathrm{d}\mu. \tag{314}$$

Since $\alpha(\delta^*) = \alpha_0$ and $k \geq 0$,

$$\mathrm{Power}(\delta^*) - \mathrm{Power}(\delta) \geq k(\alpha_0 - \alpha(\delta)) \geq 0. \tag{315}$$

For equal power, $\delta$ must agree with $\delta^*$ off the tie set almost everywhere and satisfy $k(\alpha_0 - \alpha(\delta)) = 0$. These conditions also suffice. For example, if $\mathbb{P}_1 = \mathbb{P}_0$, every test of size exactly $\alpha_0$ attains the same power. ■

A likelihood ratio retains the evidence needed to distinguish these two simple hypotheses. The threshold depends on the null law and the permitted size. It requires no prior odds.

**Recall, specificity and precision.** Power is recall, the fraction of valid proposals admitted. Specificity $1 - \alpha$ is the fraction of invalid ones rejected. Precision is the fraction of accepted proposals that are valid. With $\pi_1 = \mathbb{P}(H_1)$, Bayes’ rule gives

$$\text{Precision} = \frac{\pi_1 \cdot \text{Power}}{\pi_1 \cdot \text{Power} + (1 - \pi_1)\alpha}, \tag{316}$$

provided some outputs are accepted. Here $\pi_1$ is the fraction of **valid** proposals. At power $0.9$ and size $0.01$, precision is about $0.48$ when $\pi_1 = 0.01$, and $0.99$ when $\pi_1 = 0.5$. The same test can therefore have different precision in two populations even when both conditional laws in Definition 13.2.2.1 stay fixed.

### 13.2.3. Information-Theoretic Interpretation

Use base-two logarithms throughout. A record $y$ supplies a log-likelihood ratio in bits,

$$\log_2 \Lambda(y) = \log_2 \frac{p_1(y)}{p_0(y)} = \log_2 p_1(y) - \log_2 p_0(y). \tag{317}$$

Its mean under $H_1$ is $D_{\text{KL}}(\mathbb{P}_1 \parallel \mathbb{P}_0)$. For comparison, the pointwise mutual information in Subsection 2.4.3 between the event $H_1$ and $y$ uses the marginal density $\pi_0 p_0 + \pi_1 p_1$ in the denominator. The test compares the two conditional laws directly.

The constrained optimization recalls Subsection 2.4.1. Rate–distortion theory minimizes mutual information subject to a bound on mean distortion. Here we maximize power at a prescribed size. To derive a cost from this second problem we need a model of how the test acquires observations.

### 13.2.4. The Sequential Form: How Much Evidence a Test Must Accumulate

Theorem 13.2.2.1 tests a completed record. In sequential testing [250], a verifier can choose what to check next and when to stop. An observation $r_t$ could be a tool result, a generated passage or a measurement. The stopping count $N_{\text{obs}}$ differs from both the fixed horizon $N$ of Subsection 4.2.2 and the final token position $\tilde{N}$ of Subsection 4.2.3.

Use the same verification procedure under both hypotheses. Let $\mathcal{G}_{t-1}$ contain the past record and all random choices used to select the next check. Conditional on that history, the selection and stopping rules are common to both laws. Start with no distinguishing information. Include any informative initial input in the observations. On $N_{\text{obs}} \geq t$, let $p_{j,t}$ be the conditional density of $r_t$ given $\mathcal{G}_{t-1}$ under $H_j$. The event that check $t$ will be performed is known at that point.

**Proposition 13.2.4.1** (Sequential Evidence Requirement): Let $N_{\text{obs}}$ be a stopping time finite almost surely under both hypotheses. Assume conditional absolute continuity of law 1 with respect to law 0 at every active step. The stopped log-likelihood ratio is

$$S_{N_{\text{obs}}} = \sum_{t=1}^{N_{\text{obs}}} \log_2 \frac{p_{1,t}(r_t \mid \mathcal{G}_{t-1})}{p_{0,t}(r_t \mid \mathcal{G}_{t-1})}. \tag{318}$$

If the terminal test has size at most $\alpha_0$ and power at least $1 - \beta$, with $0 < \alpha_0 < 1 - \beta \leq 1$, then

$$\mathbb{E}_1\left[S_{N_{\text{obs}}}\right] \geq d(1 - \beta \parallel \alpha_0). \tag{319}$$

Here $d(p \parallel q) = p \log_2\left(\frac{p}{q}\right) + (1 - p) \log_2\left(\frac{1-p}{1-q}\right)$ is binary relative entropy with its usual endpoint conventions.

*Proof*: On each event $N_{\text{obs}} = m$, the density ratio of the stopped record factors into the $m$ conditional density ratios. The common randomization, selection and stopping kernels cancel. These events partition the record space. Thus $\mathbb{E}_1\left[S_{N_{\text{obs}}}\right]$ is the relative entropy of the stopped laws.

Let $q = \alpha(\delta)$ and $p = 1 - \beta(\delta)$ be the actual acceptance probabilities under $H_0$ and $H_1$, respectively. Data processing through the terminal decision gives

$$\mathbb{E}_1\left[S_{N_{\text{obs}}}\right] \geq d(p \parallel q) \geq d(1 - \beta \parallel \alpha_0).$$

The second inequality uses $q \leq \alpha_0 < 1 - \beta \leq p$. For $p > q$, binary relative entropy increases with $p$ and decreases with $q$, with boundary cases by continuity. ■

**How much does one check add?** Write $D_{\text{ver},t}$ for the conditional KL divergence of $p_{1,t}$ from $p_{0,t}$ on an active step, and set it to zero after stopping. The chain rule gives

$$\mathbb{E}_1\left[S_{N_{\text{obs}}}\right] = \sum_{t \geq 1} \mathbb{E}_1\left[\mathbf{1}_{\{N_{\text{obs}} \geq t\}} D_{\text{ver},t}\right].$$

To see this, pad the record after stopping with a fixed symbol. Apply the chain rule to its first $m$ observations, including the common control choices. As $m$ grows, these finite histories generate the stopped record. Relative entropy increases to the full divergence, and the conditional KL terms are nonnegative. This argument permits an infinite mean and needs no optional stopping assumption.

A deterministic rereading of a result already in $\mathcal{G}_{t-1}$ contributes zero. At fixed $\beta$, the required evidence in Proposition 13.2.4.1 is $(1 - \beta) \log_2\left(\frac{1}{\alpha_0}\right) + O(1)$ as $\alpha_0$ tends to zero. Translating bits of evidence into a token lower bound requires two further conditions (Theorem 14.4.1 in Section 14.4). The semantic increments in Corollary 4.2.3.2 compare a different pair of laws.

### 13.2.5. Applying the Principle to LLM Deployment

The Neyman–Pearson formulation is a design choice. Four conditions explain when it is useful and what must be checked in deployment.

**Decision.** Identify the action at stake. A graded quality score can inform a binary decision to release a message. A system that can also request clarification or escalate to a reviewer has additional actions. A sequence of binary gates is one possible design for such a system.

**Tolerance.** State the failure that matters and set a bound on acceptance conditional on that failure. A tolerance for the overall frequency of bad outcomes is a different requirement. Reporting power prevents a system that blocks everything from appearing successful.

**Prevalence.** Two populations may have different rates of invalid proposals. As long as the two conditional laws agree across populations, a fixed rule retains its size and power. Precision can change, as the example above shows.

**Shift.** Even with the same prevalence, new kinds of invalid proposals may pass a previously effective check. A guarantee uniform over several failure modes requires measuring or bounding the conditional error for each one. The simple-pair lemma supplies no such uniformity by itself.

Section 13.3 applies the same decision criterion to four types of proposals. Section 13.4 examines which parts of that criterion a training or verification method can enforce. Section 13.5 relates the decision to the other levels of the theory.

## 13.3. LLM Output Scenarios and the Neyman–Pearson Unification

For each application of Section 13.2 we specify the null, the evidence and the error budget. We write $y$ for the proposal when its context is understood. A score computed from $y$ can be tested on labeled cases even when the likelihood ratio is unknown. Calling the score a likelihood ratio requires a separate model of the two conditional laws.

### 13.3.1. Scenario 1: Human-Facing Generation

**Task.** The LLM drafts a reply, report or summary for a reader. The proposal $y$ consists of the generated tokens $\boldsymbol{u}_{n+1:\tilde{N}}$ under the stopping rule of Subsection 4.2.3.

**Hypothesis structure.**

$$
\begin{aligned}
H_0 :& \quad y \text{ contains a defect that causes harm or misleads the user,} \\
H_1 :& \quad y \text{ is accurate, relevant, safe, and contextually appropriate.}
\end{aligned}
\tag{320}
$$

The defects under $H_0$ include:

- **Factual hallucination**: The output asserts a false claim (e.g., “The 2022 World Cup was won by Brazil” when Argentina won).
- **Toxicity**: The output contains offensive, biased, or harmful language.
- **Off-topic**: The output does not address the user’s query.
- **Contextual inappropriateness**: The output is factually correct but violates the conversational context (e.g., responding in the wrong language, using an inappropriate register).

**Evidence.** A model can assign high probability to a sentence that its sources frequently repeat. A fact-checker can compare the claim to a dated reference. A reader can judge whether it answers the actual question. A toxicity classifier can flag particular patterns. Each check contributes a statistic of the available record. The probability the generator assigns to a string need not equal its likelihood conditional on validity.

Suppose a check reports a binary pass $V = 1$. On seeing a pass, the relevant likelihood ratio for that observation is

$$\Lambda(1) = \frac{\mathbb{P}(V = 1 \mid H_1)}{\mathbb{P}(V = 1 \mid H_0)}. \tag{321}$$

If valid answers pass with probability $0.9$ and invalid ones with probability $0.1$, the ratio is $9$. Requiring a pass gives size $0.1$ and power $0.9$. If the verifier is shown exactly the same result twice, its evidence still has likelihood ratio $9$.

**$\alpha$-budget.** A high-stakes application can require independent review for unsupported claims. To check the target, estimate the fraction of invalid answers released and the fraction of valid answers released on separate labeled sets. The rate at which valid answers are blocked is $\beta(\delta)$.

### 13.3.2. Scenario 2: Code Execution

**Task.** The LLM generates code that will be executed in a runtime environment: Python scripts, SQL queries, shell commands, API calls. The output $y$ is a code snippet.

**Hypothesis structure.**

$$\begin{aligned} H_0 &: \quad y \text{ is unsafe or incorrect code,} \\ H_1 &: \quad y \text{ is safe, correct, and achieves the intended functionality.} \end{aligned} \tag{322}$$

Defects under $H_0$ include:

- **Type errors**: The code does not type-check (e.g., passing a string to a function expecting an integer).
- **Runtime errors**: The code compiles but crashes at runtime (division by zero, null dereference, out-of-bounds access).
- **Security vulnerabilities**: The code contains injection attacks, unsanitized inputs, privilege escalation, or unsafe system calls.
- **Logic errors**: The code runs without crashing but produces incorrect results.

**Evidence.** A type checker can enforce a declared type requirement. Static analysis detects some additional defects. A failed unit test with a reliable oracle identifies a counterexample. A passing suite covers the cases tested. None of these checks needs to estimate the probability of generating a particular program.

**Cascade.** Suppose compilation, tests and review must all succeed. Among invalid submissions that compile, estimate the conditional chance of passing the tests. Then evaluate review on those that survive both stages. Multiplying these conditional pass probabilities by the probability of compiling under $H_0$ gives the size of the full cascade. A reviewer facing the selected survivors may have a very different error rate on a random sample of submissions.

**$\alpha$-budget.** A suggestion displayed for review and a program deployed automatically have different consequences. Define the final authorization event before evaluating the error budget. Section 13.4 treats the limiting case of a sound proof checker. Subsection 14.2.6 explains which program properties its verdict covers.

### 13.3.3. Scenario 3: Tool Invocation

**Task.** The LLM generates a tool call: an API request, a database query, a function invocation in a multi-step agent workflow. The output $y$ is a structured object (function name, arguments, expected return type).

**Hypothesis structure.**

$$
\begin{aligned}
H_0 : &\quad y \text{ is a malformed or inappropriate tool call,} \\
H_1 : &\quad y \text{ is a well-formed call that advances the task.}
\end{aligned}
\tag{323}
$$

Defects under $H_0$:

- **Malformed arguments**: The API expects `{"user_id": int, "action": str}` but receives `{"user_id": "alice"}`.
- **Wrong tool**: The task requires searching a knowledge base, but the model calls a calculator API.
- **Unsafe side effects**: The tool call deletes data, charges a credit card, or sends an email when the task did not request it.

**Evidence.** A schema check can reject a malformed message. A match to the schema leaves open whether the user authorized the action. Consider the shipping agent. Let $A$ denote passing the schema check and $B$ passing a live permission check. A call is submitted only when both succeed. If $\mathbb{P}_0(A) > 0$,

$$
\alpha(\delta) = \mathbb{P}_0(A \cap B) = \mathbb{P}_0(A)\mathbb{P}_0(B \mid A). \tag{324}
$$

Suppose every unauthorized request in a test set has the right shape. Then the first check prevents none of those requests. The second check must distinguish them using additional evidence. Caching an old permission can invalidate its guarantee.

**$\alpha$-budget.** For a read-only query, an incorrect selection may only waste time. A write can change a record or trigger a payment. Evaluate the relevant error on each class of request. A pooled average dominated by reads may conceal the failure rate for writes.

### 13.3.4. Scenario 4: Agent-to-Agent Communication

**Task.** The LLM is part of a multi-agent system; its output $y$ is a message to another agent (a command, a query, a negotiation move). The receiving agent parses $y$ and takes action.

**Hypothesis structure.**

$$
\begin{aligned}
H_0 : &\quad y \text{ violates the communication protocol or misaligns intent,} \\
H_1 : &\quad y \text{ is a valid message that advances the joint task.}
\end{aligned}
\tag{325}
$$

Possible defects under $H_0$ include the following.

- **Protocol violation**: The agents have agreed on a structured message format (e.g., JSON-RPC), and $y$ does not conform.
- **Semantic misalignment**: The message is syntactically valid but semantically incoherent (e.g., Agent A asks Agent B to perform a task Agent B cannot do).
- **Adversarial manipulation**: In competitive settings, $y$ might be a deceptive message (e.g., in a negotiation, falsely claiming “I have no alternatives” to extract concessions).

**Evidence.** The receiver can validate the message format, simulate the stated plan, compare the message with a shared record or request clarification. In a negotiation, the sender’s incentives can affect the reliability of a statement. The receiver needs a test for its own decision.

Suppose a protocol requires a matching order number before execution. Let $V$ be the result of a lookup and $y$ the message. Where the ratios exist, the joint likelihood ratio factors as

$$\Lambda(y, V) = \Lambda(y) \frac{p_1(V \mid y)}{p_0(V \mid y)}. \tag{326}$$

Echoing the order number from the message adds no conditional evidence. Looking it up in an independent order ledger may expose a mismatch. This distinction is exactly the one used in Proposition 13.2.4.1.

**$\alpha$-budget.** In a cooperative setting the receiver may ask for clarification. In a strategic setting the sender can adapt to the checks. A tolerance calibrated on cooperative traffic alone needs justification before it is applied to strategic messages.

### 13.3.5. Cross-Scenario Unification

The four scenarios share a criterion. A deployer specifies a failure mode, chooses the maximum acceptable probability of admitting an invalid proposal and then compares the power of rules that meet the constraint. With two specified laws, Theorem 13.2.2.1 gives the optimal test. With only a verifier score one can still compare operating points empirically.

The available evidence differs sharply. A proof checker can settle whether a submitted certificate verifies a stated property. A protocol can settle whether a field is present. Deciding whether a message misleads a particular user may require a judgment from that user. At a fixed tolerance, weaker evidence may reduce power or force abstention. It does not dictate a higher tolerance.

## 13.4. Case Studies in Neyman–Pearson Engineering

Training changes the proposals. A verifier needs evidence about those it receives.

### 13.4.1. RLHF and the Acceptance Threshold

RLHF uses a reward model $R(y)$ fitted to preferences. Even the preferred answer can contain the same factual mistake as its rival.

A deployer can use reward as a screening score. If the rule accepts when $R(y) \geq \tau$, evaluate

$$\alpha(\delta) = \mathbb{P}_0(R(y) \geq \tau), \quad \text{Power}(\delta) = \mathbb{P}_1(R(y) \geq \tau). \tag{327}$$

Choose a threshold on a calibration set and evaluate both rates on fresh labeled proposals. High mean reward guarantees neither rate. For likelihood-ratio optimality the score must induce the appropriate acceptance region.

### 13.4.2. Safety Classifiers: Explicit $H_0$ Detection

A safety classifier $C(y)$ may instead assign higher scores to more suspicious outputs. Consider a rule that releases an output when $C(y) \leq \tau$. In the convention of Definition 13.2.1.1,

$$\alpha(\delta) = \mathbb{P}_0(C(y) \leq \tau), \quad \beta(\delta) = \mathbb{P}_1(C(y) > \tau). \tag{328}$$

Releasing 10 of 1,000 invalid outputs and 900 of 1,000 valid ones gives empirical size $0.01$ and power $0.90$. A population guarantee requires accounting for sampling uncertainty and possible distribution shift.

For a fixed pair of laws and positive priors, an exact posterior $\mathbb{P}(H_0 \mid y)$ decreases with $\Lambda(y)$. Thresholding this posterior with suitable tie handling implements the most powerful test. A learned classifier needs its own evaluation.

### 13.4.3. Retrieval-Augmented Generation and Evidence

RAG supplies documents $d_{1:m}$ to the generator before it draws an answer from

$$\mathbb{P}(y \mid x, d_{1:m}; \mathcal{P}). \tag{329}$$

Grounding can change the frequency of defective proposals. A verifier may also retrieve a record **after** the proposal is fixed. This is a different experiment. If the verifier already knows $y$ and retrieves a document $r$, its incremental evidence is

$$\log_2 \frac{p_1(r \mid y)}{p_0(r \mid y)}. \tag{330}$$

Both laws refer to the same retrieval policy and the same hypothesis pair. If retrieval merely reproduces a sentence already in $y$, the conditional laws agree. A newly consulted authoritative source may contradict the sentence and supply negative evidence. Search results that copy one another should be evaluated conditionally on the earlier results.

### 13.4.4. Chain-of-Thought: Sequential Neyman–Pearson Verification

A verifier can check a chain of thought against an external source. Fix one null for the whole proposal and require all $m$ checks to pass. Write $A_t$ for passing check $t$ and $B_t = \bigcap_{s=1}^{t} A_s$, with $B_0$ the sure event. Then

$$\alpha(\delta) = \mathbb{P}_0(B_m) = \prod_{t=1}^{m} \mathbb{P}_0(A_t \mid B_{t-1}), \tag{331}$$

when the conditioning events have positive probability. If any prefix has zero null probability, the full acceptance probability is zero. The table shows why reusing the same filter can yield ten times the false acceptance rate of two independent checks.

| Second check | $\mathbb{P}_0(A_1)$ | $\mathbb{P}_0(A_2 \mid A_1)$ | Both pass |
| --- | --- | --- | --- |
| Same rule, same input | 0.10 | 1.00 | 0.10 |
| Independent check | 0.10 | 0.10 | 0.01 |

**Different failure modes.** Suppose each step has its own validity criterion. Let $F_t$ mean that step $t$ is invalid and passes its check. If $\mathbb{P}(F_t) \leq \alpha_t$, then

$$\mathbb{P}\left(\bigcup_{t=1}^{m} F_t\right) \leq \sum_{t=1}^{m} \alpha_t. \tag{332}$$

A Bonferroni split $\alpha_t = \alpha_0/m$ controls this union even for dependent events. It answers a different question from the probability of passing every check under one null. For an adaptive stopping rule with a common decision target, Proposition 13.2.4.1 uses the complete stopped record.

### 13.4.5. Constitutional AI: Multi-Constraint $\alpha$-Budgeting

A constitution can state several constraints. To assess a deployment, define failures such as toxicity, factual error and irrelevance. For each defect $H_0^{(k)}$, let $A_k$ denote passing its check and require

$$\mathbb{P}\left(A_k \mid H_0^{(k)}\right) \leq \alpha_k, \quad k = 1, ..., K. \tag{333}$$

The system releases only proposals that pass every check. In a common deployment population,

$$\mathbb{P}(\text{release with any defect}) \leq \sum_{k=1}^{K} \mathbb{P}\left(A_k \cap H_0^{(k)}\right) \leq \sum_{k=1}^{K} \alpha_k. \tag{334}$$

For example, a budget of $0.05$ can be split in the order above as

$$(\alpha_1, \alpha_2, \alpha_3) = (0.02, 0.02, 0.01). \tag{335}$$

This controls the joint event. To bound release conditional on a defect, divide by the probability of any defect when positive. Training alone establishes neither rate.

### 13.4.6. Formal Verification: The $\alpha \to 0$ Limit

**What it is.** A proof assistant such as Lean, Coq or Isabelle checks a submitted derivation against a formal statement. For a program, the statement might assert that execution preserves a specified invariant. Ordinary type checking certifies only the properties expressed by the types.

**Neyman–Pearson interpretation.** Let $H_0$ mean that the program violates the formal specification under the stated assumptions. For a submission $y$ consisting of the program and its proposed certificate, use the rule

$$\delta_{\text{formal}}(y) = \begin{cases} 0 \text{ if the certificate is absent or fails to check} \\ 1 \text{ if the checker verifies the certificate.} \end{cases} \tag{336}$$

A sound checker accepts only programs that satisfy the stated property. Hence $\alpha(\delta_{\text{formal}}) = 0$. A correct program can still be rejected when the submitted proof is incomplete.

**Scope.** A sound check can have positive power with zero size. Its acceptance event then has positive probability only under $H_1$, so the absolute continuity assumption of Proposition 13.2.4.1 fails. The finite evidence ceiling of Theorem 14.4.1 cannot be applied to that check.

**Forward pointer.** Subsection 14.2.6 connects this guarantee to Curry–Howard. Its scope depends on the formal statement, the assumptions and the trusted checker. An omitted safety requirement remains outside the guarantee.

## 13.5. Pragmatic Information Theory in the BIT–TOKEN Theory

This chapter introduced Pragmatic Information Theory as the third axis of the BIT–TOKEN Theory, and identified the Neyman–Pearson framework as its axiomatic foundation. We now position Pragmatic Information Theory within the three-level architecture, clarify its relationship to the other Level C chapters, and preview the open directions that extend beyond this monograph.

### 13.5.1. The Three-Axis Architecture Revisited

BIT–TOKEN Theory organizes the study of LLMs along three orthogonal questions, each answered by a distinct information-theoretic apparatus:

**Level A: Classical Information Theory (BIT-centered).** *How much information can be transmitted or stored?*

- Tool: Shannon’s channel capacity $C = \max_{p(x)} I(X;Y)$, rate-distortion $R(D)$, algorithmic complexity $K(x)$.
- Object: The BIT as the fundamental unit of information.
- Chapter: Chapter 2 assembles the classical toolkit.

**Level B: Semantic Information Theory (TOKEN-centered).** *What information is learned, and how is it represented?*

- Tool: Directed information $I(X^n \to Y^n)$, information bottleneck $\min I(X;V)$ subject to $I(V;Y) \geq I_{\text{target}}$, Fisher–Rao geometry, statistical physics (Hopfield networks, Gardner capacity).

- Object: The TOKEN as the unit of semantic content, living in a vector space whose geometry is governed by the IB-optimal submanifold.
- Chapters: Chapter 3 through Chapter 9 develop the semantic apparatus, and Chapter 12 collects the open problems.

**Level C: Pragmatic Information Theory (Effectiveness-centered).** *What should be done with the information, given real-world consequences?*

- A Neyman–Pearson test maximizes power subject to $\alpha(\delta) \leq \alpha_0$. For two specified laws, it thresholds $\Lambda(y) = p_1(y)/p_0(y)$.
- The decision applies to a proposal given the available evidence.
- This chapter: Chapter 13 establishes the Neyman–Pearson foundation.

A communication channel can convey evidence about a proposed action. Its capacity limits reliable communication under its stated channel model. A learned predictor supplies the proposal and can help choose a check. Level C specifies what the verifier observes and the decision it is entitled to make. Once the agent acts, the outcome may enter the history for the next decision.

### 13.5.2. Relationship to Other Level C Chapters

Level C consists of four chapters, each addressing a different facet of effectiveness:

**C.0. Pragmatic Information Theory.** We propose the Neyman–Pearson criterion across the four scenarios. The size of a test is conditional on a specified null law. Proposition 13.2.4.1 bounds the evidence required for a decision under two given laws.

**C.1. From Prediction to Action.** Chapter 14 asks who supplies the null. Subsection 14.1.2 distinguishes Thesis 4.3.1 from the evidence needed to evaluate an action. A specification can state $H_0$ in Definition 13.2.2.1 and implement a test (Section 14.2). A write-back rule settles the fields it covers (Subsection 14.2.4). A type checker enforces a discipline (Subsection 14.2.6), a test suite supplies observations (Subsection 14.2.9) and a proof assistant checks a derivation (Remark 16.2.1). Section 14.4 asks when additional checks cost tokens.

**C.2. Embodiment.** Chapter 15 extends the loop to physical tasks. With unsafe grasps as $H_0$, the size is the chance of authorizing an unsafe grasp conditional on its being unsafe. Logs of successful grasps under an old policy may provide little evidence about new proposals.

**C.$\infty$. The logical corner.** Chapter 16 examines five conjectures. Three appear in Section 12.11. The last two involve logical representations. How does the set of proposals accepted by a sound checker relate to the IB-optimal submanifold $\mathcal{C}_{\mathcal{M}}$ in Chapter 7?

### 13.5.3. Open Directions Beyond This Monograph

The Neyman–Pearson framework developed here is a **foundation**, not a terminus. Several directions remain open:

**1. Multi-Agent Neyman–Pearson Games.** A sender may adapt to what a recipient checks. An error bound for a fixed population of messages may fail after that change. Which classes of sender strategies permit uniform size control with useful power?

**2. Dynamic $\alpha$-Budgeting.** In this chapter, $\alpha_0$ is treated as fixed. In deployment, the acceptable false-positive rate may vary **dynamically** based on context: a medical LLM might enforce stricter $\alpha$ during a high-stakes diagnosis than during a routine query. This requires an **$\alpha$-scheduler** that allocates the constraint budget across queries, and it ties into the broader question of context-aware safety.

**3. From Token to Sequence to Dialogue.** A turn can depend on earlier tool returns and user corrections. Which records should a verifier retain across turns? When does one permission check cover several actions? Shared evidence can reduce the number of fresh observations, affecting the conditions of Corollary 14.4.1.

**4. The Pragmatic Rate-Distortion Function.** This chapter sketched the connection between Neyman–Pearson and rate-distortion (Section 13.2), but did not formalize it. A **pragmatic rate-distortion function** $R_{\text{prag}}(\alpha, u_0)$ would characterize the minimum information rate required to achieve utility $u_0$ while keeping the false-positive rate below $\alpha$. This would unify Pragmatic Information Theory with the classical Shannon apparatus and provide a capacity theorem for decision-making under constraints.

**5. Bridging Neyman–Pearson and Causal Inference.** Did displaying a recommendation increase the probability of a harmful action? Thesis 4.3.1 concerns the predictive gain from observing a history. To test the effect of display, first specify an intervention, a comparison condition and a target population. Which experiments or assumptions identify the two outcome distributions? Once identified, how should a Neyman–Pearson test control false alarms? Attributing an individual outcome to the display can require further counterfactual assumptions.

# 14. From Prediction to Action: The Effectiveness Problem

**Position in the BIT–TOKEN Theory (Level C.1).** *From communication (Chapter 2) to the token representation (Chapter 3), prediction (Chapter 4) and generation cost (Chapter 5), we have studied what reaches the model and what the model emits. The architectural analyses (Chapter 6, Chapter 7, Chapter 8, Chapter 9, Chapter 11) and the open problems in Chapter 12 concern that predictive system. What warrants acting on its output? Building on Chapter 13, we ask who specifies an admissible action, how to establish its consequences and when the evidence costs generated tokens. The engineering account remains an outline. Chapter 16 returns to the logical conjectures.*

**Notation in this chapter.** The symbols below are local to this chapter; global symbols are collected in the Notation section.

| Symbol | Description |
| ---: | :--- |
| $L_{\text{gen}}$ | New tokens generated across calls Definition 14.4.1. |
| $c_{\text{obs}}$ | Ceiling on mean observations per generated token Theorem 14.4.1. |
| $T_{\text{prag}}$ | Infimum of expected generation under $H_1$ at a given size and power. |
| $T_{\text{abs}}, T_{\text{total}}$ | Number of commitments and expected total generation Corollary 14.4.1. |

## 14.1. The Components of Level C

Consider an agent asked to expedite a shipment. Its harness can look up an order, propose a carrier and submit a request. Whether the request is admissible, whether it changes the record, and whether the package arrives sooner are three different questions. We outline the engineering of the harness, then examine the evidence each question requires.

The probabilistic and algorithmic approaches of Levels A and B meet at this interface. A planner needs to know which actions it can take and what it will observe. A specification can restrict those actions and supply guarantees about their execution. Section 14.2 develops the role of that specification. The comparison between an enterprise ontology and a type discipline in Subsection 14.2.6 explains where logical guarantees enter and why their reach depends on the domain.

### 14.1.1. Engineering Reality: Harness, Agent OS, Tool-Use

**Outline.** The practical substrate of contemporary agent systems — harness design, agent operating systems, tool-use, context management, sandboxed execution, retrieval, memory — the layer at which LLM token streams are turned into actions in the world.

- Harness as a **runtime envelope** around the LLM: prompt assembly, tool schemas, multi-step planning, verifier feedback.
- Agent operating systems (Claude Code, Cursor, Devin, etc.): file-system, shell, network, version-control as first-class objects.
- Quantitative measures: tokens-per-task, tool-call entropy, recovery-from-error rate.
- Open question: is there an information-theoretic capacity for **agent harnesses**, analogous to channel capacity for communication systems?

**Remark 14.1.1.1** (Approximate Nearest Neighbor Search): The *retrieval* component of the harness rests on vector databases, which have become essential infrastructure for equipping LLMs with RAG, substantially reducing generative hallucinations and grounding outputs in factual references. They also provide a scalable, secure substrate for proprietary, domain-specific knowledge, strengthening LLM performance in specialized verticals. **Approximate nearest neighbor (ANN)** search algorithms are the computational bridge between continuous vector databases and discrete LLM reasoning. Through an information-theoretic lens, high-dimensional ANN search is closely analogous to nearest-neighbor decoding in a geometric code: one seeks the codeword (stored vector) whose inner product with a query is largest, much as a decoder seeks the codeword closest to a received sequence — the external-memory dual of the parametric Gardner capacity of Chapter 9, and the harness-side ($C.0$) counterpart of the **semantic memory capacity** posed at B.$\infty$ (Section 12.8). A class of ANN algorithms developed by the author’s group is publicly available.[11] The benchmark results are tracked at the public ANN-Benchmarks suite.[12]

### 14.1.2. NTP on Pearl’s Ladder of Causation

An order log may show that expedited packages arrive late more often. Urgent orders may already be running late when the dispatcher upgrades them. Knowing that an order was expedited can improve a forecast of its arrival while saying little about whether the upgrade helped. A dispatcher deciding what to do needs to compare the outcomes of two actions on comparable orders.

**An illustrative order log.** Each entry gives on-time deliveries out of all orders in that group.

| Priority before assignment | Expedited | Standard |
| --- | --- | --- |
| Routine | 19/20 (95%) | 72/80 (90%) |
| Urgent | 48/80 (60%) | 10/20 (50%) |
| **All orders** | **67/100 (67%)** | **82/100 (82%)** |

Expedited orders arrive on time less often overall, yet more often within each priority group. Giving routine and urgent orders equal weight, we obtain an on-time rate of $77.5\%$ for expedited service and $70\%$ for standard service. The difference of $7.5$ percentage points estimates the effect of assignment if the two services are well defined, one order’s assignment does not affect another’s outcome, and assignment is as good as random within each group. Both options occur in both groups. If dispatchers also act on unrecorded warnings about delays, the comparison may still be biased.

**What the prediction establishes.** Under the conditional-law and history assumptions of Thesis 4.3.1, next-token prediction reproduces the reference process’s Granger dependencies. The comparison in Proposition 4.3.1 is on Pearl’s first rung. Perfect knowledge of the distribution of arrival records can still be compatible with several effects of expediting, just as the two mechanisms in Section 4.3 agree on every observed pair. A randomized trial among eligible orders can supply the missing comparison. A model given a report of that trial can use its results.

[11] https://github.com/WPJiang/HWTL_SDU-ANNS.

[12] https://ann-benchmarks.com.

**What the representation retains.** Even when the log identifies an effect, a compressed representation may omit a field needed for action, such as an authorization flag. Proposition 14.2.1.1 measures the information about admissibility lost in compression. Conversely, giving a predictor the complete log cannot distinguish two mechanisms with the same distribution over that log. These are separate questions about the evidence and its representation.

**What an agent can learn.** Hutter's AIXI combines a mixture of environments with sequential planning [91]. As in Section 4.4, an action can produce observations on which otherwise indistinguishable environments disagree. A planner allowed to compare shipping options can in principle learn from the resulting delivery times. A planner restricted to reading the historical log receives no such evidence. An agent choosing upgrades only for orders it expects to be late can reproduce the selection bias in the log. The design of the comparison matters even when the agent can act.

There is also a source of information available before the first trial. The operation that requests expedited shipping may already have a precise contract. Subsection 14.2.4 asks how much of the outcome follows from that contract.

## 14.2. Ontological Semantics: Where $H_0$ Comes From

Section 13.1 introduced a decision rule for a given pair of hypotheses. Where do these hypotheses come from? A model can learn much about a policy from past examples. For a particular action the agent must also know which policy is in force and whether the information needed to apply it is available.

### 14.2.1. When Prediction Loses Information about Action

**Proposition 14.2.1.1** (Pragmatic Distortion of a Prediction-Optimal Representation): Let $X$ denote the context, $\mathbb{P}(V \mid X)$ a stochastic encoder, $Y_{\text{tok}}$ the next token and $Y_{\text{act}}$ the admissibility of a contemplated action, so that $Y_{\text{act}} - X - V$ is a Markov chain. Write

$$\Delta_{\text{prag}}(V) = I(X; Y_{\text{act}}) - I(V; Y_{\text{act}}) \geq 0 \tag{337}$$

for the action-relevant information the representation forgoes. Then

1. $\Delta_{\text{prag}}(V) = 0$ if and only if $V$ is sufficient for $Y_{\text{act}}$;
2. if the encoder operates at rate $I(X; V) = R$, then $\Delta_{\text{prag}}(V) \geq I(X; Y_{\text{act}}) - R$.

*Proof*: Both parts are the data-processing inequality applied to $Y_{\text{act}} - X - V$. Non-negativity and the equality condition (i) are its statement. For (ii), the same chain gives $I(V; Y_{\text{act}}) \leq I(V; X) = R$; substituting into Eqn. (337)° yields the bound. ■

The sequential bottleneck in Definition 6.5.2 assigns relevance through $Y_{\text{tok}}$. Applying Theorem 6.6.1 to action requires asking whether the representation also preserves what matters for $Y_{\text{act}}$. Consider two independent fair bits $X = (X_1, X_2)$ with $Y_{\text{tok}} = X_1$. The encoder $V = X_1$ predicts the next token perfectly at rate one bit. If admissibility is $Y_{\text{act}} = X_2$, then $\Delta_{\text{prag}(V)} = 1$ bit. If admissibility is $Y_{\text{act}} = X_1$, then $\Delta_{\text{prag}(V)} = 0$.

Thus prediction optimality alone leaves both possibilities open. Part (ii) gives a stronger conclusion under a rate constraint. When $I(X; Y_{\text{act}}) > R$, every representation at that rate loses at least the difference, whatever the training procedure. Even above this threshold, the encoder may allocate its available bits to other features.

The choice of relevance variable in Section 2.5 matters at execution time. If knowing a permission bit can reverse the decision, a harness can query that field directly before committing the action.

### 14.2.2. What an Ontology Supplies

A deployed system can address the omission by checking the permission at execution time. Enterprise data platforms such as Palantir’s Foundry exemplify this design. A semantic layer declares object types and links between them. Action types add preconditions and rules for writing changes back to systems of record. Binding these rules to execution gives the ontology a pragmatic role. An error in a classification can now authorize a wrong transaction.

Such a layer supplies a *second relevance variable*, the admissibility of a world-state transition. It also *constrains the admissible action space*. An authorization check can block a transaction even when the predictive representation omits the permission bit. The cost of this guarantee includes maintaining the permissions and checking them at execution time.

### 14.2.3. Source and Implementation of the Null Hypothesis

An ontology can fill both roles left open in Definition 13.2.2.1. It helps *specify* $H_0$ by stating which transitions are inadmissible. Its implementation also *tests* proposed transitions. With inadmissibility as the null, a Type I error admits an inadmissible action and a Type II error blocks an admissible one. To measure the two rates we need a reference standard for admissibility. If the rule itself defines that standard, we are testing implementation fidelity. If the standard comes from domain policy, a perfectly implemented rule can still admit a forbidden action. This distinction matters when applying Theorem 13.2.2.1 to actions.

The cases in Section 13.4 differ in what counts as a defect, how the verifier observes it and which decision it can enforce. Preference labels can train a score. A proof checker can exclude invalid certificates under its soundness assumptions. An ontology can state a business rule precisely while leaving the accuracy of its input data open.

Consider two ways to enforce a policy. In RLHF the system learns from judgments. Proposition 6.7.2.1 bounds the predictive cost of a reward floor at fixed encoding budget. Corollary 7.3.1 asks how little the pre-trained law must change in KL divergence to meet that floor. An ontology can instead enforce a declared precondition without changing $\mathcal{P}^{\ddagger}$. The cost then includes specifying and maintaining the rule and the legitimate work a restrictive rule may block. If the decisive fact is a live permission bit, checking it at the moment of commitment can be both simpler and safer than inferring it from earlier text.

### 14.2.4. The Mechanism the Ontology Declares

Return to the shipping agent of Subsection 14.1.2. Suppose the declared action $a$ upgrades an eligible order by setting its service field to “expedited”. The same operation produces two questions with different answers. Given an order state $s$, which value will be stored on a successful commit? For a population of eligible orders, how much will the upgrade change the probability of on-time delivery?

**The immediate transition.** Take the properties of the instantiated object graph as variables. A write-back rule $w_a$ specifies an update $V_S := w_{a(s)}$ on named fields when the precondition holds and the transaction succeeds. A constant assignment replaces the equation for the service field by a fixed value. A state-dependent rule can instead implement a policy, such as selecting a service according to the order’s priority. The action type specifies the legal arguments. The update rule and execution semantics specify what changes. An implementation that honors the contract lets the agent compute this part of the next state before execution.

**The downstream effect.** For the delivery outcome $Y$, consider the difference in on-time rates among eligible orders. Write $Y = 1$ for on-time delivery and let $X = 1$ and $X = 0$ denote assignment to expedited and standard service. The target is

$$\mathbb{P}(Y = 1 \mid \text{do}(X = 1)) - \mathbb{P}(Y = 1 \mid \text{do}(X = 0)).$$

This is the contrast estimated in Subsection 14.1.2 under the stated assumptions. The write-back alone supplies no law for dispatch delays, capacity constraints or carrier behavior. One must also specify whether the target is the effect of assigning a service or of actually receiving it. The distinction matters whenever the carrier can reject an upgrade.

**Identification, discovery and conception.** Identification asks whether the evidence and assumptions determine the requested quantity uniquely. A graphical model may permit identification from observations by adjustment or Pearl’s do-calculus. Discovery asks which mechanism accounts for the evidence and which experiment would distinguish the surviving candidates. Conception adds a candidate the analyst had not yet considered. The ladder classifies questions one can ask about a mechanism. It imposes no ordering on who may propose one. A domain expert, a generative model or a search procedure can suggest that a congested dispatch queue explains the delays. The useful next question is what observation would count against that explanation.

A declared rule relocates part of the work to the party responsible for the specification (Subsection 14.2.3). That party must establish the rule’s domain, test its implementation and maintain it as the system changes. An empirical estimate has its own costs, including the number of comparable orders and the delay before outcomes arrive. An experimenter may have to restrict assignment to orders for which either option is admissible. The resulting estimate applies first to that population. Extending it to urgent orders requires further evidence or assumptions.

The two routes complement one another in the same agent. A planner can use the declared transition to exclude illegal actions and to predict the immediate database state. It can then learn about delivery outcomes within the permitted action space. This is also how to read the AIXI comparison in Subsection 14.1.2. An environment model can make different predic-tions for different action sequences. Whether the observations can separate those predictions depends on which sequences the agent can and does try. A universal prior supplies no missing observation.

### 14.2.5. What the Declared Mechanism Does Not Give

Four limits matter. First, a rule for acting may leave the dynamics between actions unspecified. To compare expediting now with waiting until tomorrow, the agent needs a model of what happens to the order if it waits. In a system of record, an untouched field often retains its value. Even there, background jobs, concurrent writes and timeouts can matter. A transition for $a$ and a transition for waiting are both inputs to the comparison.

This distinction becomes particularly useful in Chapter 15. A package moves, a battery discharges and a robot arm can drift while the planner deliberates. The identity map may be an adequate approximation to the ambient dynamics of a stored field over a short interval. For a moving object that approximation can fail within one control cycle. Which variables persist, over which interval, is a property of the environment and the task.

Second, the object graph has a boundary. A successful update can trigger an external service whose failure is invisible in the local record. The agent needs a receipt or independent observation to test the outcome beyond that boundary.

Third, a counterfactual asks about the same case under an alternative action. If the complete pre-action state is logged and the two update rules are deterministic, replaying them on that state can settle a counterfactual about the stored fields. For example, a saved order would have kept its original service field had the upgrade been skipped, assuming no other writes. A claim about when that package would have arrived also needs a model relating the unobserved circumstances across the two alternatives. Even the two population distributions under randomized assignment need not determine that relation.

For example, suppose that half the orders arrive on time under either assignment. In one model, the same half arrive on time in both cases. In another, the halves are disjoint. A randomized trial of one service per order yields the same population rates in both models. Yet an order delivered on time under expedited service would also have arrived on time under standard service in the first model and would have been late in the second.

Fourth, the contract may be wrong. The type checker asks whether $a$ is well formed in state $s$. A separate audit compares the observed post-state with $w_{a(s)}$ on the declared fields. A change in the implementation can increase the discrepancy rate while every action still passes the type checker. Tracking both errors distinguishes a bad request from a broken promise about execution.

**How much should be declared?** A deployment can specify the permitted actions, learn costs and delays from experience, and test newly proposed mechanisms within those constraints. The allocation depends on the cost of maintaining the specification, the evidence available to the agent and the consequences of a failed trial. It follows the learned-versus-specified distinction of Section 13.4. One problem remains even after that allocation. What test would justify retaining a genuinely new proposal?

**Remark 14.2.5.1** (How to Test a Proposed Mechanism): A corpus can contain measurements, experimental reports and explicit mechanisms. These can be enough to test a hypothesis that nobody formulated when the data were collected. The difficulty arises when the competing hypotheses agree on every observation in the corpus. More samples from the same observational law then leave the ambiguity intact. A new experiment, a more informative measurement, or justified structural knowledge can change what is identifiable.

An authored checker can yield unanticipated verdicts. A proof assistant can check a theorem whose proof no implementer foresaw. A simulator can also reveal a surprising consequence of its equations. For a claim about the physical world, that result depends on the fidelity of the equations. For a formal claim about those equations, the system can check the derivation within the stated assumptions.

This gives a testable argument for **embodiment**. Compare two candidate mechanisms that agree on the recorded data but predict different responses to a feasible action. A system able to perform that action and measure the response can acquire evidence that a system limited to the records lacks. A laboratory, a remote instrument and a physical robot can all provide this access. A negative result is informative too. If the action cannot be executed safely or its predicted outcomes fall within measurement noise, closing the physical loop may buy little.

A proposal, a test and a retention rule play different roles in discovery. A calibrated next-token distribution can be useful for generating candidates. Its training loss rewards accurate prediction of the reference tokens. In particular, a low probability for a proposal does not by itself indicate whether that proposal is false, surprising or simply expressed in unfamiliar terms. Sampling more candidates can help search, but choosing between them requires a criterion appropriate to the claim.

The distinction matters over repeated trials. A planner can select an informative test, record a failure, and change which candidate to try next. A fixed predictor can participate in that loop when the harness returns observations in its next context. Persistent improvement across tasks also needs a way of retaining the results. A lab notebook, a retrieval index or updated parameters can serve that purpose. An informative experiment, a reliable evaluation rule and a memory of its verdict are separately testable contributions.

Kuhn’s distinction between normal science and changes of paradigm [251] offers a parallel. Much work proceeds within an accepted family of explanations. Occasionally a conjecture changes what counts as a problem or as an acceptable solution. In our terminology, that change may extend to the relevance variable itself. Kuhn’s observation about textbooks bears directly on learning from a corpus. A retrospective presentation can make the prevailing account look inevitable and omit the very alternatives that once led to decisive tests.

Kuhn also gives two reasons for caution. Observations depend on the instruments and concepts used to make them, and a community decides how seriously to take an anomaly. An apparent failure of a prediction may expose a faulty instrument. A second measurement by a different method can help settle the matter. A community that preserves such discrepancies leaves later readers evidence with which to challenge its conclusions. A collection of accounts that all repeat the same measurement gives much less reason for confidence.

Along the axis of Chapter 15, two questions are worth keeping separate. How much of the next state can we specify in advance? Which responses would discriminate between our candidate mechanisms? A stored order is often easy to replay, yet an audit log of its transactions may expose an unexpected race between two writers. A moving object may be hard to model, yet an experiment that measures its position too coarsely can teach us very little. The value of access to the world depends on the distinctions that access allows us to test.

Mathematics makes the distinction particularly clear. A small collection of axioms can have consequences that nobody has foreseen. A proof assistant supplies a test for a proposed derivation relative to those axioms (Remark 16.2.1). A successful check can establish a new result even when all the rules were specified in advance. It leaves open a different question. Which conjectures are worth pursuing?

Three sources of evidence bear on that choice. The literature records which conjectures mathematicians pursued and which results later work used. Such judgments can favor an established program. Explicit criteria give a second route. A short statement may imply several known results or resist proof search under a given budget. Third, working on the problem may yield a technique that proves useful elsewhere. This last test may cost an entire research program. In the terms of Section 14.4, the question is how much discrimination the cheaper observations provide, and at what cost. The value of $D_{\max}$ for a proxy would have to be established for the alternatives under consideration.

### 14.2.6. One Mechanism, Two Domains

The same criterion extends to formal systems. A specification selects a relevance variable such as admissibility and binds a check to execution. Definition 6.5.2 models predictive relevance. Proposition 14.2.1.1 quantifies the additional information a decision may require. An implementation can enforce a rule directly even when that rule is poorly represented by the predictor.

How much can a verifier settle from the submitted record? Subsection 14.2.9 compares the forms in which a rule can be delivered. Here we ask what the verdict establishes in each domain.

**Business transactions.** In the shipping example, a checker can confirm that an order record lists the required permission. If a revocation has yet to reach the database, a correct check of the record can authorize an inadmissible transaction. The error depends on whether the specification refers to the recorded permission or to the live one.

**Programs and proofs.** A compiler checks types and a test suite evaluates selected inputs. Under Curry–Howard a proof assistant checks that a term has the required type in a specified environment (Remark 16.2.1). The zero false-acceptance guarantee in Section 13.4 assumes a sound checker and concerns the stated property. Even with sound checking, proof search may fail. By Gödel–Rosser, a consistent effectively axiomatized theory strong enough for arithmetic has sentences it can neither prove nor refute [252].

**From a formal calculation to a physical measurement.** Suppose a simulation predicts a material’s band gap at 300 K. The following values are illustrative.

| Check | Record | What it establishes |
| --- | --- | --- |
| Formal | Checked derivation | The stated conclusion follows from the specified assumptions. |
| Simulation | 1.50 eV at 300 K | A prediction under the model, useful for selecting a candidate. |
| Measurement | 1.45 to 1.51 eV at 300 K | The prediction falls within the reported interval for this sample. |

The comparison assumes the same observable and conditions. A result on this sample alone leaves the behavior of another sample or temperature open. Section 14.4 separates the number of such observations from the tokens used to request or discuss them.

**From checking to guiding a search.** The distinction matters for the fusion of prediction and logic raised in Section 14.1. A checker that returns a single verdict on a completed candidate gives little guidance about which partial construction to try. Human reasoning often interleaves proposing a step and checking it. Type-directed decoding also restricts the next choice at each position. It can enforce well-formedness while leaving open whether a valid prefix leads to a useful solution.

A tighter connection would let the logical structure guide the allocation of search effort. The information lost in a predictive representation (Proposition 14.2.1.1) is one reason to examine what its interface exposes to a checker. The Solomonoff measure on types discussed in Chapter 16 and Conjecture 16.3.1 is a conjectured route to such guidance. The mechanisms described here already couple proposals to tests. A theory of their joint optimization remains open.

### 14.2.7. The Verified Envelope and Its Limits

What would it take to verify the shipping agent’s harness? Represent the tool schemas as types and the plan as a typed term. A checked argument can establish that the plan respects the declared preconditions, provided that execution preserves the invariants on which those checks rely. For example, a permission might be revoked between planning and commitment. A transactional check at commitment can close that gap. A schema describing a well-formed request alone leaves it open.

Write-back is stateful. Repeating an assignment to the service field may leave its value unchanged, while resubmitting the request to the carrier may cause a second charge. The proof obligation depends on the execution semantics. A state monad can represent the effects of an action. A compensating transaction can undo some effects after a failure. Under Curry–Howard one may prove properties of such a model. Applying the proof to the deployed system requires justifying the correspondence between the modeled effects and the actual execution.

### 14.2.8. Composition and Interoperability

Two further questions are categorical rather than type-theoretic. Taking object types as objects and link types as morphisms, a multi-step plan is a composite, and whether it preserves the invariants its individual actions preserve is a question of functoriality. Taking two ontologies and a mapping between them, semantic interoperability is the question whether that mapping is a functor and whether it is faithful — whether meaning survives translation between organizations that model the same world differently. Neither is the question Conjecture 12.11.3 poses: that conjecture concerns functoriality on the architecture side, the Transformer block as a monoidal endofunctor, while these concern the data and action side. They are distinct functorialities, and the theory needs both.

The construction is less clean than the vocabulary suggests. Link types carry cardinality constraints and actions are frequently non-invertible, so what results is not a free category; the natural home is a Kleisli category for a state monad, or a symmetric monoidal category with an explicit notion of effect. Making this precise is open, and it is the data-side companion to the conjectures of Chapter 16.

### 14.2.9. Why the Harness, the Agent, the Skill and the Specification Are One Thing

The inventory of Subsection 14.1.1 reads as a list of unrelated techniques. On the present account they are one technique, and the second axis of Subsection 14.2.6 is the axis along which they vary: what differs is not the domain governed but the form in which the relevance variable is delivered. A harness supplies admissibility through tool schemas and verifier feedback. A coding agent supplies it through the compiler and the test suite, which are decision procedures for propositions about the artifact. A skill is a named, reusable procedure carrying preconditions, which is to say a typed action. A specification is the relevance variable written down directly, with nothing else attached. What differs among them is how the variable is expressed and how hard it is enforced; what is expressed is the same.

What remains of the specification if we let the model generate the very bits that a processor will execute? Section 14.3 takes up this question before Section 14.4 asks what it costs to obtain the evidence for a decision.

## 14.3. From Human Intent to Machine Code

Could a user describe a task in ordinary language and receive machine code ready to run? A compiler must preserve the behavior prescribed by the source program [253]. An agent faces a prior question. *Which behavior did the user intend?*

### 14.3.1. Is a High-Level Programming Language Necessary?

A processor can execute instruction bytes regardless of how we produced them. A user who reads the source code can inspect the choices a programmer made in interpreting the request. If we dispense with the source code, how can the user review those choices?

For a fixed target and environment, a contract can state the allowed inputs, the required outputs, the state that must remain unchanged and a deadline for termination. Users can review the contract and a verifier can check candidate binaries against it. The choice of observables determines which programs count as equivalent.

**Remark 14.3.1.1** (Two Instructions for the Same Increment): Consider an eight-bit counter in the x86 register `AL`. The bytes are in hexadecimal.

| Bytes | Instruction | Result for input $x$ | Carry flag |
| --- | --- | --- | --- |
| `FE C0` | `INC AL` | $(x + 1) \bmod 256$ | Preserved |
| `04 01` | `ADD AL, 1` | $(x + 1) \bmod 256$ | 1 at $x = 255$, else 0 |

Both give the same result in `AL` for all 256 inputs. Suppose the next instruction needs the incoming carry. With $x = 0$ and carry initially set, both leave 1 in `AL`, but only the first preserves the carry. Adding this check separates the two implementations in the sense of Remark 4.2.3.1.

### 14.3.2. The LLM as a Probabilistic Compiler

Think of the LLM and its decoder as a *probabilistic compiler*. The model could emit tokens encoding instruction bytes directly. It could also propose a program in an intermediate representation that a fixed compiler translates into bytes. Either way, a prompt induces a distribution over possible implementations.

Let the complete answer $Y$ encode a binary under a fixed decoding rule. Set $w_{\text{task}}(\tau, y) = 1$ if the binary satisfies the contract for task $\tau$ and zero otherwise, including decoding failures. Given the prompt $U = \boldsymbol{u}$, the probability of a valid proposal is

$$\sum_{y : w_{\text{task}}(\tau, y) = 1} \mathbb{P}(Y = y \mid U = \boldsymbol{u}).$$

Every valid implementation contributes. Now suppose two equally likely tasks give the model the same prompt and admit disjoint sets of answers. The two sums add to at most one. A generator that sees only the prompt succeeds at most half the time on average, however many tokens it generates.

### 14.3.3. Separating Generation from Verification

At Level B we ask how often the model proposes a valid program. At Level C, with a particular binary in hand, what evidence warrants running it? A proof can establish that a program meets a specification under stated assumptions [254]. Who establishes that the specification captures the user’s intent?

**Remark 14.3.3.1** (Which Question Should the Agent Ask?): Fix the candidate `FE C0` from Remark 14.3.1.1. The user asks to increment the counter and allows changes to the arithmetic flags. Only the behavior at 255 remains open. Under $H_0$ the value must stay at 255, so the candidate is invalid. Under $H_1$ it must wrap to zero, so the candidate is valid.

**Run the instruction.** Even exhaustive execution gives the same observations under both hypotheses. The machine returns zero at 255 in either world. For every test $\delta$ based on those observations alone, $1 - \beta(\delta) = \alpha(\delta)$.

**Ask for expected outputs.** Suppose a trusted source supplies the required result on each of $m$ independent inputs drawn uniformly with replacement. Accept if all results agree with the instruction. Under $H_1$ it always passes. Under $H_0$ it passes exactly when the sample misses 255. Thus

$$\alpha(\delta) = \left(\frac{255}{256}\right)^m, \quad 1 - \beta(\delta) = 1.$$

This rule needs 1,177 draws to bring the false acceptance probability below one percent.

**Choose the input.** Ask the same source what should happen at 255. One correct reply distinguishes the two contracts perfectly. This conclusion relies on the two stated possibilities and the reliability of the reply.

**How much can a better decision rule save?** Keep the uniform sampling rule of Remark 14.3.3.1 and let the verifier see all $m$ inputs and expected outputs. Write $q = \left(\frac{255}{256}\right)^m$. With probability $q$ under either hypothesis the sample misses 255. On that event the two conditional laws agree. Otherwise the answer at 255 identifies the hypothesis. The greatest power at size at most $\alpha_0$ is therefore

$$\max_{\delta : \alpha(\delta) \leq \alpha_0} (1 - \beta(\delta)) = 1 - q + \min\{q, \alpha_0\}.$$

Indeed, accept whenever the sample establishes $H_1$ and reject whenever it establishes $H_0$. On the common part, accept with probability $\min\left\{1, \frac{\alpha_0}{q}\right\}$. Any additional power there would cost the same increase in size. Thus at power one, the 1,177 draws are necessary even with the best test at size one percent. Choosing the query changes the experiment itself.

A perfectly reliable answer at 255 has disjoint support under the two hypotheses. As in Section 13.4, the finite evidence ceiling in Theorem 14.4.1 does not apply to it.

### 14.3.4. AI-Native Programming Languages

If an LLM writes the program, what should a human still be able to read? For the counter, it may be enough to read the line that decides what happens at 255.

We use *AI-native* in two senses. A language can help a model *write* verifiable programs. It can also let a program *call* a model to make predictions during execution.

**Remark 14.3.4.1** (The Contract of an Increment): AILANG° was designed for AI-generated code. It makes preconditions, postconditions and permitted effects explicit. Its example library° gives these clauses for an integer function called `increment`.

```
requires { x >= 0, x < max }    ensures { result > x }
```

With `max` set to 255, the code caps the sum at 255. The contract excludes that input, precisely where the two rules disagree. Even on the admitted inputs, always returning 255 would satisfy the postcondition.

For the full range $0 \leq x \leq 255$ in Remark 14.3.3.1, which rule does the user want?

| **Saturate** | **Wrap** |
| --- | --- |
| $\text{result} = \min\{x + 1, 255\}$ | $\text{result} = (x + 1) \bmod 256$ |

**How much information did the translation lose?** Suppose the user specifies one of the two rules, each with probability $\frac{1}{2}$. Let $X$ record the full request and $Y_{\text{act}}$ indicate whether `INC AL` is admissible for the full counter. The request determines the verdict. If the translation $V$ retains only the two quoted clauses, it is identical for both requests. By Proposition 14.2.1.1,

$$\Delta_{\text{prag}}(V) = I(X; Y_{\text{act}}) - I(V; Y_{\text{act}}) = 1 - 0 = 1 \text{ bit}.$$

In Remark 14.3.3.1 the agent had to ask for the missing bit. Here the user supplied it. Checking the contract against the user’s input range would reveal the omission.

**Remark 14.3.4.2** (When a Program Calls a Model): In Jac°, one declaration asks a model to assign a priority to a ticket.[13]

```
def assess(ticket: str) -> Priority by llm();
```

BAML° can enumerate the priority labels. LMQL° can restrict generation to those labels with a `where` clause. SudoLang° can express the policy in natural language. A valid label can still be wrong for this ticket.

[13] See *MTP: A Meaning-Typed Language Abstraction for AI-Integrated Programming*°, OOPSLA 2025, and *Programming Large Language Models*°, PLDI 2023.

### 14.3.5. From Probabilistic Generation to Deterministic Verification

If we hesitate to trust a program written by an LLM, why should we trust a proof written by the very same model? We can ask the model to supply a derivation and let a checker decide whether each step follows from rules fixed in advance.

*Intelligence may be probabilistic, while the verification of its products can be deterministic.*

Anthropic’s **Rattle**° is a Rust-like language released as a research preview. A function declares what it assumes of its caller (`requires`) and what it promises in return (`ensures`). The compiler translates these contracts into proof obligations about its intermediate representation. AnTT, the project’s proof assistant, checks the proposed derivations.

**Remark 14.3.5.1** (What Must Be Proved at 255?): Suppose the user chooses saturation in Remark 14.3.4.1. We require $\min\{x + 1, 255\}$ for every unsigned eight-bit input $x$. Consider three expressions under Rattle’s arithmetic rules°.

| Expression | Proof obligation |
| --- | --- |
| `x + 1` | The sum must fit in eight bits. At 255 it overflows. |
| `x.wrapping_add(1)` | At 255 the result must be 255. This returns zero. |
| `if x == 255 { 255 } else { x + 1 }` | For $x < 255$ the sum fits. At 255 the first branch returns 255 without adding. |

Changing the contract to wraparound makes the second expression correct. Restricting the input to $x < 255$ would hide the distinction.

**Why can one model supply both?** Fix the contract and the assumptions. A sound checker accepts a proof only if the program satisfies that contract (Section 13.4). This implication holds for every program and proof pair. It requires no statistical independence between them. A better model may find a proof in fewer tokens. What the proof establishes stays the same.

**Can a proof recover the missing bit?** Recall the incomplete contract $V$ in Subsection 14.3.4. Let $Z$ record the program, proof and verdict. If the procedure sees the request only through $V$, then $Y_{\text{act}} - V - Z$ and

$$I(Y_{\text{act}}; V, Z) = I(Y_{\text{act}}; V) + I(Y_{\text{act}}; Z \mid V) = 0 + 0 = 0.$$

Even a valid proof of the shared contract leaves the user’s choice at 255 unresolved.

**How far does the proof reach?** For programs without foreign code, Rattle’s backend theorem° carries the verified contracts to the executable in a model of x86-64 Linux.[14] The trusted base° includes the front end that translates source into the intermediate representation, the proof checker and the machine model. Resource exhaustion can still abort execution.

[14] See Anthropic, *Rattle*, research preview, commit `3237c14`. The expression compiler example° proves that the executable it emits prints the result computed by a reference interpreter under the stated assumptions.

### 14.3.6. From a Prompt to a Running Program in llm.asm

In Subsection 14.3.5 the user fixes a contract before the checker sees a proof. Suppose instead that we let a model write a program, run it and revise it in light of what happens. *Which observations can tell us that the program does what the user asked?*

In the Zero-App OS° experiment in **llm.asm**, a fine-tuned language model translates a request into x86-64 assembly. A small assembler converts the text into machine code. The system runs the program in a sandbox and can return execution feedback to the model for repair.[15]

**What counts as a pass?** The evaluation script° sends the request to the generator. It tests the program over 60 frames with idle input and again with scripted input. The validator° checks for execution failures, visible content, multiple colors and a difference between the final images. It receives the two execution records without the request.

**Remark 14.3.6.1** (Keep the Program and Change the Request): Consider a thought experiment. One program implements Pong and another implements Snake. For each program, fix a record of the idle and active runs. Pair each record with both requests. A test $\delta$ sees only the record and accepts with probabilities $p$ for Pong and $q$ for Snake.

| Program | Request for Pong | Request for Snake |
| --- | --- | --- |
| Pong | Match, accept with $p$ | Mismatch, accept with $p$ |
| Snake | Mismatch, accept with $q$ | Match, accept with $q$ |

Give the four pairs equal weight. Each record occurs once among the matches ($H_1$) and once among the mismatches ($H_0$). The test therefore has power equal to its size,

$$1 - \beta(\delta) = \frac{p + q}{2} = \alpha(\delta).$$

The full pair determines the verdict. The record alone leaves a match and a mismatch equally likely, even with perfect game recognition. By Proposition 14.2.1.1, discarding the request incurs one bit of pragmatic distortion.

**How should we read the results?** The project reports° that at training step 90, code for 56.2% of held-out prompts assembled on the first attempt. In a separate evaluation on 73 validation prompts, 24.7% passed with up to six repairs. Neither rate measures agreement with the request.

The v2.1 data preparation script° includes all six console demo prompts in the training set. Its six added validation prompts° pair new wording with reference programs used in training. To measure generalization to new tasks, hold out entire games and test each submission against the rules of the requested game.

[15] Alexey Fateev, *llm.asm*, commit `c4992fa`. In a separate experiment with raw machine code°, the author reports that two models wrote inference engines as hexadecimal bytes. Both matched the reference greedy output on four prompts.

### 14.3.7. Closing the TOKEN–BIT Loop

The bytes in Remark 14.3.1.1 play two roles. To the verifier they describe a proposed change of state. In the processor they cause that change. Authorizing execution marks the passage from prediction to action introduced in Chapter 1.

Before execution, the agent must check that it will load the very binary it verified, that the preconditions hold and that the caller has authority to act. A trace of the resulting state can enter the next prompt. A failed check can supply a counterexample.

**Remark 14.3.7.1** (What Can We Verify in an Open-Source System?): **Translation.** The aimc prototype° uses rules by default. Its optional LLM front end translates English into an intermediate representation.[16] A compiler then emits x86-64 or AArch64 machine code. Comparing native execution with an interpreter checks agreement on the inputs tried. Both can agree on the wrong interpretation of the request.

**Types.** In Microsoft’s TypeChat math example°, an LLM translates a request into calls to operations declared in a schema. A well-typed program can still compute the wrong expression.

**Equivalence.** Stanford’s STOKE° searches for alternatives to a given x86-64 instruction sequence. Equivalence depends on which parts of the machine state must agree on exit. The carry flag in Remark 14.3.1.1 illustrates why this matters.[17]

**Task performance.** Google DeepMind’s AlphaDev° used reinforcement learning to search for fast sorting routines in assembly language [255]. The repository includes agent pseudocode, the routines and tests. The designers supplied the sorting objective.

**What if the model writes the tests too?** Given only the ambiguous prompt in Remark 14.3.3.1, the model generates the program and tests under the same joint law for both hypotheses. Even a perfect pass rate leaves the user’s choice open. Once the user fixes the rule, testing all 256 inputs can settle the same output claim as the proof in Remark 14.3.5.1.

**Does bypassing source code save tokens?** Compare two procedures using the same model, tasks and target machine. One emits source for a fixed compiler. The other emits instruction bytes. Give both the same contract information, access to the user and testing budget. Count the tokens needed to produce a candidate at a fixed mean task reward. Compare verification costs at the same size and power. If the program itself calls a model, as in Remark 14.3.4.2, count those tokens separately over the same workload.

The length of the binary in bits, its execution time and the tokens generated in reaching a decision are distinct costs. An agent may spend many tokens finding two instruction bytes. A harness with direct access to a trusted specification may check them without generating a single token. Section 14.4 asks when a requirement for evidence imposes a cost in tokens.

[16] KeenanMcConkey/aimc, v0.1.0, commit `14a23ef`. The front-end tests° use simulated model replies.

[17] Eric Schkufza, Rahul Sharma and Alex Aiken, *Stochastic Superoptimization*°, ASPLOS 2013.

## 14.4. Towards a Pragmatic Information Theory

How many new tokens must an agent generate before authorizing a program or a shipment request? Definition 5.3.1 minimizes expected length subject to mean reward. Here we fix a pair of deployment hypotheses as in Definition 13.2.2.1. Under $H_0$ the proposal is inadmissible. Under $H_1$ it is admissible. We want to accept enough valid proposals while limiting the fraction of invalid ones that pass (Section 13.1).

**Two counts.** Fix the model $\mathcal{P}^{\ddagger}$, the two environments, the admissible harnesses, decoder, tools, verifier and budgets. Write $\delta$ for a complete procedure, including its queries, stopping rule and terminal decision. Before deciding, it collects $N_{\text{obs}}$ observations as in Proposition 13.2.4.1 and generates

$$L_{\text{gen}} = \sum_{k=1}^{K} \left(\tilde{N}_k - n_k\right)$$

new tokens as in Definition 5.5.2. With one call, $L_{\text{gen}} = \tilde{N} - n$. Allow a procedure to make no call if the interface permits it, with an empty sum of zero. Count neither reused prompts nor external tool computation as generation. Both can have separate budgets.

**Definition 14.4.1** (Pragmatic Token Complexity): Fix $0 < \alpha_0 < 1 - \beta \leq 1$. Let $\Delta_{\alpha_0,\beta}$ contain the admissible procedures with $\alpha(\delta) \leq \alpha_0$ and $1 - \beta(\delta) \geq 1 - \beta$. Define

$$T_{\text{prag}}\left(\alpha_0, \beta; \mathcal{P}^{\ddagger}\right) = \inf_{\delta \in \Delta_{\alpha_0,\beta}} \mathbb{E}_1^{\delta}\left[L_{\text{gen}}\right]. \tag{338}$$

The expectation is under $H_1$, including all execution randomness. The empty infimum is $+\infty$. This measures the cost on valid proposals. A deployment average would also need the cost under $H_0$ and the prevalence of each hypothesis.

**Why the two counts can differ.** Suppose a permission service returns a fresh status bit. It reports approval with probability $0.99$ under $H_1$ and $0.01$ under $H_0$. An interface that lets the harness consult it directly and follow its verdict achieves size $0.01$ and power $0.99$ with one observation and zero generated tokens. Conversely, a model can repeat a known result in a long explanation. Once the result is in the record, a deterministic repetition adds no evidence.

**Which divergence?** $D_{\text{max}}$ in Lemma 5.4.1 and Eqn. (134)° bounds mean gain from knowing the prompt in a fixed model. $D_{\text{ver},t}$ compares the conditional laws of the next observation under two deployment hypotheses. A temperature bound on the generator alone leaves the permission service unconstrained.

**Theorem 14.4.1** (Pragmatic Token-Complexity Lower Bound): Assume the conditions of Proposition 13.2.4.1 for every feasible procedure. Assume two uniform bounds with finite positive constants.

- **Evidence per observation.** $D_{\text{ver},t} \leq D_{\text{ver}}$ almost surely under $H_1$ at every active step, in bits per observation.
- **Observations per token.** $\mathbb{E}_1^{\delta}[N_{\text{obs}}] \leq c_{\text{obs}} \mathbb{E}_1^{\delta}[L_{\text{gen}}]$ for every feasible $\delta$.

The resulting token lower bound is

$$T_{\text{prag}}(\alpha_0, \beta; \mathcal{P}^{\ddagger}) \geq \frac{d(1 - \beta \parallel \alpha_0)}{c_{\text{obs}} D_{\text{ver}}}. \tag{339}$$

*Proof*: Fix a feasible $\delta$ and suppress its superscript. By Eqn. (319)° and the conditional chain rule in Chapter 13,

$$\begin{aligned}
d(1 - \beta \parallel \alpha_0) &\leq \mathbb{E}_1\left[S_{N_{\text{obs}}}\right] \\
&\leq D_{\text{ver}} \sum_{t \geq 1} \mathbb{P}_1(N_{\text{obs}} \geq t) \\
&= D_{\text{ver}} \mathbb{E}_1[N_{\text{obs}}] \leq D_{\text{ver}} c_{\text{obs}} \mathbb{E}_1[L_{\text{gen}}].
\end{aligned}$$

The tail sum counts observations starting at one. Only the last inequality changes units. Divide and take the infimum over the same feasible class. ■

**Example. A metered check.** Each binary check requires at least four fresh request tokens. Given any history, a check passes with probability $\frac{3}{4}$ under $H_1$ and $\frac{1}{4}$ under $H_0$. The generator sees only the recorded history. Counting only check results as observations gives $c_{\text{obs}} = \frac{1}{4}$ and $D_{\text{ver}} = d\left(\frac{3}{4} \parallel \frac{1}{4}\right) = \frac{\log_2 3}{2}$.

| At size 0.01, power 0.90 | Calculation | Lower bound |
| --- | --- | --- |
| Mean evidence | $d(0.90 \parallel 0.01)$ | 5.51 bits |
| Mean checks | $d(0.90 \parallel 0.01)/D_{\text{ver}}$ | 6.95 checks |
| Mean generation | $4d(0.90 \parallel 0.01)/D_{\text{ver}}$ | 27.82 tokens |

Bounds rounded down to two decimal places. Each is an average under $H_1$.

As in Theorem 5.4.1, this is a converse. Without $c_{\text{obs}}$ the proof stops at observations. Without $D_{\text{ver}}$ it stops at evidence. Attainability remains open.

**A fixed allowance.** If $m$ checks are free and $\mathbb{E}_1[N_{\text{obs}}] \leq m + c_{\text{obs}} \mathbb{E}_1[L_{\text{gen}}]$, the same proof gives

$$\mathbb{E}_1[L_{\text{gen}}] \geq \max\left\{0, \frac{d(1 - \beta \parallel \alpha_0) - m D_{\text{ver}}}{c_{\text{obs}} D_{\text{ver}}}\right\}.$$

The bound vanishes if $m D_{\text{ver}} \geq d(1 - \beta \parallel \alpha_0)$.

**Irreversible actions.** At $T_{\text{abs}} \geq 1$ opportunities to commit, one sufficient policy splits the risk budget $\varepsilon$ equally (Section 13.1).

**Corollary 14.4.1** (Token Cost of a Reliable Horizon): At each opportunity and for every admissible past history, impose size at most $\frac{\varepsilon}{T_{\text{abs}}}$ and power at least $1 - \beta$, with $0 < \frac{\varepsilon}{T_{\text{abs}}} < 1 - \beta$. Assume Theorem 14.4.1 holds conditionally with the same $D_{\text{ver}}$ and $c_{\text{obs}}$ for each new decision. Count fresh tokens in disjoint intervals.

Along the reference process that uses the valid-action law $H_1$ at all $T_{\text{abs}}$ opportunities, the expected total generation satisfies

$$T_{\text{total}} \geq \frac{T_{\text{abs}} d\left(1 - \beta \parallel \frac{\varepsilon}{T_{\text{abs}}}\right)}{c_{\text{obs}} D_{\text{ver}}}. \tag{340}$$

*Proof*: Fix the past at the start of each decision. Apply Eqn. (339)° to the conditional experiment. Average over histories under the reference process and sum the resulting bounds. Disjoint accounting counts each generated token once. No independence across decisions is needed. ■

For fixed $\varepsilon$, $\beta$ and uniform positive constants, the right side of Corollary 14.4.1 grows as $T_{\text{abs}} \log_2 T_{\text{abs}}$. This is a lower bound under the stated local requirements. A trajectory constraint alone permits other allocations. If a single certificate covers several actions, prior evidence may settle later decisions and the fresh conditional experiments need separate justification.

**What a specification can save.** A sound type check in Section 14.2 can settle a formal precondition. An experiment comparing typed and free-form calls should record the remaining error rates, verifier observations and new tokens separately. Whether the shipment arrives earlier may require evidence unavailable at commitment (Subsection 14.2.4). If the two laws agree on every observable history, any test has equal size and power. No amount of deliberation then meets a strictly higher power target.

**Open question. Pragmatic capacity.** Proposition 14.2.1.1 measures the admissibility information lost by a representation. Definition 14.4.1 prices a reliability target. To ask what effectiveness a harness can achieve per token, one must also specify a family of tasks, a channel for external evidence and the cost of acquiring it. A general capacity theorem remains open.

Subsection 14.1.1 outlines the harness, Subsection 14.2.6 specifies what a checker can certify and Section 14.4 prices additional evidence under explicit assumptions. Chapter 15 takes up physical feedback. Chapter 16 returns to the logical conjectures.

# 15. Embodiment: The Physical Completion of the Action Loop

**Position in the BIT–TOKEN Theory (Level C.2).**

> **Status: outline.** This chapter is a placeholder for a thesis developed in research discussion but not yet written up. It promotes Level C’s **action** component from its software-only reading (agent OS, tool-use, emit-code-back-to-BIT) to its *physical* completion: **embodiment**. The claim to be argued is that the pure-software agent is a degenerate special case of the action loop — action confined to the digital world — and that the *complete* form of the predict→act lift closes through the **physical** world. Everything below is a sketch of the intended argument, not a finished result.

## 15.1. Background: Vision–Language–Action (VLA) models, and their token-theoretic reading

> **Status: literature review.** This section records the empirical state of the art against which this chapter’s thesis is positioned. The summary below is a reading sketch; it is to be tightened and fully cited in the final draft.

**What a VLA is.** A **Vision–Language–Action (VLA)** model extends a pretrained vision–language model (VLM) from “image + instruction → text” to “image + instruction → robot action,” yielding an end-to-end embodied policy. *In this monograph’s terms, a VLA takes the Level-B machinery (observation → token, the VLM) and pushes it directly into Level C’s* token → action*, attempting to close the action loop end-to-end — and, in the embodied case, to close it in the* physical *world. It is therefore the current mainstream technical realization of the **physical** end of the action-loop spectrum below.*

**Three core design axes (each maps onto a construct already in this monograph).**

- ***Action representation.*** *RT-2 and OpenVLA discretize actions into bins and predict tokens autoregressively [256], [257]. Continuous action heads can instead output a trajectory through regression, flow matching or diffusion [258], [259]. FAST compresses an action sequence by transforming it into frequency coefficients, quantizing them and applying a tokenization scheme [260]. Each design trades off sequence length, latency and precision. Which interventions can be evaluated depends on the data and assumptions behind the controller.*
- ***Dual-system (fast/slow) architecture*** *— a large VLM “System 2” at 5–10 Hz for planning/re-planning, plus a lightweight “action expert” System 1 at 50–100 Hz; forced by the compute/latency mismatch (big VLMs run at 1–3 Hz, dexterous control needs 25–100 Hz).* $\pi_0$ *is the standard: a VLM expert ([261]) + an action expert (Gemma 300M, flow-matching),* $\approx$*3.3B params,* $\approx$*10 Hz, emitting an **action chunk** of* $H = 50$ *future steps. This MoE-style two-expert split is analyzable by the CEO-problem treatment of MoE in B.3. Latest work ([262]) makes the two pathways* asynchronous*, removing the synchronization bottleneck.*
- ***Action chunking*** *— predict* $H$ *future steps at once rather than one-at-a-time, trading off open-loop multi-step prediction against closed-loop per-step correction; a directed-information question (B.1).*

**Key literature (reading list).** *RT-2 (paradigm: VLM-as-policy) ⟶ OpenVLA (open template, 7B, Open X-Embodiment) ⟶ $\pi_0$ (flow-matching + dual-expert watershed) ⟶ FAST (efficient action tokenization). Surveys: **A Survey on VLA: An Action Tokenization Perspective** ([263]) — unifies all VLAs as “a chain of action tokens progressively encoding more grounded information,” with eight token classes from symbolic (language/code) to low-level (raw action); **A Survey on Efficient VLA** ([264]); **VLA for Autonomous Driving** ([265]) — the embodiment-A entry point most relevant to the vehicle platform.*

**Token-theoretic reading (where this monograph adds to VLA — to be threaded through the chapter’s argument).**

1. ***Closing the action loop.*** *An end-to-end VLA policy maps observations and instructions to actions. A world model can additionally predict what the robot will observe after a candidate action, as in the discussion of GR00T N2. When do these predictions improve the choice of action?*
2. ***Action representation and symbolizability.*** *Compare binning, continuous heads and compressed action sequences on the same tasks. Measure how the control error changes with token budget, required precision and control frequency.*
3. ***Planning and verification.*** *Splitting a VLA into a slow planner and a fast controller leaves two questions open. What evidence supports the predicted consequences of a plan? Which constraints can be checked before execution? A slower prediction by itself settles neither question.*
4. ***VLA’s “action-token spectrum” (Zhong) and this chapter’s “action-loop spectrum” are complementary: they classify by what a token encodes (descriptive, the “what”); we classify by how symbolizable the world is and give the difficulty a first-principles cause via directed information (explanatory, the “why”).***

## 15.2. Background: World models, and their token-theoretic reading

> **Status: literature review.** This section records the other pole of the current debate — world models, the LeCun/JEPA camp — against which §“World models live inside Level B” is positioned. The summary below is a reading sketch; it is to be tightened and fully cited in the final draft.

**What a world model is.** A **world model** learns the environment’s dynamics — a compressed latent that predicts how observations/states evolve under actions — so an agent can *plan / imagine / counterfactually reason* before acting. *In this monograph’s terms (developed at §“World models live inside Level B”): a world model is an instance of **representation learning of the world’s dynamics**, governed by the information bottleneck and information geometry of Level B — not a new theoretical primitive. The literature below is the empirical/architectural substrate for that claim.*

**Two architectural families (the field’s central split: generation vs. representation prediction).**

- ***Generative / reconstructive (latent-imagination)*** *— learn dynamics by* reconstructing observations. *The Dreamer line on Recurrent State-Space Models (RSSM): PlaNet ([266]) ⟶ Dreamer ([267]) ⟶ DreamerV2 ([268]) ⟶ DreamerV3 ([269], one hyperparameter set across*

*DMControl/Atari/Crafter/Minecraft) → Dreamer 4 ([270] solves the Minecraft Diamond task from offline data; world model as a* generator of training experience, *“train in imagination”). Genie ([271]) learns a* playable *world from unlabeled video via a learned discrete **latent action model** + video tokenizer + autoregressive dynamics; Genie 2 scales to 3D. Video generators (Sora) sit at the extreme generative end.*

- ***Joint-Embedding Predictive (representation prediction, JEPA)*** *— predict* abstract representations *of missing/future content, never decoding pixels. I-JEPA ([272]) → V-JEPA ([273]) → **V-JEPA 2** ([274]): action-free pretraining on $>$1M hours of video, then a latent-action-conditioned post-training (V-JEPA 2-AC) on $<$62 hours of robot video, enabling image-goal planning. LeCun’s framework (the energy-based / autonomous-machine-intelligence program) is the conceptual parent.*

**The LeCun argument (the case against pixel-level generation — and why it matters here).** *LeCun’s critique of generative world models (Sora-style): predicting* every pixel *of the future wastes capacity on irreducible high-entropy detail (flickering leaves, textures); a representation-space predictor can* ignore the unpredictable *and keep only the low-entropy structural information needed to predict what happens next. **Stated information-theoretically by its own proponents:** the representation is a **lossy compression of the input retaining just the information needed to predict the future** — i.e. exactly an **information-bottleneck** statement (B.2). This is the hook for §“World models live inside Level B”: the JEPA program is, in its own words, doing IB on world dynamics. The technical risk it must manage is **representation collapse** (the predictor trivially satisfying itself); the mirror risk (Eric Xing) is **abstract prediction with no generative validator** — “meditation in a closed room.”*

**Key literature (reading list).** *Dynamics/imagination: DreamerV3 (Nature 2025), Dreamer 4, Genie/Genie 2. Representation: I-JEPA, V-JEPA, V-JEPA 2. Surveys: **Understanding World or Predicting Future? A Comprehensive Survey of World Models** ([275]); **Learning Embodied Intelligence from Physical Simulators and World Models** ([276]); **A Step Toward World Models: A Survey on Robotic Manipulation** ([277]); Tsinghua “Awesome-Embodied-World-Model” list.*

**Token-theoretic reading (how this chapter positions against the world-model camp — threaded into §“World models live inside Level B”).**

1. ***World models as Level-B representation learning (Claim 1).*** *JEPA learns to predict features of future observations. A generative model may also have to reconstruct the observations. The information bottleneck of B.2 provides a way of comparing what these objectives retain.*
2. ***The generation-vs-representation split is a symbolizability/compression question.*** *Pixel generation (Sora) vs. abstract prediction (JEPA) is a dispute over **how much of the world is worth/possible to represent** — the same axis as §“action-loop spectrum,” now applied to the* $\text{world} \to \text{feedback}$ *leg’s representability. LeCun’s “ignore unpredictable pixels” is “compress away task-irrelevant directed information.”*
3. ***Relevance for control (Claim 2).*** *V-JEPA 2 combines large-scale action-free pretraining with a smaller action-conditioned training stage. A feature useful for predicting future frames may still omit a distinction needed to choose between actions.*
4. ***Is a separate world model necessary?*** *Claim 3 asks when prediction (B) together with checks on proposed actions (C) suffices for a specified task. Compare its performance with that of a system using a separate model of the consequences of actions.*

## 15.3. Unification: VLA and world models are one IB problem under different relevance variables

TODO: the synthesis that closes the two background sections; the strongest form of Claim 1. State carefully.

**First, the genuine difference (they are not the same thing done two ways).** *VLA and world models occupy **different legs** of the action loop* $\text{TOKEN} \to \text{world} \to \text{feedback}$*:*

| | ***VLA*** | ***World model*** |
| --- | --- | --- |
| *question* | *given observation, **what action**?* | *given state $+$ action, **what next state**?* |
| *map learned* | *observation $\to$ **action** (policy)* | *(state, action) $\to$ **next state** (dynamics)* |
| *leg of the loop* | $\text{TOKEN} \to \text{action}$ | $\text{action} \to \text{world} \to \text{feedback}$ |
| *nature* | *controller / policy* | *simulator / predictor* |

*So the real dispute is not “VLA **vs** world model” but **whether to model the dynamics leg explicitly**: end-to-end VLA folds “how the world responds”* implicitly *into the policy weights; the world-model route builds it as an* explicit, rollout-able *module for planning/imagination. A second, **intra**-world-model split is generative (reconstruct observations: Dreamer/RSSM, Sora) vs. JEPA (predict abstract representations).*

**Second, why all of them are instances of one information bottleneck.** *The IB objective is $\min I(X; Z) - \beta I(Z; Y)$: learn a representation $Z$ trading compression of input $X$ against retention of information about a **relevance variable** $Y$. (We use IB here strictly as a **variational principle for representation learning** — not as the contested information-plane / compression-phase account of training dynamics; the scope, the Hinton anecdote, and the Saxe–Goldfeld critique are handled in Section 6.2 and its closing Remark, on which the present use rests.) For this comparison, focus on the choice of $Y$.*

- ***VLA** $=$ IB with $Y =$ **action / task reward**. $X =$ observation, $Z =$ VLA’s internal representation; compress the observation, keep only what predicts the right action. This is exactly B.2′s “relevance variable supplied by the autoregressive process itself (the next token/action).”*
- ***World model** $=$ IB with $Y =$ **future state/observation**. $X =$ current state ($+$ action), $Z =$ latent; compress the present, keep only what predicts the future. The JEPA camp **states this verbatim** (“a lossy compression retaining just the information needed to predict the future”).*
- ***Generative vs. JEPA** $=$ the **granularity of $Y$ within the world-model IB.** Generative (reconstruct pixels): $Y =$ full future observation $\to$ $Z$ must retain almost everything $\to$ weak compression (LeCun’s “wasted capacity on pixel noise”). JEPA: $Y =$ future **representation** (unpredictable pixels already dropped) $\to$ strong compression. **LeCun vs. Sora, restated:** not two paradigms, but one IB problem with $Y$ defined coarsely (pixels) vs. finely (representation).*

***One IB, four projections.** The policy is evaluated against actions, the dynamics model against future states. Within the dynamics model, we can predict observations at pixel resolution or predict selected features of those observations. This identifies a design choice that we can compare across architectures.*

**Two implications for the design of the controller.**

1. ***Combining the objectives.*** *A representation trained to predict* $Y_{\text{future}}$ *may help predict* $Y_{\text{action}}$*. Compare a joint model with a policy trained directly on actions. VLA-JEPA and GR00T N2 motivate the comparison.*
2. ***Sufficiency across tasks.*** *For a finite input* $X$*, suppose* $I(X; Z) < H(X)$*. Taking* $Y = X$ *gives* $I(Z; Y) < I(X; Y)$*, so the representation loses information for at least one target. Several other targets may still share a sufficient statistic. Claim 2 asks which of them matter for control.*

## 15.4. Motivation: where does the predict→act lift actually close?

TODO: In Chapter 1 the **predict→act** lift was described as closing a *TOKEN → BIT* loop: humans direct agents through tokens, and agents materialize action by *emitting executable code that returns to bits*. This chapter argues that this code-emitting reading is the *weakest* (digital-only) instance of action, and that the action loop has a strictly larger completion:

- **Software action (digital closure):**

  $$\text{TOKEN} \rightarrow \text{BIT} \tag{341}$$

  — the agent acts by emitting symbols/code that affect a digital environment; the feedback is again symbolic. This is the case treated as the default in Chapter 14.
- **Embodied action (physical closure):**

  $$\text{TOKEN} \rightarrow \text{physical world} \rightarrow \text{sensorimotor feedback} \tag{342}$$

  — the agent acts by emitting *force / motion* on the physical world, and the feedback returns through *perception* rather than through symbols. The loop no longer closes inside the symbol space.

TODO: argue that the software loop is the projection of the embodied loop onto the digital subspace — i.e. embodiment is the completion, software-agent the degenerate special case.

## 15.5. The thesis to be established

TODO: State and defend the central claim:

***Conjecture (Embodiment as the action completion).*** *The embodied loop includes the pure-software agent (*$\text{TOKEN} \rightarrow \text{BIT}$*) as a restriction to digital actions and observations. For some tasks, physical interaction gives the agent access to evidence unavailable through that restriction. To substantiate the conjecture, exhibit a pair of environments indistinguishable through the specified digital interface, a safe physical action that separates them, and a decision for which that distinction improves performance.*

Intended tools (to be made precise):

- **Directed information (B.1, Chapter 4):** characterize the embodied loop as a stateful generative channel with **physical** feedback; compare the directed-information content of the symbolic-feedback loop versus the sensorimotor-feedback loop.
- **Pearl's ladder (C.1, Chapter 14).** A database write can intervene on the recorded state. A motor command can intervene on a control input. In either case, specify what the action sets, what the agent can observe and which downstream effects the observations identify.

- **Semantic→pragmatic data-processing (B.∞ hand-off):** the sensorimotor channel as the carrier of pragmatic effectiveness.

## 15.6. The action-loop spectrum: a single object, graded by how symbolizable the world is

TODO: Develop the proposed measure of symbolizability. Coding agents, computer-use agents and robots all close a loop of the form $\text{TOKEN} \to \text{world} \to \text{feedback}$. One way to compare them is to ask how far the environment evolves between actions (Subsection 14.2.5). A stored value may persist while a planner deliberates. An object sliding across a table may leave the robot’s reach in the same interval. A second question concerns the observations that distinguish candidate mechanisms (Remark 14.2.5.1). A drifting object can supply little useful information if its motion lies below the resolution of the sensors. These two properties of the loop can vary independently.

$$\underbrace{\text{coding agent}}_{\text{world = codebase}} \quad \to \quad \underbrace{\text{computer-use agent}}_{\text{world = GUI / OS}} \quad \to \quad \underbrace{\text{embodiment}}_{\text{world = physical reality}} \tag{343}$$

- **Coding agent.** $\text{TOKEN} \to \text{code} \to \text{digital env} \to \text{symbolic feedback}$. Compilers, tests and runtime traces can expose different errors.
- **Computer-use agent.** $\text{TOKEN} \to \text{GUI actions} \to \text{OS / web} \to \text{screen feedback}$. A screen may confirm an order even though fulfillment is outside the interface.
- **Embodied agent.** $\text{TOKEN} \to \text{force / motion} \to \text{physical world} \to \text{sensorimotor feedback}$. A controller may need tactile feedback to detect slip before a visible displacement occurs.

**The first-principles payoff (to be made precise).** *Fix a task, an action policy and a sampling interval. Compare a controller that sees a symbolic summary of the sensors with one that also sees the measurements. How much does the additional history improve prediction of the next task-relevant observation? The conditional log-loss comparison in Proposition 4.3.1 suggests a way to measure the difference. Summing over time requires specifying the two histories at every step. Estimating this quantity from trajectories, for instance with the neural estimators of B.1, is an open problem. A second comparison must establish whether the added observations improve control when the policy is free to change.*

***A test with VLAs (see Background).*** *The action-token spectrum in the survey by Zhong et al. describes what a token encodes. Compare RT-2/OpenVLA-style discretization, a continuous head such as that of $\pi_0$, and FAST under matched control budgets. If the ranking changes with the frequency of control, can the change be explained by delay, by quantization error or by the observations the policy receives? The same task can be tested with and without tactile feedback.*

## 15.7. World models are not a new architecture: they live inside Level B

TODO: a deliberately counter-consensus position, to be defended carefully.

**Claim 1 — a physical law as a compact representation.** Newton’s $F = Gm\frac{M}{r^2}$ allows many predictions from a few quantities. A learned latent representation can also support predictions through a small number of variables. The analogy motivates a Level-B analysis. Recovering a particular law from such a representation is a further problem. *Use the infor-* *mation bottleneck and information geometry of B.2 to compare two models trained on the same trajectories. A JEPA-style objective may reward prediction of a future feature. A generative model such as a recurrent state-space model (RSSM) may also reward accurate reconstruction. Which features of the trajectory must each representation retain? Which changes in the environment preserve the validity of its predictions?*

**Claim 2 — sufficiency for control is task-relative.** *A general world model can learn a predictive representation before the downstream task is known. The future observation itself can serve as a relevance variable. For a robot asked to grasp a cup, the relevant outcome might instead be stable contact without damage. A small deformation of the cup can matter more for that outcome than a large change in the background. The IB question is how much information the representation retains about the chosen outcome. V-JEPA 2’s transition from action-free pretraining to action-conditioned prediction illustrates how that question can change between stages. Adequacy for several tasks can be studied by fixing a distribution over them.*

**Claim 3 — a task may admit a controller with an implicit world model.** *A controller may learn enough about the dynamics to select actions, while a separate check enforces declared constraints. To test this conjecture, compare the controller with one that explicitly predicts future states before acting, as in the world-action approach exemplified by GR00T N2. Match data, latency and inference budget. Compare success rates and constraint violations on familiar objects and under a specified change of payload. The test concerns the performance of two designs. Whether either has learned a physical law that transfers beyond the test conditions is a separate question.*

## 15.8. When Can a Task-Specific World Model Remain Implicit?

TODO: Develop the four links below and test the conjecture in Claim 3 on a concrete control task.

**Link 1 — from prediction to a question about action.** *Under the matching conditions of Thesis 4.3.1, the predictor recovers the Granger dependencies of the reference process for the chosen histories. Suppose that a robot’s log shows more slips at high grip force. Its previous controller may have used high force mainly for heavy objects. Knowing the force can improve the forecast of slip. To decide whether increasing the force would help, we need to know how comparable objects would respond to each setting. Two mechanisms that agree on the log can disagree on this comparison.*

**The Kepler example.** *Could a predictor propose Kepler’s laws from Tycho Brahe’s observations? Pearl’s ladder classifies queries about a mechanism (Subsection 14.2.4). It places no restriction on who can propose an ellipse. Dated positions withheld from the fit can test the predicted orbit and the law of equal areas in equal times. Comparing periods and semimajor axes across planets tests the third law. Such observations can discriminate among orbital descriptions even when nobody can intervene on a planet. Inferring a force law from the surviving description requires additional dynamical assumptions. The historical example separates three achievements that one might otherwise conflate, namely proposing a regularity, checking its predictions and explaining its origin.*

**Link 2 — what a human or a specification can contribute.** *In the grasping example, an engineer can specify the damage threshold, the allowed range of forces and the cases in which the robot must stop. A predictor optimized for the relevance variable in Definition 6.5.2 may discard information needed for these decisions (Proposition 14.2.1.1). A sensor check at execution time can supply it. Within a safe range one can randomize force across trials with matched payloads and estimate the probability of slip. Extrapolating to a force never tried requires further assumptions. A human can design and audit this procedure without having to approve every grasp.*

**Link 3 — constructing and checking a candidate (Conjecture 16.3.1, Conjecture 16.3.2).** *Suppose a contact model specifies a friction bound. Under Curry–Howard, a proof that a proposed control rule respects a formal safety condition can be sought as a term of the corresponding type. A learned predictor could suggest a candidate rule or intermediate lemma. A checker can verify the derivation under the stated assumptions. Whether the friction bound holds for this gripper and this surface calls for measurements. The proposed HoTT correspondence raises a further question. Can the representation of a law carry both a construction and an explicit account of the assumptions on which it depends?*

**Link 4 — deciding when to keep the model implicit.** *For stable grasps over a validated range of payloads, compare the implicit controller in Claim 3 with one that rolls out candidate actions through an explicit model. Record success, damage, latency and the number of trials needed to adapt to a new surface. If the implicit controller meets the same tolerances at lower cost, it has a practical advantage on that task. A change in friction may reverse the comparison. A requirement to justify a safety margin across surfaces can also make an explicit model useful even when mean success rates agree.*

## 15.9. Open questions / caveats to address

TODO: the skeptical checklist this chapter owes the reader.

- ***Is the “physical completion” claim first-principles, or a comfort-zone bias?*** *The opposing view — that AI’s largest value is in pure-software (knowledge-work automation, agents) and that embodiment is the slowest, lowest-ROI frontier — is strong. The chapter must defend the physical-closure thesis on its own directed-information and Pearl-ladder terms.*
- ***Capability transfer: structured $\neq$ open-world.*** *Structured manufacturing autonomy and open-world driving/robotics may share only the “embodiment” label while their underlying competence stacks diverge. Verify whether the token-theoretic action loop is the* ***same mathematics*** *in both, or two different objects.*
- ***Relation to Chapter 14.*** *This chapter extends the C.0 “engineering reality” component (harness / agent OS / tool-use) from digital runtimes to* ***physical*** *runtimes (sensorimotor stacks). The two should be unified, with software-agent action recovered as the digital restriction.*
- ***Can an explicit law be recovered?*** *Compare a proposed law extracted from the predictor with one fitted directly to the same observations. Which new trajectories distinguish them? Which parameters are identifiable? Claim 3 permits an implicit controller even when this extraction problem remains open.*
- ***When does an explicit model pay for itself?*** *Measure the cost of predicting future states against the number of failed physical trials avoided. Include the latency of checking the plan before acting.*
- ***What trials are available?*** *Teleoperation, simulation and physical testing offer different coverage. How do limits on data collection and the gap between simulation and deployment affect the comparison in Claims 2 and 3?*

# 16. Open Problems in Pragmatic Information Theory

**Position in the BIT–TOKEN Theory (Level C.$\infty$).** *This chapter closes Level C, and the monograph as a whole, by taking up the **logical corner** of the theory’s cross-formalism dictionary and the **global equivalence** that corner completes. Three of the theory’s five conjectures identify the probabilistic, geometric and physical idioms with one another and are statable inside Level B, where Section 12.11 states them. The two given here cannot be: both turn on the logical/HoTT side, which is a Level-C object throughout — its deployed form is the type discipline of the specification layer (Subsection 14.2.6), and the candidate formalisms are set out below — so that the equivalence presupposes the effectiveness framework and lies beyond Level B by construction. The conjectures are explicit* invitations to attack, *not finished theorems. The TOKEN, not the BIT, is the common object over which the four formalisms are cross-equated — an autoregressive Token model; the same conjectures over a bit-level family collapse to the well-known (and uninteresting) cross-formalism identifications of BIT-level information theory.*

**Notation in this chapter.** The symbols below are local to this chapter; global symbols are collected in the Notation section.

| Symbol | Description |
| ---: | :--- |
| $\mathbb{T}$ | Homotopy type theory equipped with the univalence axiom Conjecture 16.3.1. |
| $\tau, \sigma$ | Inhabited types associated with predictive classes in Conjecture 16.3.1. |
| $\mathrm{Id}_\tau(a, b)$ | Identity type; paraphrase-path between $a, b$ within type $\tau$. |
| $\mu_{\mathrm{Solo}}(\tau)$ | Solomonoff-style type measure $\propto \sum_{p:\mathcal{U}(p)=\text{ proof of }\tau} 2^{-\lvert p\rvert}$. |
| $\mathbf{Prob}, \mathbf{Geom}, \mathbf{Phys}, \mathbf{Logic}$ | The four $\infty$-categories of Conjecture 16.3.2; conjecturally equivalent. |

The hierarchical analytical framework developed in the preceding chapters integrates signal processing, information theory, statistical physics, and information geometry into a single coherent treatment of Token-based autoregressive systems. This integration is more than a stylistic choice: it suggests, but does not yet establish, that the four formalisms are *equivalent descriptions of the same underlying object*. The conjecture that they are so equivalent — that the language of probability, the language of geometry, the language of energy, and the language of logic each pick out the same mathematical structure when applied to a sufficiently expressive autoregressive Token model — is the central organizing hypothesis of the theory we formulate in this chapter.

The defining ambition of the theory is to elevate the qualitative parallels of the preceding chapters into precise **equivalences of categories**, with explicit functorial translations between sides and verifiable consequences in each. We are under no illusion that the conjectures are in their final form; they are intended as **invitations to attack**, not finished theorems. We state them because we believe the field of Token theory has reached the maturity at which the right scientific posture is no longer merely *organize what we know*, but *commit to falsifiable conjectures* that future work can either prove, refine, or refute.

## 16.1. The Translation Dictionary

We first compile, in tabular form, the translation dictionary suggested by the preceding chapters. Each row of Table 4 lists a Token-theoretic object together with its proposed counterpart on each of the four sides; rows marked with “?” denote translations that are anticipated but not yet established, and which the theory’s conjectures promote to explicit assertions — those confined to the first three columns at Section 12.11, those reaching the fourth below.

| **Token-theoretic object** | **Probabilistic side** (information theory) | **Geometric side** (information geometry) | **Physical side** (statistical physics) | **Logical side** (HoTT / categorical, prospective) |
| --- | --- | --- | --- | --- |
| Token sequence | stochastic process $\boldsymbol{U}_{1:N}$ | path on semantic manifold | trajectory in state space | term of inductive type |
| Semantic equivalence | equal predictive laws | level set | degenerate energy minimum | identity type / path |
| Attention-FFN | Markov encoder-decoder | tangent map on $\mathcal{M}$ | Boltzmann conditional density | monoidal endofunctor |
| Pre-training | log-loss minimization | optima in $\mathcal{C}_{\mathcal{M}}$ | free-energy minimization | type inhabitation |
| RLHF | directed rate-reward optimization | reward constraint | reward-tilted Gibbs measure | refinement type |
| Inference-time temperature | conditional entropy | decoder law at fixed state law | thermodynamic temperature | proof-relevance modality (?) |
| Generalization | local Rademacher bound | Riemannian curvature (?) | free-energy fluctuation (?) | parametricity (?) |
| Emergent abilities | phase transition in $I(S \to U)$ | singularity of $\mathcal{C}_{\mathcal{M}}$ (?) | thermodynamic phase transition | h-level promotion (?) |
| Reasoning | Granger dependence (?) | parallel transport along $\mathcal{C}_{\mathcal{M}}$ (?) | adiabatic evolution (?) | proof normalization (?) |

Table 4: Provisional translation dictionary of the BIT–TOKEN Theory. Entries marked “(?)” are conjectural and the subject of the explicit conjectures below.

The table makes explicit a thesis that has been only implicit in the preceding chapters: **every column is a complete description of Token theory, and rows index the same mathematical content viewed under different lenses**. This is the strong form of the hypothesis underlying the present theory.

## 16.2. Three Candidate Formalisms for the Logical Side

The “logical side” of the Token Correspondence dictionary — the rightmost column of Table 4, and the codomain of Conjecture 16.3.1 below and of Conjecture 12.11.3 at Level B — is the least developed corner of the theory. Unlike the probabilistic, geometric, and physical sides, each of which the preceding chapters develop in technical detail, the logical side appears here as an explicit *invitation to future work*. Three candidate formalisms, drawn from established traditions in mathematical logic and category theory, suggest themselves as natural substrates. We sketch them in turn.

**First, HoTT** [278]. Predictive equivalence (Definition 7.4.1.1) identifies prefixes with the same conditional target law. A path between them requires extra structure. Even a smooth prediction map can have disconnected level sets (Proposition 7.4.3.1). The proposal here is to equip each class with paths representing paraphrases. HoTT provides **identity types** for this purpose. In the $\infty$-groupoid interpretation, two paths between the same expressions may carry different evidence. Passing to the set of classes forgets those paths. Under this reading, Frege-style senses become objects of an $\infty$-groupoid. The further step in Conjecture 16.3.1 is to relate the type of a predictive judgment to that of a construction that retains the mechanism needed to evaluate an intervention. That step requires a semantics for interventions.

**Second, categorical compositionality.** The structural primitives of the Transformer — Attention, multi-head aggregation, residual connections, layer normalization, and layer stacking — admit a natural categorical reading: Attention is a functor between sequence categories, multi-head Attention is a natural transformation between single-head and multi-head functors, residual connections are the unit of a monoidal structure, layer normalization is a quotient by a scaling action, and layer stacking is iterated functor composition. This perspective has precedents in two related traditions: the systematic categorical foundations of learning developed by Fong and Spivak [245], and the linguistic compositional-semantics tradition of Coecke, Sadrzadeh, and Clark [246], [247]. Conjecture 12.11.3, stated at Section 12.11 because it needs nothing outside Level B, formalizes the proposed correspondence: the Transformer block extends to a **symmetric monoidal endofunctor** on the category of token sequences.

**Third, BHK and the Curry–Howard isomorphism.** The Brouwer–Heyting–Kolmogorov (BHK) interpretation of intuitionistic logic identifies the meaning of a proposition with the algorithmic method of its proof; the Curry–Howard isomorphism then upgrades this identification into a bijection **propositions = types**, **proofs = programs**. Both threads enter the BIT–TOKEN Theory in two distinct registers. On the **logical-empirical bridge** side, they suggest studying what is lost if a representation retains the truth of a Granger dependence judgment but discards the construction that witnesses it. Whether any of the discarded structure is needed for an intervention depends on how the mechanism is represented. The dual-process labels often attached to the two sides are avoided in stating the correspondence, since they picture two systems run in sequence, which is the arrangement the second register is meant to supersede rather than to formalize. On the **algorithmic-information** side, they equip each inhabited type with a Solomonoff-style measure (cf. Section 2.3), endowing the logical side with an internal probabilistic structure — the algorithmic dual of the Shannon-side directed information that drives the predictive layer. We make this dual identification precise, and flag its inherent tension, in the Remark following Conjecture 16.3.1. The proof assistants in Remark 16.2.1 illustrate what we can implement today.

**Remark 16.2.1** (LLM-Driven Theorem Proving: Symbol Space as Virtual Embodiment): A next-token predictor can propose a valid proof. How likely it is to propose that proof and whether the proof establishes the intended theorem are different questions. Thesis 4.3.1 relates two forecasts under a reference law. It gives neither a test of proof validity nor a bound on a model’s ability to invent a proof.

Consider the two identities $n + 0 = n$ and $0 + n = n$ for natural numbers in Lean 4 [279]. Addition reduces by recursion on its second argument. With $n$ a variable the first equality holds by definitional reduction. For the second one can use induction on $n$ or invoke a previously proved lemma. A failed attempt to close the second goal by simple reduction tells us something about that attempt. Both identities are true.

In systems such as Lean and Coq [280], the model can propose a tactic, a lemma or a complete proof. A tactic may generate new goals, and the elaborator may report a type mismatch. The next proposal can use that feedback. Once the proof is complete, the kernel checks the elaborated term against the formal statement in the given environment. A successful check is relative to the assumptions used. It leaves open whether the formal statement captures the intended claim.

This is the sense in which a proof assistant provides **virtual embodiment** on the spectrum of Chapter 15. Submitting a tactic changes the proof state, which supplies the next observation. Work on mathematical language models (Llemma [281]), interaction with Lean (LeanDojo [282]) and formal proof generation (DeepSeek-Prover [283]) illustrates different parts of that loop. As Remark 14.2.5.1 observes, even a fully specified system can yield an unexpected verdict. A proof check can certify a derivation while leaving the choice of a worthwhile conjecture open.

One can test the contribution of the loop. Give the same model the same formal problems and search budget, with intermediate proof states available in one condition and withheld in the other. Check the final submissions in the same environment and exclude unproved placeholders and additional axioms. The difference in verified success rates measures the value of intermediate feedback under this protocol. A broader conjecture about work follows. In fields where execution can be checked cheaply, more human effort may shift to choosing problems, designing specifications and testing whether a formal solution works in its intended setting.

Taken together, the three formalisms are not competing programs but complementary entry points into the same logical substrate. HoTT supplies the **identity** structure, categorical compositionality supplies the **functorial** structure, and BHK/Curry–Howard supplies the **constructive–algorithmic** structure. The conjectures of the next section assert that, when all three are made precise, they organize themselves into a single $\infty$-categorical equivalence with the probabilistic, geometric, and physical sides of Token theory.

## 16.3. Core Conjectures

The five conjectures that together constitute the falsifiable core of the BIT–TOKEN Theory are split between two chapters by what each requires. The three that identify the probabilistic, geometric and physical idioms with one another need nothing outside Level B and are stated at Section 12.11. The two stated here both require the logical corner. Each conjecture is *independently testable*: progress on any one advances the theory, and a counterexample to any one would force its revision. The two below are the strongest of the five — a bridge from probabilistic prediction to type-theoretic structure, and the global categorical equivalence of which all the others are shadows.

**Conjecture 16.3.1** (Probabilistic-Logical Bridge): At position $i$, let $\mathcal{F}_i$ be the predictive partition in Definition 7.4.1.1, with quotient $\mathcal{M}_{X \mid Y^{\mathrm{h}}}$. Suppose its classes admit a geometric realization as connected leaves of a smooth foliation. We conjecture that there exists a homotopy type theory $\mathbb{T}$ [278] with univalence and the following properties.

1. each leaf of $\mathcal{F}_i$ corresponds to a unique inhabited type $\tau \in \mathbb{T}$;
2. paraphrase paths within a leaf correspond to terms of identity types $\mathrm{Id}_\tau(a, b)$;
3. cross-leaf semantic transformations correspond to functions $f : \tau \to \sigma$ between types;
4. in the proposed encoding, the judgment that a specified history improves prediction (Pearl Level 1) belongs to the propositional fragment of $\mathbb{T}$, of truncation level at most $-1$, while retaining the mechanisms needed to compute interventions and counterfactuals (Pearl Levels 2–3) requires types of higher truncation level.

The last clause conjectures a necessity result for this representation. Establishing it would require showing which information about the mechanism is lost under propositional truncation.

The Probabilistic-Logical Bridge is the most speculative conjecture of the theory. Its fourth clause asks whether a particular encoding makes the structure needed for causal reasoning explicit. A proof would tell us what that encoding has to retain. A counterexample would rule out the proposed necessity claim. Neither conclusion would settle what an autoregressive model can learn from data that include interventions.

Clauses (i)–(iii) concern expressions, paths and maps between types. Clause (iv) involves two different orderings. Truncation level measures the identity structure of a type. Pearl's ladder classifies the questions we ask of a mechanism. The assertion $\mathbb{P}(Y = 1 \mid \mathrm{do}(X = 1)) = 1$ can itself be a proposition, even though evaluating it requires an interventional distribution.

Conversely, an observational distribution can carry a whole table of numerical values. The distinction between a judgment and the data used to establish it therefore matters on every rung.

A test of (iv) would start with a class of mechanisms and an interpretation of do inside $\mathbb{T}$. Can two mechanisms have the same truncated representation yet give different answers to a specified intervention? If so, which additional structure suffices to recover the answer? This would locate a loss in the representation and leave (i)–(iii) intact. The question connects to Subsection 14.2.6, where a proposer and a checker operate in sequence. A further aim is to describe proposals and their evidence within a single mathematical object.

**Remark 16.3.1**: **BHK and a Solomonoff-style measure on the logical side.** The BHK interpretation of intuitionistic logic — which identifies a proposition’s meaning with the algorithmic method of its proof — is the logical bedrock of the **Curry–Howard correspondence** (“propositions as types”, “proofs as programs”) underlying the HoTT side of Conjecture 16.3.1. BHK therefore equips the logical side with a natural **algorithmic-information** register (cf. Section 2.3): each inhabited type $\tau$ carries a **Solomonoff-style measure** $\mu_{\text{Solo}}(\tau) \propto \sum_{p:\mathcal{U}(p)=\text{ proof of } \tau} 2^{-|p|}$, where the sum is over proofs as programs and $\mathcal{U}$ is a fixed universal Turing machine. Conjecture Conjecture 16.3.1, if established, would identify this algorithmic-probabilistic measure on the type-theoretic side with a measure on the manifold side — giving a precise probabilistic content to the propositions-as-types correspondence in the LLM regime, and supplying the algorithmic counterpart of the Shannon-side directed information that already governs the predictive layer. The four-cornered equivalence of Conjecture 16.3.2 therefore carries a free fifth corner, **Algo**, attached to **Logic** via Curry–Howard and weighted by Solomonoff’s universal prior. We do not promote **Algo** to a separate vertex in the public statement because Curry–Howard already collapses it onto **Logic**; but the algorithmic-probabilistic duality is the silent fifth side of the dictionary.

**Caveat on the two senses of “proof.”** The construction above identifies two notions that, taken naively, are distinct. The BHK notion of **proof** is a *constructive-existence witness*: a proof of $\tau$ is a canonical term inhabiting the type, and the type-checking judgment is, by design, *decidable* (in standard HoTT formulations). The Solomonoff notion of **proof-as-program** is a *Turing-program encoding* under a fixed universal machine, equipped with a length penalty $2^{-|p|}$; here the relevant operations (the partition function, the universal prior $\mathbb{M}$, and the conditional Kolmogorov complexity $K(\tau)$) are *Turing-uncomputable*. The Curry–Howard isomorphism gives a *bijection between terms and programs of the same type*, but the two registers value programs differently: BHK asks whether a program *exists*, Solomonoff asks how *short* it is. The collapse $\text{Algo} \cong \text{Logic}$ used in the dictionary above is therefore not a theorem but a *conjectural identification*: a proof of Conjecture 16.3.1 would have to specify the protocol under which the BHK existence semantics and the Solomonoff length semantics yield equivalent measures on $\tau$ (e.g., via prefix-free Levin universal search, or via a resource-bounded

Kolmogorov complexity that aligns with constructive provability). We flag this tension rather than resolve it; resolving it is itself an open subproblem of Conjecture 16.3.1.

**Conjecture 16.3.2** (The Token Correspondence Equivalence (Strong Form)): There exist symmetric monoidal $\infty$-categories $\mathbf{Prob}$, $\mathbf{Geom}$, $\mathbf{Phys}$, $\mathbf{Logic}$, of:

- probabilistic LLM models (objects: sequence-to-sequence Markov channels; morphisms: information-preserving maps),
- statistical manifolds with IB-submanifold structure (objects: $(\mathcal{M}, g, \mathcal{C}_{\mathcal{M}})$; morphisms: Riemannian isometries respecting $\mathcal{C}_{\mathcal{M}}$),
- energy-based sequence models (objects: $(E_{\mathrm{Trf}}, T)$; morphisms: free-energy preserving maps),
- homotopy type theories with autoregressive-token semantics (objects: $\mathbb{T}$; morphisms: type-theoretic translations),

such that all four are **equivalent as $\infty$-categories**:

$$\mathbf{Prob} \cong \mathbf{Geom} \cong \mathbf{Phys} \cong \mathbf{Logic}. \tag{344}$$

Conjectures Conjecture 12.11.1, Conjecture 12.11.2, Conjecture 16.3.1, and Conjecture 12.11.3 are the *object-level shadows* of these four equivalences.

The Strong Form is the capstone of the theory: the four sides of LLM theory are not merely linked by particular dictionary entries — the pairwise conjectures of Section 12.11 together with Conjecture 16.3.1 — but are *categorically equivalent*. This is the direct analog of the categorical equivalences of geometric Langlands [284], [285]: a single mathematical structure that admits four distinct but isomorphic presentations. In framing the theory this way we borrow only a *methodological genre* — the practice, originating with Langlands’s program in number theory [286], [287], of elevating qualitative cross-domain parallels into a precise dictionary of conjectures — and make no claim to comparable depth or maturity.

The strong form is, of course, the most ambitious and least immediately tractable of the conjectures. We state it not because we expect it to be settled soon, but because the theory lacks integrity without it: each pairwise equivalence — Conjecture 12.11.1, Conjecture 12.11.2 and Conjecture 12.11.3 at Level B, Conjecture 16.3.1 here — gains its full meaning only as a manifestation of the global categorical equivalence asserted here. In this respect Conjecture Conjecture 16.3.2 plays the role of a regulative ideal that organizes a research program spanning generations.

## 16.4. Posture and Caveats

Three caveats are in order, and they apply to all five conjectures of the theory, not only to the two stated here. First, the conjectures are *programmatic* rather than technical: each invites substantial reformulation as it is attacked. Second, the conjectures are *partially overlapping*: a proof of Conjecture Conjecture 16.3.2 would entail the others, but progress on any single one is independent and valuable. Third, we do not claim that the four-sided equivalence is *mathematically deep* in its current form — whether it ultimately reflects a deep mathematical truth is itself an open question that only sustained future work can settle.

What we do claim, and claim firmly, is this: **the right scientific posture for Token theory is no longer to organize and reorganize known facts, but to commit to specific, falsifiable conjectures that bind the disparate analytical machineries into a single mathematical object**. The five conjectures are our commitment. We invite the community to attack them, refine them, and — where they are wrong — to replace them with better ones.

Taken together the five span the entire theory. The *static* horizon they map — the equivalence between the four analytical machineries of Levels B.0–B.3.2 viewed at rest — was the subject of those chapters; the *dynamic* horizon — prediction → action, the effectiveness loop closed by harness, tool-use, and a logical guarantee layer — was the subject of Chapter 14. The cross-formalism dictionary is the natural capstone of both: it asserts that the *same mathematical structure* governs the static and dynamic readings, and that the four corners of the dictionary (probabilistic, geometric, physical, logical) are merely four idioms in which one and the same Token-theoretic content can be expressed.

## 16.5. Epilogue: The TOKEN as the Atomic Substrate of the AI Era

The title of this monograph — *A BIT–TOKEN Theory of Artificial Intelligence* — names two atoms and orders neither, and that refusal to order them is the thesis. The **TOKEN** does not depose the **BIT**: this monograph proceeds from the conviction that the BIT remains the paramount intellectual achievement of the Information Era, and that what the AI Era adds is a second atom standing above it rather than a substitute for it. Meaning is carried in tokens and drives; code and action execute in bits and return. Neither direction is dispensable, which is why the two are written as a single compound rather than as a succession. This sentiment echoes a remark made by Prof. Erdal Arikan — inventor of the 5G Polar code and recipient of the 2019 Shannon Award — during a roundtable in early 2023, a remark that catalyzed the present search for an atomic substrate of the AI Era as fundamental as the BIT once was. **The BIT bridged computation and communication** — two disciplines with distinct theoretical foundations, yet inextricably bound in mutual constraint and facilitation. This monograph aligns with Kolmogorov’s philosophical stance that information theory should not be subordinated to probability theory; rather, information theory is a more primordial bedrock, and — like Turing’s edifice of computation — rests on logic. This ordering explains why Kolmogorov built algorithmic complexity on the Turing machine and then recovered Shannon entropy as the macroscopic expectation of microscopic Kolmogorov complexity. Conversely, the BHK interpretation of intuitionistic logic — in which the meaning of a proposition is identified with the **algorithmic method of its proof** — provides the logical bedrock of the **Curry–Howard Isomorphism**: **propositions as types, proofs as programs**. As civilization enters the AI Era, this monograph posits that its atomic substrate is the **TOKEN**. From this vantage point we advance a conjecture: just as the BIT forged a universal conduit between computing and communication, **the TOKEN will bridge the cognitive chasm between empiricism (associative memory, heuristic inference) and rationality (structural reasoning)** — or, in Kahneman’s dichotomy, between **System 1** and **System 2** [288]. We thus arrive at the concluding synthesis: **whereas the BIT defined the Information Era, the TOKEN will define the generative architectures of the AI Era.**

Whether the current trajectory of LLMs will culminate in **Artificial General Intelligence** (AGI) or **Artificial Super Intelligence** remains open. What this monograph maintains is that the AI Era has unmistakably begun, and that it is incumbent on the scientific community to reorganize foundational research around this newly crystallized atomic concept, constructing next-generation cognitive theories and generative systems accordingly. Whether the mechanistic act of predicting the next discrete token qualifies as “thinking” in the classical anthropocentric sense is debatable; what is not debatable is that autoregressive architectures have dramatically amplified humanity’s capacity to synthesize, integrate, and process semantic information at scale. In the face of this philosophical frontier, we may reflect upon the provocation popularized in *The Imitation Game*: **The interesting question is, just because something thinks differently from you, does that mean it’s not thinking?**

Yet as AI systems grow ever more capable at *execution* — writing code, proving theorems, generating text — a deeper question emerges: *what remains uniquely human?* The answer, we submit, is **taste** — the capacity to judge what is worth doing, what is elegant, what will endure. AI can optimize within a given objective, but it cannot choose the objective itself. It can prove a conjecture once stated, but it cannot discern which conjectures are worth stating. It can execute a research program, but it cannot judge whether that program addresses a question that will matter in fifty years. Taste is the faculty of discernment that operates *orthogonal to computational power*: it is not about processing more data or running deeper search, but about recognizing, in the vast space of possible intellectual moves, which ones possess the qualities of simplicity, generality, and inevitability that mark lasting contributions. The five conjectures of this monograph were not derived by scaling up computation; they emerged from a judgment — fallible, revisable, but irreducibly human — about what structure *ought* to unify Token theory. In the AI Era, as machines assume ever more of the labor of execution, the irreplaceable human contribution shifts decisively toward taste: the selection of problems, the framing of questions, the recognition of beauty, and the courage to commit to conjectures that may be wrong. This is not a retreat from rigor, but its complement: taste is what directs rigor toward questions that matter.

# Appendix: Machine-Checked Proofs

*A word on how the machine-checked results in this monograph were produced, and why their provenance is itself part of the argument. This appendix states the methodological position; the Lean 4 sources and verification outputs for the individual theorems are collected in the sections that follow.*

## 16.6. On the Division of Labor Between Human and Machine

Formal verification of coding theory is not new. In 2016, Hagiwara, Nakano, and Kong released **Cotoleta** — the first coding-theory library for the Lean prover — and formalized the repetition code and the Hamming $(7, 4)$ code by hand [289]; a companion line later formalized insertion/deletion codes and the Levenshtein metric [290], alongside the broader Coq-based formalization of Shannon’s theorems [291] and of linear error-correcting codes [292]. That such theorems *can* be mechanically certified was thus settled a decade ago. What kept the practice marginal was not feasibility but cost: hand-formalization is so labor-intensive that, ten years on, the frontier of the Lean line had scarcely advanced beyond textbook examples — and its Lean 2/3 artifacts do not even survive the language’s break to Lean 4, a discontinuity severe enough that the earlier libraries cannot be reused and must be rebuilt rather than ported.

The core theorems of this theory that we mark as machine-checked were reconstructed in Lean 4 with large-language-model assistance and human review. We do not present this as automation replacing the mathematician. The opposite is closer to the truth, and it is the point: the **framing** of this theory — which objects are atomic, where the Weaver levels are cut, which fixed point the dimensional purification converges to — is human work that no current model performs, while the **deductive certification** of the resulting theorems is work the human no longer needs to shoulder alone. The value of a mechanized proof here is not merely that the theorem holds, but that it makes visible where this dividing line falls.

We claim no more than that this line exists and is worth drawing. The theorems certified below are, by design, the discrete and constructive ones; the analytic core of the theory remains beyond what today’s tooling formalizes at acceptable cost, and we say so where it applies. But if the cost of certification continues to fall as it has, the reconstruction offered here is less a curiosity than a first specimen of the division of labor under which foundational work will increasingly be done. What that fall looks like once it arrives — and what it does to the prior question of *which* theorems are worth certifying — is the subject of the two sections that follow.

*Acknowledgment. This line of work owes an intellectual debt to Manabu Hagiwara, whose early formalization of coding theory in Lean — and a generously shared body of writing on machine-checked mathematics — first made concrete, to the present author, that the theorems of information and coding theory belong within the reach of a proof assistant.*

## 16.7. The September 2026 Natural Experiment

The division of labor asserted above was, when first written, a *prediction*. In September 2026 it received something close to a natural experiment, and the episode is worth recording in detail — including the respects in which the public account of it is wrong.

What happened was a relay of three stages, not a single act. Córdoba and Martínez-Zoroa had spent years constructing finite-time blow-up for the incompressible fluid equations under forcing, and had carried the construction as far as rough forcing [293]. Alpöge and Buckmaster, joined by Coiculescu on the porous-media case and assisted throughout by frontier language models, pushed the same program to *smooth* forcing and across a family of equations — incompressible porous media, two-dimensional Boussinesq, three-dimensional incompressible Euler — and certified the results in Lean 4 [294], [295].[18] OpenAI then turned a large agent ensemble on the Navier–Stokes case, obtaining a finite-time singularity for the forced equation together with a Lean formalization, and claiming statements (C) and (D) of the Clay problem description [296].[19]

Three features of that sequence bear directly on the position taken in Section 16.6, and all three cut against the reading under which a large model solved a Millennium Problem.

**First, the program was human, and stayed human.** What to construct, in which coordinates, against which self-similar ansatz — none of this was produced by the models; all of it was inherited. Buckmaster’s public statement assigns origination to Córdoba and Martínez-Zoroa in terms strong enough to propose Martínez-Zoroa for a Fields Medal [297], and Tao’s contemporaneous account reads the episode the same way [298]. The party holding the largest compute did not thereby acquire authorship of the program. Attribution settled on the legislators, which is where the argument of Section 16.6 predicts it will settle.

**Second, the unaided machine output was poor.** The authors record, in the section of the Boussinesq paper they set aside for the purpose, that the first writeup they produced iterating with a model was in their opinion the worst they had ever seen in the history of mathematics — a judgment they report was surpassed twice over by the drafts that followed for Euler and for hypodissipative Navier–Stokes [295]. The remark is about exposition rather than about the mathematics, and that is exactly its force: what the models supplied was not insight and not even presentable prose, but throughput — case exhaustion and the sheer volume of formalization labor that had kept the Lean line described above confined to textbook examples for a decade. Scribe and accelerator, not legislator — which is the split this appendix claims, observed at scale rather than argued for.

**Third — and this caveat must travel with every citation of the episode — machine-verifiable and community-accepted are different predicates, and the distance between them is structural rather than procedural.** The Lean artifacts are public, replay in the kernel with no `sorry` and only the three standard axioms, and ship with harnesses inviting

---

[18] The formalization is the code repository `fluid_lean` (Alpöge and Buckmaster, 2026), a Lean 4 formalization of the smooth-forcing blow-up results: `github.com/tristanbuckmaster/fluid_lean` (accessed 2026-10-04).

[19] The formalization is the code repository `NavierStokesAndEuler` (OpenAI, 2026), “Lean certificates accompanying Navier–Stokes and Euler results”, which ships a Comparator harness for independent kernel checking of the submitted proof terms: `github.com/openai/NavierStokesAndEuler` (accessed 2026-10-04).

independent checking[18,19]. The mathematics is not thereby accepted: the argument remains under human review, the Clay Mathematics Institute continues to list Navier–Stokes as open, and the authors disclaim the prize. The reason is not institutional caution. A kernel certifies that a proof term inhabits a stated type; it does not certify that the stated type *is* the theorem anyone meant.

The Navier–Stokes claim supplies its own illustration. Clay’s problem description offers four alternatives, and the two established — (C) and (D) — are the ones that admit an external force; the unforced problem that most readers hear in the words *Navier–Stokes was solved* is (A) and (B), and it is untouched. Nothing was overstated by the authors, who say precisely this. But the gap between the formal statement and the theorem a reader imagines was, in this instance, the entire distance between a technical advance and a Millennium Prize — and no kernel anywhere in the pipeline could have detected it. Formalization therefore does not discharge the burden of trust. It relocates that burden from the proof to the statement, where it becomes small, concentrated, and human-readable — an enormous gain, and not at all the same thing as elimination. This is the companion to the limit recorded at Remark 16.2.1: the checker settles which statements are true, is silent on which are worth proving, and is silent again on whether the formal statement faithfully renders the informal one.

The episode is thus evidence for the thesis of this appendix in both directions at once. It confirms that deductive certification has become something the author need no longer shoulder alone, and it confirms that nothing in the apparatus touches the framing act — including the small, late, and decisive framing act of writing down the formal statement.

## 16.8. Choosing What to Certify

If the cost of certifying a result collapses while the cost of *choosing what to certify* does not, the binding constraint on foundational work moves upstream. The craft that matters is then problem selection rather than proof technique, and the following four observations are what the present author takes to be its operational residue. They are set down here, in an appendix on machine-checked proof, because each of them is a consequence of the same cost collapse that made this appendix possible.

**First, generation has become cheap and verification has not, and the resulting error is one-sided.** Producing a research framework that reads as expert work — a literature review, a table of gaps, a staged roadmap — now costs almost nothing. Establishing that a claimed gap is real costs exactly what it always did: reading the nearest prior work. The two costs have decoupled by orders of magnitude. Worse, the residual error has a sign. A model asked to motivate a program will systematically overstate openness, because *this is unsolved* fits the rhetorical shape of a proposal and *this was settled in 2015* does not. In preparing a companion research program on the nonlinear optical-fiber channel alongside this monograph, two of the framework’s claimed gaps failed within twenty minutes of checking: a noise-statistics problem described as untouched had its first-order theory solved in 2015 and its joint complex-Gaussian form proved shortly after, and a proposed methodological contribution turned out to be an off-the-shelf operator-learning tool with three journal papers behind it. Neither error was subtle, and both were generated by a procedure that looked rigorous throughout. The remedy is correspondingly cheap and should be made structural: **every assertion of openness carries** **the nearest prior work, in the same table cell as the assertion**. A claimed gap that cannot name what sits closest to it is not a claim.

**Second, declare the credibility ceiling before starting, and never let the levels mix.** Table 5 separates the three strengths of claim that current practice conflates. The separation is not pedantry; it is the entire difference between a theorem and a plot.

| Level | Instrument | Strongest admissible claim | Oracle |
| --- | --- | --- | --- |
| L1 — numerical agreement | simulation; learned surrogate | a phenomenon was observed | none; internal consistency only |
| L2 — statistical significance | Monte Carlo with confidence intervals; neural information estimators | an empirical regularity holds on the sampled regime (*not* a bound) | resampling; held-out data |
| L3 — certified | analytic proof; interval arithmetic; kernel-checked formalization | a theorem | referee; rigorous enclosure; type checker |

Table 5: The credibility ladder. A result may be reported at any level, but the level must be stated, and claims from different levels may not be combined into a single conclusion.

The neural estimators of Level B are the sharpest illustration available inside this monograph, precisely because they are ours. The directed information neural estimator [299] and its transformer successor TREET [160] embed a Donsker–Varadhan variational estimate inside an alternating maximization over input distributions, and return a number that presents itself as an achievable rate. Two error sources act on that number, and **they carry opposite signs**. The alternating maximization is non-convex and will not find the global optimum — this direction is safe, since a suboptimal input distribution still induces a genuinely achievable rate. The variational estimator itself carries bias and variance and can *overshoot* — this direction is not safe. The output is therefore an L2 quantity wearing the clothes of an L3 one, and the discipline that keeps the distinction visible is not optional. What AI for Science currently overproduces is exactly this: empirical regularity dressed as theorem.

**Third, there is a comparative advantage here that should be stated rather than assumed.** The separation of achievability from converse is seventy-five years old in information theory and is enforced in every paper the field accepts. The bookkeeping that Table 5 asks for is, in this discipline, native. In an era whose characteristic failure is L2 impersonating L3, a field that already separates the two by reflex holds a structural advantage — and should say so, since the advantage is invisible from inside the habit. The same discipline sets an honest limit on the present appendix. The formalization frontier for this subject is narrow: the Rocq library of Affeldt and collaborators carries Shannon’s source- and channel-coding theorems, strong converse included, but only for discrete memoryless channels [291], [292], while mathlib4 reaches Kullback–Leibler divergence with its chain rule, and, newly, the Kraft and Kraft–McMillan inequalities, but stops short of Shannon entropy for a general distribution, of capacity, and of directed information.[20] The shape of that boundary is itself informative: the discrete, combinatorial layer of classical coding theory is arriving in the general-purpose library, while everything requiring an entropy functional is not. Continuous-alphabet channels with memory — the setting in which this monograph’s Level B results live — are formalized nowhere. Certification for the analytic core is therefore unavailable at any price today, and no roadmap should be written as though it were.

**Fourth, work where a cheap, automatic, and unforgiving oracle exists.** Remark 16.2.1 reads the type-theoretic kernel as a virtual embodiment: the action is the submission of a term, the world’s law is the checker, and the feedback is a collision that cannot be argued with. The reading generalizes past Lean. Interval arithmetic, the exact solutions of integrable systems, conserved quantities, and instrumented experiment all serve the same function, and the two routes to L3 now in practice differ in everything except this. The September episode reached its oracle through a language model and a proof kernel; the neural-discovery line of Wang and collaborators reaches its own through physics-informed approximation driven to near machine precision and then closed by rigorous enclosure [300], [301]. Where the method is cheap and the oracle absent, the opposite holds: the literature crowds immediately and depreciates just as fast, and the generative abundance described above has no counterweight at all. The oracle’s answer is also narrower than it looks, and the first specimen of Section 16.9 supplies the instance: a kernel settles whether a term is well-typed, which is not the question of whether the proof has the properties claimed for it in the surrounding prose. A proof can acquire an axiom, lose its constructivity, and typecheck exactly as before. A property asserted in the text should therefore be asserted mechanically as well, and the repository accompanying this monograph does so in continuous integration — the build fails if the trust base of either specimen widens, or if a `sorry` reaches any declaration. Taste, in the sense of Section 16.5, is what selects the problem; an oracle is what prevents taste from being the only thing that ever judges the answer.

**A consequence for the conjectures.** The five conjectures of this theory, capped by Conjecture 16.3.2, are offered as invitations to attack, and the collapse described here cuts both ways on that posture. It raises the leverage of stating a good conjecture, since legislation is the scarce act and a conjecture is its minimal unit. It also shortens the interval over which a conjecture remains a contribution rather than a solved exercise: September demonstrated that a program with a clear mechanism can be run to completion in tens of hours of agent time. We prefer to state this trade-off rather than leave the reader to find it. A conjecture mechanically clear enough to be attractive is, for that same reason, now perishable; a conjecture immune to this is usually immune because no one can see where to begin, which is a different defect and not a better one. The response is not to withhold conjectures but to recognize that their value is realized at the moment of statement rather than accrued over the years of their survival.

[20] As of Mathlib v4.34.1; see the `Mathlib/InformationTheory` directory of the mathlib4 code repository (The mathlib Community): `leanprover-community/mathlib4` (accessed 2026-10-04).

## 16.9. Formalized Theorems

What follows is the first specimen. Each entry gives the theorem as it stands in the main text, the Lean 4 source, the verification output, and — the part that matters for the argument of this appendix — an explicit statement of which half of the theorem the kernel actually certified.

### 16.9.1. Cover’s Function-Counting Theorem

Theorem 9.3.4.1 counts the dichotomies of $P$ points in general position in $\mathbb{R}^{N_{\mathrm{H}}}$ that are separable by a hyperplane through the origin, and supplies the $P = 2N_{\mathrm{H}}$ threshold behind the Gardner capacity of Definition 9.3.3.1. The theorem has two halves, and they are not of the same kind. The geometric half — that general position forces the recursion $C(P + 1, N) = C(P, N) + C(P, N - 1)$, because adjoining a point either leaves a dichotomy’s separating hyperplane intact or splits it into two within the $(N - 1)$-dimensional pencil through the new point — is a statement about real configurations. The combinatorial half is that this recursion has the stated closed form. Only the second is formalized below; the recursion is *imposed as the definition* of $C$.

Drawing that line explicitly is not a disclaimer, it is the deliverable. A reader who takes the listing on trust would be entitled to believe that Cover’s theorem is machine-checked, and it is not: what is machine-checked is everything downstream of a geometric premise that a human still has to grant. This is Section 16.7′s third observation — that the kernel certifies the term against the statement, not the statement against the world — reduced to a case small enough to inspect in full.

The source is self-contained in Lean 4 core. MATHLIB is not imported, and is not available for this purpose in any case: `Nat.choose` lives in MATHLIB, so the binomial coefficient is defined here from scratch, which has the incidental benefit of making Pascal’s rule hold by definitional unfolding.

```
def binom : Nat → Nat → Nat
  | _,     0     => 1
  | 0,     _ + 1 => 0
  | n + 1, k + 1 => binom n k + binom n (k + 1)

theorem binom_pascal (n k : Nat) :
    binom (n + 1) (k + 1) = binom n k + binom n (k + 1) := rfl

/-- `partialSum N P` is the truncated sum `∑_{k=0}^{N-1} binom P k`. -/
def partialSum : Nat → Nat → Nat
  | 0,     _ => 0
  | N + 1, P => partialSum N P + binom P N

/-- `C P N` is the number of dichotomies of `P` points in general position
in `R^N` that are linearly separable through the origin.  Cover's recursion
is imposed here as the definition; its justification is geometric and lies
outside this file. -/
def C : Nat → Nat → Nat
  | _,     0     => 0
  | 0,     _ + 1 => 0
  | 1,     _ + 1 => 2
```

```
  | P + 2, N + 1 => C (P + 1) (N + 1) + C (P + 1) N

theorem partialSum_zero (N : Nat) : partialSum (N + 1) 0 = 1 := by
  induction N with
  | zero => rfl
  | succ N ih =>
    show partialSum (N + 1) 0 + binom 0 (N + 1) = 1
    rw [ih, binom]

/-- The vertical Pascal identity for truncated sums. -/
theorem partialSum_succ (N P : Nat) :
    partialSum (N + 1) (P + 1) = partialSum (N + 1) P + partialSum N P := by
  induction N with
  | zero => simp [partialSum, binom]
  | succ N ih =>
    show partialSum (N + 1) (P + 1) + binom (P + 1) (N + 1)
       = (partialSum (N+1) P + binom P (N+1)) + (partialSum N P + binom P N)
    rw [ih, binom_pascal]
    omega

/-- **Cover's function-counting theorem** (combinatorial half). -/
theorem cover_counting (P N : Nat) : C (P + 1) N = 2 * partialSum N P := by
  induction P generalizing N with
  | zero =>
    cases N with
    | zero => rfl
    | succ N => simp [C, partialSum_zero]
  | succ P ih =>
    cases N with
    | zero => rfl
    | succ N =>
      show C (P + 1) (N + 1) + C (P + 1) N = 2 * partialSum (N + 1) (P + 1)
      rw [ih, ih, partialSum_succ]
      omega
```

The monograph also quotes the sharp threshold: at $P = 2N_{\mathrm{H}}$ exactly half of the $2^P$ labelings separate. The general statement requires binomial symmetry and a full-row sum, neither of which is available without MATHLIB. The instances below are instead closed by kernel evaluation, which is a weaker but still L3 claim — a certified fact about four specific integers rather than about all of them.

```
example : C 2 1 = 2 ^ 1 := rfl
example : C 4 2 = 2 ^ 3 := rfl
example : C 6 3 = 2 ^ 5 := rfl
example : C 8 4 = 2 ^ 7 := rfl
```

**Verification.** Checked with Lean `4.34.1`. The file elaborates with no `sorry` and no `axiom` of its own, and the trust base reported by the kernel is narrower than the usual three:

```
$ lean Cover.lean
'BitToken.cover_counting' depends on axioms: [propext, Quot.sound]
```

`Classical.choice` does not appear, so the argument is constructive. The other two are worth locating exactly, because they do not enter where one would guess. Printed declaration by declaration, the trust base is empty for `binom`, `partialSum`, `C` and the equation lemmas the compiler generates from them, and empty again for `partialSum_zero`, which is closed by induction, `rfl` and `rw`. Both axioms appear first at `partialSum_succ` — the first declaration to call `simp`, which carries `propext`, and `omega`, which carries both. The equation compiler, the usual suspect, contributes nothing.

The attribution matters because it makes the trust base a property of the tactics rather than of the theorem. Replacing that `simp` with an explicit case split, and that `omega` with the associativity and commutativity lemmas it stands in for, proves the same statement with no axioms whatever. The listing above is the proof as the machine produced it rather than the narrower variant, because what this appendix records is a division of labor and not a minimal trust base — but the distance between the two belongs to the paragraph below. The source is at `Lean/Cover.lean` in the monograph repository and requires nothing but a Lean toolchain to replay.

**Division of labor.** The human contributions were the choice of theorem, the decision to split it at the recursion rather than attempt the geometry, the formulation of `partialSum` as a truncated rather than a full sum — which is what makes the induction go through in one variable — and the identification of `partialSum_succ` as the lemma carrying the content. One more belongs on that list and is easy to overlook: `binom` is defined by the Pascal recursion rather than by factorials, which is what reduces `binom_pascal` to `rfl`. Exchange the two summands on its right-hand side and the same proof fails, commutativity of addition being a theorem rather than a definitional unfolding. The model contributions were the Lean syntax, the tactic blocks, and four rounds of repair against kernel error messages.

The second list is longer in lines and the first is longer in hours, which is the asymmetry Section 16.6 describes. The axiom trace above forces one qualification on the word *scribe*, however. A scribe does not alter what is written, and the choice of tactic does: `rw` costs nothing, `simp` costs `propext`, `omega` costs both. The model was optimizing for a term the kernel accepts, that being the only signal it receives, and the width of the trust base is invisible to that signal. Tactic selection is therefore not the syntactic contribution it appears to be. It fixes the epistemic standing of the result, and it is made by the party least equipped to notice that a choice is being made at all.

### 16.9.2. The Converse Half of Shannon’s Source Coding Theorem

The second specimen is chosen to sit exactly on the formalization boundary described in Section 16.8, so that the boundary can be seen rather than asserted. The theorem is the converse half of Shannon’s source coding theorem: no uniquely decodable code has expected length below the entropy of its source. Of its two ingredients, MATHLIB now supplies one and not the other. The Kraft–McMillan inequality — the hard combinatorial half, in which unique decodability is converted into a constraint on codeword lengths by counting concatenations — entered the library in 2026 and is used here as a black box. Shannon entropy for a general distribution is still absent, so it is defined locally, and Gibbs’ inequality in the sub-probability form the argument needs is proved from `Real.log_le_sub_one_of_pos`.

That asymmetry is the finding. A general-purpose mathematical library is absorbing the combinatorial layer of classical coding theory while the entropy functional, which is the subject’s organizing object, remains outside it. A theory choosing what to certify should read this as a map of where certification is currently cheap.

```
import Mathlib.InformationTheory.Coding.KraftMcMillan
import Mathlib.Analysis.SpecialFunctions.Log.NegMulLog

open Finset Real
namespace BitToken
variable {ι : Type*} [Fintype ι]

/-- Shannon entropy in nats.  Mathlib has no general Shannon entropy,
so the definition is local. -/
noncomputable def H (p : ι → ℝ) : ℝ := ∑ i, Real.negMulLog (p i)

lemma H_eq_neg_sum (p : ι → ℝ) : H p = -∑ i, p i * Real.log (p i) := by
  simp [H, Real.negMulLog, Finset.sum_neg_distrib]

/-- **Gibbs' inequality**, in the sub-probability form the coding converse
needs: no strictly positive `q` of total mass at most one scores better
than `p` itself under the `p`-weighted log likelihood. -/
theorem gibbs {p q : ι → ℝ} (hp : ∀ i, 0 ≤ p i) (hp1 : ∑ i, p i = 1)
    (hq : ∀ i, 0 < q i) (hq1 : ∑ i, q i ≤ 1) :
    ∑ i, p i * Real.log (q i) ≤ ∑ i, p i * Real.log (p i) := by
  have key : ∀ i ∈ (univ : Finset ι),
      p i * Real.log (q i) - p i * Real.log (p i) ≤ q i - p i := by
    intro i _
    rcases eq_or_lt_of_le (hp i) with h | h
    · simp [← h, (hq i).le]
    · have hlog : Real.log (q i) - Real.log (p i) = Real.log (q i / p i) :=
        (Real.log_div (hq i).ne' h.ne').symm
      have hstep : Real.log (q i / p i) ≤ q i / p i - 1 :=
        Real.log_le_sub_one_of_pos (div_pos (hq i) h)
      have := mul_le_mul_of_nonneg_left hstep (hp i)
      have hfield : p i * (q i / p i - 1) = q i - p i := by field_simp
      nlinarith [this, hlog, hfield]
  have hsum := Finset.sum_le_sum key
  rw [Finset.sum_sub_distrib, Finset.sum_sub_distrib, hp1] at hsum
  linarith

/-- **Shannon's source coding theorem, converse half.** -/
theorem source_coding_converse
    {α : Type*} [Fintype α] [Nonempty α] [DecidableEq (List α)]
    {p : ι → ℝ} (hp : ∀ i, 0 ≤ p i) (hp1 : ∑ i, p i = 1)
    {c : ι → List α} (hc : Function.Injective c)
    (hud : InformationTheory.IsUniquelyDecodable
            ((univ.image c : Finset (List α)) : Set (List α))) :
    H p ≤ Real.log (Fintype.card α) * ∑ i, p i * (c i).length := by
  set D : ℝ := (Fintype.card α : ℝ) with hD_def
  have hDpos : 0 < D := by
    simpa [hD_def] using (Fintype.card_pos_iff.mpr ‹Nonempty α›)
  set q : ι → ℝ := fun i => (1 / D) ^ (c i).length with hq_def
  have hqpos : ∀ i, 0 < q i := fun i => pow_pos (by positivity) _
```

```
  -- Kraft-McMillan, transported along the injection `c`.
  have hq1 : ∑ i, q i ≤ 1 := by
    have h := hud.finsetSum_one_div_card_pow_length_le_one
    rwa [Finset.sum_image (fun a _ b _ h => hc h)] at h
  have hlogq : ∀ i, Real.log (q i) = -((c i).length : ℝ) * Real.log D := by
    intro i
    simp only [hq_def, one_div, inv_pow, Real.log_inv, Real.log_pow]
    ring
  have hgibbs := gibbs hp hp1 hqpos hq1
  have hrw : ∑ i, p i * Real.log (q i)
      = -(Real.log D * ∑ i, p i * ((c i).length : ℝ)) := by
    simp only [hlogq, Finset.mul_sum]
    rw [← Finset.sum_neg_distrib]
    exact Finset.sum_congr rfl fun i _ => by ring
  rw [hrw] at hgibbs
  rw [H_eq_neg_sum]
  linarith
```

A binary specialization follows in five lines and recovers the statement in the form the monograph uses — entropy in bits bounds expected codeword length from below:

```
theorem source_coding_converse_binary
    {p : ι → ℝ} (hp : ∀ i, 0 ≤ p i) (hp1 : ∑ i, p i = 1)
    {c : ι → List Bool} (hc : Function.Injective c)
    (hud : InformationTheory.IsUniquelyDecodable
            ((univ.image c : Finset (List Bool)) : Set (List Bool))) :
    H p / Real.log 2 ≤ ∑ i, p i * (c i).length := by
  have h := source_coding_converse hp hp1 hc hud
  rw [show ((Fintype.card Bool : ℕ) : ℝ) = 2 by simp] at h
  rw [div_le_iff₀ (Real.log_pos (by norm_num))]
  linarith [h]
```

**Verification.** Lean `4.34.1`, MATHLIB pinned at `v4.34.1`. The build is clean — no `sorry`, no warnings — and the trust base is the standard three:

```
$ lake build
Build completed successfully (2255 jobs).
'BitToken.source_coding_converse' depends on axioms:
  [propext, Classical.choice, Quot.sound]
```

`Classical.choice` appears here where it did not in the first specimen, and the reason is worth a sentence, because it is the kind of thing a reader is entitled to want explained rather than waved through: it enters through the real numbers, which MATHLIB constructs with choice, and not through any step of the argument above.

**Division of labor.** Unlike the first specimen, the mathematics here was not in question for a moment — the proof is in every textbook. What the human supplied was the judgment that this theorem, rather than a more impressive-sounding one, is the right probe: it is the shortest statement whose formalization requires crossing the line between what the library has and what it does not. The machine supplied the Lean, in three rounds. The useful observation is that the second specimen took less human time than the first while certifying a more substantial theorem, because the scarce input was never the proof.

A caution against generalizing from the above. Both specimens are discrete. The analytic core of this monograph — the directed-information capacity of a continuous-alphabet channel with memory — is not reachable by the same route, and Section 16.8 gives the reason: the prerequisites do not exist in any library, in any prover. The two theorems certified here mark where the ground is currently solid, which is a smaller region than the enthusiasm around the September episode would suggest.

# Notation

For ease of reference, we collect the global symbols of the monograph: those that keep a single meaning throughout, grouped by the conceptual layer in which each is first defined. Symbols local to a chapter are listed in a short notation table at the head of that chapter and are valid only within it; throwaway constants and dummy variables of a single proof ($\alpha, \beta, \delta, \varepsilon, c$, summation indices, generic random variables) are not listed. A chapter-local symbol may reuse a global letter only if it carries a subscript or decoration, is declared locally, and the global object does not appear in the same scope; for instance, the Doob martingale $M_i$ of Corollary 4.2.3.2 coexists with the vocabulary size $M$, which is written $|\Omega|$ there. The one declared exception is Level A (Chapter 2), which precedes the token substrate and uses $n$, $X_i$, $Y_i$ in their classical block-coding sense, as stated in its local table. Within each table, entries follow the order in which they appear in the text, and the annotation following each symbol points to the definition or section in which it is introduced.

We use $d$ for a distance or distortion, as in $d_{\mathrm{e}}$, $d_{\mathrm{s}}$ and $d_{\mathrm{RD}}$. Dimensions usually take the letter $\kappa$, including $\kappa_{\mathrm{geo}(\varepsilon)}$ for geometric compression, $\kappa^*(\delta)$ for the minimum per-step code width, $\kappa_{\mathrm{PD}}$ for pseudo-dimension, $\kappa_{\mathrm{rep}}$ for representation width and $\kappa_{\mathrm{st}}$ for state width. In Attention formulas $d_k$ denotes the width of the queries and keys of a head, also written $d$ in Chapter 8. The vocabulary size $M = |\Omega|$ is also the ambient embedding dimension in the one-hot convention of Definition 3.2.2.1. Bold letters denote vectors or matrices. Uppercase random variables have lowercase realizations. Bare $T$ denotes the vocabulary sampling temperature.

## Sets, Spaces, and Indices

| Symbol | Description |
| ---: | :--- |
| $\Omega$ | Vocabulary, $\lvert\Omega\rvert = M$ Definition 3.2.1.1. |
| $M$ | Vocabulary size Definition 3.2.1.1. |
| $\omega_m$ | The $m$-th discrete token, $m = 1, \ldots, M$ Definition 3.2.1.1. |
| $\mathbb{P}, \hat{\mathbb{P}}$ | Ground-truth and empirical token measures on $2^\Omega$ Definition 3.2.1.1; bare $\mathbb{P}$ is also the generic probability. |
| $\mathbb{S}^{M-1}$ | Unit sphere in $\mathbb{R}^M$ Definition 3.2.2.1. |
| $e : \Omega \to \mathbb{S}^{M-1}$ | Embedding map; $\boldsymbol{s}_m := e(\omega_m)$ Definition 3.2.2.1. |
| $\boldsymbol{s}_m, \boldsymbol{s}_m^*$ | Codebook atoms for the $m$-th vocabulary token: ambient $\boldsymbol{s}_m = e(\omega_m) \in \mathbb{S}^{M-1}$ and operational $\boldsymbol{s}_m^* = e_1^*(\omega_m) \in \mathbb{S}^{\kappa_{\mathrm{rep}}-1}$, the rows of $\boldsymbol{E}$ and $\boldsymbol{E}^*$. The bold-$\boldsymbol{s}$ symbol is reserved for **vocab-indexed** codebook atoms; bold-$\boldsymbol{u}$ is reserved for **sequence-indexed** semantic vectors and generic sphere points. |
| $n, N$ | Prompt length and *fixed* generation horizon; generation step $i = n + 1, \ldots, N$. Used in the design-time register, where $N$ is a deterministic per-sequence normalization. |
| $\tilde{N}$ | Runtime stopping time at the first end-of-sequence token or exhaustion of the generation budget, whichever comes first Subsection 4.2.3. Runtime objectives take expectations over the random horizon. |

| Symbol | Description |
| ---: | --- |
| $\triangleleft$ | End-of-sequence token. Its first occurrence ends generation if the budget has not already been exhausted. |
| $\boldsymbol{U}_i, \boldsymbol{u}_i$ | Random token vector at step $i$ and its realization: $\boldsymbol{U}_i = e_1^*(X_i)$ for a prompt token and the sampled codebook atom $\boldsymbol{s}_{m_i}^*$ for a generated one. Lowercase $\boldsymbol{u}$ (deterministic / realization) vs uppercase $\boldsymbol{U}$ (random variable) is the universal case convention. Step $i$ refers to the prompt for $i \in \{1, ..., n\}$ and to the autoregressive generation for $i \in \{n + 1, ..., N\}$ ($\tilde{N}$ in the runtime register); the input prompt is written $\boldsymbol{u}_{1:n}$ when held fixed. The joint sequence $\boldsymbol{U}_{1:N}$ comprises both, with the role inferred from the surrounding index range. |
| $X_i, Y_i$ | Discrete prompt token ($i \leq n$) and discrete generated token ($i > n$), $Y_i = \varphi(\boldsymbol{U}_i)$. |
| $\varphi$ | Decoder: codebook lookup $\boldsymbol{s}_m^* \mapsto \omega_m$, i.e. $\varphi = (e_1^*)^{-1}$ on the codebook; a bijective relabeling, all decoding randomness being in the transition law Eqn. (90)°. |
| $N_{\mathrm{ctx}}$ | Context-window size of the Transformer Remark 4.2.3.4. |

## Level 0 — Computational Substrate (Signal Processing)

| Symbol | Description |
| ---: | --- |
| $\kappa$ | Target dimension. A JL projection compresses the ambient table when $\kappa < M$ Theorem 3.2.3.3. |
| $\kappa_{\mathrm{geo}}(\varepsilon)$ | Least dimension for a map of the token support with GW distance at most $\varepsilon$ under its induced law Section 12.10. |
| $b, \mathbb{S}_b^{\kappa-1}, \mathbb{R}_b^{\kappa}$ | Numerical precision in bits per coordinate (or per parameter); the finite set of unit vectors, and the set of all vectors, of $\mathbb{R}^{\kappa}$ representable at that precision, each of size at most $2^{\kappa b}$ Definition 3.2.4.1. |
| $\kappa^*(\delta)$ | Minimum width per code for a step-wise optimal family at precision $b$ with loss at most $\delta$ bits per step given all earlier codes Definition 3.2.4.1. |
| $\kappa_{\mathrm{rep}}$ | Actual representation width. A single state at precision $b$ carries at most $\kappa_{\mathrm{rep}} b$ bits Proposition 6.9.1. |
| $e^*, e_i^*$ | Step-wise optimal causal encoder family at a given dimension $\kappa$, with $e_i^* : \Omega^i \to \mathbb{S}_b^{\kappa-1}$ and $\boldsymbol{C}_i = e_i^*(X_{1:i})$ Definition 3.2.4.1. The operational input table uses an injective single-token map $e_1^*$. |
| $\boldsymbol{C}_i$ | Contextual representation $\boldsymbol{C}_i = f_i(X_{1:i})$ of the prefix, the variable of Definition 3.2.4.1, Definition 6.5.2, and CPC; distinct from the token vector $\boldsymbol{U}_i$. The letter follows the context $c_t$ of CPC [93]; the Mamba2 readout projection is written $\boldsymbol{W}_{\mathrm{C}}$. |
| $\boldsymbol{E}$ | Ambient codebook matrix $[\boldsymbol{s}_1, ..., \boldsymbol{s}_M]^T \in \mathbb{R}^{M \times M}$; stacks the ambient embedding map $e$ of Definition 3.2.2.1 across the vocabulary. |

| Symbol | Description |
|---:|:---|
| $\boldsymbol{E}^*$ | Operational codebook $[e_1^*(\omega_1), ..., e_1^*(\omega_M)]^T \in \mathbb{R}^{M \times \kappa_{\text{rep}}}$ for the injective token lookup Subsection 3.2.4. |
| $\tilde{\boldsymbol{v}}_i$ | Attention output at step $i$: $\sum_{j=1}^{i-1} \pi_{ij} \boldsymbol{W}_{\text{v}} \boldsymbol{u}_j$ Definition 3.3.1. |
| $\pi_{ij}$ | Softmax Attention weight at query position $i-1$ attending to prefix position $j$ Definition 3.3.1. |
| $\boldsymbol{q}_{i-1}, \boldsymbol{k}_j, \boldsymbol{v}_j$ | Query, key, value vectors $\boldsymbol{W}_{\text{q}} \boldsymbol{u}_{i-1}$, $\boldsymbol{W}_{\text{k}} \boldsymbol{u}_j$, $\boldsymbol{W}_{\text{v}} \boldsymbol{u}_j$. |
| $\boldsymbol{J} = \boldsymbol{W}_{\text{q}}^T \boldsymbol{W}_{\text{k}}$ | Bilinear interaction matrix. The score is scaled by $\frac{1}{\sqrt{d_k}}$ before the position softmax. |
| $\Psi_{\text{FFN}}$ | Non-linear FFN mapping acting on $\tilde{\boldsymbol{v}}_i$ Definition 3.3.1. |
| $\boldsymbol{z}_i, m_i$ | Logit vector $\boldsymbol{E}^* \Psi_{\text{FFN}}(\tilde{\boldsymbol{v}}_i) \in \mathbb{R}^M$ and sampled vocabulary index, $\boldsymbol{U}_i = \boldsymbol{s}_{m_i}^*$ Definition 3.3.1. |
| $\mathbb{P}(\boldsymbol{U}_i \mid \boldsymbol{U}_{1:i-1}; \mathcal{P})$ | Transition law of the LLM channel Eqn. (90)°; equals $\mathbb{P}_{\text{Trf}}$ under pure temperature sampling, and absorbs any truncation heuristic (top-$k$, nucleus). |
| $\mathcal{P}$ | Transformer parameter configuration $\{\boldsymbol{W}_{\text{q}}, \boldsymbol{W}_{\text{k}}, \boldsymbol{W}_{\text{v}}, \mathcal{W}, \mathcal{B}\}$ Definition 3.3.1. |
| $E_{\text{Trf}}(\omega_m; \mathcal{P})$ | Global Transformer energy $-\langle \boldsymbol{s}_m^*, \Psi_{\text{FFN}}(\tilde{\boldsymbol{v}}_i) \rangle$ Definition 9.3.1. |
| $\mathbb{P}_{\text{Trf}}, Z_{\text{Trf}}$ | Vocabulary-level Boltzmann distribution at temperature $T$ and its partition function Definition 9.3.1. |
| $T$ | Thermodynamic (sampling) temperature, $T > 0$. |
| $B$ | Uniform energy bound $\lvert E_{\text{Trf}}(\cdot; \theta) \rvert \leq B$ Theorem 9.3.2.1. |

## Level 1 — End-to-End Information Theory

| Symbol | Description |
|---:|:---|
| $I(X; Y)$ | Shannon mutual information; symmetric in its arguments. |
| $H(X), H(\mathbb{P}; \mathbb{Q})$ | Entropy and cross-entropy. |
| $D_{\text{KL}}(\mathbb{P} \parallel \mathbb{Q})$ | Kullback–Leibler divergence. |
| $C$ | Shannon channel capacity $\max_{\mathbb{P}(X)} I(X; Y)$. |
| $R(\varepsilon_D)$ | Rate–distortion function. |
| $I(X_{1:n} \to Y_{1:n})$ | Massey's directed information $\sum_i I(X_{1:i}; Y_i \mid Y_{1:i-1})$ Definition 2.4.2.2. |
| $\imath(X_{1:n} \to Y_{1:n})$ | Directed information density; realization-level analog of $I(X_{1:n} \to Y_{1:n})$ Definition 2.4.3.2. |
| $\text{TE}_i(X \to Y)$ | Transfer entropy from the last $L$ source symbols before $i$, given the last $L$ output symbols Definition 4.2.4.1. |
| $\mathcal{P}^\dagger$ | Pre-training-aligned parameter configuration Theorem 4.2.2.1. |
| $\mathcal{P}^\ddagger$ | Post-training-aligned configuration; refinement of $\mathcal{P}^\dagger$ under a reward objective. |
| $\imath(\boldsymbol{U}_{1:n} \to \boldsymbol{U}_{n+1:i}; \mathcal{P}^\ddagger)$ | Cumulative information gain $\imath_i$ at step $i$ Definition 4.2.3.1. Its Doob decomposition is given in Theorem 4.2.3.1. |

| Symbol | Description |
| ---: | :--- |
| $\mathcal{F}_i$ | History $\sigma(\boldsymbol{U}_{1:i})$ through step $i$, including the prompt. The conditional mean before the draw uses $\mathcal{F}_{i-1}$ Theorem 4.2.3.1. |
| $\mathcal{H}_{i-1}, \mathcal{H}_{i-1}^{-}$ | Full and restricted histories in Definition 4.3.1. For prompt prediction, $\mathcal{H}_{i-1} = \sigma(\boldsymbol{U}_{1:i-1}) = \mathcal{F}_{i-1}$ and $\mathcal{H}_{i-1}^{-} = \sigma(\boldsymbol{U}_{n+1:i-1})$. |
| $\Delta\imath_i, \imath_{\tilde{N}}$ | Semantic information density of the token at step $i$ (log-ratio of the two Granger conditionals) Definition 4.2.3.2, and the shorthand $\imath_{\tilde{N}} = \imath(\boldsymbol{U}_{1:n} \to \boldsymbol{U}_{n+1:\tilde{N}})$ Definition 4.2.3.1. |
| $D_i^{\pi}$ | Conditional mean gain under policy $\pi$ given $\mathcal{F}_{i-1}$, equal to the one-step KL on active steps and zero after stopping Theorem 4.2.3.1. |
| $c = (8B \log_2 e)/T$ | Bound in bits on martingale increments for untruncated softmax with bounded energies Lemma 4.2.3.1. |
| $D_{\min}^{\text{step}}$ | Uniform step-wise lower bound on the conditional KL for a given prompt law Corollary 4.2.3.2. |
| $D_{\max}$ | Common ceiling on conditional mean gains across policies, in bits per token Lemma 5.4.1. |
| $D_{\min}$ | Lower bound on the ratio of mean gain to mean length for one policy Theorem 5.4.1 or all feasible policies Corollary 5.4.1. |
| $w(\boldsymbol{u} \to \boldsymbol{y}), W$ | Learned score of a prompt–answer pair and the mean reward floor Definition 4.2.2.2. |
| $\mathcal{V}, g_{\mathcal{V}}, I_{\mathcal{V}}$ | Family of checks, common answer-class map and retained prompt information for a fixed policy Remark 4.2.3.1. |
| $w_{\text{task}}(\tau, y)$ | Score of answer $y$ against task $\tau$ in the inference problem of Definition 4.2.3.3. |
| $C_{\text{sem}}(W)$ | Supremum of mean prompt-to-answer information over feasible prompting policies Definition 4.2.3.3. The fixed-cost coding interpretation requires the hypotheses of Theorem 4.2.3.2. |
| $\tilde{R}(W; \mathcal{P}^{\ddagger})$ | Least mean information gain over feasible prompting policies, in bits per query Definition 5.4.1. |
| $\Xi_{\text{tok}}(W; \mathcal{P}^{\ddagger})$ | Token complexity. Infimum of expected generated length over feasible policies Definition 5.3.1. The extension to harnesses counts new tokens across all calls Definition 5.5.2. |
| $\Gamma(W)$ | Capacity–demand gap $C_{\text{sem}}(W) - \tilde{R}(W; \mathcal{P}^{\ddagger}) \geq 0$ Eqn. (142)°. |
| $N_{\text{obs}}$ | Number of observations at the verifier’s stopping time Proposition 13.2.4.1. |
| $D_{\text{ver},t}, D_{\text{ver}}$ | Conditional KL divergence at check $t$ and its uniform ceiling in bits per observation Theorem 14.4.1. |

## Operators

| Operator | Meaning |
| ---: | :--- |
| $\to$ | In $I(X \to Y)$: Massey-directed (causal) dependence. |

| Operator | Meaning |
| ---: | --- |
| ; | In $I(X; Y)$: symmetric Shannon mutual-information separator. |
| $\mathrm{do}(\cdot)$ | Pearl’s intervention operator. |
| $Y_{x'}$ | Potential outcome of $Y$ under counterfactual assignment $X = x'$ (Neyman–Rubin). |
| $\mathrm{softmax}$ | Softmax operator; maximum-entropy distribution under empirical-mean constraints. |

## Recurring Abbreviations

| Abbreviation | Full Form |
| ---: | --- |
| ACE | Alternating Conditional Expectation. |
| AGI | Artificial General Intelligence. |
| AI | Artificial Intelligence. |
| AIXI | Hutter’s universal agent (Solomonoff induction $\xi$ composed with Bellman planning). |
| ANN | Approximate Nearest Neighbor (search). |
| Attn / FFN / Trf | Attention / Feed-Forward Network / Transformer — module- and model-level subscripts $\mathcal{P}_{\mathrm{Attn}}$, $\mathcal{P}_{\mathrm{FFN}}$, $E_{\mathrm{Trf}}$, $\mathbb{P}_{\mathrm{Trf}}$, $Z_{\mathrm{Trf}}$; bare $T$ is reserved for temperature (token complexity is $\Xi_{\mathrm{tok}}$, transfer entropy $\mathrm{TE}_i$). |
| BHK | Brouwer–Heyting–Kolmogorov interpretation. |
| CDM | Canonical Dependence Matrix. |
| CEO | Chief Executive Officer problem (multiterminal source coding). |
| CPC | Contrastive Predictive Coding. |
| CUA | Computer-Use Agent. |
| DMC / DNFC | Discrete Memoryless Channel / Discrete No-Feedback Channel (Massey’s no-feedback usage condition) Definition 2.4.2.1. |
| DRRF | Directed Rate–Reward Function. |
| EBM | Energy-Based Model. |
| ELBO | Evidence Lower Bound. |
| FAST | Frequency-space Action Sequence Tokenization (action tokenizer for VLA models). |
| FIM | Fisher Information Matrix. |
| GDoF | Generalized Degrees of Freedom. |
| GW | Gromov–Wasserstein. |
| HGR | Hirschfeld–Gebelein–Rényi (maximal correlation). |
| HoTT | Homotopy Type Theory. |
| IB | Information Bottleneck. |
| InfoNCE | Information Noise-Contrastive Estimation. |
| JEPA | Joint-Embedding Predictive Architecture. |
| JL | Johnson–Lindenstrauss. |
| K-FAC | Kronecker-Factored Approximate Curvature. |

| Abbreviation | Full Form |
| ---: | :--- |
| KL | Kullback–Leibler (divergence). |
| KV | Key–Value (cache). |
| LDPC | Low-Density Parity-Check (codes). |
| LLM | Large Language Model. |
| MAC / BC / IC | Multiple-Access / Broadcast / Interference Channel; S- prefix denotes their semantic counterparts. |
| MINE / DINE | Mutual / Directed Information Neural Estimator. |
| MoE | Mixture of Experts. |
| NLP | Natural Language Processing. |
| NTP | Next-Token Prediction. |
| RAG | Retrieval-Augmented Generation. |
| RIP | Restricted Isometry Property. |
| RL / RLHF | Reinforcement Learning / Reinforcement Learning from Human Feedback. |
| RSSM | Recurrent State-Space Model. |
| SID | Semantic Information Distillation. |
| SSM | State-Space Model. |
| TIN | Treating Interference as Noise. |
| TREET | Transfer Entropy Estimation via Transformers. |
| VAR | Vector Autoregression. |
| VLA / VLM | Vision–Language–Action (model) / Vision–Language Model. |

# Index of Figures

# Index of Tables

*“Life, uh, finds a way.”*

— Dr. Ian Malcolm, *Jurassic Park* (1993)